\documentclass[11pt]{article}

\usepackage[usenames,dvipsnames]{xcolor}
\usepackage[a4paper]{geometry}
\usepackage[english]{babel}
\usepackage{cite,enumerate,enumitem,booktabs,float,graphicx}
\usepackage[utf8]{inputenc}
\usepackage{amsmath,amssymb}
 
\usepackage{caption}
\usepackage{scalerel}
\usepackage{mathtools}
\usepackage{graphicx, nicefrac}
\usepackage{wrapfig}
\usepackage{xcolor}
\usepackage{braket}
\usepackage{soul}
\usepackage{comment}
\usepackage{color,soul}
\usepackage{yfonts}
\usepackage{subcaption}
\usepackage{cite}
\usepackage{amsfonts} 
\DeclareMathSymbol{\sm}{\mathbin}{AMSa}{"39}
\numberwithin{equation}{section}

\usepackage[T1]{fontenc}
\usepackage[utf8]{inputenc}
\usepackage{lmodern}

\makeatletter
\g@addto@macro\bfseries{\boldmath}
\makeatother

\usepackage{bm,amsmath,amssymb,tensor,mathtools}
\numberwithin{equation}{section}
\usepackage{nth}

\usepackage{tikz}
\usetikzlibrary{cd}

\usepackage{caption}

\usepackage[pdftex]{hyperref}
\definecolor{dark-blue}{rgb}{0.15,0.15,0.4}
\hypersetup{
  colorlinks,
  linkcolor={dark-blue},
  citecolor={blue}
}

\usepackage{enumitem}
\usepackage{amsthm}
\usepackage{array}

\usepackage{authblk}

\newcommand{\T}{\mathcal{T}}

\definecolor{darkgreen}{rgb}{0.0, 0.4, 0.1}
\definecolor{darkyellow}{rgb}{0.75, 0.75, 0.1}

\title{\textbf{Post-Newtonian and Multipolar Post-Minkowskian Expansions for Radiative Sources in Transverse Gauge}
}

\date{\today}
\author[1]{Jelle Hartong}
\author[1,2]{J\o rgen Musaeus}
\affil[1]{
  School of Mathematics and Maxwell Institute for Mathematical Sciences,
  \protect\\
  University of Edinburgh,
  Peter Guthrie Tait Road,
  Edinburgh EH9 3FD, UK
}
\affil[2]{School of Mathematical Sciences and STAG Research Centre, University of Southampton, Southampton, United Kingdom, SO17 1BJ}

\begin{document}

\maketitle
\thispagestyle{empty}

\begin{abstract}
In this paper we continue the development of the framework, put forward in [Phys. Rev. D 109, 124058 (2024)] by the same authors, for the post-Newtonian expansion of a radiative source in any gauge that admits a Newtonian limit. In this framework a multipolar post-Minkowskian (MPM) expansion outside the matter source is glued onto the post-Newtonian expansion in the near zone by the method of matched asymptotic expansions. Using a decomposition of the metric into transverse and longitudinal fields, the MPM field equations reduce at each order to Poisson and relativistic wave equations for the transverse fields, supplemented by gauge fixing equations for the longitudinal fields. We construct the general homogeneous solution to the transverse fields in the MPM expansion, under no-incoming-radiation boundary conditions at past null infinity, in terms of symmetric tracefree tensors. Throughout the paper we apply our framework to transverse gauge which is defined by $\partial_{i}h_{it} = 0$ and $\partial_j (h_{ij}- \frac{1}{3} \delta_{ij} h_{kk}) =0$ with $g_{\mu \nu} = \eta_{\mu \nu} + h_{\mu \nu}$ and $\eta_{\mu \nu}$ the Minkowski metric in inertial coordinates. This serves as a proof of principle of our framework and at the same time it is an interesting gauge choice in its own right. In transverse gauge only the transverse-traceless part of the spatial metric obeys a wave equation, and all other components obey Poisson-type equations. We construct a particular solution at order $G^2$ that satisfies the gauge condition and that is independent of the exterior-zone cutoff. We  show that the contributions of the particular solution that come from wave-zone integrals do not affect the near-zone metric until 4PN order. We explicitly compute the transverse gauge near-zone metric to 2.5PN order (and the far-zone metric to 1PN order beyond the quadrupole formula) for a compactly supported perfect fluid. The half-PN orders in the near zone are particularly simple with the 1.5PN order vanishing and the 2.5PN order corresponding to the Schäfer radiation-reaction gauge.

\end{abstract}

\newpage
\tableofcontents
\newpage
\section{Introduction}

This is a companion paper to Ref.~\cite{Hartong:2023ckn} in which we introduced a framework for the post-Newtonian expansion of radiative sources that can be applied to any gauge that admits a Newtonian limit.
The post-Newtonian expansion is a weak field and slow motion approximation of general relativity. This approximation scheme is almost as old as the theory of general relativity itself and has been an essential analytical tool for producing predictions of the theory. The approximation was first used by Einstein to calculate the correction to the perihelion precession of Mercury's orbit \cite{einstein1915erklarung} but has since undergone several stages of development. Despite the expansion being widely applied in general relativity, recent developments in post-Newtonian theory have largely been driven by the need for accurate predictions in the two-body problem, where the expansion is used to model the orbital evolution of compact binaries and the associated gravitational wave signal during the early inspiral phase. Modern approaches to the post-Newtonian expansion of the two-body problem include an effective field theory approach\cite{Goldberger:2004jt,Porto:2016pyg,Levi:2018nxp}, a Hamiltonian approach \cite{SCHAFER198581,Schafer:2018jfw} as well as the Blanchet-Damour (BD) approach\footnote{Also known as the MPM-PN approach.} \cite{damour1983gravitational,Blanchet:1985sp,blanchet1987radiative,Blanchet:1989ki,Blanchet:1992br,PhysRevD.51.2559,LucBlanchet_1998,Damour:1990ji,PhysRevD.47.4392,PhysRevD.65.124020,PhysRevD.72.044024} and the DIRE approach\cite{Will:1996zj,Pati:2000vt,Pati:2002ux,Will:2005sn,Wang:2007ntb,Mitchell:2007ea}. Of these, the BD and DIRE approaches are the most closely related to the present work. The BD and the DIRE approaches provide a method for calculating the approximate metric anywhere in the spacetime and are applicable to any compact matter source not just the two-body problem.

These methods, particularly the Blanchet-Damour approach, have been enormously successful in producing predictions for the orbital evolution and gravitational wave signal in the two-body problem. The approach played a crucial role in a recent milestone where the equations of motion of non-spinning compact binaries are now known to 4PN order\footnote{With the radiation-reaction force even being computed to $4.5$PN order (which is 2PN orders past the leading order radiation reaction force at 2.5PN) \cite{Blanchet:2024loi,Blanchet:2026suq}.} \cite{Foffa_2019,Foffa_2019_2,Marchand_2018,Bernard_2017,Damour_2016,Damour_2014,Bernard:2015njp}\footnote{As is reflected in the papers cited here these results were also obtained independently with EFT and ADM-Hamiltonian methods.}, while the gravitational wave energy flux and the phase are now known to 4.5PN order (beyond the quadrupole formula) for quasi-circular orbits \cite{Blanchet_2023_2,Blanchet_2023,Trestini_2023,Larrouturou_2022,Blanchet_2022,Marchand_2016,Marchand_2020,Larrouturou:2021dma,Henry:2021cek,Trestini:2022tot}.  One potential drawback of the BD and the DIRE approach, at least from a theoretical standpoint, is that they heavily rely on one specific gauge choice for solving the field equations, namely the harmonic gauge. More specifically, their starting point is the Landau–Lifshitz formulation of Einstein's field equations in harmonic gauge which is given by a relativistic wave equations for the metric deviation $\sqrt{-g}\,g^{\mu\nu}-\eta^{\mu\nu}$, sourced by the matter stress-energy tensor and terms that are non-linear in the metric \cite{poisson2014gravity,Blanchet2014}.

Meanwhile, there exists a different approach to the non-relativistic limit of gravity started by Cartan \cite{cartan1923varietes,cartan1924varietes,Friedrichs:1928,Trautman:1963,Trautman:1964}, which focuses on retaining the geometrical aspects of general relativity. This is known as Newton--Cartan gravity and can be thought of as the covariant generalization of Newtonian gravity. The main lesson of Cartan's work (which was made particularly clear in the work of Trautman \cite{Trautman:1963}) is that the geometric interpretation of gravity is not unique to general relativity and also applies to Newtonian gravity. The diffeomorphism covariant description of Newtonian gravity is called Newton--Cartan gravity. The difference is that in Newton-Cartan gravity the local observer experiences Galilean relativity instead of special relativity \cite{Andringa:2010it}. This approach to non-relativistic gravity has had a revival in recent times motivated in part by the study of non-relativistic string theory \cite{Gomis:2000bd,Andringa:2012uz,Harmark:2017rpg,Bergshoeff:2018yvt} and holography \cite{Christensen:2013lma,Christensen:2013rfa,Hartong:2014pma} where similar geometries appear. This has led to a more systematic study of the $1/c$-expansion of general relativity \cite{Dautcourt:1996pm,Tichy:2011te,VandenBleeken:2017rij,Hansen:2019pkl,Hansen:2019vqf,VandenBleeken:2019gqa,HHO,Ergen:2020yop,Hartong:2023yxo,Hansen:2020wqw,Musaeus:2023oyp,Hartong:2024lqb}. We shall refer to this as the covariant $1/c$-expansion which can be thought of as an expansion around the limit in which the tangent space lightcone flattens. For a review of non-relativistic gravity, see \cite{Hartong:2022lsy}. Within the covariant $1/c$-expansion it was found that the next-to-next-to-leading order (NNLO) term in the $1/c^2$ expansion of the Einstein--Hilbert action, which is the same order at which we get Newtonian gravity, is described by a type II torsional Newton-Cartan geometry. This is more general than Newton--Cartan gravity as it allows for gravitational time dilation at leading order, among other things. Though, if one requires time to be absolute (which can be enforced by an appropriate $1/c^2$-expansion of the matter source) then one recovers Newton--Cartan gravity. To get to Newtonian gravity requires one to gauge fix Newton--Cartan gravity \cite{Andringa:2010it,Hartong:2023ckn,HHO}.

This was the starting point for the preceding paper \cite{Hartong:2023ckn} which we build on here. In \cite{Hartong:2023ckn} we provide a bridge between the covariant $1/c$-expansion and the post-Newtonian expansion as described by the BD and DIRE approaches, that allows us to improve upon certain theoretical aspects of the latter. This mainly refers to generalising the post-Newtonian expansion to a much wider class of gauges. More specifically, in \cite{Hartong:2023ckn} we used the covariant $1/c$-expansion to construct a framework that allows us to perform the post-Newtonian expansion in any gauge with a Newtonian limit. This means any gauge in which the leading order geometry is described by Newtonian gravity (in inertial coordinates), we refer to this class of gauges as post-Newtonian gauges. Due to the limited region of validity of the post-Newtonian expansion, this also required us to construct a similarly general framework for the multipolar post-Minkowskian (MPM) expansion. With this we were able to write down the general structure of the field equations to arbitrary order and give explicit expressions for the source terms in the near zone to 2.5PN order valid in any post-Newtonian gauge. 
In this framework the metric is viewed as a perturbation of flat spacetime in inertial coordinates. By using a decomposition of the various components of the metric in terms of longitudinal and transverse fields, we were able to show that the field equations reduce to a set of Poisson and relativistic wave equations at each order in the weak field expansion 
for any post-Newtonian gauge. One then has to supplement these equations with a set of gauge fixing equations. We also tested the framework by reproducing the 2.5PN metric in harmonic gauge for a perfect fluid. We chose a perfect fluid for the source term, which we do again in this paper, in order to have a specific stress-energy tensor\footnote{This can also be used for the two body problem by modeling the bodies as small fluid balls \cite{Pati:2002ux}.} but the framework can be straightforwardly applied to any compact matter source.

In this paper we improve upon the work in \cite{Hartong:2023ckn} in two ways. The first is that we improve upon the framework itself, particularly for the MPM expansion. Here we decompose the exterior zone homogeneous solution completely into irreducible representations of $SO(3)$ in the form of symmetric tracefree (STF) tensors. We also provide a more complete treatment of the particular solutions in the MPM expansion, though most of this is done for a specific gauge choice 
the method used here can also be applied to other post-Newtonian gauge choices.
Meanwhile, for the PN expansion we provide a definition of a conserved current at every order in the near zone and re-express the near-zone equations of motion in terms of said current. These expressions are particularly useful for the multipole expansion of the near-zone metric that is needed in the matching.

The other major objective of the paper is to provide a proof of principle for our framework through explicit computations in a specific non-harmonic gauge choice. We decided to work with transverse gauge. By transverse gauge we mean
\begin{align}
	\partial_{i}h_{it} &= 0\,,  \qquad \partial_j (h_{ij}- \frac{1}{3} \delta_{ij} h_{kk}) =0\,, \label{eq:transversegauge}
\end{align}
with $g_{\mu \nu} = \eta_{\mu \nu} + h_{\mu \nu}$ and where $\eta_{\mu \nu}$ is the Minkowski metric in inertial coordinates. This can be thought of as a GR analogue to the Coulomb gauge in electromagnetism\footnote{In the same vein harmonic gauge is equivalent to the Lorenz gauge in electromagnetism.}. 

We construct the particular solution outside the matter source (i.e. for vacuum Einstein equations) at order $G^2$ and show that the solution obeys the transverse gauge condition and is independent of the cutoff used to regularise the solution. This cutoff is the radius of a sphere outside of which we can assume vacuum Einstein equations.
We also compute the transverse gauge near-zone metric to 2.5PN order and the far-zone metric to 1PN order beyond the quadrupole formula using a perfect fluid as our source term. 

Aside from providing a proof of principle for our framework, the transverse gauge has also proven an interesting alternative to the harmonic gauge choice. First, it reduces the number of relativistic wave equations one has to solve in the MPM expansion. In transverse gauge it is only the traceless part of the spatial components that fulfill a relativistic wave equation, the rest fulfill Poisson-type equations. Additionally, the half-PN orders in the near zone seem to be a lot simpler in transverse gauge. We find that the 1.5PN correction vanishes and the 2.5PN contribution to the near-zone metric is identical to that of the Schäfer radiation-reaction gauge\footnote{This is not surprising since the Schäfer radiation-reaction gauge is the 2.5PN form of the ADMTT gauge, whose condition on the spatial metric coincides with ours.} \cite{Schaefer:1983hv,SCHAFER198581,Blanchet:1989fg} in which the radiation-reaction force takes a simple form and involves at most four time derivatives of the quadrupole moment, compared with five in harmonic and Burke–Thorne gauge\cite{thorne1969nonradial,burke1971gravitational}. Though the transverse gauge is interesting in its own right, this work also paves the way for exploring other post-Newtonian gauge choices. Another interesting line of inquiry could be to use our framework to construct the PN expansion in a gauge for which the far-zone metric is given directly in radiative coordinates such that no extra work is needed to get the waveform.

The rest of the paper is structured as follows. We begin in section \ref{sec:PM} by setting up the problem, discussing transverse gauge and then deriving the STF composition of the homogeneous solution to the exterior zone equations. In section \ref{sec:Beyond_linear_order} we construct the particular solutions to the inhomogeneous equation at order $G^2$ in the MPM expansion of the exterior zone. We then discuss the $1/c$-expansion of the exterior-zone metric in the overlap region, including wave-zone integrals in the particular solution which lead to hereditary terms. We show that these wave-zone integrals do not contribute to the fixing of the near-zone metric until 4PN order in transverse gauge. In section \ref{sec:nearzone} we begin by summarising our approach to the post-Newtonian expansion of the near zone laid out in \cite{Hartong:2023ckn} and discuss the possibility of adding another requirement to our definition of a post-Newtonian gauge. We then introduce a definition for a near-zone conserved current at every order and rewrite the near-zone equation of motion in terms of said current. We end section \ref{sec:nearzone} by discussing the multipole expansion of the near zone and the matching procedure. In section \ref{sec:transverse} we employ the results of the previous sections to calculate the transverse gauge near-zone metric to 2.5PN and the far-zone metric to 1PN order past the quadrupole formula. Finally, we discuss the radiation-reaction force in our framework. We end the paper in section \ref{sec:Outlook} with a discussion of results and outlook on future prospects. 

Lastly, we point out that this paper is the completion of the work presented in one of the author's (JM) PhD thesis \cite{musaeus2025new}.

\section{Setup and homogeneous solution} \label{sec:PM}

The setup we are considering is a self-gravitating compact matter source that is evolving slowly, meaning the characteristic velocity is much smaller than the speed of light, ${v_c/c\ll1}$. Due to the virial theorem this means that the gravitational field is also weak. It follows that the gravitational dynamics can be approximated by that of Newton. Starting from general relativity, one can then compute corrections to the Newtonian gravity in a post-Newtonian expansion with the usual counting parameter being $1/c$. This incorporates correction in $v_c/c$ as well as $\frac{Gm}{c^2L}$ with $m$ and $L$ being mass and characteristic length scale. 

The $1/c$-expansion has a limited region of validity as this assumes that interactions are approximately instantaneous but due to retardation effects this breaks down at distances that are on the order of or larger than the characteristic wavelength ${\lambda_c = c t_c}$ ($t_c$ being the characteristic timescale). The region of validity is called the near zone. So for a complete approximation scheme one needs a different expansion to determine the metric in the rest of spacetime, namely a post-Minkowskian expansion which is a relativistic weak-field expansion. Here the standard counting parameter is $G$. This expansion is applied everywhere outside of the matter which is referred to as the exterior zone. Thus, one has to solve the vacuum post-Minkowskian expansion for a spacetime with a hole cut out. This expansion naturally lends itself to a multipolar decomposition.

Since the matter source lies deep inside the near zone, $L\ll \lambda_c$, the exterior zone and the near zone overlap. This region is referred to as the overlap region. Within the overlap region the two expansions can be glued together. By equating the multipole expanded near-zone metric and the $1/c$-expanded exterior-zone metric one can fix undetermined functions on both sides. For the exterior zone this means determining the multipole moments in terms of integrals over the near zone and for the near-zone metric this means fixing the homogeneous solutions that encode the boundary conditions at the edge of the near zone. The final product can then be used to compute the matter equations of motion from the near-zone metric and the gravitational wave signal from the exterior-zone metric.

The DIRE approach and the Blanchet-Damour approach apply this procedure of matched asymptotic expansion to the harmonic gauge where the post-Minkowskian equations at every order can be written as a set of relativistic wave equations with a source that only depends on lower-order fields (see \cite{Blanchet2014} and \cite{poisson2014gravity} for comprehensive reviews of the two approaches or \cite{Hartong:2023ckn} for a slightly longer summary). In this paper and the previous one \cite{Hartong:2023ckn} we generalise this procedure to any gauge with a Newtonian limit. This means any gauge for which the leading order correction is given by Newtonian gravity (in inertial coordinates). We will use inertial coordinates throughout, so this means
\begin{align}
    g_{00} = -1 + \frac{2U}{c^2} + \mathcal{O}(c^{-4})\,,
    \qquad
    g_{0i} = \mathcal{O}(c^{-3})\,,
    \qquad
    g_{ij} = \delta_{ij} + \mathcal{O}(c^{-2})\,,
\end{align}
where $U$ is the Newtonian potential. We decided to work with a perfect fluid source in order to be explicit and we will be assuming this matter source for the remainder of the paper, though this will not become relevant until section \ref{sec:nearzone}. 

For the remainder of this section, we cover the basics of the exterior-zone expansion, discuss transverse gauge and find the most general homogeneous solution to the exterior-zone field equations requiring no-incoming radiation at past null infinity and decay at spatial infinity. We will express this solution in terms of symmetric tracefree (STF) tensors.

\subsection{The exterior-zone field equations and transverse gauge} \label{Non-lin_choice}

We now focus in on the multipolar post-Minkowskian expansion in the exterior zone. Here we expand the metric around Minkowski spacetime in powers of $G/c^2$
\footnote{Note that the convention here is different from the one of our previous paper \cite{Hartong:2023ckn}, where we expanded in $G$ but where the overall powers of $1/c$ in $h_{\mu \nu}^{[n]}$ were not fixed.}
\begin{align}\label{eq:Gexp}
     g_{\mu \nu} = \eta_{\mu \nu} + \frac{G}{c^2} h_{\mu \nu}^{[1]} + \left( \frac{G}{c^2}\right)^2 h_{\mu \nu}^{[2]}+ \cdots
\end{align}
where $\eta_{\mu \nu}$ is the Minkowski metric in inertial coordinates with $\mu=(0,i)$ and $x^0=ct$. The fact that we can expand in $G/c^2$ in this way is because we are going to match this onto a bound gravitational system.

We start with the following decomposition of $h^{[n]}_{\mu \nu}$ which is taken from \cite{Hartong:2023ckn}:
\begin{eqnarray}
    h_{ij}^{[n]} & = & h_{ij}^{[n]}(\text{TT})+\partial_i L_j^{[n]}+\partial_j L_i^{[n]}+\frac{1}{3}\delta_{ij} H^{[n]}\,,\label{eq:decompositionhij}\\
    h_{0i}^{[n]} & = & -M_i^{[n]}(\text{T})+\partial_0 L_i^{[n]}+\partial_i N^{[n]}\,,\\
    h_{00}^{[n]} & = & -2 M^{[n]}_0+2\partial_0 N^{[n]}\,, \label{eq:decompositionh00}
\end{eqnarray}
where T refers to the field being transverse and TT refers to the field being transverse trace-free. The objects $L^{[n]}_i$ and $N^{[n]}$ encode the gauge freedom at each order.

In \cite{Hartong:2023ckn} we also showed that the post-Minkowskian expansion of Einstein's vacuum field equations can be written as
\begin{eqnarray}
    \partial^2 H^{[n]} & = & -\frac{3}{4}\left(\tau_{00}^{[n]}+\tau_{kk}^{[n]}\right)\,,\label{eq:einst1}\\
    \partial^2 M_i^{[n]}(\text{T}) & = & \frac{2}{3}\partial_0\partial_i H^{[n]}+\tau_{0i}^{[n]}\,,\label{eq:einst3}\\
    \partial^2 M_0^{[n]} & = & \frac{1}{2}\partial_0^2 H^{[n]}+\frac{1}{2}\tau_{00}^{[n]}\,,\label{eq:einst2}\\
    \square h_{ij}^{[n]}(\text{TT}) & = & 2\partial_0\partial_{(i}M_{j)}^{[n]}(\text{T})-2\partial_{\langle i}\partial_{j\rangle}M_0^{[n]}-\frac{1}{3}\partial_{\langle i}\partial_{j\rangle}H^{[n]}-\tau^{[n]}_{\langle ij\rangle}\,,\label{eq:einst4}
\end{eqnarray}
where $\tau_{\mu \nu}^{[n]}$ depends non-linearly on the lower-order components of the metric expansion and $\langle \rangle$ over a set of indices indicates the symmetric trace-free combination of those indices, e.g. for a $(0,2)$ tensor $T_{ij}$ we have $T_{\langle ij\rangle} = \frac{1}{2}(T_{ij}+T_{ji}) - \frac{1}{3}\delta_{ij} T_{kk}$. Explicit expressions for $\tau_{\mu \nu}^{[2]}$ and $\tau_{\mu \nu}^{[3]}$ are given in section 5.7 of \cite{Hartong:2023ckn}. The transversality properties of $M^{[n]}_i(T)$ and $h_{ij}^{[n]}(\text{TT})$ as well as the other equations imply that
\begin{eqnarray}
    0 & = & -\frac{1}{2}\partial_0\left(\tau^{[n]}_{00}+\tau^{[n]}_{kk}\right)+\partial_i\tau^{[n]}_{0i}\,,\label{eq:conservationtau1}\\
    0 & = & -\partial_0\tau^{[n]}_{0j}+\frac{1}{2}\partial_j\tau^{[n]}_{00}-\frac{1}{2}\partial_j\tau^{[n]}_{kk}+\partial_i\tau^{[n]}_{ij}\,.\label{eq:conservationtau2}
\end{eqnarray}

In order to solve for the metric the equations above must be supplemented with a gauge condition. In this paper we will use transverse gauge as an interesting example which will provide a proof of principle for our framework. The transverse gauge (also known as the Poisson gauge \cite{Bertschinger:1993xt,Asada:1996ya,Fragkos:2022tbm}) refers to a gauge choice at linear order, namely
\begin{equation}\label{eq:Cgauge}
    \partial_i h_{0i}^{[1]}=0\,,\qquad \partial_i \left(h_{ij}^{[1]}-\frac{1}{3}\delta_{ij}h_{kk}^{[1]}\right)=0\,.  
\end{equation}
This gauge choice has many similarities with the Coulomb gauge or transverse gauge in Maxwell's theory. The linearised Einstein equations in this gauge involve only a wave equation for $h^{[1]}_{\langle ij\rangle}$. All other components obey Poisson-type equations. Furthermore, the residual gauge transformations likewise only involve solutions to Poisson-type equations. 
There are infinitely many ways to extend this to a non-linear gauge choice. We discuss a few possible choices below and present the one we make in this paper.

We want to choose a non-linear generalisation of \eqref{eq:Cgauge}. To compare with known examples, we will use
ADM variables which can be defined as follows
\begin{align}
    g_{\mu \nu} &= \begin{pmatrix}
-N^2 + \gamma_{kl} N^k N^l & N_j \\
N_i & \gamma_{ij}
\end{pmatrix}\,,
\\
g^{\mu \nu} &= \begin{pmatrix}
-1/N^2 & \frac{1}{N^2} N^j \\
\frac{1}{N^2} N^i & \gamma^{ij} - \frac{1}{N^2} N^i N^j
\end{pmatrix}\,,
\end{align}
where $N_i = \gamma_{ij}N^j$.
From the perspective of our decomposition in \eqref{eq:decompositionhij}--\eqref{eq:decompositionh00}, a natural choice is simply to use our gauge freedom to put
\begin{equation}\label{eq:ourgauge}
L_i^{[n]}=0\,,\qquad\text{and}\qquad N^{[n]}=0\qquad\text{for all $n$}.     
\end{equation}
In ADM variables, this corresponds to 
\begin{align}
    \partial_i N_i =0, \qquad \partial_i \left( \gamma_{ij} - \frac{1}{3} \delta_{ij} \gamma_{kk}\right) = 0\,, \label{eq:non-linearGauge}
\end{align}
where two repeated lower indices are used to indicate contraction with a Kronecker delta.  Here it is worth noting that the second condition agrees with the ADMTT gauge\cite{Schafer:2018jfw}. However, the other part of the ADMTT gauge, which involves the vanishing of the trace of the canonical momentum, at linear order does not reduce to \eqref{eq:Cgauge} and so does not fall under the definition of transverse gauge.

For the non-linear generalisations of the second condition in \eqref{eq:Cgauge}, we see that the Dirac gauge\cite{PhysRev.114.924} provides another alternative given by 
\begin{align}
    \partial_i \left( \gamma^{1/3} \gamma^{ij}\right) =0\,,\label{eq:Dgauge}
\end{align}
where $\gamma=\text{det}\,\gamma_{ij}$.
We could not see any clear benefit of this compared to the gauge choice in \eqref{eq:non-linearGauge}. In fact, it can be shown that the gauge condition up to 2.5PN order in the near zone is the same for \eqref{eq:Dgauge} and 
\eqref{eq:non-linearGauge}. The Dirac gauge also involves another gauge condition which, like the ADMTT gauge, is related to a vanishing of the trace of the canonical momentum and as such does not fall under the definition of transverse gauge.

It is easy to come up with other natural choices for the non-linear generalisations of the first condition in \eqref{eq:Cgauge}, like
\begin{align}
    \partial_i N^i =0\,,
    \qquad \text{or} \qquad
    \nabla_i N^i = 0\,. \label{eq:codivN}
\end{align}
Both of these choices are very similar to  \eqref{eq:non-linearGauge}. Within the near zone the difference becomes manifest at 2PN order, though the effect is just a seemingly innocuous shift of a coefficient for one of the potentials. We were not able to see any clear benefit of the choices in \eqref{eq:codivN}. Thus, we will use \eqref{eq:non-linearGauge} for the rest of this paper which is natural from the perspective of our decomposition in \eqref{eq:decompositionhij}--\eqref{eq:decompositionh00} as it amounts to setting $L^{[n]}_i=0=N^{[n]}$ or equivalently
\begin{equation}\label{eq:NLTgauge}
    \partial_i h_{0i}^{[n]}=0\,,\qquad \partial_i \left(h_{ij}^{[n]}-\frac{1}{3}\delta_{ij}h_{kk}^{[n]}\right)=0\,. 
\end{equation}
With this choice of non-linear gauge we see from \eqref{eq:decompositionhij}--\eqref{eq:decompositionh00} that the metric components can be written as 
\begin{eqnarray}
    h_{ij}^{[n]} & = & h_{ij}^{[n]}(\text{TT})+\frac{1}{3}\delta_{ij} H^{[n]}\,, \label{eq:PotToh1}\\
    h_{0i}^{[n]} & = & -M_i^{[n]}(\text{T})\,,\\
    h_{00}^{[n]} & = & -2 M^{[n]}_0\,. \label{eq:PotToh3}
\end{eqnarray}

Thus, in transverse gauge the field equations can be written as
\begin{eqnarray}
    \partial^2 h_{ii}^{[n]} & = & -\frac{3}{4}\left(\tau_{00}^{[n]}+\tau_{kk}^{[n]}\right)\,,\\
    \partial^2 h_{i0}^{[n]} & = & -\frac{2}{3}\partial_0\partial_i h_{kk}^{[n]}-\tau_{0i}^{[n]}\,,\\
    \partial^2 h_{00}^{[n]} & = & -\partial_0^2 h_{ii}^{[n]}-\tau_{00}^{[n]}\,,\\
    \square h^{[n]}_{ij}(\text{TT}) & = & -2\partial_0\partial_{(i}h_{j)0}^{[n]}+\partial_{\langle i}\partial_{j\rangle}h_{00}^{[n]}-\frac{1}{3}\partial_{\langle i}\partial_{j\rangle}h_{kk}^{[n]}-\tau^{[n]}_{\langle ij\rangle}\,.
\end{eqnarray}

The order $G^n$ residual gauge transformations are\footnote{The order $G^n$ solution also transforms under lower-order gauge transformations but we will not explicitly write those.}
\begin{eqnarray}
    \delta h_{ii}^{[n]} & = & 2\partial_{i}\chi^{[n]}_{i}\,,\label{eq:residualgauge1}\\
    \delta h^{[n]}_{ij}(\text{TT}) & = & 2\partial_{\langle i}\chi^{[n]}_{j\rangle}\,,\\
    \delta h^{[n]}_{i0} & = & \partial_i\chi^{[n]}_0+\partial_0\chi^{[n]}_i\,,\\
    \delta h^{[n]}_{00} & = & 2\partial_0\chi^{[n]}_0\,,
\end{eqnarray}
where $\chi^{[n]}_0$ and $\chi^{[n]}_i$ obey the equations
\begin{eqnarray}
    \partial^2\chi^{[n]}_i +\frac{1}{3}\partial_i\partial_j\chi^{[n]}_j & = & 0\,,\\
    \partial^2\chi^{[n]}_0+\partial_0\partial_j\chi^{[n]}_j & = & 0\,,\label{eq:residualgauge6}
\end{eqnarray}
which follows from the requirement that $\delta h^{[n]}_{ij}(\text{TT})$ and $\delta h^{[n]}_{i0}$ are transverse.

\subsection{Homogeneous solution: instantaneous sector}\label{sec:HomSol}
We now move on to find the most general solution to the homogeneous equations ($\tau^{[n]}_{\mu \nu} = 0$). Since we are dealing with vacuum equations in the exterior this will be the full solution to linear order in G. Then at quadratic order, the source term will be entirely made out of products of the linear solution. So the homogeneous solutions form the fundamental building blocks for the solution in the exterior zone. Therefore, finding a convenient form for the homogeneous solution has a big impact on higher order calculations as well as matching. The major improvement to the general homogeneous solution we make in this paper compared to \cite{Hartong:2023ckn} is that we express the solution in terms of irreducible representations of $SO(3)$, specifically STF tensors.

The homogeneous equations are \eqref{eq:einst1}--\eqref{eq:einst4} with $\tau^{[n]}_{\mu \nu}$ set to zero, which are given by
\begin{eqnarray}
    \partial^2 H^{[n]} & = & 0\,, \label{eq:HomExt1}\\
    \partial^2 M_i^{[n]}(\text{T}) & = & \frac{2}{3}\partial_0\partial_i H^{[n]}\,,\label{eq:HomExt3}\\
    \partial^2 M_0^{[n]} & = & \frac{1}{2}\partial_0^2 H^{[n]}\,,\label{eq:HomExt2}\\
    \square h^{[n]}_{ij}(\text{TT}) & = & 2\partial_0\partial_{(i}M_{j)}^{[n]}(\text{T})-2\partial_{\langle i}\partial_{j\rangle}M_0^{[n]}-\frac{1}{3}\partial_{ i}\partial_{j} H^{[n]}\,. \label{eq:propsec}
\end{eqnarray}
Furthermore, we require the boundary conditions to be such that $H^{[n]}$, $M_0^{[n]}$ and $M^{[n]}_i(\text{T})$ are $\mathcal{O}(r^{-1})$ for large $r$ and fixed $t$ as well as for large $r$ and fixed $v$. We require similar fall-off for $h^{[n]}_{ij}(\text{TT})$ as well as the Sommerfeld no-incoming radiation condition at past null infinity. This is the statement that
\begin{equation}
  \lim_{\overset{r\rightarrow\infty}{v=\text{cst}}}\partial_v\left(rh^{[n]}_{ij}(\text{TT})\right)=0\,,
\end{equation}
where $v=t+r/c$ is advanced time. We stress that these are the homogeneous equations in any gauge. Of course, they need to be supplemented by the gauge fixing condition that allows us to solve for $L^{[n]}_i$ and $N^{[n]}$ in order to solve for the full metric. This is particularly simple in the case of transverse gauge where we simply have $L^{[n]}_i=0$ and $N^{[n]}=0$.

We will drop the $[n]$ superscript in this subsection as the homogeneous solution will take the same general form at every order. We begin by solving the instantaneous sector, this is the part of the solution characterized by a set of undetermined functions of time, $t$ (unlike the propagating sector which depends on retarded time, $u$). The solutions to \eqref{eq:HomExt1}--\eqref{eq:HomExt2} lie fully in the instantaneous sector while the solution to \eqref{eq:propsec} are a mix of instantaneous and propagating solutions. From \cite{Hartong:2023ckn} we know that the homogeneous solution is given by
\begin{align}
    M_i(T) &= H_i + \frac{x^i}{3} \partial_0 H \label{eq:Mi}
    \\
    M_0 &= \tilde H- \frac{r^2}{12} \partial_0^2 H - \frac{x^i}{2} \partial_0 H_i \label{eq:M0}
\end{align}
where $H_i$, $H$ and $\tilde H$ are harmonic functions and where 
\begin{eqnarray}
    \partial_i H_{i}=-\partial_0 H-\frac{1}{3}x^i\partial_i\partial_0 H\,, \label{eq:condition_H^i}
\end{eqnarray}
in order that $M_i(T)$ is transverse. The goal is now to express this in terms of a multipole expansion parameterised by a set of symmetric trace-free (STF) tensors.

Since $H$ must be a decaying harmonic function we can write
\begin{align}
    H = \sum_{l=0}^\infty \frac{(-)^l}{l!} \partial_{L} \left( \frac{\mathcal{H}_L(t) }{r} \right)\, ,
\end{align}
where $L = i_1 \cdots i_l$ (so $\partial_L = \partial_{i_1} \cdots \partial_{i_l}$) and $\mathcal{H}_{L}(t)$ is an STF tensor that is only a function of time. Next, we turn to the harmonic function $H_i$
\begin{align}
    H_i = \sum_{l=0}^\infty\frac{(-)^l}{l!}  \partial_L \left( \frac{\mathcal{H}_{i,L}(t)}{r}\right)\,, \label{eq:Ti,L}
\end{align}
where $\mathcal{H}_{i,L}$ is STF in the last $l$ indices but with no symmetry imposed between $i$ and $L$. In general we are going to use a comma between two sets of indices when there is no symmetry imposed between them. We can then express $\mathcal{H}_{i,L}$ for $l\ge 1$ in terms of STF tensors
\begin{equation}
    \mathcal{H}_{i,j_1\cdots j_l}(t)=\mathcal{S}_{ij_1\cdots j_l}(t)+
    \delta_{i\langle j_1}\mathcal{T}_{j_2\cdots j_l\rangle}(t)+\epsilon_{im( j_1}\mathcal{A}_{j_2\cdots j_l) m}(t)\,, \label{eq:DecomposeHi,L}
\end{equation}
where $\mathcal{S}_{L}$, $\mathcal{T}_{L}$ and $\mathcal{A}_{L}$ are STF in all indices and $\epsilon_{ijk}$ is the Levi-Civita symbol with $\epsilon_{123}=1$.

Using this along with STF tensor identities in appendix \ref{app:propsSTF}, we then impose the transversality condition in \eqref{eq:condition_H^i} and find that the solution to \eqref{eq:HomExt1}--\eqref{eq:HomExt2} can be written as 
\begin{align}
    H =&\sum_{l=0}^\infty \frac{(-1)^l}{l!} \partial_{L} \left( \frac{{\mathcal{H}}_L(t) }{r} \right)\,,  \label{eq:Hintermed}
    \\
    M_i(T) =& -\frac{2}{3c} \sum_{l=0}^\infty \frac{(-1)^{l+1}}{(l+1)!}  \partial_L \left( \frac{\dot {\mathcal{H}}_{iL}(t)}{r}\right)+\frac{1}{3c}\sum_{l=1}^\infty\frac{(-1)^l}{l!}\dot{\mathcal{H}}_L(t)\partial_{iL}r  \nonumber
    \\
   &+\frac{1}{c}\partial_i T+ \frac{1}{c}\varepsilon_{ijk}\partial_j A_k\, , \label{eq:Miintermed}
   \\
    M_0 =&  \frac{1}{4c^2} \sum_{l=2}^\infty \frac{(-1)^l}{l!} \ddot {\mathcal{H}}_L(t) \partial_L r+\tilde H-\frac{1}{2c}x^i\partial_i\partial_0 T\,, \label{eq:M0intermed}
\end{align}
where a dot denotes a derivative with respect to the argument of the multipole moment which in this case is $t$ (but will be $u$ in other cases). In addition, we have
\begin{align}
    T =& \sum_{l=0}^\infty \frac{(-)^{l}}{l!}\partial_L \left( \frac{\mathcal{T}_{L}(t)}{r}\right)
    \\
    \partial_i T+\varepsilon_{ijk}\partial_j A_k=&\sum_{l=0}^\infty\frac{(-)^{l}}{l!}\left[ \partial_{iL} \left( \frac{\mathcal{T}_{L}(t)}{r} \right)-\epsilon_{ikm} \partial_{kL} \left( \frac{\mathcal{A}_{mL}(t)}{r}\right)\right]\,. \label{eq:AT}
\end{align}
From the transversality condition and the fall-off conditions we also find that
\begin{equation}\label{eq:lowlcondcalH}
\dot {\mathcal{H}}  =  0\,,\qquad\ddot {\mathcal{H}}_i  =  0\,.
\end{equation}
For the details of this calculation see appendix \ref{app:instanthomog}. Note that we have rescaled $T$ and $A_k$ by a factor $1/c$ compared to what we did in appendix \ref{app:instanthomog}. As we will see later this makes $\mathcal{T}_{L}$ and $\mathcal{A}_{mL}$ order $\mathcal{O}(1)$ in the matching. We also rescaled $\mathcal{T}_{L}$ and $\mathcal{A}_{mL}$ by a factor of $- (l+1)$ relative to \eqref{eq:DecomposeHi,L} as this is again more convenient for the matching.

We now turn our attention to \eqref{eq:propsec} for which the right-hand side is made up of the instantaneous fields that we have just solved for. So solving this equation is done by finding a particular solution and then adding to that the most general solution to the free wave equation of a transverse-traceless field, $W_{ij}$. We will deal with $W_{ij}$ in the following subsection, but for now we focus on the particular solution to \eqref{eq:propsec}.

To find a particular solution we rewrite the right-hand side of \eqref{eq:propsec} as the $\square$ of some other function. This is fairly straightforward as the right-hand side is made up entirely of harmonic and biharmonic functions. This allows us to find the following solution
\begin{equation}
    h_{ij}(\text{TT})=W_{ij}+\tilde{\mathcal{F}}_{ij}-c^2\partial_i\partial_j F-\epsilon_{ikm}\partial_j\partial_kB_m-\epsilon_{jkm}\partial_i\partial_kB_m\,, \label{eq:hijParticular}
\end{equation}
where
\begin{eqnarray}
    \tilde{\mathcal{F}}_{ij}
    &=& \frac{2}{3} \sum_{l=0}^\infty \frac{(-1)^{l+1}}{(l+1)!}  \left[ \partial_{iL}\left( \frac{{\mathcal{H}}_{jL}}{r} \right) + \partial_{jL}\left( \frac{{\mathcal{H}}_{iL}}{r} \right) \right] - \frac{1}{3}\delta_{ij} \sum_{l=1}^\infty \frac{(-1)^l}{l!} \partial_L \left( \frac{{\mathcal{H}}_{L}}{r}\right) \nonumber
    \\
    && -\frac{1}{6}\sum_{l=1}^\infty\frac{(-1)^l}{l!}\mathcal{H}_L\partial_{ijL}r\,,
\end{eqnarray}
while $F$ \footnote{We rescaled $F$ by a factor of $c^2$ compared to appendix \ref{App:hom2} in order for it to be order unity in the matching with the near zone.} and $B_m$ are harmonic functions defined by
\begin{equation}\label{eq:defF1}
    c^2\partial_0^2 F=-2\tilde H+\frac{2}{c}\partial_0 T+\frac{1}{c}x^k\partial_k\partial_0 T-\frac{1}{3}\frac{\mathcal{H}}{r}\,, \qquad \partial_0 B_k= \frac{1}{c}A_k\,.
\end{equation}
For the details of this calculation see appendix \ref{App:hom2}. We remind the reader that $\tilde H$, $T$ and $A_k$ were defined in \eqref{eq:Miintermed} and \eqref{eq:M0intermed}.

We can solve equations \eqref{eq:defF1} for $\tilde H$ and $A_m$. Applying this to \eqref{eq:Miintermed} and \eqref{eq:M0intermed}, we then get the following expressions for $M_i(T)$ and $M_0$
\begin{align}
    M_i(T) =& -\frac{2}{3c} \sum_{l=0}^\infty \frac{(-1)^{l+1}}{(l+1)!}  \partial_L \left( \frac{\dot {\mathcal{H}}_{iL}}{r}\right)+\frac{1}{3c}\sum_{l=1}^\infty\frac{(-1)^l}{l!}\dot{\mathcal{H}}_L\partial_{iL}r  \nonumber
    \\
   &+\frac{1}{c}\partial_i T+\varepsilon_{ijk}\partial_j \partial_0 B_k\, ,
   \\
    M_0 =&\frac{1}{4c^2} \sum_{l=2}^\infty \frac{(-1)^l}{l!} \ddot {\mathcal{H}}_L(t) \partial_L r-\frac{1}{6}\frac{\mathcal{H}}{r}-\frac{1}{2}\left(c^2\partial_0^2F-\frac{2}{c}\partial_0T\right)\,.
\end{align}

We can now assemble all the free harmonic functions $F, T$ and $B_m$ into
\begin{eqnarray}
    \Lambda_0 & = & -\frac{1}{c}T+\frac{c^2}{2}\partial_0 F\,,\label{eq:Lambda0}\\
    \Lambda_i & = & -\frac{c^2}{2}\partial_iF-\varepsilon_{ikm}\partial_k B_m\,.\label{eq:Lambdai}
\end{eqnarray}
Both $\Lambda_0, \Lambda_i$ are harmonic and $\partial_i\Lambda_i=0$.
This leads to 
\begin{align}
h_{ij}(\text{TT})=&W_{ij}+\tilde{\mathcal{F}}_{ij}+\partial_i\Lambda_j+\partial_j\Lambda_i\,, \label{eq:hijTT}\\
    M_i(T) =& -\frac{2}{3c} \sum_{l=0}^\infty \frac{(-1)^{l+1}}{(l+1)!}  \partial_L \left( \frac{\dot {\mathcal{H}}_{iL}}{r}\right)+\frac{1}{3c}\sum_{l=1}^\infty\frac{(-1)^l}{l!}\dot{\mathcal{H}}_L\partial_{iL}r  \nonumber
    \\
   &-\partial_0\Lambda_i-\partial_i\Lambda_0\, , \label{eq:expMi}
   \\
    M_0 =& -\frac{1}{6}\frac{\mathcal{H}}{r}- \frac{r^2}{4c^2} \sum_{l=2}^\infty \frac{(-1)^l}{l!} \frac{1}{2l-1} \partial_L \left( \frac{\ddot {\mathcal{H}}_L(t)}{r}\right)-\partial_0\Lambda_0\,,
    \\
     H =& \sum_{l=0}^\infty \frac{(-1)^l}{l!} \partial_{L} \left( \frac{\mathcal{H}_L(t) }{r} \right)\, . \label{eq:expH}
\end{align}

In transverse gauge the presence of $\Lambda_0$ and $\Lambda_i$ takes the form of a residual gauge transformation \eqref{eq:residualgauge1}--\eqref{eq:residualgauge6} that leaves $h_{ii}$ invariant. The latter condition means that in 
\eqref{eq:residualgauge1}--\eqref{eq:residualgauge6} we have $\partial_i\chi_i=0$. There are also residual gauge transformations that change $h_{ii}$ but these amount to changes of the coefficients ${\mathcal{H}}_L$. Since these are already fully general we do not need to consider such residual gauge transformations.

We conclude that in transverse gauge we can write
\begin{eqnarray}
    h_{ii} &=&\sum_{l=0}^\infty \frac{(-1)^l}{l!} \partial_{L} \left( \frac{{\mathcal{H}}_L(t) }{r} \right)\,, \label{eq:finalformlinsolii}
    \\
    h_{0i} &=& \frac{2}{3c} \sum_{l=0}^\infty \frac{(-1)^{l+1}}{(l+1)!}  \partial_L \left( \frac{\dot {\mathcal{H}}_{iL}}{r}\right)-\frac{1}{3c}\sum_{l=1}^\infty\frac{(-1)^l}{l!}\dot{\mathcal{H}}_L\partial_{iL}r  \nonumber
    \\
   &&+\partial_0\Lambda_i+\partial_i\Lambda_0\, , \label{eq:finalformlinsoli0}
   \\
    h_{00} &=&  \frac{1}{3}\frac{{\mathcal{H}}}{r}-\frac{1}{2c^2} \sum_{l=2}^\infty \frac{(-1)^l}{l!} \ddot {\mathcal{H}}_L(t) \partial_L r+2\partial_0 \Lambda_0\,,\label{eq:finalformlinsol00}\\
    h_{ij}(\text{TT})&=&W_{ij}+\partial_i\Lambda_j+\partial_j\Lambda_i\nonumber\\
    &&+\frac{2}{3} \sum_{l=0}^\infty \frac{(-1)^{l+1}}{(l+1)!}  \left[ \partial_{iL}\left( \frac{{\mathcal{H}}_{jL}}{r} \right) + \partial_{jL}\left( \frac{{\mathcal{H}}_{iL}}{r} \right) \right] - \frac{1}{3}\delta_{ij} \sum_{l=1}^\infty \frac{(-1)^l}{l!} \partial_L \left( \frac{{\mathcal{H}}_{L}}{r}\right) \nonumber
    \\
    && -\frac{1}{6}\sum_{l=1}^\infty\frac{(-1)^l}{l!}\mathcal{H}_L\partial_{ijL}r\,. \label{eq:finalformlinsolij}
\end{eqnarray}

The instantaneous sector of the linearised solution is thus described by the ${\mathcal{H}}_L$ and the harmonic functions $\Lambda_0$ and $\Lambda_i$ with the latter being transverse. We will refer to $W_{ij}$ as the propagating sector, but we stress that not all of $W_{ij}$ actually behave like waves. For example, we will see that it is possible that some of $W_{ij}$ can be written as a residual gauge transformation \eqref{eq:residualgauge1}--\eqref{eq:residualgauge6}.

The solution \eqref{eq:finalformlinsolii}--\eqref{eq:finalformlinsolij} could have been obtained by writing down the expansion for $h_{ii}$,  finding particular solutions (depending only on ${\mathcal{H}}_L$ terms) for the other components and adding to this the most general residual gauge transformation that does not change $h_{ii}$. This gives the full solution up to $W_{ij}$.

Finally, a note about the factors of $1/c$. We have added factors of $1/c$ such that all the multipole moments will be order unity at leading order in the $1/c$-expansion. The $1/c$ factors can be derived by requiring that $h_{00}, h_{ij} \sim \mathcal{O}(c^0)$ and $h_{i0} \sim \mathcal{O}(1/c)$\footnote{In $(t,x^i)$ coordinates this means that $h_{tt}\sim \mathcal{O}(c^2)$ and $h_{it}, h_{ij}  \sim \mathcal{O}(c^0)$. So, this is the requirement that the leading order contribution to $h_{00}$ is 0PN while the leading order contribution to $h_{ij}$ and $h_{0i}$ is 1PN. This is the case for any post-Newtonian gauge.}. From $h_{ii}\sim \mathcal{O}(c^0)$ it follows that $\mathcal{H}_L \sim \mathcal{O}(c^0)$. From $h_{00} \sim \mathcal{O}(c^0)$ we get that $\Lambda_0 \sim \mathcal{O}(c)$. Meanwhile requiring $h_{i0} \sim \mathcal{O}(1/c)$ means that $\partial_0\Lambda_i+\partial_i\Lambda_0 \sim \mathcal{O}(1/c)$. Given the scaling of $\Lambda_0$ we know that there has to be some cancellation between the two terms and thus $\Lambda_i \sim \mathcal{O}(c^2)$. These last two statements lead to the scaling of $F$, $T$ and $B_m$. Finally, requiring $h_{ij}(\text{TT}) \sim \mathcal{O}(c^0)$\footnote{In fact, we will see that $h_{ij}(\text{TT}) \sim \mathcal{O}(c^{-2})$ in transverse gauge but we do not need that for this argument.} leads to $W_{ij} \sim \mathcal{O}(c^2)$.

\subsection{Homogeneous solution: propagating sector} \label{sec:Homprop}
The last step to determining the full set of homogeneous solutions is to write $W_{ij}^{[n]}$ in terms of a relativistic multipole expansion and decompose the multipole moments in STF tensors. As is well-known, the most general solution to the free wave equation with Sommerfeld boundary conditions is given by
\begin{align}
    W_{ij} = \sum_{l=0}^\infty \partial_{L} \left( \frac{\mathcal{W}_{ij,L} (u)}{r}\right)\,, \label{eq:SolFreeWave}
\end{align}
where $\mathcal{W}_{ij,L}$ is symmetric traceless in the $ij$ and $L$ indices separately. In addition, the components of the multipole moments $\mathcal{W}_{ij,L}$ are related by the transversality condition. In order to solve for the transversality condition it is convenient to first decompose $\mathcal{W}_{ij,L}$ in STF tensors. We do this and then solve for the transversality condition in appendix \ref{sec:Transverse and traceless solution to free wave equation}. The end result is given by
\begin{align}
    W_{ij} =& \sum_{l=0}^\infty \Bigg[ \partial_{ijL} \left( \frac{\mathcal{N}_L (u)}{r}\right) - 2 \left( \partial_{iL} \left( \frac{{\ddot{\mathcal{N}}}_{jL}(u)}{c^2 r}\right) +\partial_{jL} \left( \frac{{\ddot{\mathcal{N}}}_{iL}(u)}{c^2 r}\right) \right)+ \delta_{ij} \partial_L \left( \frac{\ddot{\mathcal{N}}_L (u)}{c^2 r}\right)  \nonumber
    \\
    &\qquad\quad + 2 \partial_L \left( \frac{ \partial_u^4 \mathcal{N}_{ijL} (u)}{c^4 r}\right) \Bigg] \nonumber
    \\
    & +\left(\sum_{l=0}^\infty \epsilon_{ikm}\left[ \partial_{jkL} \left( \frac{{\mathcal{D}}_{mL}(u)}{r} \right) - \partial_{kL} \left( \frac{ \ddot {\mathcal{D}}_{mjL}(u)}{c^2 r} \right) \right] + (i \leftrightarrow j)\right)\,,
\end{align}
where $\mathcal{N}_L$ and ${\mathcal{D}}_{L}$ are functions of retarded time $u=t-r/c$ and STF in all indices. The notation $(i \leftrightarrow j)$ means that we interchange $i$ and $j$ in all terms to the left that are inside the parentheses. The lower multipole moments are subject to the following conditions as a result of requiring transversality 
\begin{align}
    \ddot{\mathcal{N}} = 0\,, \qquad \partial_u^4\mathcal{N}_i=0\,, \qquad \ddot{\mathcal{D}}_i = 0\,, \label{eq:cond_lowmodes}
\end{align}

In anticipation of the matching we make the following redefinitions 
\begin{align}
    \mathcal{N}_L \rightarrow c^2 \frac{(-1)^l}{l!}\mathcal{N}_L\,, \qquad {\mathcal{D}}_{mL} \rightarrow \frac{(-1)^l}{l!} {\mathcal{D}}_{mL}\,.
\end{align}
This is in accordance with the analysis of scaling with $1/c$ at the end of section \ref{sec:HomSol} and makes it so that $\mathcal{N}_L$ and ${\mathcal{D}}_{mL}$ are order unity in the $1/c$-expansion. From this redefinition it follows that 
\begin{align}
    W_{ij} =& c^2 \sum_{l=0}^\infty \frac{(-1)^l}{l!} \Bigg[ \partial_{ijL} \left( \frac{\mathcal{N}_L}{r}\right) + \frac{2}{l+1} \left( \partial_{iL} \left( \frac{\ddot{\mathcal{N}}_{jL}}{c^2 r}\right)+\partial_{jL} \left( \frac{\ddot{\mathcal{N}}_{iL}}{c^2 r}\right)\right)+ \delta_{ij} \partial_L \left( \frac{\ddot{\mathcal{N}}_L}{c^2 r}\right)  \nonumber
    \\
    &\qquad \qquad \quad+ \frac{2}{(l+1)(l+2)}\partial_L \left( \frac{ \partial_u^4\mathcal{N}_{ijL}}{c^4 r}\right) \Bigg] \nonumber
    \\
    & +\sum_{l=0}^\infty \frac{(-1)^l}{l!} \left[ \epsilon_{ikm} \partial_{jkL} \left( \frac{{\mathcal{D}}_{mL}}{r} \right) + \frac{1}{l+1} \epsilon_{ikm}\partial_{kL} \left( \frac{\ddot {\mathcal{D}}_{mjL}}{c^2 r} \right) + (i \leftrightarrow j) \right]\,.
\end{align}

The transversality condition restricts the low $l$ modes to obey equation \eqref{eq:cond_lowmodes}. To understand better what kind of solutions these correspond to we will consider $W_{ij}^{[n]}$ with only $\mathcal{N}, \mathcal{N}_i, \mathcal{D}_i$ turned on (denoted $\left( W_{ij} \right)_{l\leq1}$). 
We can solve \eqref{eq:cond_lowmodes} by writing
\begin{eqnarray}
    \mathcal{N} & = & \mathcal{N}^{\{0\}}+u\mathcal{N}^{\{1\}}\,,\\
    \mathcal{N}_i & = & \mathcal{N}^{\{0\}}_i+u\mathcal{N}^{\{1\}}_i+u^2\mathcal{N}^{\{2\}}_i+u^3\mathcal{N}^{\{3\}}_i\,,\\
    \mathcal{D}_m & = & \mathcal{D}_m^{\{0\}}+u\mathcal{D}_m^{\{1\}}\,.
\end{eqnarray}
We can show that
\begin{equation}
    \left( W_{ij} \right)_{l\leq1}=2\partial_{\langle i}\chi_{j\rangle}\,,
\end{equation}
where 
\begin{align}
    \chi_i  = & \frac{c^2}{2}\partial_i\left(\frac{\mathcal{N}^{\{0\}}+t \mathcal{N}^{\{1\}}}{r}\right)+\varepsilon_{ikm}\partial_{k}\left(\frac{\mathcal{D}_m^{\{0\}}+t \mathcal{D}_m^{\{1\}}}{r}\right)\nonumber\\
    &-\frac{c^2}{2}\partial_{ik}\left(\frac{\mathcal{N}^{\{0\}}_k+t\mathcal{N}^{\{1\}}_k+t^2\mathcal{N}^{\{2\}}_k+t^3\mathcal{N}^{\{3\}}_k}{r}\right)+\frac{18}{5}\frac{\mathcal{N}^{\{2\}}_i+3t \mathcal{N}^{\{3\}}_i}{r}\nonumber
    \\
    &-\frac{1}{5}x^i\partial_k\left(\frac{\mathcal{N}^{\{2\}}_k+3t \mathcal{N}^{\{3\}}_k}{r}\right)+\frac{r^2}{10}\partial_{ik}\left(\frac{\mathcal{N}^{\{2\}}_k+3t \mathcal{N}^{\{3\}}_k}{r}\right)\,.
\end{align}

Consider first the case $\mathcal{N}^{\{2\}}_k=\mathcal{N}^{\{3\}}_k = \mathcal{D}_m^{\{1\}}=0$. In that case we have $\partial_i\chi_i=0$ and $\partial^2\chi_i=0$. This means that we can absorb these solutions into $\Lambda_i$ in \eqref{eq:finalformlinsolij}. Now changing $\Lambda_i$ could potentially alter the other equations \eqref{eq:finalformlinsoli0} and \eqref{eq:finalformlinsol00}, but we can construct a $\chi_0$ such that $\partial_0\chi_i+\partial_i\chi_0=0$, $\partial_0 \chi_0 = 0$ and $\partial^2\chi_0=0$. Absorbing $\chi_0$ into $\Lambda_0$ then means that we modify both $\Lambda_0$ and $\Lambda_i$ such that equations \eqref{eq:finalformlinsoli0} and \eqref{eq:finalformlinsol00} remain unaffected and such that it absorbs the above solutions with $\mathcal{N}^{\{2\}}_k=\mathcal{N}^{\{3\}}_k = \mathcal{D}_m^{\{1\}}=0$. The $\chi_0$ that does the job is
\begin{equation}
    \chi_0=-\frac{c}{2}\frac{ \mathcal{N}^{\{1\}}}{r}+\frac{c}{2}\partial_{k}\left(\frac{\mathcal{N}^{\{1\}}_k}{r}\right)\,.
\end{equation}
We conclude that without loss of generality we can restrict our attention to 
\begin{eqnarray}
    \mathcal{N} & = & 0\,,\\
    \mathcal{N}_i & = & u^2\mathcal{N}^{\{2\}}_i+u^3\mathcal{N}^{\{3\}}_i\,,\\
    \mathcal{D}_i & = & u\mathcal{D}^{\{1\}}_i\,.
\end{eqnarray}
For the remaining $\mathcal{N}^{\{2\}}$, $\mathcal{N}^{\{3\}}$ and $\mathcal{D}_i^{\{1\}}$, it is not possible to absorb the associated terms into what we already have, i.e. in $\mathcal{H}_i$ and $\Lambda_i$, whilst keeping the other metric components unchanged, so we have to keep them. For this class of solutions we can write $\left( W_{ij} \right)_{l\leq1}$ as
\begin{eqnarray}
    \left( W_{ij} \right)_{l\leq1}& = &2\epsilon_{km(i} \partial_{j)k} \left( \frac{\mathcal{Q}_m}{r}\right)-c^2\partial_{ijk}\left(\frac{\mathcal{P}_k}{r}\right)\\
    &&+\frac{9}{5}\left[\partial_i\left(\frac{\ddot{\mathcal{P}}_j}{r}\right)+\partial_j\left(\frac{\ddot{\mathcal{P}}_i}{r}\right)-\frac{2}{3}\delta_{ij}\partial_k\left(\frac{\ddot{\mathcal{P}}_k}{r}\right)+\frac{r^2}{18}\partial_{ijk}\left(\frac{\ddot{\mathcal{P}}_k}{r}\right)\right]\,,\nonumber
\end{eqnarray}
where we defined ${\mathcal{P}}_k=t^2\mathcal{N}^{\{2\}}_k+t^3\mathcal{N}^{\{3\}}_k$ and ${\mathcal{Q}}_k=t\mathcal{D}^{\{1\}}_k$. We can split this term off from $W_{ij}^{[n]}$ as it is not a wave-like solution. We thus write 
\begin{eqnarray}
    W_{ij}&=&\tilde W_{ij}+ 2\epsilon_{km(i} \partial_{j)k} \left( \frac{\mathcal{Q}_m}{r}\right)-c^2\partial_{ijk}\left(\frac{{\mathcal{P}}_k}{r}\right)\nonumber\\
    &&+\frac{9}{5}\left[\partial_i\left(\frac{\ddot {\mathcal{P}}_j}{r}\right)+\partial_j\left(\frac{\ddot {\mathcal{P}}_i}{r}\right)-\frac{2}{3}\delta_{ij}\partial_k\left(\frac{\ddot {\mathcal{P}}_k}{r}\right)+\frac{r^2}{18}\partial_{ijk}\left(\frac{\ddot {\mathcal{P}}_k}{r}\right)\right]\,, \label{eq:Wij}
\end{eqnarray}
where $\tilde W_{ij}$ is transverse and STF and given by
\begin{align}
    \tilde W_{ij} =& c^2 \sum_{l=2}^\infty \frac{(-1)^l}{l!} \Bigg[ \partial_{ijL} \left( \frac{\mathcal{N}_L(u)}{r}\right) + \delta_{ij} \partial_L \left( \frac{\ddot{\mathcal{N}}_L(u)}{c^2 r}\right)\Bigg] \nonumber\\
    &+\sum_{l=1}^\infty \frac{(-1)^l}{l!} \frac{2}{l+1} \left[ \partial_{iL} \left( \frac{\ddot{\mathcal{N}}_{jL}(u)}{r}\right)+\partial_{jL} \left( \frac{\ddot{\mathcal{N}}_{iL}(u)}{r}\right)\right]  \nonumber
    \\
    &+ \frac{1}{c^2} \sum_{l=0}^\infty \frac{(-1)^l}{l!} \frac{2}{(l+1)(l+2)}\partial_L \left( \frac{ \partial_u^4\mathcal{N}_{ijL}(u)}{r}\right) \label{eq:tildeWij}
    \\
    &+\sum_{l=1}^\infty \frac{(-1)^l}{l!} \epsilon_{ikm} \partial_{jkL} \left( \frac{{\mathcal{D}}_{mL}(u)}{r} \right)+ (i \leftrightarrow j)\nonumber\\
    &+\frac{1}{c^2}\sum_{l=0}^\infty \frac{(-1)^l}{l!}  \frac{1}{l+1} \epsilon_{ikm}\partial_{kL} \left( \frac{\ddot {\mathcal{D}}_{mjL}(u)}{r} \right) + (i \leftrightarrow j)\nonumber\,.
\end{align}
In $\tilde W_{ij}$ the $u$-dependence is unrestricted.

With this we have now found the most general solution to the homogeneous field equation with Sommerfeld boundary conditions and expressed in terms of STF tensors. For general gauge choices the solutions in \eqref{eq:hijTT}--\eqref{eq:expH} have to be supplemented with solutions for $N^{[n]}$ and $L_i^{[n]}$ which are given through the gauge condition. However, in transverse gauge $N^{[n]} =0$ and $L_i^{[n]}=0$ so the results of this subsection gives the full homogeneous solution to the exterior-zone metric perturbation at every order.

To summarise, from \eqref{eq:PotToh1}--\eqref{eq:PotToh3} we know that the homogeneous solution in transverse gauge leads to the following metric 
\begin{eqnarray}
    h_{ii} &=&\sum_{l=0}^\infty \frac{(-1)^l}{l!} \partial_{L} \left( \frac{{\mathcal{H}}_L(t) }{r} \right)\,,\label{eq:h[1]ii}
    \\
    h_{i0} &=& G_{i0}+\partial_0\Lambda_i+\partial_i\Lambda_0\, ,\label{eq:h[1]i0}
   \\
   h_{00} &=& G_{00}+2\partial_0\Lambda_0\,,\label{eq:h[1]00}\\
    h_{ij}(\text{TT})&=&\tilde W_{ij}+G_{ij}+\partial_i\Lambda_j+\partial_j\Lambda_i\,,\label{eq:h[1]ijTT}
\end{eqnarray}
where we defined
\begin{eqnarray}
        G_{i0}& = & \frac{2}{3c} \sum_{l=0}^\infty \frac{(-1)^{l+1}}{(l+1)!}  \partial_L \left( \frac{\dot {\mathcal{H}}_{iL}}{r}\right)-\frac{1}{3c}\sum_{l=1}^\infty\frac{(-1)^l}{l!}\dot{\mathcal{H}}_L\partial_{iL}r\,,\\
        G_{00} & = & \frac{1}{3}\frac{{\mathcal{H}}}{r}+ \frac{r^2}{2c^2} \sum_{l=2}^\infty \frac{(-1)^l}{l!} \frac{1}{2l-1} \partial_L \left( \frac{\ddot {\mathcal{H}}_L(t)}{r}\right)\,,\\
        G_{ij}&=&\frac{9}{5}\left[\partial_i\left(\frac{\ddot {\mathcal{P}}_j}{r}\right)+\partial_j\left(\frac{\ddot {\mathcal{P}}_i}{r}\right)-\frac{2}{3}\delta_{ij}\partial_k\left(\frac{\ddot {\mathcal{P}}_k}{r}\right)+\frac{r^2}{18}\partial_{ijk}\left(\frac{\ddot {\mathcal{P}}_k}{r}\right)\right] -c^2\partial_{ijk}\left(\frac{{\mathcal{P}}_k}{r}\right)\nonumber\\
     &&+ 2\epsilon_{km(i} \partial_{j)k} \left( \frac{\mathcal{Q}_m}{r}\right)+\frac{2}{3} \sum_{l=0}^\infty \frac{(-1)^{l+1}}{(l+1)!}  \left[ \partial_{iL}\left( \frac{{\mathcal{H}}_{jL}}{r} \right) + \partial_{jL}\left( \frac{{\mathcal{H}}_{iL}}{r} \right) \right] \nonumber
    \\
    && - \frac{1}{3}\delta_{ij} \sum_{l=1}^\infty \frac{(-1)^l}{l!} \partial_L \left( \frac{{\mathcal{H}}_{L}}{r}\right) -\frac{1}{6}\sum_{l=1}^\infty\frac{(-1)^l}{l!}\mathcal{H}_L\partial_{ijL}r\,.
\end{eqnarray}
In particular $G_{ij}$ is transverse, traceless and it obeys $\partial^2 G_{ij}=-\frac{1}{3}\partial_{ij}\left(h_{kk}-\frac{\mathcal{H}}{r}\right)-\partial_{ijk}\left(\frac{\ddot{\mathcal{P}_k}}{r}\right)$. We furthermore defined
\begin{align}
\Lambda_0  = & - \frac{1}{c}\sum_{l=0}^\infty\frac{(-1)^l}{l!}\partial_L\left(\frac{\mathcal{T}_L}{r}\right)+\frac{c}{2}\sum_{l=0}^\infty\frac{(-1)^l}{l!}\partial_{L}\left(\frac{\dot{\mathcal{F}}_L}{r}\right)\,,\\   
\Lambda_i  = & -\frac{c^2}{2}\sum_{l=0}^\infty\frac{(-1)^l}{l!}\partial_{iL}\left(\frac{\mathcal{F}_L}{r}\right)-\varepsilon_{ikm}\sum_{l=0}^\infty\frac{(-1)^l}{l!}\partial_{kL}\left(\frac{\mathcal{B}_{mL}}{r}\right)\,.\label{eq:tildeLambdai}
\end{align}
This follows from \eqref{eq:Lambda0} and \eqref{eq:Lambdai}. The multipole moments $\mathcal{H}_L, \mathcal{T}_L, \mathcal{F}_L, \mathcal{B}_{mL}$, $\mathcal{N}_L$, $\mathcal{D}_L$, $\mathcal{Q}_k$ and $\mathcal{P}_i$ are all order unity in the $1/c$ expansion. Finally, we know that not all of these multipole moments are truly independent and we will see that they get related in the matching. One could of course get rid of several of the multipole moments with a residual gauge transformation but what is a residual gauge transformation in the exterior zone is in general not going to be a residual gauge transformation of the full spacetime and so we need the most general solution when matching.

The homogeneous solution consists of two parts. The first part involves radially decaying terms whose coefficients depend on time and the second part consists of $\tilde W_{ij}$. We will demand that as we reach past null infinity ($v=\text{cst}$ and $r\to\infty$) that the homogeneous solution rapidly decays to a time-independent solution. The multipole moments in the expansion of the homogeneous solution are either a function of $t$ or a function of $u$. We thus demand that for large negative values of their arguments these all rapidly decay to a constant\footnote{It is possible that for some multipole moments this constant is forced to be zero.}. As we approach spatial infinity ($t=\text{cst}$ and $r\to\infty$) we still have that $u\to-\infty$ so that the above rapid decay assumption still applies to the multipole moments of $\tilde W_{ij}$, but it will no longer apply to the rest of the homogeneous solution, so a priori we allow for $t$ dependence as we reach spatial infinity.

\section{Exterior zone beyond linear order} \label{sec:Beyond_linear_order}

In this section we will construct the exterior zone particular solution at order $G^2$. We will first do this for the instantaneous sector and then for the propagating sector. We will make sure that the solution obeys the transverse gauge condition and is exterior zone cutoff-independent. 

At the end of the section we work out the near-zone $1/c$ expansion. In general this involves two categories of terms. In order to compute the $1/c$ expansion we need to split the exterior zone particular solutions, which involves integrals over the exterior zone, into integrals over the overlap region and over the rest of the exterior zone (the wave zone). We show that the part of the particular solution that comes from integrations over the wave zone does not contribute to the fixing of the near-zone metric (which happens through matching to near-zone harmonic function) until 4PN order.

\subsection{Non-linear exterior-zone equations} \label{sec:PartSolExt}

We will next discuss the general structure of the particular solution that obeys the Sommerfeld boundary conditions, and that furthermore obeys the transverse gauge condition and is independent of the lower cutoff that defines the exterior zone. 

The field equations at order $G^n$ in transverse gauge are given by
\begin{eqnarray}
    \partial^2 h_{ii}^{[n]} & = & -\frac{3}{4}\left(\tau_{00}^{[n]}+\tau_{kk}^{[n]}\right)\,,\\
    \partial^2 h_{i0}^{[n]} & = & -\frac{2}{3}\partial_0\partial_i h_{kk}^{[n]}-\tau_{0i}^{[n]}\,,\\
    \partial^2 h_{00}^{[n]} & = & -\partial_0^2 h_{ii}^{[n]}-\tau_{00}^{[n]}\,,\\
    \square h^{[n]}_{ij}(\text{TT}) & = & -2\partial_0\partial_{(i}h_{j)0}^{[n]}+\partial_{\langle i}\partial_{j\rangle}h_{00}^{[n]}-\frac{1}{3}\partial_{\langle i}\partial_{j\rangle}h_{kk}^{[n]}-\tau^{[n]}_{\langle ij\rangle}\,.
\end{eqnarray}
We split the solutions $h_{\mu\nu}^{[n]}$ in terms of the homogeneous solution and a particular solution $P^{[n]}_{\mu\nu}$ whose properties we will define shortly, as follows
\begin{eqnarray}
    h^{[n]}_{ii} &=&\sum_{l=0}^\infty \frac{(-)^l}{l!} \partial_{L} \left( \frac{{\mathcal{H}}^{[n]}_L(t) }{r} \right)+P^{[n]}_{ii}\,,
    \\
    h^{[n]}_{i0} &=& G^{[n]}_{i0}+\partial_0\Lambda^{[n]}_i+\partial_i\Lambda^{[n]}_0+P^{[n]}_{i0}\, ,
   \\
   h^{[n]}_{00} &=& G^{[n]}_{00}+2\partial_0\Lambda^{[n]}_0+P^{[n]}_{00}\,,\\
    h^{[n]}_{ij}(\text{TT})&=&\tilde W_{ij}+G^{[n]}_{ij}+\partial_i\Lambda^{[n]}_j+\partial_j\Lambda^{[n]}_i+P^{[n]}_{\langle ij\rangle}\,,
\end{eqnarray}
where the homogeneous part was given at the end of the previous subsection. We have just reinstated the label $[n]$.

The particular solutions are such that $\partial_i P^{[n]}_{0i}=0$ and $\partial_i P^{[n]}_{\langle ij\rangle}=0$ and they obey the following equations
\begin{eqnarray}
    \partial^2 P^{[n]}_{ii} & = & -\frac{3}{4}\left(\tau_{00}^{[n]}+\tau_{ii}^{[n]}\right)\,,\label{eq:PoissonPii}\\
    \partial^2 P^{[n]}_{0i} & = & -\tau^{[n]}_{0i}-\frac{2}{3}\partial_i\partial_0 P^{[n]}_{kk}\,,\label{eq:PoissonP0i}\\
    \partial^2 P^{[n]}_{00} & = & -\tau_{00}^{[n]}-\partial_0^2 P^{[n]}_{ii}\,,\label{eq:PoissonP00}\\
    \square P_{\langle ij\rangle}^{[n]} & = & -\tau^{[n]}_{\langle ij\rangle}-2\partial_0\partial_{(i}P_{j)0}^{[n]}+\partial_{\langle i}\partial_{j\rangle}\left(P_{00}^{[n]}-\frac{1}{3}P_{kk}^{[n]}\right)\,.\label{eq:wavePij}
\end{eqnarray}
Finally, they obey the same boundary conditions as $h^{[n]}_{\mu\nu}$. 
The right-hand side of the second and fourth equations is divergence free which follows from \eqref{eq:conservationtau1} and \eqref{eq:conservationtau2}.
We will refer to the first three Poisson-type equations as the instantaneous sector and the fourth equation as the sourced wave equation. 

Instead of \eqref{eq:PoissonP0i}, we can also write
\begin{equation}
    \partial^2\left(P^{[n]}_{0i}+\frac{1}{3}x^i\partial_0P^{[n]}_{jj}\right)=-\tau^{[n]}_{0i}-\frac{1}{2}x^i\partial_j\tau^{[n]}_{0j}\,,
\end{equation}
where we used \eqref{eq:PoissonPii} and \eqref{eq:conservationtau1}. This allows us to find an expression for $P^{[n]}_{0i}$ using an instantaneous Green's functions and check if the result is transverse. In a similar fashion, we can write instead of \eqref{eq:PoissonP00} the following
\begin{equation}
\partial^2\left(P^{[n]}_{00}+\frac{1}{6}r^2\partial_0^2P^{[n]}_{ii}+x^i\partial_0P^{[n]}_{0i}\right)=-\tau_{00}^{[n]}-\frac{1}{8}r^2\partial_0^2\left(\tau_{00}^{[n]}+\tau_{ii}^{[n]}\right)-x^i\partial_0\tau^{[n]}_{0i}\,.
\end{equation}

\begingroup \allowdisplaybreaks
At order $G^2$ the sources are
\begin{eqnarray}
    \tau_{00}^{[2]}+\tau_{ii}^{[2]} & = & -\frac{1}{3}\left(\partial_0h^{[1]}_{ii}\right)^2-\frac{1}{3}\left(\partial_i h_{jj}^{[1]}\right)^2-2h^{[1]}_{\langle ij\rangle}\left(\partial^2 h^{[1]}_{ij}(\text{TT})+\frac{1}{3}\partial_i\partial_j h^{[1]}_{kk}\right)\nonumber\\
    &&+\frac{1}{2}\left(\partial_0 h^{[1]}_{ij}(\text{TT})-\partial_i h_{0j}^{[1]}-\partial_j h_{0i}^{[1]}\right)^2-\frac{1}{2}\partial_i h^{[1]}_{kl}(\text{TT})\partial_i h^{[1]}_{kl}(\text{TT})\nonumber\\
    &&-\frac{1}{2}\left(\partial_k h^{[1]}_{li}(\text{TT})-\partial_l h^{[1]}_{ki}(\text{TT})\right)\left(\partial_k h^{[1]}_{li}(\text{TT})-\partial_l h^{[1]}_{ki}(\text{TT})\right)\,,\label{eq:sourcetraceP}\\
    \tau_{00}^{[2]} & = & \frac{1}{2}\partial_0h^{[1]}_{ii}\partial_0 h^{[1]}_{00}-\frac{1}{6}\left(\partial_0h^{[1]}_{ii}\right)^2-\frac{1}{2}\left(\partial_0 h^{[1]}_{ij}(\text{TT})\right)^2-\frac{1}{3}\partial_0 h^{[1]}_{0i}\partial_i h^{[1]}_{jj}\nonumber\\
    &&+\frac{1}{2}\left(\partial_i h^{[1]}_{00}\right)^2+\frac{1}{6}\partial_i h^{[1]}_{00}\partial_i h^{[1]}_{jj}-\frac{1}{2}\left(\partial_i h^{[1]}_{j0}-\partial_j h^{[1]}_{i0}\right)^2\nonumber\\
    &&-h^{[1]}_{ij}(\text{TT})\left(\partial^2 h^{[1]}_{ij}(\text{TT})+\frac{1}{3}\partial_i\partial_j h^{[1]}_{kk}\right)\,, \\\label{eq:sourcetau00}
    \tau_{0i}^{[2]} & = & \frac{1}{3}\partial_0 h_{kk}^{[1]}\partial_i\left(h^{[1]}_{00}-\frac{2}{3}h^{[1]}_{ll}\right)-\frac{1}{2}\partial_0 h^{[1]}_{ij}(\text{TT})\partial_j\left(h_{00}^{[1]}+\frac{1}{3}h^{[1]}_{kk}\right)\nonumber\\
    &&-\frac{1}{2}\partial_0 h^{[1]}_{jk}(\text{TT})\partial_i h^{[1]}_{jk}(\text{TT})+\frac{1}{3}h^{[1]}_{ik}(\text{TT})\partial_k\partial_0 h^{[1]}_{ll}\nonumber\\
    &&+h^{[1]}_{jk}(\text{TT})\left(\partial_k\partial_0 h^{[1]}_{ij}(\text{TT})-\partial_i\partial_0 h^{[1]}_{jk}(\text{TT})\right)\nonumber\\
    &&+\frac{1}{2}\partial_jh^{[1]}_{00}\partial_i h^{[1]}_{0j}+\frac{1}{2}\partial_jh^{[1]}_{00}\partial_j h^{[1]}_{0i}-\frac{1}{6}\partial_jh^{[1]}_{kk}\partial_j h^{[1]}_{0i}+\frac{1}{6}\partial_jh^{[1]}_{kk}\partial_i h^{[1]}_{0j}\nonumber\\
    &&-\partial_j h^{[1]}_{k0}\left(\partial_j h^{[1]}_{ki}(\text{TT})-\partial_k h^{[1]}_{ij}(\text{TT})\right)-h^{[1]}_{0j}\left(\partial^2 h^{[1]}_{ij}(\text{TT})+\frac{1}{3}\partial_i\partial_jh^{[1]}_{kk}\right)\nonumber\\
    &&+h^{[1]}_{jk}(\text{TT})\partial_k\left(\partial_i h_{0j}^{[1]}-\partial_j h_{0i}^{[1]}\right)\,, \label{eq:tau0i}\\
    \tau_{\langle ij \rangle}^{[2]} &=& \left(\frac{1}{6} \partial_0 h^{[1]}_{kk} - \frac{1}{2}\partial_0 h^{[1]}_{00}\right) \partial_0 h^{[1]}_{ij}(\text{TT}) +\left(\partial_0 h^{[1]}_{00} +\frac{1}{3}\partial_0 h^{[1]}_{kk}\right) \partial_{\langle i} h^{[1]}_{j \rangle 0} \nonumber
    \\
    &&+ \frac{1}{2} \left( \partial_k h^{[1]}_{00} -2 \partial_0 h^{[1]}_{0k} - \frac{1}{3} \partial_k h^{[1]}_{ll} \right) \left( 2 \partial_{\langle i} h^{[1]}_{j\rangle k}(\text{TT}) - \partial_k h^{[1]}_{ij}(\text{TT})\right) \nonumber
    \\
    && +\frac{1}{3}\left(\partial_{\langle j} h^{[1]}_{00} \partial_{i \rangle}h^{[1]}_{ll} - 2 \partial_0 h^{[1]}_{0\langle j} \partial_{i\rangle} h^{[1]}_{ll} - \frac{1}{3} \partial_{\langle i|}h^{[1]}_{ll} \partial_{|j\rangle} h^{[1]}_{ll} \right)\nonumber\\
    &&-\frac{1}{2} \partial_{\langle i} h^{[1]}_{00} \partial_{j \rangle} h^{[1]}_{00}  + \partial_0 h^{[1]}_{k\langle i}(\text{TT}) \partial_0 h^{[1]}_{j \rangle k}(\text{TT})- 2 \partial_0 h^{[1]}_{k\langle i}(\text{TT}) \partial_k h^{[1]}_{j \rangle 0}\nonumber
    \\
    &&  +\partial_{\langle i} h^{[1]}_{k0} \partial_{j \rangle} h^{[1]}_{k0} +\partial_{k} h^{[1]}_{\langle i|0} \partial_{k} h^{[1]}_{j \rangle0}- \frac{1}{18} \partial_{\langle i} h^{[1]}_{ll} \partial_{j \rangle} h^{[1]}_{ll} \nonumber
    \\
    &&- \frac{1}{2} \partial_{\langle i|} h^{[1]}_{kl}(\text{TT}) \partial_{|j \rangle} h^{[1]}_{kl}(\text{TT})  -\partial_{k} h^{[1]}_{\langle i|l}(\text{TT}) \partial_{k} h^{[1]}_{|j \rangle l}(\text{TT}) \nonumber
    \\
    &&+ \partial_{k} h^{[1]}_{\langle i|l}(\text{TT}) \partial_{l} h^{[1]}_{|j \rangle k}(\text{TT}) -\frac{2}{3} \partial_k h^{[1]}_{ij}(\text{TT}) \partial_k h^{[1]}_{ll} + \frac{2}{3} \partial_{(i} h^{[1]}_{j) k}(\text{TT})\partial_k h^{[1]}_{ll} \nonumber
    \\
    &&- (h^{[1]}_{00} + \frac{1}{3}h^{[1]}_{kk} ) (\partial^2 h^{[1]}_{ij}(\text{TT}) + \frac{1}{3} \partial_{\langle ij \rangle} h^{[1]}_{kk}) + \frac{2}{3} h^{[1]}_{l \langle i}(\text{TT}) \partial_{j \rangle l}h^{[1]}_{ll} \nonumber
    \\
    &&+ h^{[1]}_{kl}(\text{TT}) \left( 2 \partial_{l} \partial_{\langle i} h^{[1]}_{j \rangle k} (\text{TT}) - \partial_{kl} h^{[1]}_{ij}(\text{TT}) - \partial_{\langle ij \rangle} h^{[1]}_{kl}(\text{TT}) \right) \label{eq:sourcetauij}
    \\
    &&- h^{[1]}_{0k} \left( 2 \partial_0 \partial_{\langle i} h^{[1]}_{j \rangle k} (\text{TT}) -2 \partial_{0k} h^{[1]}_{ij}(\text{TT}) +  \frac{2}{3} \delta_{k \langle i} \partial_{j \rangle} \partial_0 h^{[1]}_{ll} + 2\partial_{k \langle i} h^{[1]}_{j \rangle 0}\right)\,,\nonumber
\end{eqnarray}
where we eliminated terms with $\partial_0^2$ using the linearised equations of motion
\begin{eqnarray}
    0 & = & \partial^2 h^{[1]}_{ii}\,,\\
    0 & = & \partial^2 h^{[1]}_{0i}+\frac{2}{3}\partial_0\partial_i h^{[1]}_{kk}\,,\\
    0 & = & \partial^2 h^{[1]}_{00}+\partial_0^2 h^{[1]}_{ii}\,,\\
    0 & = & -\partial_0^2 h^{[1]}_{ij}(\text{TT})+\partial^2 h^{[1]}_{ij}(\text{TT})+2\partial_0\partial_{(i}h_{j)0}^{[1]}-\partial_{\langle i}\partial_{j\rangle}h^{[1]}_{00}+\frac{1}{3}\partial_i\partial_j h^{[1]}_{kk}\,.
\end{eqnarray}
The expressions for $\tau^{[2]}_{\mu\nu}$ follow from section 5.7 of \cite{Hartong:2023ckn} and applying the transverse gauge choice to it. 
\endgroup

For later purposes we show that when $\tilde W_{ij}^{[n]}=0$ the sources are all $\mathcal{O}(r^{-3})$. More specifically we have
\begin{eqnarray}
    \left(\tau^{[2]}_{00}+\tau^{[2]}_{ii}\right)\Big\vert_{\tilde W_{ij}^{[n]}=0} & = & \mathcal{O}(r^{-4})\,,\label{eq:typeIdecaytau00+ii}\\
    \tau^{[2]}_{0i}\Big\vert_{\tilde W_{ij}^{[n]}=0} & = & \mathcal{O}(r^{-4})\,,\label{eq:typeIdecaytau0i}\\
    \tau^{[2]}_{00}\Big\vert_{\tilde W_{ij}^{[n]}=0} & = & \frac{1}{2}\partial_0h^{[1]}_{ii}\partial_0 h^{[1]}_{00}+\mathcal{O}(r^{-4})\,,\label{eq:typeIdecaytau00}
\end{eqnarray}
where the first term is order $r^{-3}$. This follows from \eqref{eq:h[1]ii}--\eqref{eq:h[1]ijTT}.
Furthermore, in \eqref{eq:falloffSIl=1} we show that 
\begin{equation}\label{eq:typeIdecaytau00+iil=1}
    \int d\Omega n^i \left(\tau^{[2]}_{00}+\tau^{[2]}_{ii}\right)\Big\vert_{\tilde W_{ij}^{[n]}=0} = \mathcal{O}(r^{-5})\,.
\end{equation}
Also equation \eqref{eq:conservationtau1} implies that
\begin{equation}\label{eq:typeIdecaypartial0tau00+ii}
    \partial_0\left(\tau^{[2]}_{00}+\tau^{[2]}_{ii}\right)\Big\vert_{\tilde W_{ij}^{[n]}=0}=\mathcal{O}(r^{-5})\,.
\end{equation}

For the purposes of this paper where we construct the near-zone solution to 2.5PN order we will also need $\tau^{[3]}_{00}$. However, as we will see later we will need only some limited aspects of it, so we can just work with the general gauge result of section 5.7 of \cite{Hartong:2023ckn}.

There are two types of equations that we need to solve. The first is of the form 
\begin{equation}
    \partial^2 P^{[2]}=S^{[2]}\,.
\end{equation}
The simplest example is \eqref{eq:PoissonPii}. Once we have solved for $P^{[2]}_{ii}$ the other two equations \eqref{eq:PoissonP00} and \eqref{eq:PoissonP0i} are also of this type. The second type of equation is of the form
\begin{equation}
    \square P^{[2]}=S^{[2]}\,.
\end{equation}
See for example equation \eqref{eq:wavePij} where the right-hand side is a known source after we solved all the Poisson equations.

\subsection{Particular solution: instantaneous sector}\label{subsec:multipoleexpinstantsec}

From now on when we talk about the particular solution we will mean at order $G^2$ unless explicitly stated otherwise. For this reason we will drop the superscript $[n]$ for $n=2$.

We start constructing the particular solution by looking at the instantaneous sector, equations \eqref{eq:PoissonPii}--\eqref{eq:PoissonP00}.
In appendix \ref{app:partsolinstsec} we show that the particular solutions to the instantaneous sector in the exterior zone $\mathcal{E}$ are given by
\begin{eqnarray}
    P_{ii} & = & \frac{3}{16\pi}\left[\int_{\mathcal{E}}d^3 x'\frac{\tau_{00}+\tau_{ii}}{\vert x-x'\vert}-r^{-1}\mathcal{M}+\partial_i r^{-1}\mathcal{M}_i\right.\nonumber\\
    &&\left.-\frac{16\pi}{3}\sum^\infty_{l=2}\frac{(-1)^l}{l!}\partial_L r^{-1}\mathcal{F}_L(t,\varepsilon)\right]\,,\label{eq:Piiv3}\\
    P_{0i} & = & \mathcal{P}_{0i}-\frac{2}{3}\partial_i\partial_0 Q_{jj}\,,\label{eq:P0iv3}\\
P_{00} & = & {\mathcal{P}}_{00}-\partial_0^2Q_{ii}\,,\label{eq:P00v3}
\end{eqnarray}
where
\begin{eqnarray}
\mathcal{M}(t) & = & \int_{\mathcal{E}}d^3x' \left(\tau_{00}+\tau_{ii}\right)(t,x')\,,\\
    \mathcal{M}_i(t) & = & \int_{\mathcal{E}}d^3x' x'^i\left(\tau_{00}+\tau_{ii}\right)(t,x')\,.
\end{eqnarray}
In above expressions for the particular solutions we defined
\begin{eqnarray}
    Q_{ii} & = & \frac{3}{32\pi}\left[\int_{\mathcal{E}} d^3x'\vert x-x'\vert\left(\tau_{00}+\tau_{jj}\right)-r\mathcal{M}+\partial_i r\mathcal{M}_i\right.\nonumber\\
    &&\left.-\frac{16\pi}{3}\sum^\infty_{l=2}\frac{(-1)^l}{l!}\partial_L r\mathcal{G}_L(t,\varepsilon)\right]\,,\\
   \mathcal{P}_{0i} & = &  \frac{1}{4\pi}\int_{\mathcal{E}} d^3x'\frac{\tau_{0i}}{\vert x-x'\vert}-\frac{1}{4\pi} r^{-1}\int_{\mathcal{E}}d^3 x' \tau_{0i}\nonumber\\
   &&-\frac{1}{4\pi}\sum_{l=1}^\infty\frac{(-1)^{l+1}}{(l+1)!}\partial_L r^{-1}\int_{r'=\varepsilon}d\Omega'\varepsilon^2 n'^j x'^{iL}\tau_{0j}\nonumber\\
&&-\frac{2}{3}\sum_{l=1}^\infty\frac{(-1)^{l+1}}{(l+1)!}\partial_L r^{-1}\partial_0\mathcal{F}_{iL}-\bar F'_i(T)\,,\label{eq:calP0iv4}\\
    {\mathcal{P}}_{00}& = & \frac{1}{4\pi}\int_{\mathcal{E}}d^3x'\frac{\tau_{00}}{\vert x-x'\vert}-\bar F\,.
\end{eqnarray}
In here all the $\tau_{\mu\nu}$ are functions of $(t,x')$.
Each of these building blocks can be made to be independent of $\varepsilon$ by choosing appropriate $\mathcal{G}_L(t,\varepsilon)$ which is such that $\mathcal{G}_{\langle L\rangle}(t,\varepsilon)=\mathcal{F}_{L}(t,\varepsilon)$, as well as by appropriate choices for the harmonic and transverse function $\bar F'_i(T)$ and the harmonic function $\bar F$. Doing so leads to the following (Hadamard) finite part expressions
\begin{eqnarray}
    P_{ii} & = & \frac{3}{16\pi}\text{FP}\left[\int_{\mathcal{E}}d^3 x'\frac{\tau_{00}+\tau_{ii}}{\vert x-x'\vert}-r^{-1}\mathcal{M}+\partial_i r^{-1}\mathcal{M}_i\right]\,,\\\label{eq:FPexpPii}
    Q_{ii} & = & \frac{3}{32\pi}\text{FP}\left[\int_{\mathcal{E}} d^3x'\vert x-x'\vert \left(\tau_{00}+\tau_{ii}\right)-r\mathcal{M}+\partial_i r\mathcal{M}_i\right]\,,\\
{\mathcal{P}}_{00} & = &  \frac{1}{4\pi}\text{FP}\int_{\mathcal{E}}d^3x'\frac{\tau_{00}}{\vert x-x'\vert}\,,\\
   \mathcal{P}_{0i} & = &  \text{FP}\left[\frac{1}{4\pi}\int_{\mathcal{E}} d^3x'\left(\frac{1}{\vert x-x'\vert}-\frac{1}{r}\right)\tau_{0i}(t,x')\right.\nonumber\\
   &&\left.-\frac{1}{4\pi}\int_{r'=\varepsilon}d\Omega' r'^2 n'^j\tau_{0j}\sum_{l=1}^\infty\frac{(-1)^{l+1}}{(l+1)!}x'^{iL}\partial_L r^{-1}\right]\,.
\end{eqnarray}
These building blocks have the properties
\begin{eqnarray}
    \partial^2Q_{ii} & = & P_{ii}\,,\label{eq:laplaceQ=p}\\
    \partial_i{\mathcal{P}}_{0i} & = & \frac{2}{3}\partial_0 P_{ii}\,,\label{eq:divcalP0i}\\
    \partial^2 \mathcal{P}_{0i} & = & -\tau_{0i}\,,\\
    \partial^2 \mathcal{P}_{00} & = & -\tau_{00}\,.
\end{eqnarray}

\subsection{Particular solution: propagating sector}

In the previous subsection we constructed a particular solution for the instantaneous sector. We will now focus on the remaining propagating sector, i.e. 
it is left to solve \eqref{eq:wavePij}. Using \eqref{eq:P0iv3}, \eqref{eq:P00v3} and \eqref{eq:laplaceQ=p} we can also write this as
\begin{equation}\label{eq:newformsourcedwaveeq}
    \square\left(P_{\langle ij\rangle}+\frac{1}{3}\partial_{\langle ij\rangle}Q_{kk}\right)=-\tau_{\langle ij\rangle}+\partial_{\langle ij\rangle}\mathcal{P}_{00}-\partial_0\partial_i\mathcal{P}_{0j}-\partial_0\partial_j\mathcal{P}_{0i}+\frac{2}{3}\delta_{ij}\partial_0\partial_k\mathcal{P}_{0k}\,.
\end{equation}
In appendix \ref{app:partsolpropsec} we construct objects $V_{00}$ and $V_{0i}$ that obey $\square V_{00}=\mathcal{P}_{00}$ and $\square V_{0i}=\mathcal{P}_{0i}$ which allows us to write \eqref{eq:newformsourcedwaveeq} as
\begin{equation}
    \square\left(P_{\langle ij\rangle}+\frac{1}{3}\partial_{\langle ij\rangle}Q_{kk}-\partial_{\langle ij\rangle}V_{00}+\partial_0\partial_iV_{0j}+\partial_0\partial_jV_{0i}-\frac{2}{3}\delta_{ij}\partial_0\partial_k V_{0k}\right)=-\tau_{\langle ij\rangle}\,.
\end{equation}
This can then be solved with a retarded Green's function. 
Concretely, in appendix \ref{app:partsolpropsec} we show that the solution for $P_{\langle ij\rangle}$ can be written as
\begin{equation} \label{eq:Pijsol}
    P_{\langle ij\rangle} = -\frac{1}{3}\partial_{\langle ij\rangle}Q_{kk}+\partial_{\langle ij\rangle}V_{00}-\partial_0\partial_iV_{0j}-\partial_0\partial_jV_{0i}+\frac{2}{3}\delta_{ij}\partial_0\partial_kV_{0k}+\mathcal{R}_{ij}\,,
\end{equation}
where 
\begin{eqnarray}
    V_{00}& = & \text{FP}\left[-\int_{\mathbb{R}\times\mathcal{E}}d^4x' G(T,R)\tau_{00}(t',x')\right.\nonumber\\
    &&\left.-\frac{1}{4}\int_{\mathbb{R}\times\mathcal{E}} d^4x'\left(G_2(T,r)-x'^i\partial_i G_2(T,r)\right)\left(\tau_{00}+\tau_{kk}\right)(t',x')\right]\,,\label{eq:V00final}\\
    V_{0i} & = &  \text{FP}\left[-\int_{\mathbb{R}\times\mathcal{E}}d^4x' \left[G(T,R)-G(T,r)\right]\tau_{0i}(t',x')\right.\nonumber\\
    &&\left.+\sum_{l=1}^\infty\frac{(-1)^{l+1}}{(l+1)!}\int_{-\infty}^\infty dt' \int_{r'=\varepsilon}d\Omega'\varepsilon^2 n'^j\tau_{0j}(t',x')x'^{ iL}\partial_L G(T,r)\right]\,,\label{eq:V0ifinal}\\
    \mathcal{R}_{ij} & = & \text{FP}\left[-\int_{\mathbb{R}\times\mathcal{E}}d^4x'G_{\text{ret}}(T,R)\tau_{\langle ij\rangle}(t',x')-\mathcal{W}_{ij}\right]\,,\label{eq:calRfinal}
\end{eqnarray}
with $\mathcal{W}_{ij}$ obeying \eqref{eq:divWijapp} which follows from the condition that $P_{\langle ij\rangle}$ is transverse. Note that both $\mathcal{R}_{ij}$ and $\mathcal{W}_{ij}$ are STF.

In these expressions we used the following Green's function
\begin{eqnarray}
    G(T,R) & = & \frac{c^2}{4\pi R}\left[T\theta(T)-(T-R/c)\theta(T-R/c)\right]\nonumber\\
    & = & \frac{c}{4\pi}\left\{\begin{array}{cl}
    0 & T<0\\
    \frac{cT}{R} & 0<T<R/c\\
    1 & T>R/c
        \end{array}\right.\,,\label{eq:GTRstepwiseM}
\end{eqnarray}
where $T=t-t'$ and $R=\vert x-x'\vert$. This obeys the properties
\begin{eqnarray}
    \partial^2 G(T,R) & = & -\frac{1}{4\pi  R}\delta(T-R/c)=:G_{\text{ret}}(T,R)\,,\label{eq:prop1GTR}\\
    \square G(T,R) & = & -\frac{1}{4\pi  R}\delta(T)=:G_{\text{inst}}(T,R)\,,\label{eq:prop2GTR}\\
    \partial^2_0 G(T,R) & = & -G_{\text{inst}}(T,R)+G_{\text{ret}}(T,R)\,,
\end{eqnarray}
where we defined the retarded and instantaneous Green's functions $G_{\text{ret}}$ and $G_{\text{inst}}$. 
In particular it follows that
\begin{equation}
    \partial^2\square G(T,R)=\delta(t-t')\delta(x-x')\,.
\end{equation}
We sometimes decompose $G(T,R)$ as follows
\begin{equation}
    G(T,R)=G_1(T,R)-G_2(T,R)\,,
\end{equation}
where we defined
\begin{eqnarray}
    G_1(T,R) & = & \frac{c^2}{4\pi R}T\theta(T)\,,\\
    G_2(T,R) & = & \frac{c^2}{4\pi R}(T-R/c)\theta(T-R/c)\,.\label{eq:G2M}
\end{eqnarray}
The objects $G_1$ and $G_2$ have the properties
\begin{eqnarray}
    \partial^2 G_1 & = & -c^2T\theta(T)\delta(R)\,,\\
    \square G_1 & = & G_{\text{inst}}(T,R)-c^2T\theta(T)\delta(R)\,,\\
    \partial^2 G_2 & = &-G_{\text{ret}}(T,R)-c^2T\theta(T)\delta(R)\,,\\
    \square G_2 & = & -c^2T\theta(T)\delta(R)\,.
\end{eqnarray}

The expressions for $V_{00}$ and $V_{0i}$ contain two types of improper integrals. Those involving time integration and those involving radial integration. In appendix \ref{app:multipolarexppartsol} we will multipole expand these expressions which makes the radial integrations more manifest. Here we make some remarks about the time integrals. Because $G(T,R)$ and $G_2(T,R)$ vanish for $T<0$ the time-integral runs from $-\infty$ to $t$ we therefore only need to worry about what happens for large negative times.

The function $V_{00}$ only enters the expression for $P_{\langle ij\rangle}$ with spatial derivatives acting on it. We have
\begin{eqnarray}
    \partial_i V_{00} & = & \text{FP}\left[\int_{\mathbb{R}\times\mathcal{E}}\!\!\!d^4x'\partial'_i\left[\left(G(T,R)-G(T,r)\right)\tau_{00}\right]-\int_{\mathbb{R}\times\mathcal{E}}\!\!\!d^4x'\left(G(T,R)-G(T,r)\right)\partial'_i\tau_{00}\right.\nonumber\\
    &&\hspace{-1.5cm}\left.-\frac{c^2}{16\pi}\partial_i\left(r^{-1}\int_{-\infty}^u dt'(u-t')\mathcal{M}(t')\right)+\frac{c^2}{16\pi}\partial_{ij}\left(r^{-1}\int_{-\infty}^u dt'(u-t')\mathcal{M}_j(t')\right)\right]\,.\label{eq:partialiV00}
\end{eqnarray}

We see that both $\partial_i V_{00}$ and $V_{0i}$ contain the Green's function $G(T,R)-G(T,r)$. From equation \eqref{eq:GTRstepwiseM} it follows that $G(T,R)-G(T,r)$ has compact support on the $T$-axis and so the $t'$ integrals for those terms are finite. Also the second line on the right-hand side of $V_{0i}$ in equation \eqref{eq:V0ifinal} contains 
$\partial_L G(T,r)$ which has compact $T$ support on account of the fact that $G(T,r)$ vanishes for $T<0$ and goes to a constant for $T>r/c$. 

For example, if we take the special case where $\tau_{\mu\nu}$ rapidly decays to a set of time independent sources for large negative times then we can make the split 
\begin{equation}
\tau_{\mu\nu}=\left(\tau_{\mu\nu}-\tau_{\mu\nu}(\text{stat})\right)+\tau_{\mu\nu}(\text{stat})\,,
\end{equation}
where $\tau_{\mu\nu}(\text{stat})$ denotes the stationary or time-independent part limit of $\tau_{\mu\nu}$. The part $\tau_{\mu\nu}-\tau_{\mu\nu}(\text{stat})$ rapidly decays to zero and all time integrals are finite. For the stationary part of the source we use that 
\begin{eqnarray}
    \int_{-\infty}^\infty dt'\left(G(T,R)-G(T,r)\right) & = & -\frac{1}{8\pi}(R-r)\,,\\
    \int_{-\infty}^\infty dt'\partial_L G(T,r) & = & -\frac{1}{8\pi}\partial_L r\,.
\end{eqnarray}

The $t'$ integrals on the second line of \eqref{eq:partialiV00} are potentially infinite. This happens for example when $\mathcal{M}(t')$ goes to some nonzero constant in the distant past. This can be dealt with introducing a cutoff time $-\mathcal{T}$ with $\mathcal{T}>0$ and to write instead $\int_{-\infty}^u dt'(u-t')\mathcal{M}(t')$ the following
\begin{equation}\label{eq:TFP}
    \int_{-\mathcal{T}}^u dt'(u-t')\mathcal{M}(t')+X(u,\mathcal{T})\,,
\end{equation}
where $X(u,\mathcal{T})$ is some function that makes \eqref{eq:TFP} independent of $\mathcal{T}$, i.e. we choose $X$ such that\footnote{For example, if $\mathcal{M}(t')$ rapidly decays to a constant and we focus on the constant part then we would take $X(u,\mathcal{T})=-u\mathcal{T}-\frac{1}{2}\mathcal{T}^2$. Note that because the second time derivative of $\int_{-\mathcal{T}}^u dt'(u-t')\mathcal{M}(t')$ is independent of $\mathcal{T}$, the function $X$ will be at most linear in $u$.}
\begin{equation}
\lim_{\mathcal{T}\to\infty}\left[\int_{-\mathcal{T}}^u dt'(u-t')\mathcal{M}(t')+X(u,\mathcal{T})\right]=\text{FP}\int_{-\infty}^u dt'(u-t')\mathcal{M}(t')\,.
\end{equation}
Note that including $X$ into the expression for $V_{00}$ does not change the expressions for $\square V_{00}$ and $\partial^2 V_{00}$. This means that this regularised $V_{00}$ also obeys $\square V_{00}=\mathcal{P}_{00}$ and that $P_{ij}$ is still transverse because this depends on 
\eqref{eq:partial^3V00} which only sees $\partial^2 V_{00}$.
We will do the same with $\int_{-\infty}^u dt'(u-t')\mathcal{M}_j(t')$ so that in the end we replace $V_{00}$ in \eqref{eq:V00final} with
\begin{eqnarray}
    V_{00}& = & \text{FP}\left[-\int_{\mathbb{R}\times\mathcal{E}}d^4x' G(T,R)\tau_{00}(t',x')\right.\label{eq:V00reallyfinal}\\
    &&\hspace{-1cm}\left.-\frac{c^2}{16\pi}r^{-1}\text{FP}\int_{-\infty}^u dt'(u-t')\mathcal{M}(t')+\frac{c^2}{16\pi}\partial_{j}\left(r^{-1}\text{FP}\int_{-\infty}^u dt'(u-t')\mathcal{M}_j(t')\right)\right]\,.\nonumber
\end{eqnarray}
Note that this means that we take the finite part in the $t'$ integrals before we take the finite part in the $r'$ integrals. The $t'$ integrals in the first line are still divergent\footnote{We could introduce a finite part there as well but this is immaterial because we only care about spatial derivatives of $V_{00}$.} but the divergences go away upon taking the $\partial_i$ derivative because we have
\begin{eqnarray}
    \partial_i V_{00} & = & \text{FP}\left[\int_{\mathbb{R}\times\mathcal{E}}\!\!\!d^4x'\partial'_i\left[\left(G(T,R)-G(T,r)\right)\tau_{00}\right]-\int_{\mathbb{R}\times\mathcal{E}}\!\!\!d^4x'\left(G(T,R)-G(T,r)\right)\partial'_i\tau_{00}\right.\nonumber\\
    &&\hspace{-1.85cm}\left.-\frac{c^2}{16\pi}\partial_i\left(r^{-1}\text{FP}\int_{-\infty}^u \!\!dt'(u-t')\mathcal{M}(t')\right)+\frac{c^2}{16\pi}\partial_{ij}\left(r^{-1}\text{FP}\int_{-\infty}^u \!\!dt'(u-t')\mathcal{M}_j(t')\right)\right]\!.\label{eq:partialiV00final}
\end{eqnarray}

The way we solved \eqref{eq:newformsourcedwaveeq} was via the construction of $V_{00}$ and $V_{0i}$ and these can be computed directly from $\tau_{00}$ and $\tau_{0i}$ using the appropriate Green's function. An alternative approach would have been to view the entire right-hand side of \eqref{eq:newformsourcedwaveeq} as a single (known) source. It is known once we solved for the particular solutions to the instantaneous sector. In this approach we would write
\begin{equation}\label{eq:altersourcedwaveeq}
    \square\left(P_{\langle ij\rangle}+\frac{1}{3}\partial_{\langle ij\rangle}Q_{kk}\right)=S_{ij}\,,
\end{equation}
where we defined
\begin{equation}
    S_{ij}=-\tau_{\langle ij\rangle}+\partial_{\langle ij\rangle}\mathcal{P}_{00}-\partial_0\partial_i\mathcal{P}_{0j}-\partial_0\partial_j\mathcal{P}_{0i}+\frac{2}{3}\delta_{ij}\partial_0\partial_k\mathcal{P}_{0k}\,.
\end{equation}
This can be solved using a retarded Green's function. 

Both of these particular solutions obey the same boundary conditions. Hence, the particular solution we obtained in \eqref{eq:Pijsol} differs from the method used above by (at most) a homogeneous solution that obeys the same boundary conditions as our general homogeneous solution from section \ref{sec:PM}. Thus, the two methods are equivalent.

Using the results of appendix \ref{app:multipolarexppartsol} we can perform a multipolar expansion of 
\eqref{eq:V00reallyfinal}, \eqref{eq:V0ifinal} and \eqref{eq:calRfinal}.

\subsection{\texorpdfstring{$1/c$}{1/c}-expansion of exterior-zone solution} \label{sec:Ext1/c-exp}
In the matching with the near zone we will need to $1/c$--expand the exterior-zone metric in the overlap region denoted $\text{O} := \mathcal{N} \cap \mathcal{E}$. This is the region which is exterior to the compact matter source but still within the near zone ($r \ll \lambda_c$). For the exterior-zone homogeneous solution, this means that any function of $u=t-r/c$ will be expanded around the $1/c\rightarrow0$ limit, such that
\begin{align}
    f_L(u) = \sum_{n=0}^\infty \frac{(-r)^n}{c^n n!} \frac{d^nf_L(t)}{dt^n}\,. \label{eq:uexp}
\end{align}
In addition, we know that through the matching the multipole moments $\mathcal{H}_L, \mathcal{T}_L, \mathcal{F}_L, \mathcal{B}_{mL}$, $\mathcal{N}_L$, $\mathcal{D}_L$, $\mathcal{Q}_k$ and $\mathcal{P}_i$ will be given in terms of integrals over the near zone. As such the multipole moments themselves naturally posses a $1/c$-expansion that, unlike \eqref{eq:uexp}, is valid everywhere in the exterior zone. More precisely, for a given multipole moment we have $f_L(u) = \int_{\mathcal{N}} \mathcal{F}_L(u,x') dx'$ and because $x'$ is always evaluated in the near zone, $\mathcal{F}_L(u,x')$ comes as a $1/c$-expansion (for fixed $u$), meaning
\begin{align}
    f_L(u) = f^{(0)}_L(u) + \frac{1}{c} f^{(1)}_L(u) + \frac{1}{c^2} f^{(2)}_L (u) + \mathcal{O}(c^{-3})\,. \label{eq:multipexp}
\end{align}
The same goes for the multipole moments that are functions for $t$ instead of $u$.

For the particular solutions, the $1/c$-expansion is slightly more complicated. This is because the particular solutions involve integrals over the entire exterior zone. The two main integrals of interest are the Poisson integral and the retarded Green's function integral, specifically:
\begin{align}
    -\frac{1}{4\pi}\int_{\mathcal{E}} d^3 x'\frac{S(t,x')}{\vert x-x'\vert}\,, \qquad -\frac{1}{4\pi}\int_\mathcal{E} d^3 x'\frac{S(t-|x-x'|/c,x')}{\vert x-x'\vert}\,, \label{eq:PoissonRelWave}
\end{align}
where $S(t,x')$ is a known source term. For $S^{[2]}$ we note that since the source is quadratic in the homogeneous solution, it consists of the following types of terms: 
\begin{align}
    \text{case I:}\qquad&r^{-n}S_L(t)S'_{L'}(t)\hat n^L\hat  n^{L'} =\sum_{l''=|l-l'|}^{l+l'} r^{-n}S_L(t)S'_{L'}(t)C_{L''}^{L,L'}\hat n^{L''}\,, \label{eq:caseI}\\
    \text{case II:}\qquad&r^{-n}S_L(u)S'_{L'}(u)\hat n^L\hat n^{L'} = \sum_{l''=|l-l'|}^{l+l'}r^{-n}S_L(u)S'_{L'}(u)C_{L''}^{L,L'}\hat n^{L''}\,, \label{eq:caseII}\\
    \text{case III:}\qquad&r^{-n}S_L(t)S'_{L'}(u)\hat n^L\hat n^{L'} =\sum_{l''=|l-l'|}^{l+l'}r^{-n}S_L(t)S'_{L'}(u)C_{L''}^{L,L'}\hat n^{L''}\,, \label{eq:caseIII}
\end{align}
where $C_{L''}^{L,L'}$ are Clebsch-Gordan coefficients, $n\ge 2$ ($n\ge 3$ for case I\footnote{To see this, we note that case I can only come from products of the instantaneous fields which are all $\mathcal{O}(r^{-1})$. In addition, the $1/r$-piece of the instantaneous fields is time independent for every component except $h_{00}$. After using the linearised equations to eliminate all appearances of $\partial_0^2$ in the source, one finds that $(\partial_0 h_{00})^2$ does not appear in $\tau_{\mu \nu}$. Thus, we get that every case I term has $n\geq3$.}) and $l$ and $l'$ can be any non-negative integer.

In addition, the exterior-zone particular solution also contains integrals of the form
\begin{align}
    -\frac{1}{4\pi}\int_{\mathcal{E}} d^3 x' \vert x-x'\vert S(t,x')\,,\qquad \frac{1}{4\pi}\int_{\mathcal{E}} d^3 x'  x'^{\langle L \rangle} S(t,x')\quad (l=0,1)\,. \label{eq:OtherIntegrals}
\end{align}
Since all the integrals above extend over the entire exterior zone the integrand is in general not evaluated within the near zone and so we cannot simply perform a $1/c$--expansion of the integrand. To overcome this, we split the domain of integration between the overlap region and the wave zone  (meaning $\mathcal{E}\backslash\text{O}$), ${\int_{\mathcal{E}} = \int_{\text{O}} + \int_{\mathcal{E}\backslash\text{O}}}$. 

Let us start with the integral over the overlap region. In this case we will have ${x,x' \in \mathcal{N}}$ and so the integrand itself can be $1/c$--expanded in the manner explained at the beginning of the section. For example, expanding the integrand of the integrals in \eqref{eq:PoissonRelWave}, we see that both types of integrals reduce to a series of Poisson integrals with a case I source term, meaning a sum over terms of the form
\begin{align}
   I_\text{O}:= -\frac{1}{4\pi}\int_\text{O} d^3 x'\frac{S_L(t) \hat{n}'^L }{r'^n\vert x-x'\vert} = -\frac{1}{4\pi}\int_\epsilon^\Lambda d r' \int d \Omega' \frac{S_L(t) \hat{n}^L(\theta',\phi') }{r'^{n-2}\vert x-x'\vert} 
\end{align}
In appendix \ref{sec:overlap} we show that 
\begin{align}
    I_\text{O} = \begin{cases}
			- \frac{1}{(2l+1)^2} \frac{\hat{n}^L S_L(t)}{r^{l+1}} \left( 1+(2l+1) \log(r/\epsilon)\right)+\cdots, & \text{if } n=l+3\\
            -\frac{\hat{n}^L S_L(t) r^l}{2 l+1}\left(\log \left(\frac{\Lambda }{r}\right)+\frac{1}{2 l+1} \right) + \cdots, & \text{if } n=2-l
            \\
            - \frac{1}{(3+l-n)(n+l-2)} \frac{\hat{n}^L S_L(t)}{r^{n-2}}+\cdots, & \text{otherwise}
		 \end{cases} \label{eq:IO}
\end{align}
where $\cdots$ denote terms proportional to a non-zero power of $\Lambda$ or $\epsilon$ . We have suppressed these as they are not relevant. As discussed earlier, the $\epsilon$-dependence acts as a regulator and will be absorbed in the homogeneous solution. Meanwhile, the $\Lambda$--dependence will cancel against the $\Lambda$-dependence of the wave-zone integral.  
The equivalent result for the first integral in \eqref{eq:OtherIntegrals} is also derived in appendix \ref{sec:overlap} and is given by
\begin{align}
     -\frac{1}{4\pi}&\int_{\text{O}} d^3 x' \frac{S_L(t) \hat{n}'^L }{r'^n} \vert x-x'\vert \nonumber
     \\
     &= \begin{cases}
			\frac{S_L(t) \hat{n}^{\langle L\rangle } }{4 l^2-1}\left(\log \left(\frac{r}{\epsilon }\right)-\frac{4l^2-8l-1 }{2 \left(4 l^2-1\right)}\right)r^{1-l} + \cdots, & \text{if } n=l+3\\
            \frac{S_L(t) \hat{n}^{\langle L\rangle }}{4 l (l+2)+3}\left( \log \left(\frac{\epsilon }{r}\right)-\frac{4 l^2 +16l+11 }{2 (4 l (l+2)+3)}\right)r^{-l-1} + \cdots & \text{if } n=l+5\\
            \frac{S_L(t) \hat{n}^{\langle L\rangle } }{4 l (l+2)+3}\left(\log \left(\frac{r}{\Lambda }\right) -\frac{4 l^2+16l+11 }{2 (4 l (l+2)+3)} \right)r^{l+2} + \cdots, & \text{if } n=2-l
            \\
             \frac{S_L(t) \hat{n}^{\langle L\rangle }}{4 l^2-1}\left(\log \left(\frac{\Lambda }{r}\right) -\frac{4l^2-8l-1 }{2 \left(4 l^2-1\right)}\right)r^{l} + \cdots, & \text{if } n=4-l
            \\
            \frac{2S_L(t) \hat{n}^{\langle L\rangle }}{(3+l-n)(5+l-n)(l+n-4)(l+n-2)} \frac{1}{r^{n-4}} + \cdots\,. & \text{otherwise}
		 \end{cases}  \label{eq:IO2}
\end{align}

Finally, for the second integral in \eqref{eq:OtherIntegrals} we see that for the STF decomposition of the source $S(t,x') = \sum_{k=0}^\infty S_K(t,r') \hat{n}'^K $ it picks out exactly $k=l$. We then use that the $1/c$-expanded $S_L(t,r')$ consists of terms of the form $\frac{S_L(t)}{r'^n}$ and we find that
\begin{align}
    \frac{1}{4\pi}\int_{\text{O}} d^3 x'  x'^{\langle L \rangle} \frac{S_K(t)\hat n^K}{r'^n} =\begin{cases}
			\frac{l!}{(2l+1)!!}S_L(t)\frac{\Lambda ^{l-n+3}-\epsilon ^{l-n+3}}{l-n+3}, & \text{if } n\neq l+3\\
            \frac{l!}{(2l+1)!!}S_L(t) \log \left(\frac{\Lambda }{\epsilon }\right), & \text{if } n= l+3
		 \end{cases}. \label{eq:IO3}
\end{align}

Next, we shall explore the $1/c$-expansion of the integrals over the wave zone ($\mathcal{E}\backslash\text{O}$) and then show that in transverse gauge these do not contribute to the fixing of the near-zone metric in the matching until 4PN.

\subsubsection{Integrals over the wave zone} \label{sec:WavezoneIntegrals}
\textbf{Integrals from the instantaneous sector} \newline
The Poisson integral and the integrals in \eqref{eq:OtherIntegrals} make up everything in \eqref{eq:Piiv3}--\eqref{eq:P00v3}, which are all the particular solutions except $P_{\langle ij\rangle}$. These instantaneous sector integrals over the wave zone all reduce to the same type of radial integral.

To see this, let us begin with the Poisson integrals. The integral over $\mathcal{E}\backslash\text{O}$ will clearly depend on $\Lambda$ but this $\Lambda$--dependence  will cancel against the $\Lambda$--terms in \eqref{eq:IO}. So, to focus on the relevant part of the integral we define
\begin{equation}
    \mathcal{R}_I:=-\frac{1}{4\pi}\int_{\mathcal{E}\backslash\text{O}}d^3 x'\frac{S(t,x')}{\vert x-x'\vert} -G_\Lambda \label{eq:RIdef}
\end{equation}
The function $G_\Lambda$ is the harmonic function that removes any dependence on $\Lambda$. Next, we decompose the source in STF tensors, such that $S(t,x') = \sum_{l=0}^\infty \hat n^{L} S_L(t,r')$. Using this we find
\begin{align}
    \mathcal{R}_I =-\sum_{l=0}^\infty\frac{\hat n^L}{2l+1}r^l\int_\Lambda^\infty dr' r'^{-l+1}S_L(t,r')-G_\Lambda\,.
\end{align}
We see that the problem reduces to treating the following one dimensional integral
\begin{align}
    \int_\Lambda^\infty dr' r'^{-q}S_L(t,r')\,,
\end{align}
with $q= l-1$. 

To progress from here we need to specify $S_L(t,r')$ and this will depend on the type of source term we have. For a case I source term, Eq. \eqref{eq:caseI}, $\mathcal{R}_I$ vanishes as the integral simply reduces to a boundary term where the upper limit goes to zero\footnote{One might worry about a divergent upper limit here but since $n\geq 3$ for \eqref{eq:caseI}, this will always vanish.} and the lower limit gets cancelled by $G_\Lambda$.
For case II, \eqref{eq:caseII}, we have terms of the form $S_L (t,r')= c^{-m}r'^{-n}S_L(t-r'/c)$\footnote{At order $G^3$ there can be $\log r'$ terms but we will not consider $\log r'$ terms in the source here.} where $m$ is defined to account for any overall factors of $1/c$ in front of the given term in the source (for example from the expansion of the multipole moments themselves in \eqref{eq:multipexp}). We therefore consider the integral
\begin{equation}
    c^{-m}\int_\Lambda^\infty dr' r'^{-q-n}S_L(t-r'/c)\,. \label{eq:233}
\end{equation}
We know that the result will be $\Lambda$--independent and that any explicit $\Lambda$--dependence will be removed by $G_\Lambda$. We can make \eqref{eq:233} cutoff independent by repeatedly integrating by parts. For this we use the result \eqref{eq:intbyparts}, from which it follows that
\begin{align}
    &c^{-m}\int_{\Lambda}^\infty dr'\, r'^{-N -1}S_L(t-r'/c)\, \nonumber
    \\
    &= c^{-N-m} \frac{(-)^N}{N!} \left( \int_0^\infty d\tau \log \left(\frac{\tau c}{\Lambda} \right) S^{(N+1)}_L(t-\tau) + S^{(N)}_L(t) H_{N} \right) + \cdots\,,
\end{align}
where $N= q+n-1$ and the dots denote terms that are proportional to $\Lambda$ to a non-zero power, and these terms will be cancelled by equivalent boundary terms coming from \eqref{eq:IO}. Using this we end up with 
\begin{align}
    \mathcal{R}_I =-\sum_{l=0}^\infty \frac{(-)^N}{N!c^{N+m}}\frac{\hat n^Lr^l}{2l+1}   \left( \int_0^\infty d\tau \log \left(\frac{\tau c}{\Lambda} \right) S^{(N+1)}_L(t-\tau) + S^{(N)}_L(t) H_{N} \right)- G_\Lambda.
\end{align}
At this point, one might be worried about the factor of $\Lambda$ in the logarithm. This scale can of course be absorbed into $G_\Lambda$ but then this has to be replaced by another scale in order to keep the argument of the logarithm dimensionless. This problem gets fixed once we include $I_{\text{O}}$ from the same source term, and to see this we first note that in the overlap region
\begin{align}
    S_L(t-r/c) = \sum_{k=0}^\infty \frac{(-1)^k}{k!} S^{(k)}_L(t) \left( \frac{r}{c} \right)^k\,,
\end{align}
each of these terms give rise to a contribution from an integral of the form \eqref{eq:IO}. For the specific term where $k=l+n-2 = N$ we find 
\begin{align}
    I_{\text{O}}^{k=N} =  -\frac{(-1)^{N}\hat{n}^L S_L^{(N)}(t) r^l}{(2 l+1)N!c^{N+m}}\left(\log \left(\frac{\Lambda }{r}\right)+\frac{1}{2 l+1} \right)\,. 
\end{align}
When combined with $\mathcal{R}_I$ we find that the $\log \Lambda  $ terms cancel and we get 
\begin{align}
    &\mathcal{R}_I+I_{\text{O}}^{k=N} \nonumber
    \\
    &=\sum_{l=0}^\infty \frac{(-)^{N+1}}{N!c^{N+m}}\frac{\hat n^Lr^l}{2l+1}   \left( \int_0^\infty\!\! d\tau \log \left(\frac{\tau c}{r} \right) S^{(N+1)}_L(t-\tau) + S^{(N)}_L(t)\bigg( H_{N}+ \frac{1}{2l+1}\bigg) \right). \label{eq:hereditary}
\end{align}

This was all for case II. Finally, we turn our attention to case III, \eqref{eq:caseIII}, which is described by 
$S_L(t,r')=c^{-m}r'^{-n}\sum_{l'=0}^\infty\sum_{l''=|l-l'|}^{l+l'}C_L^{L',L''}S_{L'}(t-r'/c) \tilde S_{L''}(t)$ where $C_L^{L',L''}$ are Clebsch--Gordan coefficients. The calculation for case III is completely similar to that of case II as the extra function of time can be pulled outside of the integral and has no effect on the final result. Dropping the sum over $l'$ and $l''$, we see that for each of the case III terms
\begin{align}
    \mathcal{R}_I =-\sum_{l=0}^\infty&  \frac{(-)^N}{N!c^{N+m}}\frac{\hat n^Lr^l C_{L}^{L',L''} \tilde S_{L''}(t)}{2l+1} \nonumber
    \\
    \times &\left( \int_0^\infty d\tau \log \left(\frac{\tau c}{\Lambda} \right) S_{L'}^{(N+1)}(t-\tau) + S_{L'}^{(N)}(t) H_N\right),
\end{align}

In conclusion, the $1/c$-expansion of $\mathcal{R}_I$ leads to a non-zero contribution in the near zone at order $c^{-N-m}$ for both case II and case III terms. This means that these wave-zone integrals first appear at $N_{c} = \left( l + n+m+2\right)$ order in $1/c$ relative to the $c^0$ part of the metric (in $(x^0,x^i)$ coordinates) where we have taken into account the two factors of $G/c^2$ (from the definition of $h^{[1]}_{\mu \nu}$).

We then turn our attention to \eqref{eq:OtherIntegrals}. Using \eqref{eq:LmodesofS2} and \eqref{eq:LmodesofS} for the first term in \eqref{eq:OtherIntegrals}, we see that the integral over the wave zone is given by
\begin{align}
     &-\frac{1}{4\pi}\int_{\mathcal{E}\backslash\text{O}} d^3 x' \vert x-x'\vert S(t,x') \nonumber
     \\
     &= \hat{n}^L \int_\Lambda^\infty dr' S_L(t,r') r'^3\left( \frac{1}{4l^2-1} \left(\frac{r}{r'}\right)^{l}-\frac{1}{4l^2 +8l+3} \left(\frac{r}{r'}\right)^{l+2}\right)\,. \label{eq:inst1}
\end{align}
This reduces to the same type of radial integral as for the Poisson integral over the wave zone. So assuming a case III source and using the result in \eqref{eq:intbyparts} we find that first non-trivial contribution from the wave-zone integrals above come in at $\left( l + n+m\right)$ order in $1/c$ for the first term in \eqref{eq:inst1} and at $\left( l + n+m+2\right)$ order in $1/c$ for the second term in \eqref{eq:inst1}. In conclusion, we first get a non-zero contribution in the near zone at $N_{c} = \left( l + n+m\right)$ order in $1/c$ relative to the $c^0$ part of the metric.

Turning our attention to the second term in  \eqref{eq:OtherIntegrals} we find that the wave-zone integral once again reduces to the same type of radial integral
\begin{align}
    \mathcal{R}_M =&\, \frac{1}{4\pi}\int_{\mathcal{E}\backslash\text{O}} d^3 x'  x'^{\langle L \rangle} S(t,x') - G_\Lambda \label{eq:monopole}
    \\
    =&\, \sum_{k=0}^\infty\frac{1}{4\pi}\int_{\Lambda}^\infty dr' {S_{K}(t,r') }r'^{2+l} \int d\Omega' \hat n^{L}(\theta',\phi') \hat n^{K}(\theta',\phi')- G_\Lambda\nonumber
    \\
    =&\, \frac{l!}{(2l+1)!!}\int_{\Lambda}^\infty dr' {S_{L}(t,r') }r'^{2+l}- G_\Lambda\,,\nonumber
\end{align}
Using the result in \eqref{eq:intbyparts} once again we find that the first contribution from the wave-zone integral, for a case III source term, comes in at $\left( n+m-l+1\right)$ order in $1/c$. We note that if we have a case I term, $S_{L}(t,r') = S_L(t)/r^n$, then $\mathcal{R}_M =0$ as the integral becomes entirely $\Lambda$--dependent.

\vspace{1mm}

\noindent\textbf{The retarded Green's function:}\newline
Next, we turn to the equivalent of \eqref{eq:RIdef} for the retarded Green's function which is
\begin{align}
    \mathcal{R}_W =& -\frac{1}{4\pi}\int_{\mathcal{E}\backslash\text{O}}d^3 x'\frac{S(t-|x-x'|/c,x')}{\vert x-x'\vert} - G_\Lambda\nonumber
    \\
    &= -\frac{1}{4\pi}\int_{\Lambda}^\infty dr' \int d\Omega' \frac{S(t-|x-x'|/c,x')}{\vert x-x'\vert}r'^2 - G_\Lambda\,,\label{eq:calRW}
\end{align}
where once again a function $G_\Lambda$ is introduced to remove any dependence on $\Lambda$ and is a solution to the free wave equation in this case. We decompose the source in STF tensors, i.e. we write $S(t,x') = \sum_{l=0}^\infty \hat n^{L} S_L(t,r')$. This gives us
\begin{align}
\mathcal{R}_W =& -\sum_{l=0}^\infty\frac{1}{4\pi}\int_{\Lambda}^\infty dr' \int d\Omega' \frac{S_L(t-|x-x'|/c,r') \hat n^L(\theta',\phi')}{\vert x-x'\vert}r'^2 - G_\Lambda\,.
\end{align}
For case II,  $S_L(t,r')= c^{-m}r'^{-n}S_L(t-r'/c)$, the integral can be reduced to the following, 
\begin{align}
     \mathcal{R}_W = - \sum_{l=0}^\infty\frac{\hat n^L}{c^mr} \bigg[&\int^{\Lambda}_{\Lambda-r} ds S_L\left(u-2s/c\right) \int_\Lambda^{s+r} d r'    \frac{P_l(\xi(r',s))}{r'^{n-1}} \nonumber
     \\
     &+ \int^{\infty}_{\Lambda} ds S_L\left(u-2s/c \right) \int_{s}^{s+r} d r'    \frac{P_l(\xi(r',s))}{r'^{n-1}}  \bigg] -G_\Lambda\,, \label{eq:RW_CaseIV}
\end{align}
where we used a known result (see for example chapter 6 of \cite{poisson2014gravity}) and where we defined
\begin{align}
    \xi(r',s) =\frac{r+2s}{r} - \frac{2s(r+s)}{rr'}\,.
\end{align}
One can use this expression to compute the order in $1/c$ where one gets the first non-trivial contribution. However, we shall hold off on this for now as we will do this for case III (which contains case II and I as special cases).

If instead we take case I, $S_L(t,r')= c^{-m}r'^{-n}S_L(t)$, then through an analogous calculation to that of case II we can show that 
\begin{align}
\mathcal{R}_W =\,& -\sum_{l=0}^{\infty}\frac{\hat{n}^L}{c^m r}\Bigg[\int_{(\Lambda-r)/2}^{(\Lambda+r)/2} ds\, S_L\left(t-2s/c\right)\int_{\Lambda}^{2s+r} dr'\,\frac{P_l\big(\zeta(r',s)\big)}{r'^{\,n-1}} \nonumber\\
&\qquad\qquad + \int_{(\Lambda+r)/2}^{\infty} ds\, S_L\left(t-2s/c\right)\int_{2s-r}^{2s+r} dr'\,\frac{P_l\big(\zeta(r',s)\big)}{r'^{\,n-1}}\Bigg] - G_\Lambda\,,
\end{align}
where
\begin{equation}
\zeta(r',s) = \frac{r^2+r'^2-4s^2}{2rr'}\,.
\end{equation}

Finally, let us consider case III 
\begin{align}
    S_L(t,r')=c^{-m}r'^{-n}C_L^{L',L''}S_{L'}(t-r'/c) \tilde S_{L''}(t)\,,
\end{align}
where $C_L^{L',L''}$ are Clebsch-Gordan coefficients. Here, one can  do the same rewriting as was done for case II in \eqref{eq:RW_CaseIV}, in which case one finds 
\begin{align}
     \mathcal{R}_W &= - \frac{\hat n^L}{c^mr} C_L^{L',L''}\bigg[\int^{\Lambda}_{\Lambda-r} ds S_{L'}\left(u-2s/c\right) A_{L''}(s,r) + \int^{\infty}_{\Lambda} ds S_{L'}\left(u-2s/c \right) B_{L''}(s,r)  \bigg] \nonumber
     \\
     &\quad -G_\Lambda\,, \label{eq:RW_allcases} 
\end{align}
where
\begin{align}
    A_{L''}(s,r):=& \int_\Lambda^{s+r} d r'    \frac{P_l(\xi(r',s))}{r'^{n-1}} \tilde{S}_{L''}(u+r'/c-2s/c)\,,
    \\
    B_{L''}(s,r):=& \int_{s}^{s+r} d r'    \frac{P_l(\xi(r',s))}{r'^{n-1}} \tilde{S}_{L''}(u+r'/c-2s/c)\,.
\end{align}
In appendix \ref{sec:LORW} we find that the first non-zero contribution to the retarded Green's function comes in at $N_{c} = (n+m+l+2)$ order in $1/c$ relative to the $c^0$ part of the metric for case III terms (which includes case I and case II as special cases).

\subsubsection{Evaluating wave-zone integrals in transverse gauge} \label{sec:EvalWaveZoneInt}
Using what we learned in the previous subsection we can now analyse the transverse gauge source terms in \eqref{eq:sourcetraceP}--\eqref{eq:sourcetauij} to find the leading PN order in transverse gauge for which the wave-zone integrals influence the fixing of the near zone metric. As we explain in a later section, the PN expanded field equations of the near zone are solved up to a set of near-zon regular harmonic functions. These are given STF polynomials, i.e. $\sum_{l=0}^\infty x^{\langle L \rangle} \mathcal{H}_{L}$ (see also \eqref{eq:generalSol} and the surrounding text for more detail), and the coefficients are determined through the matching with the exterior zone metric. 

To analyze the particular solutions $P_{00}$, $P_{0i}$ and $P_{kk}$, we use the results from the first half of section \ref{sec:WavezoneIntegrals} along with equations \eqref{eq:sourcetraceP}--\eqref{eq:sourcetau00}. When doing so we find that the first order at which we get a contribution from the wave-zone integrals that could be matched to a near-zone harmonic function is 4PN\footnote{In addition, the $1/c$-expansion of the wave-zone integrals vanish completely until 3.5PN. At 3.5PN order we get non-zero contributions but these cannot be matched on to near-zone harmonic functions and so equivalent terms must appear through the multipole expansion of the near zone particular solution or the terms must get cancelled by terms from the $1/c$-expansion of the exterior zone homogeneous solution.}. For more details see appendix \ref{sec:CountingPowers}.

What remains is the particular solution for $h_{ij}(\text{TT})$ which (at order $G^2$) is given by 
\begin{equation}
    P_{\langle ij\rangle} = -\frac{1}{3}\partial_{\langle ij\rangle}Q_{kk}+\partial_{\langle ij\rangle}V_{00}-\partial_0\partial_iV_{0j}-\partial_0\partial_jV_{0i}+\frac{2}{3}\delta_{ij}\partial_0\partial_kV_{0k}+\mathcal{R}_{\langle ij\rangle}\,,
\end{equation}
where $Q_{kk}$ appears in the instantaneous sector and so by the argument given in section \ref{sec:WavezoneIntegrals} cannot contribute to the fixing of the near-zone harmonic functions until at least 4PN order. Meanwhile, $\mathcal{R}_{\langle ij\rangle}$ is a retarded Green's function, so applying the argument from the latter half of section \ref{sec:WavezoneIntegrals} to the expression for $\tau_{\langle ij \rangle}^{[2]}$ (given in \eqref{eq:sourcetauij}) we find that in transverse gauge the wave-zone integral of $\mathcal{R}_{\langle ij\rangle}$ vanishes until 4PN order in the near zone. See appendix \ref{sec:CountingPowers} for details.

Finally, we consider the wave-zone integrals coming from the remaining two terms $V_{00}$ and $V_{0i}$. We define their wave-zone integrals as follows
\begin{align}
    \partial_{\langle ij\rangle} V_{00}^\mathcal{W} =& - \partial_{\langle ij \rangle} \int_{\mathbb{R}\times(\mathcal{E}\backslash\text{O})}d^4x' G(T,R)\tau_{00}(t',x') \nonumber\\
    &-\frac{1}{4}\partial_{\langle ij\rangle }\int_{\mathbb{R}\times(\mathcal{E}\backslash\text{O})}d^4x'\left(G_2(T,r)-x'^k\partial_kG_2(T,r)\right)\left(\tau_{00}+\tau_{kk}\right)(t',x')\,,
    \\
    \partial_0 \partial_i V_{0j}^\mathcal{W}=&-\partial_0\partial_i \int_{-\infty}^\infty dt'\int_{\mathcal{E}\backslash\text{O}}d^3x' \left[G(T,R)-G(T,r)\right]\tau_{0j}(t',x')\,.
\end{align}
To evaluate these we use that derivative with respect to time commutes with the $1/c$-expansion and that
\begin{align}
    \partial^2_0 G(T,R)  =&  -G_{\text{inst}}(T,R)+G_{\text{ret}}(T,R)\,,
    \\
    \partial^2_0 G_2(T,R)  =&-G_{\text{ret}}(T,R)\,.
\end{align}
Using this we obtain the following for the second time-derivative of the wave-zone integrals defined above, 
\begin{align}
    \partial_t^2 \partial_{\langle ij \rangle} V_{00}^\mathcal{W}   = &\,c^2 \partial_{\langle ij \rangle} \int_{\mathbb{R}\times(\mathcal{E}\backslash\text{O})}d^4x' [G_{\text{inst}}(T,R)-G_{\text{ret}}(T,R)]\tau_{00}(t',x')  
    \nonumber
    \\
    &\,+\frac{c^2}{4}\partial_{\langle ij\rangle }\int_{\mathbb{R}\times(\mathcal{E}\backslash\text{O})}d^4x'\left(G_{\text{ret}}(T,r)-x'^k\partial_kG_{\text{ret}}(T,r)\right)\left(\tau_{00}+\tau_{kk}\right)(t',x') \label{eq:Rv1}
\\
    \partial_t \partial_0 \partial_i V_{0j}^\mathcal{W} = &-c\partial_i \int_{-\infty}^\infty dt'\int_{\mathcal{E}\backslash\text{O}}d^3x' \left[G_{\text{ret}}(T,R)-G_{\text{inst}}(T,R)\right]\tau_{0j}(t',x') \nonumber 
    \\
    &+c\partial_i \int_{-\infty}^\infty dt'\int_{\mathcal{E}\backslash\text{O}}d^3x' \left[G_{\text{ret}}(T,r)-G_{\text{inst}}(T,r)\right]\tau_{0j}(t',x')\,.\label{eq:Rv2}
\end{align}
For the integrals on the first line of \eqref{eq:Rv1} and \eqref{eq:Rv2}, we can use the same argument as in appendix \ref{sec:CountingPowers} to see that these must vanish until at least 4PN order. One might worry that the extra factors of $c$ in front of the wave-zone integral spoil this but these get compensated by an equal number of spatial derivatives that can be transferred on to the source terms through integration by parts and using that $\partial_i f(R) = -\partial_i' f(R)$.

Moving on to the term on the second line of \eqref{eq:Rv2}, we rewrite this as 
\begin{align}
    c \partial_i\left( \frac{J_j(t)-J_j(u)}{r} \right)\,, \quad \text{where} \quad J_i(\tau):= \frac{1}{4\pi}\int_{\mathcal{E}\backslash\text{O}}d^3x'\tau_{0i}(\tau,x') 
\end{align}
In appendix \ref{sec:CountingPowers} we show that $J_i(t)$ is at least 4PN order and we furthermore see that if we $1/c$--expand the $u$-dependence above we get
\begin{align}
    c \partial_i\left( \frac{J_j(t)-J_j(u)}{r} \right) = -\frac{1}{2c} \partial_i\left( r\ddot J_j(t) \right) + \mathcal{O}(J_j/c^2)
\end{align}
So, with the extra factor of $1/c$ in front the term does not contribute until 4.5PN order.

Finally, we consider the term on the second line of \eqref{eq:Rv1} which can be written as 
\begin{align}
    -\frac{c^2}{16\pi}\sum_{l=0}^1(-1)^l\partial_{\langle ij\rangle L}  \left(\frac{\mathcal{M}_L^{\mathcal{W}}(u)}{r} \right)\,, \quad \mathcal{M}_L^{\mathcal{W}}(u):=\int_{\mathcal{E}\backslash\text{O}}d^3x'x'^L\left(\tau_{00}+\tau_{kk}\right)(u,x')\,. \label{eq:Mterm}
\end{align}
In appendix \ref{sec:CountingPowers} we found that the first hereditary term in $\mathcal{M}_L(u)$ shows up at 4.5PN order. However, since there is an extra factor of $c^2$ in front of the term in \eqref{eq:Mterm} this becomes a 3.5PN contribution in $P_{\langle ij \rangle}$. To understand this better, let us $1/c$-expand the $u$-dependence which we are allowed to do since $r$ is evaluated in the near zone. This would give us the following contribution
\begin{align}
    \partial_t^2 \partial_{\langle ij \rangle} V_{00}^\mathcal{W} =  -\frac{c^2}{16\pi}\sum_{l=0}^1(-1)^l\partial_{\langle ij\rangle L}  \left(\frac{\mathcal{M}_L^{\mathcal{W}}(t)}{r} \right) + \mathcal{O}(c^0\mathcal{M}_L(t)) + \cdots \label{eq:M3.5}
\end{align}
where the error term comes from the expansion of $\mathcal{M}_L(u)$ and the $\cdots$ are the other terms in $\partial_t^2 \partial_{ij} V_{00}^\mathcal{W}$. This remaining 3.5PN term in \eqref{eq:M3.5} cannot be matched onto a near-zone harmonic function and so there must either be a similar term that shows up in the multipole expansion of the near-zone metric, or this term must be cancelled by a contribution from the $1/c$-expansion of the exterior-zone homogeneous solution. Since hereditary terms do not arise on their own through near-zone interactions, we conclude that this term must be cancelled by a term from the $1/c$-expansion of the exterior zone homogeneous solution\footnote{It could for example be absorbed into $\mathcal{F}$ and $\mathcal{F}_k$ at 3.5PN order, see the contribution from $2\partial_{(i}\Lambda_{j)}$ in the \eqref{eq:h[1]ijTT}.}. 

We thus conclude that the wave-zone integrals in the particular solution do not contribute to the fixing of the near-zone metric until 4PN order.

\section{Near-zone generalities and matching procedure}\label{sec:nearzone}
We begin this section with a brief review of our approach to the $1/c$-expansion of general relativity and its application in the context of a perfect fluid matter source. This includes a discussion about the notion of a post-Newtonian gauge as first introduced in \cite{Hartong:2023ckn}. After that we review the results from \cite{Hartong:2023ckn} regarding the near-zone equations of motion in post-Newtonian gauges. At each order in the PN expansion we will express the near-zone equations in terms of a conserved current. This current will be used in the multipole expansion of the near-zone metric. We give explicit expressions for the currents appearing in the equations of motion up to 2.5PN order. We then review our approach to solving the near-zone equations of motion. Finally, we discuss the multipole expansions of the near-zone metric and subsequently the generalities of the process of matching the near-zone solution with the exterior-zone solution.

\subsection{Non-relativistic variables and post-Newtonian gauges}
The near zone is where we perform the full $1/c$-expansion. In order to make the $c$-dependence of GR manifest in a covariant manner it is useful to first introduce what are known as pre-non-relativistic (PNR) variables \cite{HHO,Hansen:2019pkl}. This is a rewriting of GR where instead of using the metric as a variable we use $T_\mu$ and $\Pi_{\mu\nu}$ which are defined as   
\begin{align}
g_{\mu \nu} = - c^2 T_\mu T_\nu + \Pi_{\mu \nu}\,, \label{metric 1}
\end{align}
where $T_\mu$ is a timelike vielbein and $\Pi_{\mu \nu}$ has signature $(0,1,1,1)$. The inverse metric can be written as
\begin{align} 
    g^{\mu \nu} = -\frac{1}{c^2} T^\mu T^\nu + \Pi^{\mu \nu}\,, \label{metric2}
\end{align}
where 
\begin{equation}
T^\mu\Pi_{\mu\nu}=0\,,\qquad T_\mu\Pi^{\mu\nu}=0\,,\qquad \Pi^{\mu\rho}\Pi_{\rho\nu}=\delta^\mu_\nu+T^\mu T_\nu\,.    
\end{equation}
The objects $T_\mu$ and $\Pi_{\mu\nu}$ transform under local Lorentz transformations and diffeomorphisms as
\begin{eqnarray}
    \delta T_\mu & = & \mathcal{L}_\Xi T_\mu+\frac{1}{c^2}\Lambda_\mu\,,\\
    \delta \Pi_{\mu\nu} & = & \mathcal{L}_\Xi \Pi_{\mu\nu}+\Lambda_\mu T_\nu+\Lambda_\nu T_\mu\,,
\end{eqnarray}
where $\Xi^\mu$ is the generator of diffeomorphisms and $\Lambda_\mu$ which is such that $T^\mu\Lambda_\mu=0$ corresponds to the local Lorentz transformation. Using the local Lorentz freedom we can set $T^i=0$ which is equivalent to
\begin{align}
    \Pi_{it} =0\,.
\end{align}
This implies that $\Pi_{tt}=0$ due to the signature of $\Pi_{\mu\nu}$. 

The main assumption about the PNR variables is that they admit an expansion in powers of $1/c$ and $\log c$. However, we will ignore the $\log c$ corrections in this work as these only come in at higher PN orders and are not needed for the calculations we perform in section \ref{sec:transverse}. We thus expand $T_\mu$ and $\Pi_{\mu\nu}$ as
\begin{align}
    T_\mu &=\tau_\mu+ \sum_{n=1}^\infty \frac{1}{c^n} \tau_\mu^{(n)}, \qquad & T^\mu &=v^\mu+ \sum_{n=1}^\infty \frac{1}{c^n} v^\mu_{(n)}\,,
    \\
    \Pi_{\mu \nu} &=h_{\mu\nu}+  \sum_{n=1}^\infty \frac{1}{c^n} h_{\mu \nu}^{(n)}, \qquad & \Pi^{\mu \nu} &=h^{\mu\nu}+  \sum_{n=1}^\infty \frac{1}{c^n} h^{\mu \nu}_{(n)}\,.
\end{align}
The leading order terms in the expansion of $T_\mu$ and $\Pi_{\mu\nu}$ define the metric data of the Newton--Cartan spacetime that we expand around. In particular, $(\tau_\mu,h^{\mu \nu})$ are natural variables in the non-relativistic limit that are invariant under local (Galilean) boost transformations and describe the geometry of the Newton--Cartan spacetime. 

In the weak field regime, which is what we assume throughout, the expansion is around flat spacetime, which we take to be described in terms of (Galilean) inertial coordinates. This means that we take
\begin{equation}
    \tau=dt\,,\qquad h_{\mu\nu}dx^\mu dx^\nu=dx^i dx^i\,.
\end{equation}
In \cite{Hartong:2023ckn} we defined a post-Newtonian gauge as any gauge choice for $g_{\mu\nu}$ such that its $1/c$-expansion is described by
\begin{eqnarray}
    T_\mu dx^\mu & = &  dt -\frac{1}{c^2} U dt + \mathcal{O}(c^{-3}) \,,\\
    \Pi_{\mu \nu} dx^\mu dx^\nu & = &  \delta_{ij} dx^i dx^j + \mathcal{O}(c^{-1}) \,.
\end{eqnarray}
It turns out that a slightly more restrictive choice, that can be made without loss of generality, is actually rather convenient. This slightly stronger notion of a post-Newtonian gauge is to demand that 
\begin{eqnarray}
    T_\mu dx^\mu & = &  dt -\frac{1}{c^2} U dt + \mathcal{O}(c^{-4}) \label{eq:ExtendedPNdef1}\,,\\
    \Pi_{\mu \nu} dx^\mu dx^\nu & = &  \delta_{ij} dx^i dx^j + \frac{2}{c^2}U \delta_{ij} dx^i dx^j + \mathcal{O}(c^{-3}) \,.\label{eq:ExtendedPNdef2}
\end{eqnarray}
We have removed the 0.5PN order as this is always pure gauge \cite{Hartong:2023ckn} and we have fixed the 1PN term in the expansion of $\Pi_{\mu\nu}$.
In terms of components the latter choice amounts to
\begin{eqnarray}
    T_t & = & 1-\frac{1}{c^2}U+\mathcal{O}(c^{-4})\,,\\
    T_i & = & \mathcal{O}(c^{-4})\,,\\
    \Pi_{ij} & = & \delta_{ij}+\frac{2}{c^2}U\delta_{ij}+\mathcal{O}(c^{-3})\,,\\
    \Pi_{it} & = & \Pi_{tt}=0\,.
\end{eqnarray}
The harmonic and transverse gauge choices have a Newtonian regime which satisfies this stronger definition\footnote{One might object that the $\mathcal{O}(c^{-2})$ term in $h_{ij}$ is not Newtonian because it does not survive the Newtonian limit. This is true and the reason we did not consider it in \cite{Hartong:2023ckn}. However, one can show that this order is fully determined by the Newtonian limit. The action formulation of Newton--Cartan gravity contains a field called $\Phi_{\mu\nu}$ which plays the role of a Lagrange multiplier (see \cite{HHO,Hartong:2024lqb}) and that field obeys an equation of motion that is decoupled from the ones relevant for Newtonian gravity. However, its solution is fully determined (up to gauge transformations) once we solved for the Newtonian fields which are $\tau_\mu, h_{\mu\nu}, \tau^{(2)}_\mu$. The $\Phi_{\mu\nu}$ field is precisely the order $c^{-2}$ term in the expansion of $\Pi_{\mu\nu}$. So, whilst $\Phi_{\mu\nu}$ does not appear in the Newtonian limit, it is a post-Newtonian field that is fully determined by the Newtonian limit and so it is convenient to fix it along with the Newtonian order fields.}. For the transverse gauge this will be confirmed below.

Having discussed the $1/c$ expansion of the metric variables we will now turn our attention to the fluid variables. We consider the setting where GR is coupled to a perfect fluid. The latter has an energy-momentum tensor given by
\begin{align}
    \T^{\mu \nu} = \frac{E+P}{c^2} U^\mu U^\nu + P\Pi^{\mu \nu} - \frac{1}{c^2}P T^\mu T^\nu\,, \label{PNREMT}
\end{align}
where $U^\mu$ is the fluid velocity normalised such that
\begin{align}
    g_{\mu \nu} U^\mu U^\nu = - c^2\,. \label{VeloNorm}
\end{align}
In terms of the PNR variables in the gauge $\Pi_{ti}=0$ this means that
\begin{equation}\label{eq:Unorm}
    \left(T_\mu U^\mu\right)^2=1+\frac{1}{c^2}\Pi_{ij}U^i U^j\,.
\end{equation}
Apart from an energy-momentum tensor the fluid also has a conserved particle number current $J^\mu=nU^\mu$ where $n$ is the particle number density.

The fluid variables are thus $E$, $P$, $n$ (which are related via an equation of state) and $U^\mu$ which is normalised. The fluid dynamics follows from the following conservation equations:
\begin{equation}
    \nabla_\mu\mathcal{T}^{\mu\nu}=0\,,\qquad\nabla_\mu J^\mu=0\,.
\end{equation}

Meanwhile, the $1/c$-expansion of the fluid variables is given by 
\begin{align}
    E &= c^2 E_{(\sm2)}  + E_{(0)} + \frac{1}{c^2} E_{(2)}  +  \frac{1}{c^3} E_{(3)}+\mathcal{O} (c^{-4})\,,  \label{eq:E_2.5}  \\
    P &= P_{(0)} + \frac{1}{c^2} P_{(2)}+  \mathcal{O} (c^{-4})\,,\label{eq:P_2.5}\\
    n &= n_{(0)}+\mathcal{O} (c^{-2})\,,\\
    U^i &= v^i + \frac{1}{c^2} v^i_{(2)}+  \mathcal{O}(c^{-4})\,.\label{eq:Ui_2.5}
\end{align}
We will always assume that $n_{(0)}$ is equal to $E_{(\sm2)}> 0$, so that at leading order in the $1/c$ expansion $\mathcal{T}^{0i}$ is equal to $J^i$ as is required by Galilean boost invariance \cite{deBoer:2017ing}. The scaling for $E$ and $P$ follows from requiring Newtonian gravity at leading order \cite{HHO}. Furthermore, most of the low half-PN orders have been set to zero because the associated PN orders in the metric where these variables would first appear are trivial or pure gauge. For example, 2.5PN order is the first non-trivial half-PN order and this requires a nonzero $E_{(3)}$.

The 4-velocity $U^\mu$ will be expanded as
\begin{equation}\label{eq:LOfluidu_1}
 U^\mu=u^\mu+\mathcal{O}(c^{-2})\,,   
\end{equation}
and equation \eqref{eq:Unorm} tells us that at leading order we have
\begin{equation}\label{eq:LOfluidu_2}
\tau_\mu u^\mu=1\,.    
\end{equation}
Higher order corrections to $U^\mu$ then lead to equations that can be solved for $\tau_\mu u^\mu_{(n)}$.

\subsection{Near-zone equations of motion and conserved currents} \label{sec:NearEOM}
In \cite{Hartong:2023ckn} we showed that for any post-Newtonian gauge the equations of motion at $n/2$ PN order reduce to 
\begin{align}
&\partial^2 h_{ij}^{(n)}+\partial_i\partial_j h_{kk}^{(n)}-\partial_i\partial_k h_{kj}^{(n)}-\partial_j\partial_k h_{ki}^{(n)}  =  S^{(n)}_{ij}\,,\label{eq:PNPoissoneq1} \\
&\partial^2 \tau_i^{(n+2)}-\partial_i\partial_k\tau_k^{(n+2)}+\partial_t\left(\partial_k h_{ki}^{(n)}-\partial_i h_{kk}^{(n)}\right)  =  S^{(n)}_i\,,\label{eq:PNPoissoneq2}\\
&\partial^2 \tau_t^{(n+2)}-\partial_t\partial_k\tau_k^{(n+2)}-\frac{1}{2}\partial_t^2 h^{(n)}_{kk} -\partial_i\tau^{(2)}_t\left(\partial_j h^{(n)}_{ij}-\frac{1}{2}\partial_i h_{jj}^{(n)}\right) -h_{ij}^{(n)}\partial_i\partial_j \tau^{(2)}_t  =  S^{(n)}\,,\label{eq:PNPoissoneq3}
\end{align}
where $S^{(n)}$, $S_{it}^{(n)}$ and $S_{ij}^{(n)}$ only depend on the matter variables and the lower-order corrections to the metric. Specific expressions for these source terms are given to 2.5PN order in section 4.2 of \cite{Hartong:2023ckn}
for the case of a perfect fluid.

As we showed in \cite{Hartong:2023ckn} we can derive the following relations from the equations of motion above 
\begin{eqnarray}
    0 & = & \partial_t \left[S^{(n-2)}+\partial_k\tau_t^{(2)}\left(\partial_l h_{kl}^{(n-2)}-\frac{1}{2}\partial_l h_{kk}^{(n-2)}\right)+h_{kl}^{(n-2)}\partial_k\partial_l\tau_t^{(2)}-\frac{1}{2}\tilde S_{kk}^{(n)}\right]\nonumber\\
    &&-\partial_i S^{(n)}_i \,, \label{eq:cons1} \\ 
    0 & = & \partial_t S^{(n-2)}_j-\partial_j\left[S^{(n-2)}+\partial_k\tau_t^{(2)}\left(\partial_l h_{kl}^{(n-2)}-\frac{1}{2}\partial_l h_{kk}^{(n-2)}\right)+h_{kl}^{(n-2)}\partial_k\partial_l\tau_t^{(2)}\right]\nonumber\\
    &&+\partial_i\tilde S_{ij}^{(n)}-\frac{1}{2}\partial_j\tilde S_{ii}^{(n)}\,, \label{eq:cons2}
\end{eqnarray}
where $n\geq 2$ and where $\tilde S_{ij}$ is defined by
\begin{align}
    S^{(n)}_{ij}=\partial_t\left(\partial_i\tau_j^{(n)}+\partial_j\tau_i^{(n)}\right)+\partial_t^2 h_{ij}^{(n-2)}-2\partial_i\partial_j\tau_t^{(n)}+\tilde S_{ij}^{(n)}\,,
\end{align}
with $\tilde S_{ij}^{(n)}$ only depending non-linearly on the corrections to the metric. We note that $S^{(n)}$ and $S_i^{(n)}$ do not contain terms that are linear in any lower-order fields. Put another way $S^{(n)}$, $S_i^{(n)}$ and $\tilde S_{ij}^{(n)}$ represent non-linearities. Equations \eqref{eq:cons1} and \eqref{eq:cons2} correspond to the ($\tfrac{n}{2}$\,-\,1)PN fluid equations. These fluid equations can be expressed as the conservation of a current, namely
\begin{align}
    0= \partial_t \mathcal{T}^{t\mu}_{(n)} + \partial_i \mathcal{T}^{i\mu}_{(n)} \,,  \label{eq:CurrentConservation}
\end{align}
where
\begin{align}
    \mathcal{T}^{tt}_{(n)} &= \frac{1}{16\pi G} \left( S^{(n)}+\partial_k\tau_t^{(2)}\left(\partial_l h_{kl}^{(n)}-\frac{1}{2}\partial_l h_{kk}^{(n)}\right)+h_{kl}^{(n)}\partial_k\partial_l\tau_t^{(2)}-\frac{1}{2}\tilde S_{kk}^{(n+2)}\right)\,, \label{eq:Ttt}
    \\
    \mathcal{T}^{it}_{(n)} &= - \frac{1}{16\pi G} S_i^{(n+2)} \,, \label{eq:Tit}
    \\
    \mathcal{T}^{ij}_{(n)} &= \frac{1}{16\pi G} \bigg[ \delta_{ij}\left( S^{(n+2)}+\partial_k\tau_t^{(2)}\left(\partial_l h_{kl}^{(n+2)}-\frac{1}{2}\partial_l h_{kk}^{(n+2)}\right)+h_{kl}^{(n+2)}\partial_k\partial_l\tau_t^{(2)} + \frac{1}{2} \tilde S_{ii}^{(n+4)} \right) \nonumber
    \\
    &\qquad \qquad  - \tilde S_{ij}^{(n+4)} \bigg]\,. \label{eq:Tij}
\end{align}
This gives us an expression at every order for the conserved current in the near zone which will be used in the definition of the energy and momentum for the system.

In fact, we can rewrite the near-zone equations of motion in \eqref{eq:PNPoissoneq1}-\eqref{eq:PNPoissoneq3} in terms of these conserved currents as
\begin{align}
    \partial^2 h_{ij}^{(n)}+\partial_i\partial_j h_{kk}^{(n)}-2\partial_k\partial_{(i} h_{j)k}^{(n)}= 2\partial_t \partial_{(i} \tau^{(n)}_{j)}&  + \partial_t^2 h_{ij}^{(n-2)} - 2 \partial_{i}\partial_{j} \tau^{(n)}_t \nonumber
    \\
      - 16\pi G \bigg[&\mathcal{T}_{(n-4)}^{ij} + \frac{1}{2} \delta_{ij} \left(\mathcal{T}_{(n-2)}^{tt}- \mathcal{T}_{(n-4)}^{kk}\right) \!\bigg],\label{eq:hijn}
      \\
    \partial^2 \tau_i^{(n+2)}- \partial_i \partial_k \tau_k^{(n+2)} + \partial_t \left( \partial_k h^{(n)}_{ki}- \partial_i h^{(n)}_{kk}\right) =& - 16 \pi G \mathcal{T}^{it}_{(n-2)} \,,\label{eq:tauin+2}
      \\
    \partial^2 \tau_t^{(n+2)} - \partial_t \partial_k \tau^{(n+2)}_k - \frac{1}{2} \partial_t^2 h^{(n)}_{kk}=\,& 4 \pi G \left( \mathcal{T}_{(n)}^{tt} + \mathcal{T}_{(n-2)}^{kk}\right)\,.\label{eq:tautn+2}
\end{align}
This is a useful rewriting for solving the PN metric in the near zone, as the expressions for the currents are needed in a subsequent multipole expansion and matching with the exterior-zone metric. Using our extended definition of the post-Newtonian gauge defined in \eqref{eq:ExtendedPNdef1}-\eqref{eq:ExtendedPNdef2}, we get the following expressions for the currents as they appear in the equation of motion for $\tau^{(n)}_t$ to 2.5PN order 
\begin{align}
    \mathcal{T}^{tt}_{(0)} =& E_{(\sm 2)}\,, \label{eq:T0tt}
    \\
    4 \pi G \left( \mathcal{T}_{(2)}^{tt} 
    + \mathcal{T}_{(0)}^{kk}\right)=&4 \pi G \left( \mathcal{S}_{tt}^{(2)} + 3E_{(\sm 2) }U\right) + \partial_i U \partial_i U \,, \label{eq:1PNcurrentstt}
    \\
    4 \pi G \left( \mathcal{T}_{(4)}^{tt} 
    + \mathcal{T}_{(2)}^{kk}\right)=& 4 \pi G (\mathcal{S}_{tt}^{(4)} + 3 U \mathcal{S}_{tt}^{(2)} + 3 U^2 E_{(\sm 2)} - E_{(\sm 2)} \tau^{(4)}_t) -  \partial_{[i}\tau^{(4)}_{j]} \partial_i \tau^{(4)}_{j} \nonumber
    \\
    &- \partial_t (\tau^{(4)}_i \partial_i U)  + 3 U \partial_t^2 U - 2 U \partial_j U \partial_j U + \partial_j U (\partial_{t}\tau^{(4)}_{j}-\partial_{j}\tau^{(4)}_{t})  \nonumber
    \\
    &- h^{(4)}_{ij} \partial_i \partial_j U- \partial_i U \left(K_i^{(4)} - \frac{1}{6} \partial_i h^{(4)}_{kk} \right)\,,\label{eq:2PNcurrentstt}
    \\
    4 \pi G \left( \mathcal{T}_{(5)}^{tt} 
    + \mathcal{T}_{(3)}^{kk}\right)=& 4 \pi G (\mathcal{S}_{tt}^{(5)} + 3 U \mathcal{S}_{tt}^{(3)}- E_{(\sm 2)} \tau^{(5)}_t) - 2\partial_{[i} \tau^{(5)}_{j]} \partial_i\tau^{(4)}_{j} - \partial_t (\tau^{(5)}_i \partial_i U) \nonumber
    \\
    &+ \partial_j U \tau^{(5)}_{tj} - h^{(5)}_{ij} \partial_i \partial_j U - \partial_i U \left(K_i^{(5)} - \frac{1}{6} \partial_i h^{(5)}_{kk} \right) \,. \label{eq:2.5PNcurrentstt}
\end{align}
where we have defined 
\begin{align}
    K_i^{(n)}&:=\partial_j h^{(n)}_{ij} - \frac{1}{3} \partial_i h^{(n)}_{jj} \, \,,\label{eq:defKi}
    \\
    K^{(n)}&:=\partial_k \tau^{(n)}_k \,.\label{eq:defK}
\end{align}
$K^{(n)}$ and $K^{(n)}_i$ will be fixed by our gauge choice which in the case of transverse gauge will be come from expanding equation \eqref{eq:non-linearGauge}.

Similarly, we get the following expressions for the currents as the appear in the equations of motion for $\tau^{(n)}_i$ and $h_{ij}^{(n)}$ to 2.5PN
\begin{align}
    \mathcal{T}^{it}_{(0)} =& E_{(\sm 2)} v^i\,, \label{eq:1PNcurrentsit}
    \\
    - 16\pi G \mathcal{T}^{it}_{(2)} =& 8 \pi G \left( \mathcal{S}_{it}^{(4)} + 3 U \mathcal{S}_{it}^{(2)} - \frac{1}{2} E_{(\sm 2)} \tau^{(4)}_i\right) + 4(U \partial_i \partial_t U - \partial_i U\partial_t U)  \nonumber
    \\
    &+ 4 \partial_k U \partial_{[k}\tau^{(4)}_{i]}+ \tau^{(4)}_k\partial_k \partial_i U - \partial_k U \partial_i \tau^{(4)}_k + K^{(4)} \partial_i U \,, \label{eq:2PNcurrentsit}
    \\
    - 16\pi G \mathcal{T}^{it}_{(3)} =& 8 \pi G \left( \mathcal{S}_{it}^{(5)} - \frac{1}{2} E_{(\sm 2)} \tau^{(5)}_i\right)+ 4 \partial_k U \partial_{[k}\tau^{(5)}_{i]}+ \tau^{(5)}_k\partial_k \partial_i U  \nonumber
    \\
    & - \partial_k U \partial_i \tau^{(5)}_k + K^{(5)} \partial_i U \,, 
\end{align}
\vspace{-7mm}
\begin{align}
    &-16\pi G \left[ \mathcal{T}^{ij}_{(0)} + \frac{1}{2} \delta_{ij} \left( \mathcal{T}^{tt}_{(2)} -\mathcal{T}^{kk}_{(0)}\right)\right] \nonumber
    \\
    &= - 8 \pi G \left( \mathcal{S}_{ij}^{(4)} + 2 \delta_{ij}U E_{(\sm 2)}\right) + 6 U \partial_i \partial_j U +2 \partial_i U \partial_j U + 4 \delta_{ij} \partial_k U \partial_k U \,, \label{eq:2PNcurrentsij}
\end{align}
where $\mathcal{T}_{(1)}^{ij}=0$, $\mathcal{T}_{(1)}^{it}=0$ and $\mathcal{T}_{(1)}^{tt}=\mathcal{T}_{(3)}^{tt}=0$. Additionally, the expressions for $\mathcal{S}^{(n)}$, $\mathcal{S}_{it}^{(n)}$ and $\mathcal{S}_{ij}^{(n)}$ can be found in section 4.2 in \cite{Hartong:2023ckn} but are also restated here for convenience. For the $(ij)$-components we have
\begin{align}
    \overset{(2)}{\mathcal{S}}_{ij}  = & E_{(\sm2)}\delta_{ij}\,,\\
    \overset{(4)}{\mathcal{S}}_{ij}  = & E_{(\sm2)}h^{(2)}_{ij}+2E_{(\sm2)}v^i v^j+\left(E_{(0)}-P_{(0)}\right)\delta_{ij}\,,\\
    \overset{(5)}{\mathcal{S}}_{ij}  = & E_{(\sm2)}h^{(3)}_{ij}\,.
\end{align}
For the $(it)$-components we have
\begin{eqnarray}
 \hspace{-1cm}   \overset{(2)}{\mathcal{S}}_{ti} & = & -2E_{(\sm2)}v^i\,,\\
  \hspace{-1cm}  \overset{(4)}{\mathcal{S}}_{ti} & = & E_{(\sm2)}\tau^{(4)}_i-2\tau_t^{(2)}E_{(\sm2)}v^i-E_{(\sm2)}v^2 v^i-2\left(E_{(0)}+P_{(0)}\right)v^i\nonumber\\
   \hspace{-1cm} &&-2E_{(\sm2)}h^{(2)}_{ij}v^j-2E_{(\sm2)}v_{(2)}^i\,,\\
   \hspace{-1cm} \overset{(5)}{\mathcal{S}}_{ti} & = & -2E_{(\sm2)}h^{(3)}_{ij}v^j+E_{(\sm2)}\tau_i^{(5)}\,.
\end{eqnarray}
For the $(tt)$-component we have
\begin{eqnarray}
    \overset{(2)}{\mathcal{S}}_{tt} & = & E_{(0)}+3P_{(0)}+2E_{(\sm2)}v^2+2E_{(\sm2)}\tau_t^{(2)}\,,\\
    \overset{(4)}{\mathcal{S}}_{tt} & = & E_{(\sm2)}\left(2\tau_t^{(4)}+\left(\tau_t^{(2)}\right)^2+4v^2\tau_t^{(2)}+4v^i v^i_{(2)}+2h^{(2)}_{ij}v^i v^j\right)\nonumber\\
    &&+2\left(E_{(0)}+P_{(0)}\right)v^2+2\left(E_{(0)}+3P_{(0)}\right)\tau_t^{(2)}+E_{(2)}+3P_{(2)}\,,\\
    \overset{(5)}{\mathcal{S}}_{tt} & = & 2E_{(\sm2)}\tau_t^{(5)}+2E_{(\sm2)}h^{(3)}_{ij}v^i v^j+E_{(3)}\,.
\end{eqnarray}

In solving the equations of motion in \eqref{eq:hijn}--\eqref{eq:tautn+2} we need to apply our gauge choice which as stated above comes from fixing $K^{(n)}$ and $K^{(n)}_i$. The transverse gauge condition at linear order leads to $K_i^{(n)} =0$ for $n\leq 3$ and $K^{(n)}= 0$ for $n \leq 5$. For the non-linear generalisation of the transverse gauge given in \eqref{eq:non-linearGauge} we furthermore find that
\begin{subequations}\label{eq:TransPNgauge}
\begin{align}
    K_i^{(n)} &=0 \quad \text{for $n \leq5$}\,,
    \\
    K^{(6)} &= - \tau^{(4)}_i \partial_i \tau^{(2)}_t, \label{eq:GaugeCondK6}
    \\
     K^{(7)} &= - \tau^{(5)}_i \partial_i \tau^{(2)}_t.
\end{align}
\end{subequations}

Once the gauge conditions are applied there are at least two ways of going about solving \eqref{eq:PNPoissoneq1}-\eqref{eq:PNPoissoneq3} (or equivalently \eqref{eq:hijn}-\eqref{eq:tautn+2}). First, one could follow the example of section \ref{sec:PM} by finding both homogeneous and particular solutions to the full set of equations at a given order. Alternatively, one can note that every equation reduces to a Poisson equation if it is solved in the right order. More specifically, applying \eqref{eq:defKi} and \eqref{eq:defK} to \eqref{eq:hijn}-\eqref{eq:tautn+2}, we find that the gauge fixed $\frac{n}{2}\,$PN equations can be expressed as
\begin{align}
 \partial^2 h_{kk}^{(n)} \!=&\,\frac{3}{2}\partial_{l} K_{l}^{(n)}- 24\pi G \mathcal{T}_{(n-2)}^{tt}\,,
      \\
    \partial^2 h_{\langle ij \rangle}^{(n)}\! =&\,2\partial_{\langle i} K_{j \rangle}^{(n)}-\frac{1}{3}\partial_{\langle ij \rangle} h_{kk}^{(n)}+ 2\partial_t \partial_{\langle i} \tau^{(n)}_{j \rangle}  + \partial_t^2 h_{\langle ij \rangle}^{(n-2)} - 2 \partial_{\langle ij \rangle} \tau^{(n)}_t - 16\pi G \mathcal{T}_{(n-4)}^{\langle ij \rangle} \,,
      \\
    \partial^2 \tau_i^{(n+2)} &= \partial_i K^{(n+2)} - \partial_t \left( K^{(n)}_{i}- \frac{2}{3}\partial_i h^{(n)}_{kk}\right) - 16 \pi G \mathcal{T}^{it}_{(n-2)} \,,
      \\
    \partial^2 \tau_t^{(n+2)}  &=\frac{1}{2} \partial_t^2 h^{(n)}_{kk}+ \partial_t K^{(n+2)}+ 4 \pi G \left( \mathcal{T}_{(n)}^{tt} + \mathcal{T}_{(n-2)}^{kk}\right)\,,
\end{align}
where the first two equations are the trace and the trace-free part of \eqref{eq:hijn}. Here it becomes obvious that if one solves the equations in order, from top to bottom, then the right-hand side always consists of known quantities. So, each equation reduces to a Poisson equation with a known source
\begin{align}
    \partial^2 F(t,x) = - 4\pi S(t,x)\,, \label{eq:Poisson}
\end{align}
where $S(t,x)$ depends on the fluid variables and lower-order corrections to the metric.

By solving the above equations, in the order in which they are presented, the problem reduces to finding the most general solution to \eqref{eq:Poisson} while requiring regularity within the near zone. We do not impose boundary conditions at the boundary of the near zone as this part is fixed by matching with the exterior zone. We have to construct a particular solution that regularises the infrared divergences that appear in the near zone. For this we use a Poisson integral with an upper cutoff (set by the boundary of the near zone), as explained in section 4.3 of \cite{Hartong:2023ckn}:
\begin{align}
    F(t,x) =  P_{\mathcal{N}}[4\pi S] + \sum_{l=0}^\infty x^{\langle L \rangle} \mathcal{H}_{L}(t) \,, \qquad P_{\mathcal{N}}[4\pi S]:= \int_{\mathcal{N}} \frac{S(t,x')}{|x-x'|} d^3x' \label{eq:generalSol}
\end{align}
where $\mathcal{N}$ denotes the near zone and is described by a ball{}\footnote{Note that in \cite{Hartong:2023ckn} we used $\Omega_{R_\star}$ instead of $\mathcal{N}$ and $R_\star$ instead of $R$.} of radius $R$ centered around the origin $r=0$. Additionally, $x^{L }=x^{i_1} x^{i_2}\cdots x^{i_l}$ and $\mathcal{H}_{L}(t)$ parametrise the near-zone harmonic function which is given by a symmetric trace-free polynomial, this is the most general solution to the homogeneous equation that is regular within the near zone.

For a source term with compact support, $S_c(t,x)$, we note that \linebreak ${P_{\mathcal{N}}[4\pi S_c] = P[4\pi S_c]}$ (where the latter is a Poisson integral over all of $\mathbb{R}^3$).  Additionally, we note that
\begin{align}
    P_{\mathcal{N}}[P[4\pi S_c]] = -\frac{1}{2} Y^{\{0\}}[4\pi S_c] + \mathcal{H}_{R}\,, \label{eq:superpot}
\end{align}
where $\mathcal{H}_{R}$ is an $R$-dependent harmonic function and where 
\begin{align}
    Y^{\{n\}}[4\pi S] = \int d^3x' S(t,x') |x-x'|^{2n+1}\,. \label{eq:DefOfY} 
\end{align}
One can more generally show that
\begin{align}
     P_{\mathcal{N}}[Y^{\{n\}}[4\pi S]] = -\frac{1}{(2n+4)(2n+3)} Y^{\{n+1\}}[4\pi S] + \mathcal{H}_{R}\,, \label{eq:Poisson OfY}
\end{align}
where $\mathcal{H}_{R}$ is again an $R$-dependent harmonic function that we can absorb into the general harmonic function in \eqref{eq:generalSol}. We will use this repeatedly in section \ref{sec:transverse}.

 When the source term, $S_{nc}(x,t)$, is non-compact the treatment of $P_{\mathcal{N}}[4\pi S_{nc}]$ is a bit more complicated. For the full analysis of this, see section 4.4 of \cite{Hartong:2023ckn}. For the purposes of this paper we will simply need to use that if $S_{nc}(x,t)$ goes like $r^{-n}$ with $n>2$ for $r \rightarrow \infty$ then the integral is convergent\footnote{Assuming the angular integral $\int d\Omega S_{nc}$ is well-behaved}. In that case we can and will simply extend the integration domain to $\mathbb{R}^3$ by sending $R \rightarrow \infty$ which is equivalent to a redefinition of the harmonic function in \eqref{eq:generalSol} (as $x \in \mathcal{N}$).

\subsection{Matching procedure} \label{sec:MatchingProcedure}
Once we have solved for the metric in both the near and exterior zone we match the two solutions in the overlap region. The formal matching condition is given by
\begin{align}
    \mathcal{M} \left(g_{\mu \nu}^{\mathcal{N}}\right) = \mathcal{C} \left( g_{\mu \nu}^{\mathcal{E}}\right)\,,\label{eq:matchingCond} 
\end{align}
where $\mathcal{M}$ denotes the operation of multipole expanding and where $\mathcal{C}$ denotes the operation of $1/c$-expanding. We have already discussed the $1/c$-expansion of the exterior-zone solution in section \ref{sec:Ext1/c-exp}. So we begin by discussing the multipole expansion of the near-zone metric.

We will need to do multipole expansions of near-zone potentials that contain integrals over non-compact sources, $S(t,x')$. Let us consider the case of a Poisson integral over a non-compact source. We begin by splitting the integral into one over the exterior zone $\mathcal{E}$ and one over the interior zone $I=\mathbb{R}^3\backslash\mathcal{E}$
\begin{align}
    \int \frac{S(t,x')}{|x-x'|} d^3x' = \int_{\mathcal{E}} \frac{S(t,x')}{|x-x'|} d^3x'+\int_I \frac{S(t,x')}{|x-x'|} d^3x'\,. \label{eq:non-compact}
\end{align}

We start by discussing the integral over the interior, which for compact source terms is the whole integral. Here we use that for $r>r'$
\begin{align}
       |x-x'|^n = \sum_{l=0}^\infty \frac{(-)^l}{l!} x'^L\partial_L r^n \,, \label{eq:mult}
   \end{align}
where $n\geq -1$ and so $x'^L$ is not in general STF. This formula is more general than just the Poisson integral and can be applied to the $Y^{\{n\}}$ integrals in \eqref{eq:DefOfY} as well which will be needed in the case of compact sources. 
Applying \eqref{eq:mult} we find
\begin{align}
    \int_I S(t,x') |x-x'|^n d^3x'  = \sum_{l=0}^\infty \frac{(-)^l}{l!} \partial_Lr^n \int_I S(t,x') x'^{L} d^3 x'\,, \label{eq:mult2}
\end{align}
where we used $r > r'$ since we are evaluating at a field point in the overlap region. We now see that the right-hand side is parameterised in terms of a set of multipole moments
\begin{align}
    \int_I S(t,x') x'^{L} d^3 x'\,.
\end{align}

For the multipole expansion of the near-zone metric we will repeatedly encounter the following sources $S = \mathcal{T}^{ij},\mathcal{T}^{it},\mathcal{T}^{tt}$. These multipole moments are, however, not unique as they are related by the conservation equation in \eqref{eq:CurrentConservation}. This leads to the following identities (similar versions of these expressions also appear in \cite{Pati:2000vt} and \cite{Hartong:2023ckn})\,,
\begin{align} 
    \mathcal{T}^{ti} x^L =& \frac{1}{l+1} \partial_t \left( \mathcal{T}^{tt} x^{iL}\right)  + \frac{l}{l+1} \epsilon^{im(k_1} \mathcal{A}^{|m|k_2\cdots k_l)}+ \frac{1}{l+1} \partial_m \left( \mathcal{T}^{tm} x^{iL} \right)\,, \label{eq:Iden1}
    \\
    \mathcal{T}^{ij} =& \frac{1}{2} \partial_t^2 \left( \mathcal{T}^{tt} x^{ij}\right) + \frac{1}{2} \partial_m \left( \mathcal{T}^{m p} \partial_p \big( x^{ij}\big) + \partial_t \mathcal{T}^{tm} x^{ij}\right)\,, \label{eq:Iden2}
    \\
    \mathcal{T}^{ij} x^k =&  \frac{1}{6} \partial_t^2 \left( \mathcal{T}^{tt} x^{ijk}\right) + \frac{2}{3} \epsilon^{mk(i} \partial_t \mathcal{A}^{|m|j)} + \frac{1}{6}  \partial_m \left( \mathcal{T}^{m p} \partial_p \big( x^{ijk}\big) + \partial_t \mathcal{T}^{tm} x^{ijk}\right)  \nonumber
    \\
    &- \frac{2}{3} \partial_m \left( \mathcal{T}^{mk} x^{ij} - \mathcal{T}^{m(i} x^{j)k} \right),
    \\
    \mathcal{T}^{ij} x^L =& \frac{1}{(l+1)(l+2)} \partial_t^2 \left( \mathcal{T}^{tt} x^{ijL} \right) + \frac{1}{l+2} \partial_t\left( \epsilon^{im(k_1} \mathcal{A}^{|m|k_2\cdots k_l)j} + \epsilon^{jm(k_1} \mathcal{A}^{|m|k_2...k_l)i} \right) \nonumber
    \\
    &+ \frac{8(l-1)}{(l+1)} \mathcal{B}^{ij(k_1...k_l)} + \frac{1}{(l+1)(l+2)} \partial_m \left( \mathcal{T}^{m p} \partial_p \big( x^{ijL}\big) + \partial_t \mathcal{T}^{tm} x^{ijL}\right)\nonumber
    \\
    &+ \frac{2}{l+2} \partial_m \left( \mathcal{T}^{m(i} x^{j)L} - \mathcal{T}^{m (k_1} x^{k_2\cdots k_l)ij} \right)\,,\label{eq:Iden4}
\end{align}
where the last identity, (\ref{eq:Iden4}), only holds for $l\geq 2$ and where we defined
\begin{align}
    \mathcal{A}^{iL} := \epsilon^{ijk} ~x^j\mathcal{T}^{tk}  x^L\,, \qquad \mathcal{B}^{ij km L}:= x^{[k} \mathcal{T}^{i][j} x^{m]L}\,.
\end{align}

In the end, the multipole expanded near-zone metric is parameterised by the following set of multipole moments and their derivatives
\begin{align}
    \mathcal{I}_L (t)&:= \text{FP}\int_I d^3x \mathcal{T}^{tt} x^{L}\,,
    \qquad
    \mathcal{J}_{iL} (t):= \text{FP}\int_I d^3x \mathcal{A}^{iL}\,,\\
    \mathcal{P}_{ijkmL} (t)
&:= \text{FP}\int_I d^3x ~ \mathcal{B}^{ijkmL}\,. \label{eq:DefI&J&P}
\end{align}
where FP denotes the finite part as the radius $\epsilon$ of the interior zone is taken to infinity, i.e.\ the coefficient of $\epsilon^0$ in the large-$\epsilon$ expansion of the integral. This is necessary to obtain the cutoff-independent result as the current do not in general have compact support. Only at low orders does the current have compact support and in that case the cutoff-dependence naturally drops out. These multipole moments will be subject to a $1/c$-expansion coming from the $1/c$-expansion of the currents themselves. We will use the following notation for the $1/c$-expansion of the multipole moments
\begin{align}
    \mathcal{Q}_L = \mathcal{Q}^{(0)}_L + \frac{1}{c} \mathcal{Q}^{(1)}_L + \frac{1}{c^2}\mathcal{Q}^{(2)}_L + \cdots
\end{align}
where $\mathcal{Q}_L = \mathcal{I}_L,\mathcal{J}_L,\mathcal{P}_L$. 

The quantity $\mathcal{T}^{tt}$ is associated with the energy density of the system and so $\mathcal{I}_L$ are the associated mass multipole moments. Due to the conservation of the currents we have $\dot{\mathcal{I}}=0$ and $\ddot{\mathcal{I}_k} =0$, from which it follows that
\begin{align}
    \mathcal{I}_k = K_k + P_k t\,.
\end{align}
In harmonic gauge one can use the Lorentz symmetry of the gauge condition to set $\mathcal{I}_k=0$ without loss of generality through a boost and a translation (by going to the centre of mass frame). Transverse gauge does not possess the same symmetry and so a Lorentz boost transformation would in general bring one out of the transverse gauge. As a result one has to contend with a non-zero $\mathcal{I}_k$. 

Returning to \eqref{eq:non-compact}, we still need to deal with the integral over the exterior. Here we begin by multipole expanding $S(t,x')$, using that $x' \in \mathcal{E}$. Then we use \eqref{eq:IO} with $\Lambda \rightarrow \infty$ to solve for the integral itself.

With the multipole expansion of the near-zone metric worked out we can match order by order using \eqref{eq:matchingCond}. From \cite{Hartong:2023ckn} we know that in any post-Newtonian gauge $g_{tt} = -c^2 + 2U + \mathcal{O}(c^{-2})$ where $U$ is the Newtonian potential defined as
\begin{align}
    U := G\int \frac{E_{(\sm2)}(t,x')}{|x-x'|} d^3x'\,. \label{eq:NewPot}
\end{align}
We can multipole expand this in the overlap region using \eqref{eq:mult} and \eqref{eq:T0tt} in which case we get $U = G\sum_{l=0}^\infty \frac{(-1)^l}{l!}\partial_L \left( {\mathcal{I}^{(0)}_L}/{r} \right) $.
It follows that the $(tt)$ component of the matching condition at Newtonian order is given by
\begin{align}
    \mathcal{C}(h_{00}^{[1]}) = 2\sum_{l=0}^\infty \frac{(-1)^l}{l!}\partial_L  \left( \frac{\mathcal{I}^{(0)}_L}{r} \right) + \mathcal{O}(c^{-2})\,,
\end{align}
and so using the form of $h_{00}^{[1]} = -2M_0^{[1]}$ given in \eqref{eq:h[1]00} it follows that in transverse gauge
\begin{align}
    \ddot{\mathcal{F}}^{(0)}_L& = 2\mathcal{I}^{(0)}_L\, \quad \text{for } \quad l\geq1\,, \label{eq:NewtonianMatching}
    \\
    \ddot{\mathcal{F}}^{(0)}+\frac{1}{3}\mathcal{H}^{(0)}&=2\mathcal{I}^{(0)}\,. \label{eq:F0}
\end{align}
Going to higher post-Newtonian orders, one could continue to solve the matching conditions in full at every order. However, depending on what quantities one is interested in this is rarely the most efficient path forward. We will see an example of this in the following section where we want to solve the near-zone metric in transverse gauge up to 2.5PN order. For this goal, solving the matching condition in full at every order is much more work than one actually needs to do. In section \ref{MatchTransverse}, we will design an appropriate matching strategy whose goal is to construct the near-zone metric to 2.5PN order.

\section{Post-Newtonian metric in transverse gauge} 
\label{sec:transverse}

The main goal of this section is to compute the 2.5PN near-zone metric in transverse gauge. This serves as a proof of principle for our framework and it allows us to highlight some of the interesting features of the transverse gauge. We perform the explicit computation of the near-zone metric in sections \ref{sec:4.1}--\ref{sec:NZ2.5PN}. We then summarise the result of this computation in section \ref{sec:RRforce}. This includes the near-zone metric in transverse gauge to 2.5PN order and the far-zone metric up to the 1PN order past the quadrupole formula. We will see that in transverse gauge the half-PN orders in the near zone will be particularly simple, with the 1.5PN order metric contribution vanishing and the 2.5PN metric contribution corresponding to that of the Schäfer radiation-reaction gauge \cite{Schaefer:1983hv,SCHAFER198581,Blanchet:1989fg}. We conclude in section \ref{sec:RRforce} with a brief discussion of the radiation-reaction force in our framework.

\subsection{Matching in transverse gauge} \label{MatchTransverse} 
 To determine the near-zone metric we need to fix the near-zone harmonic functions, i.e. functions such as $\sum_{l=0}^\infty x^{\langle L \rangle} \mathcal{H}_{L}(t)$ in \eqref{eq:generalSol}, through the matching with the exterior zone. Since the near-zone harmonic functions are polynomials in $x^i$,  we note that they either diverge or go to a constant as $r \rightarrow \infty$. This trivial observation can be quite useful in ruling out contributions to the near-zone harmonic functions. For example, using what we learned in section \ref{sec:Ext1/c-exp} we immediately see that all of the $1/c$--expanded homogeneous exterior-zone solutions, except $\tilde W_{ij}$, go to zero as $r \rightarrow \infty$. Therefore, $\tilde W_{ij}$ is the only part of the exterior-zone homogeneous solution that can possibly be matched on to near-zone harmonic function in the overlap region.

Similar statements can be made for the exterior-zone particular solution but this requires a bit more work. First, we recall that in section \ref{sec:Ext1/c-exp} we split the Green's function integrals in the exterior-zone particular solutions into integrals over the overlap region and integrals over the wave zone. We then showed that the wave zone integrals do not contribute to determining the near-zone harmonic functions until 4PN order. This means that we can restrict the domain of integration of the exterior-zone Green's functions to the overlap region for the purposes of matching to 2.5PN order\footnote{Just to be clear when we say ``to 2.5PN order'' we mean ``up to and including 2.5PN order''.}. 

For the $P_{00}$, $P_{0i}$ and $P_{kk}$ the Green's function itself is independent of $c$ and so one simply needs to $1/c$--expand the source terms ($\tau_{00}$, $\tau_{0i}$ and $\tau_{kk}$) and evaluate the integrals using \eqref{eq:IO}--\eqref{eq:IO3}. One can show that to 2.5PN order, $\mathcal{C}(\tau_{\mu \nu})$ is made up entirely of terms of the form $S_L(t) \hat n^L r^{-n}$ with $n\geq3$. So using \eqref{eq:IO}--\eqref{eq:IO2} as well as \eqref{eq:conservationtau1}--\eqref{eq:conservationtau2} we find that
\begin{align}
    \lim_{r \rightarrow\infty} (\mathcal{C(}P_{00}^{\mathcal{E}},P_{i0}^{\mathcal{E}},P_{kk}^{\mathcal{E}})) =0 \quad \text{to 2.5PN order}.
\end{align}
It follows that to 2.5PN order we have
    \begin{align}
        \lim_{r \rightarrow\infty} \mathcal{C}(h_{00}^{\mathcal{E}},h_{i0}^{\mathcal{E}},h_{kk}^{\mathcal{E}}) = 0\,.
    \end{align}
This means for a near-zone solution of the form $h_{\mu \nu}^\mathcal{N} = P^\mathcal{N}_{\mu \nu} + \mathcal{H}_{\mu \nu}^\mathcal{N}$, we know that
\begin{align}
        \lim_{r \rightarrow\infty} (P_{00}^{\mathcal{N}},P_{i0}^{\mathcal{N}},P_{kk}^{\mathcal{N}}) = 0 \qquad \Rightarrow \qquad \mathcal{H}_{00}^{\mathcal{N}},\mathcal{H}_{i0}^{\mathcal{N}},\mathcal{H}_{kk}^{\mathcal{N}} = 0\,.
\end{align}
We will use this repeatedly in the following section.

For $h_{ij}(\text{TT})$ things are a bit more complicated. We remind ourselves that the particular solution is given in equation \eqref{eq:Pijsol} which we repeat here for convenience
\begin{equation} \label{eq:parthijTT}
    P_{\langle ij\rangle} = -\frac{1}{3}\partial_{\langle ij\rangle}Q_{kk}+\partial_{\langle ij\rangle}V_{00}-2\partial_0\partial_{\langle i}V_{j\rangle0}+\mathcal{R}_{ij}\,.
\end{equation}
First we note that $Q_{kk}$ is given by an instantaneous Green's function and by the same argument as was made above for the instantaneous sector we find that $\lim_{r \rightarrow\infty} \mathcal{C}(Q_{kk}) =0$ to 2.5PN order. For the remaining terms the Green's function has a non-trivial $1/c$--expansion.

Next, we turn to $V_{00}$ and $V_{0i}$. Starting with the former, which is given in \eqref{eq:V00reallyfinal}, we note that the $1/c$--expansions of $\tau_{00}$ and $\tau_{kk}$ start at $\mathcal{O}(c^0)$, so for the purposes of the 2.5PN metric we only need to know the Green's functions to order $\mathcal{O}(1/c)$\footnote{There is an extra factor of $G^2/c^4$ from the fact that $\tau^{[2]}_{00}$ is 2PM, which is why an extra factor of $1/c$ gets us to to 2.5PN.}. Expanding $G(T,R)$ we find
\begin{align}
     \mathcal{C}(G(T,R))&=\mathcal{C}\left( \frac{c^2}{4\pi R}\left[T\theta(T)-(T-R/c)\theta(T-R/c)\right] \right) \nonumber
     \\
     &= \frac{1}{4\pi } \left( c\, \theta(T)-\frac{1}{2}R \delta(T)+\frac{1}{6c}R^2 \delta'(T) \right) + \mathcal{O}(1/c^2)\,.\label{eq:CG}
\end{align}
Hence, the expansion of the first integral in \eqref{eq:V00reallyfinal} becomes
\begin{align}
    \mathcal{C} \left(\partial_{\langle ij \rangle}\int_{\mathbb{R}\times\mathcal{E}}d^4x' G(T,R)\tau_{00}(t',x') \right)= - \frac{1}{8\pi} \partial_{\langle ij \rangle}\int_{\text{O}}d^4x' |x-x'|\mathcal{C}(\tau_{00}(t,x')) + \mathcal{O}\left(\frac{1}{c^2} \right)\,, \label{eq:Greens1/c}
\end{align}
where the contribution from first and the third term in the expansion of the Green's function in \eqref{eq:CG} were annihilated by the $\partial_{\langle ij \rangle}$ derivative. For the remaining term in \eqref{eq:Greens1/c} we again use that $\mathcal{C}(\tau_{00})$ is made up entirely of terms of the form $S_L(t) \hat n^L r^{-n}$ with $n\geq3$ and so this term vanishes as $r \rightarrow \infty$.

For the monopole and dipole integrals in  $V_{00}$ (second line of \eqref{eq:V00reallyfinal}) we have a slightly different Green's function. However, we showed in \ref{sec:EvalWaveZoneInt} that the wave-zone integrals do not contribute to the fixing of the near-zone harmonic function until 4PN order. What remains are the overlap integrals which will be of the form \eqref{eq:IO3}. These are entirely\footnote{The $\epsilon$-dependence is removed by the finite part.} $\Lambda$-dependent and so can be ignored (as these will be cancelled by a similar contribution from the wave-zone integral). 

Moving on to $V_{0i}$, here we note that  $\mathcal{C}(\tau_{0i}^{[2]}) = \mathcal{O}(1/c)$ and the term that appears in $P_{\langle ij\rangle}$ is $-2\partial_0 \partial_{\langle i}V_{j\rangle 0}$ where the time derivative, $\partial_0 = c^{-1}\partial_t$, comes with an extra factor of $1/c$. This means that only the leading order term in the expansion of the Green's function (given in \eqref{eq:CG}) could contribute at 2.5PN. However, since the leading order term is independent of $x$, it gets annihilated by the spatial derivative in $-2\partial_0 \partial_{\langle i}V_{j\rangle 0}$. Thus, we conclude that the overlap integral in $-2\partial_0 \partial_{\langle i}V_{j\rangle 0}$ vanishes until 3PN.

Finally, let us turn to $\mathcal{R}_{ij}$. The contribution from $\mathcal{C}(\tau_{ij})$ to the metric vanishes until 2PN order. So for the purposes of the 2.5PN metric we only need to know the Green's function to $\mathcal{O}(1/c)$. We see that
\begin{align}
     \mathcal{C}(G_{\text{ret}}(T,R))&=  -\frac{1}{4\pi}\frac{\delta(t-t'-|x-x'|/c)}{\vert x-x'\vert} = G_{\text{inst}}(T,R) +\frac{1}{4 \pi c} \delta'(t-t')\,.
\end{align}
Thus, we find that
\begin{align}
    &-\mathcal{C}\int_{\mathbb{R}\times\mathcal{E}}d^4x'G_{\text{ret}}(T,R)\tau_{\langle ij\rangle}(t',x')\nonumber
    \\
    &= \frac{1}{4\pi}\int_{\text{O}}d^3x' \frac{\mathcal{C}(\tau_{\langle ij\rangle}(t,x'))}{|x-x'|} -\frac{1}{4\pi c}\int_{\text{O}}d^3x' \,\partial_t\mathcal{C}(\tau_{\langle ij\rangle}(t,x')) + \mathcal{O}(1/c^2)\,. \label{eq:cR}
\end{align}
Starting with the second term, this takes the form of a near-zone harmonic function but vanishes completely once we take the $\Lambda$ and $\epsilon$ independent part. 
This is because the leading order term in $\mathcal{C}(\tau_{\langle ij\rangle}(t,x'))$ takes the form of \eqref{eq:IO3} with\footnote{To see this note that $\partial_0 = \frac{1}{c}\partial_t$, $h_{0i} = \mathcal{O}(1/c)$ and $h_{ij}(\text{TT}) = \mathcal{O}(1/c^2)$. So $\mathcal{C}(\tau_{\langle ij\rangle})$ comes with two spatial derivatives and is bilinear in $h_{00}$ and $h_{kk}$ at this order. Hence, we get a source term of the form \eqref{eq:IO3} with $n\geq4$ (with the monopole contribution to $\mathcal{C}(\tau_{\langle ij\rangle})$ in fact being $n\geq 6$).} $n\geq4$.

For the first term in \eqref{eq:cR} we use the same argument as for the instantaneous sector to see that ${\lim_{r \rightarrow\infty} \mathcal{C}(\mathcal{R}_{\langle ij \rangle}) =0}$ up to and including 2.5PN. Thus, we conclude that 
\begin{align}
    \lim_{r \rightarrow\infty} (\mathcal{C(}P_{\langle ij \rangle }^{\mathcal{E}}) =0 \quad \text{to 2.5PN order}\,.
\end{align}

In conclusion, when matching with the near zone, it is only the expansion of $\mathcal{H}_{\langle ij \rangle}^{\mathcal
E}$, more specifically $\tilde{W}_{ij}$, that can be matched on to $\mathcal{H}^\mathcal{N}_{\langle ij \rangle}$. In addition, using just the Newtonian order matching, we will see that the first nonzero near-zone harmonic function that appears in the $1/c$-expansion of $\tilde{W}_{ij}(TT)$ comes in at 2.5PN order. In appendix \ref{sec:matchingTT} we match the $h_{ij}(\text{TT})$ component of the metric to 1.5PN order, but already from the Newtonian order matching we learn that 
\begin{align}
    &\mathcal{N}_L^{(0)} = \mathcal{F}_L^{(0)} \quad \text{for}\quad  l\geq 2\,.
\end{align}
We know from the matching of the $tt$ component at the Newtonian order that 
\begin{equation}
    \ddot{\mathcal{F}_L}^{(0)} =2 \mathcal{I}_L^{(0)}-\frac{1}{3} \delta_{l,0}\mathcal{H}^{(0)}\,.
\end{equation}
Using this we see that $1/c$-expanding $\tilde W_{ij}$ gives
\begin{align}
    \mathcal{C} \left( \tilde W_{ij}(TT)\right) =&\cdots  - \frac{1}{5! c^3} \sum_{l=2}^\infty \frac{(-)^l}{l!} \partial_{ij L} (r^4 \partial_t^5 \mathcal{N}^{(0)}_L(t)) -\frac{1}{6 c^3} \delta_{ij} \sum_{l=2}^\infty \frac{(-)^l}{l!} \partial_{L} (r^2 \partial_t^5 \mathcal{N}^{(0)}_L(t)) \nonumber
    \\
    &-\frac{1}{c^3} \sum_{l=0}^\infty \frac{(-)^l}{l!} \frac{2}{(l+1)(l+2)}\partial_{L} ( \partial_t^5 \mathcal{N}^{(0)}_{ijL}(t)) \nonumber
    \\
    &- \frac{1}{6 c^3} \sum_{l=1}^\infty \frac{(-)^l}{l!} \frac{2}{l+1} \left[ \partial_{i L} (r^2 \partial_t^5 \mathcal{N}^{(0)}_{jL}(t)) +\partial_{j L} (r^2 \partial_t^5 \mathcal{N}^{(0)}_{iL}(t)) \right] \nonumber
    \\
    &- \frac{1}{6 c^3} \sum_{l=1}^\infty \frac{(-)^l}{l!}  \left[ \partial_{jkL}\left( r^2 \epsilon_{mik} \dddot{\mathcal{D}}_{mL}^{(0)} (t)\right) + (i \leftrightarrow j)\right] + \mathcal{O}(c^{-4})\nonumber
    \\
    =&\cdots -\frac{4}{5c^3} \dddot{\mathcal{I}}_{\langle ij \rangle}^{(0)} (t) + \mathcal{O}(c^{-4})\,, \label{eq:NZH2.5PN}
\end{align}
where $\cdots$ indicate terms that are lower order in $1/c$, none of which can be matched on to a near-zone harmonic function as they vanish for $r \rightarrow \infty$ (the 1.5PN term, for example, completely vanishes). 

The conclusion is that we can simply set the near-zone harmonic functions to zero, to 2PN order, once we have found a cutoff-independent near-zone particular solution and have shown that it vanishes as $r \rightarrow \infty$. Meanwhile, at 2.5PN order we will have to include the contribution in \eqref{eq:NZH2.5PN} from the exterior-zone homogeneous solution.

\subsection{Near-zone metric to 1.5PN order} \label{sec:4.1}
As we covered above equation \eqref{eq:TransPNgauge}, the 1PN transverse gauge condition is given by
\begin{align}
    \partial_k \tau^{(4)}_k =0
    \qquad
    \partial_j \Big( h^{(2)}_{ij} -\frac{1}{3} \delta_{ij} h_{ll}^{(2)} \Big) = 0\,.
\end{align}
Using this along with \eqref{eq:hijn}--\eqref{eq:tautn+2}
we find the following expression for the 1PN equations of motion
\begin{align}
      \partial_k \partial_k h_{ ij}^{(2)} + \frac{1}{3}   \partial_i \partial_j  h^{(2)}_{ll}   &= 2 \partial_i \partial_j U -8 \pi G \delta_{ij} E_{(\sm 2)}, \label{eq:1PNij}
    \\
    \partial^2 \tau^{(4)}_i- \frac{2}{3} \partial_i \partial_t h^{(2)}_{kk} &=  - 16 \pi G v^i E_{(\sm 2)}.\label{eq:1PNit}
    \\
    \partial^2 \tau^{(4)}_t - \frac{1}{2} \partial_t^2 h^{(2)}_{kk} &= 4 \pi G \bigg( E_{(0)} + 3P_{(0)}+ E_{(\sm 2)} (2v^2 +U) \bigg) + \partial_k U \partial_k U\, . \label{eq:1PNtt}
\end{align}
Here we note that the expression for the right-hand side of \eqref{eq:1PNtt} relies on $h^{(2)}_{ij} = 2 U \delta_{ij}$. However, we will see that this holds true before we make use of equation \eqref{eq:1PNtt}.

We begin by solving (\ref{eq:1PNij}). If we take the trace of this equation we find that
\begin{align}
    \partial^2 h^{(2)}_{ll} &= -24 \pi G E_{(\sm 2)}
\end{align}
It follows that 
\begin{align}
    h^{(2)}_{ll} &= 6U \,, \label{eq:traceh2}
\end{align}
where we have set the near-zone harmonic function to zero per the argument in section \ref{MatchTransverse} and the fact that the particular solution, $6U$, goes to zero as $r\rightarrow \infty$.

If we plug \eqref{eq:traceh2} back into equation (\ref{eq:1PNij}) we see that 
\begin{align}
    \partial^2 h_{ij}^{(2)} (\text{TT}) =0\, .  
\end{align}
It follows that $h_{ij}^{(2)} (\text{TT}) = \mathcal{H}_{ij}$,
where $\mathcal{H}_{ij}$ is a near-zone harmonic function that is transverse-traceless. We know that this can only be matched onto the $1/c$-expansion of the exterior-zone solution given in \eqref{eq:h[1]ijTT}, more specfically $\tilde{W}_{ij}$. However, we know from Newtonian order matching that $\mathcal{N}_L,\mathcal{D}_L = \mathcal{O}(c^0)$, and this is enough to show that the $1/c$-expansion of the homogeneous solution does not lead to near-zone harmonic functions until 2.5PN. Thus, $\mathcal{H}_{ij}=0$. We have now established that
\begin{align}
    h^{(2)}_{ij} = 2 U \delta_{ij},
\end{align}
and we can therefore use all the extended post-Newtonian gauge results from the previous section.

We now turn to (\ref{eq:1PNit}) which becomes
\begin{align}
    \partial^2 \tau^{(4)}_i &=  - 16 \pi G v^i E_{(\sm 2)}+ 4 \partial_i \partial_t U\,,
\end{align}
Using that $U = P[4 \pi G E_{(\sm 2)}]$ along with equation \eqref{eq:superpot}, we get
\begin{align}
    \tau^{(4)}_i = 4 U^i + 2 \partial_i \dot{X} +  \mathcal{H}_i\,,
\end{align}
where $\mathcal{H}_i$ is a near-zone harmonic function and 
\begin{align}
    X(x,t): = Y^{\{0\}}[4 \pi G E_{(\sm 2)}]\,, \qquad U^i(x,t): = P[4 \pi G E_{(\sm 2)} v^i]\,.
\end{align}
We know from the argument in section \ref{MatchTransverse}  that $\mathcal{H}_i=0$ as both $U^i$ and $\partial_i \dot X$ vanish as $r \rightarrow \infty$.

Finally, we turn to \eqref{eq:1PNtt} which can be rewritten as  
\begin{align}
    \partial^2 \tau^{(4)}_t = 3\partial_t^2 U + \frac{1}{2} \partial^2 U^2 + 4 \pi G \left( 2E_{(\sm 2)}(U+v^2)+ E_{(0)} + 3P_{(0)}\right)
\end{align}
It follows that 
\begin{align}
    \tau_t^{(4)} = \frac{1}{2}U^2 + \frac{3}{2} \ddot X -\psi + \mathcal{H}^{(4)}, \label{eq:tau4_t}
\end{align}
where $\mathcal{H}^{(4)}$ is a near-zone harmonic function and 
\begin{align}
    \psi(x,t) &:= 4\pi G P[2E_{(\sm 2)}(U+v^2) +E_{(0)}+ 3P_{(0)}]\,.
\end{align}
Since the particular solution in \eqref{eq:tau4_t} vanishes as $r \rightarrow \infty$, it follows from the argument of section \ref{MatchTransverse} that $\mathcal{H}^{(4)}=0$. However, we will also see this confirmed more explicitly when matching with the exterior zone in section \ref{sec:matching}.

The 1.5PN transverse gauge condition is given by
\begin{align}
    \partial_k \tau^{(5)}_k = 0\,, \qquad \partial_k\left( h^{(3)}_{ki}-\frac{1}{3}\delta_{ik}h^{(3)}_{ll} \right)= 0\,.
\end{align}
Using this, the near-zone equations of motion at 1.5PN order become
\begin{align}
    \partial^2 h^{(3)}_{ij} + \frac{1}{3} \partial_{ij} h^{(3)}_{kk} =&0\,, \label{eq:1.5PNij}
    \\
     \partial^2 \tau^{(5)}_i =&0\,, \label{eq:1.5PNit}
    \\
    \partial^2 \tau^{(5)}_t =&0\,, \label{eq:1.5PNtt}
\end{align}
where \eqref{eq:1.5PNit} and \eqref{eq:1.5PNtt} assume $h^{(3)}_{ij} =0$. So we will first show that this is indeed the case. 

Taking the trace of equation (\ref{eq:1.5PNij}) we find $h_{kk}^{(3)} = \mathcal{H}^{(3)}$,
where $\mathcal{H}^{(3)}$ is a near-zone harmonic function that we can set to zero as per the argument in section \ref{MatchTransverse}. Using this we find 
\begin{align}
    \partial^2 h_{ij}^{(3)}(\text{TT}) &=0
\end{align}
Using the same argument as we used at 1PN order we conclude that
\begin{align}
    h^{(3)}_{ij} =0.
\end{align}

For equation (\ref{eq:1.5PNit}) and (\ref{eq:1.5PNtt}) we use the argument of section section \ref{MatchTransverse} to conclude ${\tau^{(5)}_\mu = 0}$ which we will also get confirmed with the explicit matching at 1.5PN order in the following section.

\subsection{Matching with exterior zone to 1.5PN order} \label{sec:matching}
We now want to match the exterior-zone metric to the 1.5PN near-zone metric in the overlap region. We first multipole expand the 1PN metric
\begin{align}
    \mathcal{M}\left( g_{tt}^{1\text{PN}} \right) =& - 2U^2 +G\sum_{l=0}^\infty \frac{(-)^l}{l!} \partial_L \left( \frac{2\mathcal{I}_L^{(2)}}{r}\right)+3 Gr^2 \sum_{l=2}^\infty \frac{1}{2l-1} \frac{(-)^l}{l!} \partial_L \left( \frac{\ddot{\mathcal{I}}_{L}^{(0)}}{r}\right) \nonumber
    \\
    &- G\sum_{l=0}^\infty \frac{l(3l+5)}{(2l+3)} \frac{(-)^l}{(l+2)!} \partial_L \left( \frac{\ddot{\mathcal{I}}_{kkL}^{(0)}}{r}\right) + 16G\sum_{l=2}^\infty \frac{(-)^l}{l!} \frac{(l-1)}{(l+1)} \partial_{L} \left( \frac{\mathcal{P
    }_{kkL}^{(0)}}{r} \right)  \nonumber
    \\
    &+ G\sum_{l=0}^\infty \frac{(-)^l}{l!} \frac{4}{(l+1)(l+3)} \partial_{kL} \left( \frac{\epsilon_{mnk} \dot{\mathcal{J}}_{mnL}^{(0)}}{r} \right)\,, \label{eq:MultipolExpandedgtt}
    \\
    \mathcal{M}\left( -g_{it}^{1\text{PN}} \right)=& \, 4G\sum_{l=0}^\infty \frac{(-)^l}{l!} \frac{l+2}{(l+1)(2l+3)} \partial_L \left( \frac{\dot{\mathcal{I}}_{\langle iL \rangle}^{(0)}}{r}\right) - 4\sum_{l=0}^\infty \frac{(-)^l}{l!} \frac{G}{l+2} \partial_{kL} \left(\frac{\epsilon_{imk} \mathcal{J}_{\langle mL \rangle}^{(0)}}{r} \right) \nonumber
    \\
    &+ G\sum_{l=0}^\infty \frac{(-)^l}{l!} \frac{4l}{(l+2)(l+1)} \partial_{iL} \left(\frac{\epsilon_{\langle i_1|mk} \mathcal{J}_{ mk| i_2 \cdots i_l\rangle}^{(0)}}{r} \right)   \nonumber
    \\
    &+ 2G \sum_{l=0}^\infty \frac{(-)^l}{l!} \frac{l}{(2l+3)(l+2)} \partial_{iL} \left( \frac{\dot{\mathcal{I}}_{kkL}^{(0)}}{r} \right)\nonumber
    \\
    &- 2 Gr^2 \sum_{l=0}^\infty \frac{(-)^l}{l!} \frac{1}{2l+1} \partial_{ iL } \left( \frac{\dot{\mathcal{I}}_L^{(0)}}{r} \right)\,,
    \\
    \mathcal{M}\left( g_{ll}^{1PN} \right) =&\, 6 G \sum_{l=0}^\infty \frac{(-)^l}{l!} \partial_L \left( \frac{\mathcal{I}_L^{(0)}}{r}\right)\,, 
\end{align}
where we used the expression for the relevant currents in section \ref{sec:NearEOM} along with equation \eqref{eq:mult}, the definition of the multipole moments in \eqref{eq:DefI&J&P} and the identities in \eqref{eq:Iden1}-\eqref{eq:Iden4}. We have also purposefully not written out the multipole expansion of $U^2$ as it will be convenient to keep it in this form for the matching with the exterior-zone metric. For the multipole expansion of the individual near-zone potentials see the beginning of appendix \ref{App:1.5PNMatch}. 

Next, we work out the other side of the matching condition. Namely, the $1/c$-expansion of the exterior-zone metric. For the $(it)$- and the $(ll)$-components we get
 \begin{align}
     \mathcal{C}\left( h_{ll}^{\mathcal{E}} \right) =&\sum_{l=0}^\infty \frac{(-)^l}{l!} \partial_{L} \left( \frac{\mathcal{H}_L^{(0)}(t) }{r} \right) + \mathcal{O}(c^{-2})\,,
    \\
    - \mathcal{C}\left( h_{it}^{\mathcal{E}} \right) =& \sum_{l=0}^\infty \frac{(-)^l}{l!} v_l \partial_L \left( \frac{\dot{\mathcal{H}}_{iL}^{(0)}}{r}\right)- \frac{r^2}{3} \sum_{l=1}^\infty \frac{(-)^l}{l!} \frac{1}{2l+1} \partial_{iL} \left( \frac{\dot{\mathcal{H}}_{L}^{(0)}(t)}{r} \right) \nonumber 
    \\
    & + \sum_{l=0}^\infty \frac{(-)^l}{l!} \partial_{iL} \left( \frac{{\mathcal{T}}_L^{(0)}(t)}{r} \right)+ \sum_{l=0}^\infty \frac{(-)^l}{l!} \partial_{kL} \left( \frac{\epsilon_{ikm} \dot{\mathcal{B}}_{mL}^{(0)}(t)}{r}\right)+ \mathcal{O}(c^{-2})\,, 
 \end{align}
where $v_l$ is defined in \eqref{eq:vldefinition}. From the matching condition it follows that
\begin{align}
    \mathcal{H}_L^{(0)}(t) &=6 \mathcal{I}_{\langle L \rangle }^{(0)}(t)\,, \qquad \dot{\mathcal{B}}_{mL}^{(0)}(t) = \frac{4}{l+2} \mathcal{J}_{\langle mL \rangle }^{(0)}(t)\,, \label{eq:matchingresult1} 
    \\ 
    {\mathcal{T}}_{L}^{(0)}(t) &= \frac{2l}{(2l+3)(l+2)} \dot{\mathcal{I}}_{kk \langle L \rangle }^{(0)}(t) + \frac{4l}{(l+2)(l+1)} \epsilon_{\langle i_1|mn} \mathcal{J}^{(0)}_{mn|i_2\cdots i_l\rangle}(t)\,. \label{eq:matchingresult2}
\end{align}

Matching $g_{tt}^{1PN}$ with the exterior-zone metric we find
\begin{align}
    \mathcal{C} \left(  g_{tt}^{\mathcal{E}}\right) = \cdots &+ \frac{1}{c^2} \bigg[\frac{G\mathcal{H}^{(2)}}{3r} +G\sum_{l=0}^\infty \frac{(-)^l}{l!} \partial_{L} \left( \frac{\ddot{\mathcal{F}}_L^{(2)}(t)}{r} \right) + Gr^2\sum_{l=2}^\infty \frac{(-)^l}{l!} \frac{3}{2l-1} \partial_L \left( \frac{\ddot{\mathcal{I}}^{(0)}_L(t)}{r}\right) \nonumber 
    \\
     &\!\!\!\!-G\sum_{l=0}^\infty \frac{(-)^l}{l!}\left\{ \frac{4l}{(2l+3)(l+2)}\partial_L \left( \frac{\ddot{\mathcal{I}}_{kkL}}{r}\right) -\frac{8}{(l+2)(l+3)} \partial_{kL} \left( \frac{\epsilon_{kmn}\dot{\mathcal{J}}_{mnL}}{r}\right)\right\} \nonumber 
    \\
    &-2  G^2\mathcal{C} \left( \tilde M_0^{[2]} \right) \bigg] +\mathcal{O}(c^{-4})\, , \label{eq:CgttE}
\end{align}
where $\cdots$ here mean lower-order correction in $\frac{1}{c}$ and  $\tilde M_0^{[2]}$ is our particular solution to the 2PM equation for $M_0^{[2]}$ given by
\begin{align}
    \partial^2 M_0^{[2]} = \frac{1}{2} \tau_{00}^{[2]} = \frac{1}{12} \partial_k h_{ll}^{[1]} \partial_k h^{[1]}_{00} + \frac{1}{4} \partial_k h_{00}^{[1]} \partial_k h^{[1]}_{00}+\cdots
\end{align}
where the $\cdots$ here denote terms that only contribute at order 2PN or higher in the overlap region. Using what we found in \eqref{eq:matchingresult1}-\eqref{eq:matchingresult2} along with \eqref{eq:NewtonianMatching}, we see that in the overlap region 
\begin{align}
    \mathcal{C}\left( \frac{G}{3}h^{[1]}_{ll} \right) = \mathcal{C}\left(G h^{[1]}_{00} \right) +\mathcal{O}(c^{-2})   =  G\sum_{l=0}^\infty \frac{(-)^l}{l!} \partial_{L} \left( \frac{2\mathcal{I}_{\langle L \rangle }^{(0)}(t)}{r} \right) + \mathcal{O}(c^{-2}) = 2U  + \mathcal{O}(c^{-2})\,.
\end{align}
It then follows from here that 
\begin{align}
    -2  G^2\mathcal{C} \left( \tilde M_0^{[2]} \right) = -2 U^2 + \mathcal{O}(c^{-2})\,.
\end{align}
So, in matching \eqref{eq:MultipolExpandedgtt} with \eqref{eq:CgttE} we find
\begin{align}
	\ddot{\mathcal{F}}_L^{(2)} =&\,2 \mathcal{I}_{\langle L\rangle}^{(2)}  +  \frac{l(l-1)}{(2l+3)(l+2)(l+1)} \ddot{\mathcal{I}}_{kk \langle L \rangle}^{(0)} +16\frac{l-1}{l+1} \mathcal{P}_{kkL}^{(0)} \nonumber
    \\
    &+ \frac{4(l-1)}{(l+2)(l+1)} \epsilon_{mn\langle i_1} \dot{\mathcal{J}}^{(0)}_{|mn|i_2 \cdots i_l \rangle}\qquad \qquad \qquad \qquad \qquad \text{for}\ l\geq1\,.\label{eq:F2}
    \\
    \ddot{\mathcal{F}}^{(2)} =&2 \mathcal{I}^{(2)} - \frac{1}{3}\mathcal{H}^{(2)}\,
\end{align}

Finally, the matching condition for $h_{ij}(\text{TT})$ is given by
\begin{align}
    \mathcal{C}\left( h_{ij}^{[1]}(\text{TT}) \right) = \mathcal{O}(c^{-2}) \,.
\end{align} 
The detail of this matching is given in appendix \ref{sec:matchingTT}. 

The end result is that from the 0PN matching we find 
\begin{align}
    &\mathcal{N}_L^{(0)} = \mathcal{F}_L^{(0)} \quad \text{for}\quad  l\geq 2\,,\\
    &\mathcal{P}_k^{(0)}=  \mathcal{F}_k^{(0)}\, \qquad \mathcal{F}^{(0)}=0\,.
\end{align}
The 1PN matching gives
\begin{align}
    \mathcal{D}_{mL}^{(0)} &=\mathcal{B}_{mL}^{(0)} \quad \text{for} \quad l\geq 1\,,
    \\
    \mathcal{N}^{(2)}_L &=\mathcal{F}_L^{(2)} \quad \text{for} \quad l\geq 2\,,
\end{align}
as well as
\begin{align}
    \mathcal{P}_k^{(2)}=  \mathcal{F}_k^{(2)}\, \qquad Q_m^{(0)} = \mathcal{B}_m^{(0)}\, \qquad \mathcal{F}^{(2)}=0\,.
\end{align}
Since $\mathcal{F}^{(0)}=\mathcal{F}^{(2)}=0$ it follows from \eqref{eq:F0} and \eqref{eq:F2} that $\mathcal{H}^{(0)} = 6 \mathcal{I}^{(0)}$ and $\mathcal{H}^{(2)} = 6 \mathcal{I}^{(2)}$ which one can show is in agreement with the multipole expansion of $h^{(2)}_{kk}$ and $h^{(4)}_{kk}$.

Finally, matching at 1.5PN order is trivial and leads to 
\begin{align}
   \ddot N^{(3)}_L = \ddot{\mathcal F}^{(3)}_L =0\,, \qquad
    \dot{\mathcal B}^{(1)}_{mL} = \dot D^{(1)}_{mL}=0\,,
    \qquad \mathcal P^{(3)}_k =\mathcal Q^{(1)}_k=0\,.
\end{align}

\subsection{Near-zone metric to 2.5PN order} \label{sec:NZ2.5PN}
At 2PN order the transverse gauge condition is given by 
\begin{align}
    \partial_{k} h^{(4)}_{ki} - \frac{1}{3} \partial_i h^{(4)}_{kk} &= 0\,, \label{eq:Gauge2PNK_i}
    \\
    \partial_k \tau^{(6)}_k &=- \tau^{(4)}_i \partial_i \tau^{(2)}_t\,, \label{eq:GaugeCondtaui6}
\end{align}
Using this we see that equation \eqref{eq:hijn} at 2PN order becomes 
 \begin{align}
     \partial^2 h^{(4)}_{ij} + \frac{1}{3} \partial_{ij} h_{kk}^{(4)} =& - 8 \pi G \left[ 2 E_{(\sm 2)} \left( v^i v^j + U\delta_{ij} \right) + \left( E_{(0)} - P_{(0)}\right) \delta_{ij}\right] \nonumber
     \\
     &+ 2 \partial_{ij} P\big[4\pi G\big(2E_{(\sm 2)}(U+v^2)+ E_{(0)} + 3P_{(0)}\big)\big] \nonumber
     \\
     &+ 2 \delta_{ij} \partial^2 U^2  + 8 \partial_{(i} \dot U_{j)} + \partial_{ij} \ddot X  + 4 U \partial_{ij} U + 2 \delta_{ij} \partial_t^2 U \,.\label{eq:partialsquaredh4ij}
 \end{align}
 Taking the trace of this we find the equation for $h^{(4)}_{kk}$ 
 \begin{align}
     \partial^2 h^{(4)}_{kk} = -6\pi G\left[ 2 E_{(\sm 2)} (2v^2 + 5U) + 4E_{(0)} \right] + \frac{9}{2} \partial^2 U^2\,. 
 \end{align}
 The solution to this is given by
 \begin{align}
     h^{(4)}_{kk} = 3\varphi + \frac{9}{2} U^2 + \hat{\mathcal{H}}^{(4)}\, , \label{eq:EoMij2PN}
 \end{align}
 where $\hat{\mathcal{H}}^{(4)}$ is a near-zone harmonic function and 
 \begin{align}
     \varphi(t,x) = P\left[4 \pi G\left( E_{(\sm 2)} (2 v^2+ 5U) + 2E_{(0)}  \right)\right]\,.
 \end{align} 
 Seeing as $\varphi(x,t)$ and $U^2$ both go to zero as $r \rightarrow \infty$ we can conclude from our analysis in \ref{MatchTransverse} that $\hat{\mathcal{H}}^{(4)} =0$. 

 Using what we just found we see that \eqref{eq:partialsquaredh4ij} reduces to
 \begin{align}
     \partial^2 h^{(4)}_{ij} =& -8 \pi G \left[ 2E_{(\sm 2)} (v^i v^j + U \delta_{ij}) + (E_{(0)} - P_{(0)}) \delta_{ij}\right]\nonumber
     \\
     &+  \partial_{ij } P [4 \pi G (E_{(\sm 2)} (2v^2-U) + 6P_{(0)})]  + 8 \partial_{ (i} \dot U_{j)} + \partial_{ij} \ddot{X}\nonumber
     \\
     &+ 2 \delta_{ij} \partial^2 U^2 + U \partial_{ij} U - 3 \partial_{i}U \partial_{j} U  + 2 \delta_{ij} \partial_t^2 U\,.
 \end{align}
The solution to this equation is given by
\begin{align}
    h_{ij}^{(4)} =& P[4\pi G (4E_{(\sm 2)} (v^i v^j + U \delta_{ij}) + 2(E_{(0)} - P_{(0)}) \delta_{ij})]  \nonumber
     \\
     &+ \frac{1}{2}\partial_{ ij} Y^{\{0\}} [4 \pi G (E_{(\sm 2)} (2v^2-U) + 6P_{(0)})]+ \frac{1}{12} \partial_{ ij }  Y^{\{1\}}[4\pi G \ddot{E}_{(\sm 2)}] \nonumber \\
     &+ 4 \partial_{(i} \dot X_{j)} - P[U \partial_{ij} U]+ 3 P[\partial_{i} U \partial_{j} U]   + \delta_{ij}(2U^2 + \ddot X) +\mathcal{H}_{ij}^{(4)}(TT)\,, \label{eq:h4ijSol}
\end{align}
where $X_i := G\int d^3x' E_{(\sm 2)} v^i |x-x'|$  and $\mathcal{H}_{ij}^{(4)}$ is a transverse-traceless near-zone harmonic function. In deriving this we also made use of \eqref{eq:Poisson OfY} several times, where we remind the reader that the definition of $Y^{\{n\}}$ is given in \eqref{eq:DefOfY}. Additionally, we used that $U \partial \partial U$ and $ \partial U \partial U$\,\footnote{We omitted indices as this holds for both spatial and time derivatives, as well as for any combination of $U$ and $U^i$} go to zero faster than $r^{-2}$ when $r \rightarrow \infty$ in order to extend the integration domain of the Poisson integrals to all of $\mathbb{R}^3$. The analysis of these types of Poisson integrals is explained in more detail in \cite{Hartong:2023ckn}.

We can check that our particular solution fulfills the gauge condition in \eqref{eq:Gauge2PNK_i}. More precisely, substituting \eqref{eq:h4ijSol} into equation  \eqref{eq:Gauge2PNK_i} reduces to the expected lower-order fluid equation
\begin{align}
     \partial_t \mathcal{T}^{it}_{(0)}+\partial_j \mathcal{T}^{ij}_{(0)} = 0\,.
\end{align}

Finally, we note that the transverse-traceless components of the particular solution vanish as $r\rightarrow \infty$ (see section \ref{sec:fall off} for details). Thus, using the argument in section \ref{MatchTransverse}, we can set $\mathcal{H}_{ij}^{(4)}=0$.

Moving on to the equation for $\tau^{(6)}_i$ we have 
\begin{align}
    \partial^2 \tau_i^{(6)}-\partial_i K^{(6)}+\partial_t K^{(4)}_i- \frac{2}{3} \partial_t \partial_i h_{kk}^{(4)}= - 16 \pi G \mathcal{T}^{it}_{(2)} \,.
\end{align}
Using that for our choice of transverse gauge $K^{(6)}=\tau^{(4)}_k \partial_k U$ and $K^{(4)}_i =0$, we find
\begin{align}
    \partial^2 \tau^{(6)}_i 
    =&- 16 \pi G \bigg[\left(E_{(0)}+P_{(0)}\right)v^i+  E_{(\sm2)} \left(v_{(2)}^i + 3 U v^i + \frac{1}{2}v^2 v^i -2U^i \right)\bigg] \nonumber
    \\
    &+ \partial^2 \left( 4UU^i-2U\partial_i \dot X\right)+  \partial_t \partial_iP\left[4 \pi G\left( 2E_{(\sm 2)} (2 v^2+ 5U) + 4E_{(0)}  \right)\right] \nonumber
    \\
    & + 14 U \partial_i \partial_t U +2 \partial_i U \partial_t U - 8 \partial_k U \partial_i U^k +8 U^k\partial_i\partial_k U+4\partial_i (\partial_k \dot X\partial_k U)\,. 
\end{align}
Solving this we find 
\begin{align}
    \tau^{(6)}_i =&  P\Big[16 \pi G\left(E_{(0)}+P_{(0)}\right)v^i+  16 \pi GE_{(\sm2)} \left(v_{(2)}^i + 3 U v^i + \frac{1}{2}v^2 v^i -2U^i\right)\Big] \nonumber
    \\
    &+4U U^i - 2U\partial_i \dot X +  \partial_t \partial_i Y^{\{0\}}\left[4 \pi G\left( E_{(\sm 2)} (2 v^2+ 5U) + 2E_{(0)}  \right)\right] \nonumber
    \\
    & - 14 P[U \partial_i \partial_t U] -2 P[\partial_i U \partial_t U]  +8 P[\partial_k U \partial_i U^k] -8 P[U^k\partial_i\partial_k U] \nonumber
    \\
    &-4\partial_i P[\partial_k \dot X\partial_k U]+ \mathcal{H}_i^{(6)}\,, \label{eq:soltau6i}
\end{align}
where $\mathcal{H}_i^{(6)}$ is a transverse near-zone harmonic function. Again, we used that $U \partial \partial U$ and $ \partial U \partial U$ go to zero faster than $r^{-2}$ when $r \rightarrow \infty$ in order to extend the integration domain of the Poisson integrals to all of $\mathbb{R}^3$. We again find that inserting the particular solution back into the gauge condition in \eqref{eq:GaugeCondtaui6} reduces to the expected lower-order fluid equation 
\begin{align}
    \partial_i \mathcal{T}^{it}_{(2)} + \partial_t \mathcal{T}^{tt}_{(2)} =0\,.
\end{align}
Next, we find that the particular solution in \eqref{eq:soltau6i} vanishes for $r \rightarrow \infty$. For this we used
\begin{align}
    \mathcal{T}^{tt}_{(2)} = E_{(0)} + E_{(\sm 2)} \left( v^2 +\frac{5}{2} U\right) - \frac{3}{16 \pi G} \partial^2 U^2 \,, \label{eq:T^2}
\end{align}
along with the current conservation equation to see that the $Y^{\{0\}}$--potential above goes like $1/r$ at leading order in the multipole expansion. Thus, using the argument in section \ref{MatchTransverse} we can set $\mathcal{H}_i^{(6)} =0$.

Finally, the equation for $\tau^{(6)}_t$ becomes
\begin{align}
    \partial^2 \tau_t^{(6)} - \partial_t K^{(6)} - \frac{1}{2} \partial_t^2 h^{(4)}_{kk}=& 4 \pi G \left( \mathcal{T}_{(4)}^{tt} + \mathcal{T}_{(2)}^{kk}\right)\,,
\end{align}
Using the expressions for the currents in \eqref{eq:2PNcurrentstt} as well as $K^{(6)}=\tau^{(4)}_k \partial_k U$ and $K^{(4)}_i =0$ we find 
\begin{align}
    \partial^2 \tau^{(6)}_t 
    =& -16\partial_{[i}U_{j]} \partial_i U_j - \frac{1}{4} \partial^2 U^3 + \frac{15}{2} U \ddot U + \frac{9}{2} \partial_t U \partial_t U + 4\dot U^i \partial_i  U \nonumber
    \\
    & + \frac{1}{2} \partial_j U \partial_j \ddot X + \partial_j U \partial_j \psi - h^{(4)}_{\langle ij \rangle} \partial_i \partial_j U + \frac{1}{2} \partial_i \varphi \partial_i U +\frac{3}{2} \partial_t^2 \varphi \nonumber
    \\
    &+ 4\pi G E_{(\sm 2)} \left(6Uv^2 - \frac{3}{4} U^2 + \frac{3}{2} \ddot X +  4 v^i v_{(2)}^i - \psi +\varphi \right) \nonumber
    \\
    &+ 4\pi G \left( E_{(2)} + 3P_{(2)} + 2v^2(E_{(0)} +P_{(0)}) + U(E_{(0)} + 3 P_{(0)}) \right)\,. \label{eq:tau^6_tv1}
\end{align}
This can be rewritten further to give
\begin{align}
    \partial^2 \tau^{(6)}_t 
    =& \partial^2 \left( - \frac{1}{4} U^3 + \frac{1}{2} U \psi + \frac{1}{4} U \ddot X  + \frac{1}{4} U \varphi\right) \nonumber
    \\
    &+ 4\pi G E_{(\sm 2)} \left(\frac{15}{2}Uv^2 +\frac{3}{2}  U^2 + \frac{7}{4} \ddot X +  4 v^i v_{(2)}^i - \frac{1}{2}\psi + \frac{5}{4}\varphi \right) \nonumber
    \\
    &+ 4\pi G \left( E_{(2)} + 3P_{(2)} + 2v^2(E_{(0)} +P_{(0)}) + 2UE_{(0)} + \frac{9}{2}U P_{(0)} \right) \nonumber
    \\
    &-16\partial_{[i}U_{j]} \partial_i U_j + 7 U \ddot U + \frac{9}{2} \partial_t U \partial_t U + 4\dot U^i \partial_i U - h^{(4)}_{\langle ij \rangle} \partial_i \partial_j U  +\frac{3}{2} \partial_t^2 \varphi \,.\label{eq:tau^6_tv2}
\end{align}
Solving \eqref{eq:tau^6_tv2} we find 
\begin{align}
    \tau_t^{(6)} =& - \frac{1}{4} U^3 + \frac{1}{2} U \psi + \frac{1}{4} U \ddot X  + \frac{1}{4} U \varphi+ P[16\partial_{[i}U_{j]} \partial_i U_j] - P[4 \dot U^i \partial_i U] - 7 P[U \ddot U] \nonumber
    \\
    & - \frac{9}{2} P[\partial_t U \partial_t U]  + P[h^{(4)}_{\langle ij \rangle} \partial_i \partial_j U]  +\frac{3}{4} \partial_t^2  Y^{\{0\}}\left[4 \pi G\left( E_{(\sm 2)} (2 v^2+ 5U) + 2E_{(0)}  \right)\right] \nonumber
    \\
    &-P\left[ 4\pi G E_{(\sm 2)} \left(\frac{15}{2}Uv^2 +\frac{3}{2}  U^2 + \frac{7}{4} \ddot X +  4 v^i v_{(2)}^i - \frac{1}{2}\psi + \frac{5}{4}\varphi \right)\right] \nonumber
    \\
    &-P \left[ 4\pi G \left( E_{(2)} + 3P_{(2)} + 2v^2(E_{(0)} +P_{(0)}) + 2UE_{(0)} + \frac{9}{2}U P_{(0)} \right)\right] +\mathcal{H}^{(6)}\,, \label{eq:tau^6_t}
\end{align}
where $\mathcal{H}^{(6)}$ is a near-zone harmonic function. Again, we used that integrands of the Poisson integrals above go to zero faster than $r^{-2}$ when $r \rightarrow \infty$ in order to extend the domain of integration to all of $\mathbb{R}^3$. Next, we note that the particular solution above in \eqref{eq:tau^6_t} goes to zero as $r \rightarrow \infty$. For this we once again used \eqref{eq:T^2} along with the current conservation equation to see that the $Y^{\{0\}}$--potential above goes like $1/r$ at leading order in the multipole expansion. So, from the argument in section \ref{MatchTransverse} we conclude that $\mathcal{H}^{(6)}=0$.

Moving on to the 2.5PN equation of motion, using what we found above \eqref{eq:TransPNgauge} the gauge condition at 2.5PN order becomes
\begin{align}
    \partial_{k} h^{(5)}_{ki} - \frac{1}{3} \partial_i h^{(5)}_{kk} = 0
    \qquad
    \partial_k \tau^{(7)}_k =0\,,
\end{align}
Using this we find that the 2.5PN equations of motion in the near zone reduce to  
\begin{align}
    \partial^2 h^{(5)}_{ij} + \frac{1}{3} \partial_{ij} h^{(5)}_{kk} &=0\,, \label{eq:2.5PNij}
    \\
    \partial^2 \tau^{(7)}_i &= \frac{2}{3} \partial_t \partial_i h^{(5)}_{kk}\,, \label{eq:2.5PNit}
    \\
    \partial^2 \tau^{(7)}_t &= 4 \pi G E_{(3)} +\frac{1}{2} \partial_t^2 h^{(5)}_{kk}- h^{(5)}_{ij} \partial_i \partial_j U + \frac{1}{6} \partial_i U \partial_i h^{(5)}_{kk}\,. \label{eq:2.5PNtt}
\end{align}

Taking the trace of equation \eqref{eq:2.5PNij} we find
\begin{align}
    \partial^2 h^{(5)}_{kk} = 0\,.
\end{align}
It follows from the argument in section \ref{MatchTransverse} that $h^{(5)}_{kk} = 0$. Equation \eqref{eq:2.5PNij} then becomes
\begin{align}
    \partial^2 h_{ij}^{(5)}(\text{TT}) =0\,.
\end{align}
The solution of this is again a near-zone harmonic function 
\begin{align}
    h_{ij}^{(5)}(\text{TT}) = \sum_{l=0}^\infty x^{\langle L \rangle} \mathcal{H}^{(5)}_{ij,L}(t)\,, \label{eq:2.5PNNZH}
\end{align}
where $\mathcal{H}^{(5)}_{ij,L}(t)$ is STF in $ij$ and $L$ separately. Thus, we have a vanishing particular solution to the near-zone metric 
and as we argued in section \ref{MatchTransverse} the particular exterior-zone solution goes to zero as $r \rightarrow \infty$ at least up to 3PN order. So the only non-trivial matching is between $h_{ij}^{(5)}(\text{TT})$ and the $1/c$-expanded exterior-zone homogeneous solution. From \eqref{eq:NZH2.5PN} we know that the 2.5PN contribution is given by
\begin{align}
    \mathcal{C} \left( \mathcal{H}_{ij}^{\mathcal{E}}(\text{TT})\right) =\cdots -\frac{4}{5c^3} \dddot{\mathcal{I}}_{\langle ij \rangle}^{(0)} (t) + \mathcal{O}(c^{-4})\,, 
\end{align}
where $\cdots$ denote lower-order terms. We conclude that
\begin{align}
    h^{(5)}_{\langle ij\rangle} = -\frac{4G}{5} \dddot{\mathcal{I}}_{\langle ij \rangle}^{(0)} (t)\,. \label{eq:2.5PNmetij}
\end{align}

It then follows from \eqref{eq:2.5PNit} and the argument in section \ref{MatchTransverse} that 
\begin{align}
    \tau^{(7)}_i =&0
\end{align}
Finally, solving equation \eqref{eq:2.5PNtt} we find
\begin{align}
    \tau^{(7)}_t =& - P[4 \pi G E_{(3)}]+\frac{2G}{5} \dddot{\mathcal{I}}_{\langle ij \rangle}^{(0)} \partial_{ij} X\,, \label{eq:2.5PNttsol}
\end{align}
where we have set the near-zone harmonic function to zero using the argument in section \ref{MatchTransverse}. More specifically, we used that the particular solution in \eqref{eq:2.5PNtt} goes to zero as $r \rightarrow \infty$ along with the fact that
\begin{align}
    \mathcal{M}\left(2\frac{1}{c^3} h^{(5)}_{\langle ij \rangle} \partial_{ij} U\right) = \mathcal{O}(1/r^3)\,.
\end{align}

 Finally, we note that the 2.5PN correction to the metric derived in this subsection corresponds to the Schäfer radiation-reaction gauge \cite{Schaefer:1983hv,SCHAFER198581,Blanchet:1989fg} (see also \cite{Asada:1996ya} which uses a very similar gauge). This is not a coincidence, since the Schäfer gauge is the 2.5PN form of the ADMTT gauge used in \cite{SCHAFER198581}, whose condition on the spatial metric is exactly the second condition in \eqref{eq:non-linearGauge}. The two gauges differ only on the last condition, $\pi^{ii}=0$ versus $\partial_i N_i=0$. This difference affects $g_{00}$ and $g_{0i}$ at 1PN and 2PN, but not at 2.5PN, where both gauges have a vanishing shift.

\subsection{The far-zone metric} \label{sec:Final}
Using what we learned from the matching in \ref{sec:matching} we can also determine the far-zone metric to 1PN order past the quadrupole formula and we will do this to provide another check of our formalism. With a targeted effort the far-zone calculation can relatively easily be pushed to higher orders. However, we decided to simply use what we had from the matching done in section \ref{sec:matching} without doing any further calculations. The far-zone expansion is an expansion around $r\gg \lambda_c$. This corresponds to a $1/r$-expansion of the exterior-zone metric holding the argument of the multipole moments fixed, as in the far-zone $r/c$ is large compared with the time scale on which the moments vary. The far-zone metric is specifically the first-order correction to the metric in $1/r$:
\begin{align}
    g_{\mu \nu} = \eta_{\mu \nu} + \frac{1}{r} h^{\{1\}}_{\mu \nu} + \mathcal{O}(\lambda_c^2/r^2)\,.
\end{align}

Using $\partial_i u=-n_i/c$, we see that for STF multipole moments that are functions of retarded time we can use
\begin{equation}\label{eq:far-zone-derivative}
\sum_{l=0}^\infty \partial_L\!\left(\frac{f_L(u)}{r}\right)
=
\sum_{l=0}^\infty\frac{(-1)^l}{c^l}\,\frac{\hat n^L\partial_u^l f_L(u)}{r}+O(r^{-2})\,.
\end{equation}
Meanwhile, for multipole moments that are functions of time we see that only the monopole contributes at leading order in $1/r$:
\begin{equation}\label{eq:far-zone-derivative2}
\sum_{l=0}^\infty \partial_L\!\left(\frac{f_L(t)}{r}\right)
=
\frac{f(t)}{r}+O(r^{-2})\,.
\end{equation}

The radiative degrees of freedom in the $1/r$-piece are contained in the transverse traceless part of the spatial components which is why it is standard to go to what is known as TT gauge \cite{Thorne1980,Maggiore:2007ulw} for the far zone and read off the radiative degrees of freedom. What this means in practice is that one hits $h_{ij}^{\{1\}}$ with a transverse-traceless projector
\begin{align}
    (\mathrm{TT})_{ij}{}^{kl}=P_{i}{}^{(k}P_{j}{}^{l)}-\frac{1}{2}P_{ij}P^{ab}\,,\qquad
 P_{ij}=\delta_{ij}-n_in_j\,.
\end{align}

A nice feature of  transverse gauge is that the far-zone metric is automatically in TT gauge since the two gauge conditions become equivalent at linear order in $1/r$. Therefore, we do not need to do any projection for our far-zone metric to extract the waveform. From what we learned in section \ref{sec:matching} (where we matched the near-zone and exterior-zone metric to 1.5PN order) we can determine the far-zone metric to 1PN order past the quadrupole formula. Using \eqref{eq:far-zone-derivative} and \eqref{eq:far-zone-derivative2} along with \eqref{eq:h[1]ijTT}, we find that the far-zone expansion of the traceless spatial components of the exterior zone homogeneous solution, denoted $h_{\langle ij\rangle}^{\mathcal{E},\rm hom}$, is given by
\begin{align}
    h_{\langle ij\rangle}^{\mathcal{E},\rm hom} = &\frac{2G}{c^4r} (TT)_{ij}{}{}^{kl}\bigg[ \ddot{\mathcal{I}}_{\langle kl \rangle}^{(0)} + \frac{1}{3 c} \left( \dddot{\mathcal{I}}_{\langle klp \rangle}^{(0)} +2 \epsilon_{mpk} \ddot{\mathcal{J}}_{\langle ml \rangle}^{(0)}+ 2 \epsilon_{mpl} \ddot{\mathcal{J}}_{\langle mk \rangle}^{(0)}\right) n^p    \nonumber
    \\
    &+ \frac{1}{c^2} \left( \ddot{\mathcal{I}}_{\langle kl\rangle}^{(2)} + \frac{1}{84}\partial_u^4 {\mathcal{I}}_{qq\langle kl \rangle}^{(0)} + \frac{8}{3} \ddot{\mathcal{P}}_{qq \langle kl \rangle}^{(0)}+ \frac{1}{6} \epsilon_{mn\langle k} \dddot{\mathcal{J}}^{(0)}_{|mn|l\rangle}\,\right) \nonumber
 \\
    &+ \frac{1}{c^2}\left(\frac{1}{12} \partial_u^4 \mathcal{I}_{\langle klpq \rangle}^{(0)} + \frac{1}{4}\epsilon_{mpk} \dddot{\mathcal{J}}_{\langle ml q\rangle}^{(0)}+ \frac{1}{4} \epsilon_{mpl} \dddot{\mathcal{J}}_{\langle mk q\rangle}^{(0)} \right)n^{\langle pq \rangle} \bigg] \nonumber
 \\
 &+ \mathcal{O}(c^{-7}, r^{-2}). \label{eq:farzone 1PN} 
\end{align}

One might wonder whether the 2PM particular solution contributes at this order. However, this does not occur until 1.5PN orders past the quadrupole formula which follows from a simple counting argument. The coefficient of $1/r$  in the metric has dimension of length and we know that the 2PM particular solution must be quadratic in the multipole moments. Since the first order multipole moments have dimensions $M L^p T^q$ (for some integer $p$ and $q$), we know that the  product of two multipole moments have dimensions $M^2 L^{p_1+p_2} T^{q_1+q_2}$. For a term like this to appear in the waveform it must be multiplied by the right factors of $G$, $c$ and $du$ (meaning either derivatives or integrals with respect to $u$) in order to get a total dimension of $L$. The powers of $G$ are fixed by the mass dimension, the powers of $c$ are then fixed by the length dimension and the powers of $du$ are fixed by the time dimension. Thus, requiring the dimensions of length means that the 2PM particular solution comes with a factor of $1/c^{5+p_1+p_2}$. Since we need two free indices, we need at least one of the multipole moments to be quadrupole or higher, meaning either $p_1\geq2$ or $p_2 \geq2$. The minimal value of the other multipole moment is then $0$. Thus, the smallest possible factor of $1/c$ coming from the 2PM particular solution is $1/c^7$ (or 1.5PN orders past the quadrupole formula) which is also confirmed by results in the literature.

Thus, \eqref{eq:farzone 1PN} is the full waveform at 1PN order and this result agrees with the literature, see for example \cite{poisson2014gravity}.

\subsection{Final result and radiation-reaction force} \label{sec:RRforce}
To summarize, we have that the near-zone metric to 2.5PN order is given by\footnote{The same 2.5PN metric could also have been arrived at by requiring that the $h_{\langle ij\rangle}$ components of the metric adds up to a near-zone retarded Green's function integral (meaning the cut-off independent part of the retarded Green's function integrated over the near zone). This is not surprising as we showed earlier that all the wave-zone integrals vanish to this order.}
\begin{align}
    g_{tt}^{\mathcal{N}} =& -c^2 + 2U - \frac{1}{c^2} \left( 2\tau^{(4)}_t + U^2\right) - \frac{1}{c^4} \left( 2\tau^{(6)}_t - 2U \tau^{(4)}_t\right) - \frac{2}{c^5} \tau^{(7)}_t+  \mathcal{O}(c^{-6})\,,
    \\
    g_{it}^{\mathcal{N}}=& - \frac{1}{c^2} \tau^{(4)}_i - \frac{1}{c^4} \left( \tau^{(6)}_i - U \tau^{(4)}_i \right) +  \mathcal{O}(c^{-6}) \,,
    \\
    g_{ij}^{\mathcal{N}} =& \delta_{ij} + \frac{2}{c^2}U \delta_{ij} + \frac{1}{c^4} h^{(4)}_{ij} + \frac{1}{c^5} h^{(5)}_{ij} + \mathcal{O}(c^{-6})\,,
\end{align}
where
\begin{align}
    \tau_t^{(4)} =& \frac{1}{2}U^2 + \frac{3}{2} \ddot X -\psi, \label{eq:finalresult1}
    \\
    \tau^{(4)}_i =& 4 U^i + 2 \partial_i \dot{X} \,, \\
    \tau_t^{(6)} =& - \frac{1}{4} U^3 + \frac{1}{2} U \psi + \frac{1}{4} U \ddot X  + \frac{1}{4} U \varphi+ P[16\partial_{[i}U_{j]} \partial_i U_j] - P[4 \dot U^i \partial_i U] - 7 P[U \ddot U] \nonumber
    \\
    & - \frac{9}{2} P[\partial_t U \partial_t U]  + P[h^{(4)}_{\langle ij \rangle} \partial_i \partial_j U]  +\frac{3}{4} \partial_t^2  Y^{\{0\}}\left[4 \pi G\left( E_{(\sm 2)} (2 v^2+ 5U) + 2E_{(0)}  \right)\right] \nonumber
    \\
    &-P\left[ 4\pi G E_{(\sm 2)} \left(\frac{15}{2}Uv^2 +\frac{3}{2}  U^2 + \frac{7}{4} \ddot X +  4 v^i v_{(2)}^i - \frac{1}{2}\psi + \frac{5}{4}\varphi \right)\right] \nonumber
    \\
    &-P \left[ 4\pi G \left( E_{(2)} + 3P_{(2)} + 2v^2(E_{(0)} +P_{(0)}) + 2UE_{(0)} + \frac{9}{2}U P_{(0)} \right)\right]\,,
    \\
    \tau^{(6)}_i =&  P\Big[16 \pi G\left(E_{(0)}+P_{(0)}\right)v^i+  16 \pi GE_{(\sm2)} \left(v_{(2)}^i + 3 U v^i + \frac{1}{2}v^2 v^i -2U^i\right)\Big] \nonumber
    \\
    &+4U U^i - 2U\partial_i \dot X +  \partial_t \partial_i Y^{\{0\}}\left[4 \pi G\left( E_{(\sm 2)} (2 v^2+ 5U) + 2E_{(0)}  \right)\right] \nonumber
    \\
    & - 14 P[U \partial_i \partial_t U] -2 P[\partial_i U \partial_t U]  +16 P[\partial_k U \partial_i U^k] -2 \partial_iP[\tau_k^{(4)}\partial_k U] \,,
    \\
    h_{ij}^{(4)} =& P[4\pi G (4E_{(\sm 2)} (v^i v^j + U \delta_{ij}) + 2(E_{(0)} - P_{(0)}) \delta_{ij})]  \nonumber
     \\
     &+ \frac{1}{2}\partial_{ ij} Y^{\{0\}} [4 \pi G (E_{(\sm 2)} (2v^2-U) + 6P_{(0)})]+ \frac{1}{12} \partial_{ ij }  Y^{\{1\}}[4\pi G \ddot{E}_{(\sm 2)}] \nonumber \\
     &+ 4 \partial_{(i} \dot X_{j)} - P[U \partial_{ij} U]+ 3 P[\partial_{i} U \partial_{j} U]   + \delta_{ij}(2U^2 + \ddot X)\,,
     \\
     \tau^{(7)}_t =& - P[4 \pi G E_{(3)}]+\frac{2G}{5} \dddot{\mathcal{I}}_{\langle ij \rangle}^{(0)} \partial_{ij} X\,, \\
     h^{(5)}_{\langle ij\rangle} = &  -\frac{4G}{5} \dddot{\mathcal{I}}_{\langle ij \rangle}^{(0)} (t)\,. \label{eq:finalresult5}
\end{align}

Additionally, we find the following expression for the far-zone metric up to and including the 1PN correction to the quadrupole formula
\begin{align}
    g_{\langle ij\rangle}(\text{TT}) = &\frac{2G}{c^4r} (TT)_{ij}{}{}^{kl}\bigg[ \ddot{\mathcal{I}}_{\langle kl \rangle}^{(0)} + \frac{1}{3 c} \left( \dddot{\mathcal{I}}_{\langle klp \rangle}^{(0)} +2 \epsilon_{mpk} \ddot{\mathcal{J}}_{\langle ml \rangle}^{(0)}+ 2 \epsilon_{mpl} \ddot{\mathcal{J}}_{\langle mk \rangle}^{(0)}\right) n^p    \nonumber
    \\
    &+ \frac{1}{c^2} \left( \ddot{\mathcal{I}}_{\langle kl\rangle}^{(2)} + \frac{1}{84} \partial_u^4{\mathcal{I}}_{qq\langle kl \rangle}^{(0)} + \frac{8}{3} \ddot{\mathcal{P}}_{qq \langle kl \rangle}^{(0)}+ \frac{1}{6} \epsilon_{mn\langle k} \dddot{\mathcal{J}}^{(0)}_{|mn|l\rangle}\,\right) \nonumber
 \\
    &+ \frac{1}{c^2}\left(\frac{1}{12} \partial_u^4 \mathcal{I}_{\langle klpq \rangle}^{(0)} + \frac{1}{4}\epsilon_{mpk} \dddot{\mathcal{J}}_{\langle ml q\rangle}^{(0)}+ \frac{1}{4} \epsilon_{mpl} \dddot{\mathcal{J}}_{\langle mk q\rangle}^{(0)} \right)n^{\langle pq \rangle} \bigg] \nonumber
 \\
 &+ \mathcal{O}(c^{-7}, r^{-2}), \label{eq:farZone}
\end{align}
where every multipole moment above is a function of retarded time $u=t-r/c$.

We have thus achieved the goal of computing the near-zone metric to 2.5PN order. The reason we chose the 2.5PN metric as our benchmark is that this is the first order at which radiation-reaction forces appear in the near-zone fluid equations. Radiation-reaction forces are dissipative forces acting on the near-zone matter source as a result of the energy radiated away by gravitational waves. Since this is central to the problem of radiating source, we will use the rest of this subsection to expand on the topic and focus on how it works in our framework. However, the physics is well-known and so we will keep our review relatively brief. For a more in depth review of the topic see for example \cite{poisson2014gravity,Blanchet2014,Maggiore:2007ulw}.

The spatial component of \eqref{eq:CurrentConservation} can be written as
\begin{align}
    E \frac{DU^i}{Dt} = f^i_{(0)} + \frac{1}{c^2}f^i_{(2)} +  \frac{1}{c^4}f^i_{(4)} + \frac{1}{c^5} (f^i_{(5)}[c]+f^i_{(5)}[rr]) + \mathcal{O}(c^{-6})\,, \label{eq:EulerCorrections}
\end{align}
where $E$ and $U^i$ are the unexpanded (in $1/c$) fluid energy and three-velocity. Furthermore, $\frac{D}{Dt} = \partial_t + U^i \partial_i$ is the material derivative. We keep the left-hand side unexpanded, or rather one could think of it as a shorthand for the formal expansion, in order to avoid a proliferation of terms that might obscure the definition of the force densities. This also makes it easier to compare with the literature which in most cases do not explicitly expand the fluid variables in $1/c$. To leading order in the $1/c$-expansion, equation \eqref{eq:EulerCorrections} is simply the Euler equations. Specifically, $f_{(0)}^i = E_{(\sm 2)}\partial_i U -\partial_i P_{(0)}$. The higher order forces can be calculated from the $1/c$-expansion of \eqref{eq:CurrentConservation}. Calculating $f_{(n)}^i$ requires knowledge of the metric up to $\frac{n}{2}$PN order.

It can be shown that all the forces up to and including $f_{(4)}^i$ are conservative. Meanwhile, $f^i_{(5)}[rr]$ is the first dissipative force that breaks the time reversal symmetry of equation \eqref{eq:EulerCorrections}. $f^i_{(5)}[c]$, on the other hand, is the conservative piece of the 2.5PN force term but one has to be careful when comparing with the literature as this term only comes about due to the explicit expansion of the fluid variables in $1/c$ \footnote{As mentioned earlier, in the majority of the post-Newtonian literature the fluid variables are not explicitly expanded in $1/c$. In this case, $f^i_{(5)}[c]$ is contained within the leading order force term. To be precise, let us compare with the convention used in \cite{poisson2014gravity}. The leading order force term of \cite{poisson2014gravity} written in the notation of this paper is (up to factors of $\sqrt{-g}$ and $U^t$ that we will ignore here as it is inconsequential to the wider point)
\begin{equation}
    \tilde f_{(0)}^i =E \partial_iU[E]-\partial_i P\,,
\end{equation}
where $U[E]$ means that we take the definition of $U$ in \eqref{eq:NewPot} and exchange $E_{(\sm 2)}$ with $E$. If we now perform an explicit $1/c$-expansion of the fluid variables in this force term then we get contributions at every non-trivial order and it captures the full $f_{(5)}^i[c]$
\begin{equation}
    \tilde f_{(0)}^i = f_{(0)}^i + \cdots + f_{(5)}^i[c] + \mathcal{O}(c^{-6})\, .
\end{equation}}. So, without an explicit $1/c$--expansion of the fluid variables themselves, one would say that $f^i_{(5)}$ is purely dissipative. In harmonic gauge $f^i_{(5)}[rr]$ is given by 
\begin{align}
    f^i_{(5)}[rr]=&  2GE_{(\sm 2)} \dddot{\mathcal{I}}_{ik} \partial_k U- GE_{(\sm 2)} \dddot{\mathcal{I}}_{kl} \partial_{ikl} X  + \frac{4}{3} GE_{(\sm 2)} \dddot{\mathcal{I}}_{kk}\partial_iU -2 G\dddot{\mathcal{I}}_{ik}\partial_k P_{(0)}\nonumber
    \\
    & - \frac{2}{3}G \dddot{\mathcal{I}}_{kk} \partial_i P_{(0)} +2 GE_{(\sm 2)} \partial_t^4 \mathcal{I}_{ik}v^k + \frac{3G}{5} E_{(\sm 2)} \partial_t^5 \mathcal{I}_{ik} x^k - \frac{G}{5} E_{(\sm 2)} \partial_t^5 \mathcal{I}_{kk} x^i \nonumber
    \\
    &- \frac{2G}{15} E_{(\sm 2)} \partial_t^5 \mathcal{I}_{ikk} - \frac{2G}{3} \epsilon_{imn} E_{(\sm 2)} \partial_t^4 \mathcal{J}_{mn}\,. \label{eq:rrHar}
\end{align}
This is constructed from the 2.5PN metric where many of the crucial pieces were determined through matching with the exterior zone. This points to the direct connection between the gravitational radiation in the exterior zone and the dissipative force in the near zone. It is this interplay between near zone and exterior zone that makes the 2.5PN order (in the metric) so significant and why it serves as a non-trivial check of the framework.

Finally, it should be mentioned that the connection between the radiation-reaction force and the quadrupole formula can be made precise. To do this, one needs to have a notion of energy flux. For this we turn to the conserved current constructed using the Landau-Lifshitz energy momentum pseudo-tensor
\begin{equation}\label{eq:New_EM}
    P^\nu=\int_{V}d^3x (-g)(T^{0\nu}+T^{0\nu}_{\text{LL}})\,,
\end{equation}
where we integrate over some volume $V$. We can now compute the time derivative of the energy, $\mathcal{E}= P^0$. We choose the volume $V$ to be a sphere of constant radius $R$ and we take $R\gg\lambda_c$. Using Stokes’
theorem and the expression for the far-zone metric found in \eqref{eq:farZone} we get
\begin{align}
    \frac{d\mathcal{E}}{dt} = - \frac{G}{5c^5} \dddot{\mathcal{I}}_{\langle kl \rangle}(u) \dddot{\mathcal{I}}_{\langle kl \rangle}(u) + \mathcal{O}(c^{-6},R^{-1})\,.
\end{align}

Instead of using Stokes' theorem, one can also simply evaluate the time derivative of the integrand of the bulk integral which leads to 
\begin{align}
    \frac{d \mathcal{E}}{dt} = \frac{1}{c^5}\int  v^k f_k^{(5)}[rr] d^3x +...+ \mathcal{O}(c^{-6}, R^{-1}) \,. \label{eq:NZbulkcont}
\end{align}
where the first term corresponds to the work done on the matter source by the radiation-reaction force. The $\cdots$ refers to other non-vanishing contributions from the bulk integral. However, it can be shown when working with a system where the Newtonian dynamics are periodic (like the two body problem) or when the system begins and ends in a static state, that the $\cdots$ terms vanish under time averaging of the system \cite{poisson2014gravity}, such that
\begin{align}
    \frac{1}{c^5}\int \langle v^k f_k^{(5)}[rr] \rangle d^3x = - \frac{G}{5c^5}\langle \dddot{\mathcal{I}}_{\langle kl \rangle} \dddot{\mathcal{I}}_{\langle kl \rangle}\rangle + \mathcal{O}(c^{-6})\,, \label{eq:rrquad}
\end{align}
where large $\langle \cdot \rangle$ denotes time averaging. Thus, equation \eqref{eq:rrquad} directly links the dissipative force in the near-zone matter source with the energy flux in the far zone.

Finally, we can compute the radiation-reaction force in transverse gauge. Using \eqref{eq:finalresult1}--\eqref{eq:finalresult5} we compute the 2.5PN correction to the fluid equation in \eqref{eq:CurrentConservation} and find that 
\begin{align}
     f^i_{(5)}[rr] = - \frac{2G}{5} \left( E_{(\sm 2)} \dddot{\mathcal{I}}_{\langle kl\rangle} \partial_{ikl} X - 2 \dddot{\mathcal{I}}_{\langle ik\rangle} (E_{(\sm 2)}\partial_k U - \partial_k P_{(0)}) - 2 E_{(\sm 2)}\ddddot{\mathcal{I}}_{\langle ik\rangle} v^k\right)\,.
 \end{align}
 This is again in agreement with the expression found in the Schäfer radiation-reaction gauge \cite{Schaefer:1983hv,SCHAFER198581,Blanchet:1989fg}. We see that compared to the radiation-reaction force in harmonic gauge \eqref{eq:rrHar} the expression in transverse gauge is a lot simpler.

\section{Discussion}

\label{sec:Outlook}
We conclude this paper by discussing potential future directions associated with this line of research. The most natural next step is to push our framework to higher orders. For this one would have to develop code (for example in Mathematica) in order to produce higher order calculations. All the calculations in this paper have been done by hand but this becomes less feasible beyond 2.5PN order. In addition, one would also have to expand the analysis of the particular solutions in the MPM expansion to higher $G$ orders which will include $\log r$ terms that are not present in the $G^2$ source.  

As mentioned earlier, one of the main points of this work is to provide a framework from which to explore and compare different gauge choices for the post-Newtonian expansion. In this paper we have made the case for the transverse gauge as a potential alternative. However, this is just one example and with this framework one can try to engineer gauge choices to simplify different aspects of the calculation. For example, it would be particularly advantageous to work in a gauge for which the far-zone metric is automatically expressed in radiative coordinates or alternatively in Bondi--Sachs or Newman--Unti gauge. 
The goal of such gauge choices would be to find an efficient way of computing waveforms, Bondi mass and angular momentum aspects, and BMS charges for this class of solutions.

Another generalisation of our framework would be to make it fully covariant. Instead of fixing the leading gauge to get Newtonian gravity one could keep full gauge freedom. In this case, we would get Newton-Cartan gravity at leading order and the subleading PN orders would then be described by a post-Newton-Cartan expansion. This comes at a computational cost, though. For example, partial derivatives would then be replaced by covariant derivatives. The benefit of such an approach is that this expansion can be done off shell \cite{Hartong:2022lsy}. It would be interesting to use this approach to define conserved charges directly in a PN framework and to compare this with the Hamiltonian approach \cite{Schafer:2018jfw}.

The PN expansion is usually studied in the  case of a compact matter source, as has been the case in this paper. However, PN gravity is also used in the study of quantum theory on curved backgrounds \cite{dimopoulos2007testing, zych2011quantum, zych2012general, Pikovski:2013qwa, zych2016general,Hartong:2023yxo}  and in this case non-compact matter sources, like scalar fields and EM radiation, play an important role. Hence, it could be useful to expand our framework to non-compact sources. This would of course still require some separation of scales in order to make use of the usual method of matched asymptotic expansions\footnote{Furthermore, one would need to assume some rapid decay of the matter source to some stationary solution when going to the past.}.

Another interesting prospect is to expand around a non-flat background solution such as the Schwarzschild geometry. What we have in mind here is the following. 
If we consider the $1/c^2$ expansion of the action of GR and we consider the term at order $c^2$ we obtain a theory that is called non-relativistic gravity \cite{Hansen:2019pkl,Hansen:2020wqw}. When coupling this theory to matter we either end up with Newton-Cartan gravity for which we have a closed clock form, $d\tau =0$ (absolute time) or we land on a sector of non-relativistic gravity for which 
$d\tau\neq 0$ (but such that $\tau\wedge d\tau=0$). This latter sector allows for gravitational time dilation effects and more generally for curved Newton--Cartan solutions. Among the latter are certain $1/c^2$ approximations of spacetimes such as Schwarschild or Kerr which give rise to curved Newton--Cartan geometries \cite{VandenBleeken:2017rij,Hansen:2019pkl,Hansen:2019vqf,VandenBleeken:2019gqa,HHO,Ergen:2020yop,Hartong:2023yxo,Hansen:2020wqw,Musaeus:2023oyp,Hartong:2024lqb}. These geometries can be viewed as Newton--Cartan approximations that are valid outside the event horizon of the relativistic black hole spacetime. We stress that these are not ordinary Newtonian regimes and in some sense a clear physical interpretation of exactly what regime of GR these approximations probe is still lacking. However, it has been shown that they can reproduce the same geodesics for bound orbits that we know from the full relativistic Schwarzschild geometry \cite{Hansen:2019vqf}. The idea would then be to use these curved Newton--Cartan solutions as an alternative starting point to setup an approximation scheme that gets matched to a $G$ expansion around, say Schwarzschild, in the sense of a matched asymptotic expansion.

\addcontentsline{toc}{section}{Acknowledgements}
\section*{Acknowledgements}

We are grateful to Troels Harmark and Donal O'Connell for comments and discussions in relation to JM's PhD thesis which included an earlier version of the work presented in this paper. 

JM was supported by the Carlsberg Foundation, grant CF24-1716. JM also acknowledges support from the University of Edinburgh where the majority of this work was conducted. The work of JH was
supported by the Royal Society URF Renewal grant URF\textbackslash R\textbackslash 221038.

\textit{AI usage:} The ideas, calculations and early drafts of this manuscript were developed entirely by the authors without any AI assistance. Claude (Opus 5.5) was used after a first complete draft of the paper was written to check calculations and identify typos in equations. All corrections suggested by AI were independently verified by the authors before being incorporated into the manuscript.

\appendix
\section{Properties of symmetric trace-free tensors} \label{app:propsSTF}
Here we collect some formulas used extensively throughout the paper.

All tensors in this appendix are defined on $\mathbb{R}^3$. A rank $l$ tensor is denoted $T_{i_1\cdots i_l}$ where $i_k=1,2,3$ for each $k=1,\ldots,l$. We define the totally symmetric part as follows
\begin{equation}
    T_{(i_1\cdots i_l)}=\frac{1}{l!}\left(T_{i_1\cdots i_l}+\text{permutations}\right)\,.
\end{equation}
The trace-free part of $T_{(i_1\cdots i_l)}$ is denoted by $T_{\langle i_1\cdots i_l\rangle}$.

A totally symmetric rank $l$ tensor $S_{i_1\cdots i_l}$ has $\binom{l+2}{l}$ independent components. If we set the trace over the first pair of indices equal to zero, i.e. $S_{jji_3\cdots i_l}=0$ then by virtue of the fact that $S_{i_1\cdots i_l}$ is totally symmetric it follows that $S_{i_1\cdots i_l}$ is symmetric trace-free (STF). This means that a rank $l\ge 2$ STF tensor in 3 dimensions has $\binom{l+2}{l}-\binom{l}{l-2}=2l+1$ free components. This agrees with the dimension of the space of spherical harmonics of fixed $l$.

Let us define the following STF tensor
\begin{equation}\label{eq:hatn}
    \hat n^{i_1\cdots i_l}=n^{\langle i_1}\cdots n^{i_l\rangle}\,.
\end{equation}
In terms of the multi-index $L$ we can write this also as
\begin{equation}
    \hat n^L=n^{\langle L\rangle}\,.
\end{equation}
The primary purpose of this object is to avoid nested angle brackets.
Two useful identities from which other identities can be derived are
\begin{eqnarray}
    n^{\langle i_1}\hat n^{i_2\cdots i_l\rangle} & = & \hat n^{i_1\cdots i_l}\,,\label{eq:STFid1}\\
    n^{i_1}\hat n^{i_1 i_2\cdots i_l} & = & \frac{l}{2l-1}\hat n^{i_2\cdots i_l}\,.\label{eq:STFid2}
\end{eqnarray}
We can use these two relations to show that\footnote{One way to prove this is to say that on general grounds we must have
\begin{equation}\label{eq:nhatn}
    \hat n^{i_1\cdots i_l}=n^{i_1}\hat n^{i_2\cdots i_l}-a_l\delta^{i_1\langle i_2}\hat n^{i_3\cdots i_l\rangle}\,.
\end{equation}
We can determine $a_l$ by contracting this with $n^{i_1}$ and using \eqref{eq:STFid1} and \eqref{eq:STFid2}.}
\begin{equation}\label{eq:vectortimesSTF}
    \hat n^{i_1\cdots i_l}=n^{i_1}\hat n^{i_2\cdots i_l}-\frac{l-1}{2l-1}\delta^{i_1\langle i_2}\hat n^{i_3\cdots i_l\rangle}\,.
\end{equation}
The left-hand side is manifestly STF with respect to $i_1$ to $i_l$. The right-hand side is manifestly STF with respect to $i_2$ to $i_l$. The identity makes manifest the role of the $i_1$ index. We can also read it as a decomposition of $n^{i_1}\hat n^{i_2\cdots i_l}$ in terms of STF tensors.

We have the following symmetrisation identity
\begin{equation}
    (l+1)\delta^{j(i}\hat n^{i_1\cdots i_l)}=\delta^{ji}\hat n^{i_1\cdots i_l}+l\delta^{j(i_1}\hat n^{i_2\cdots i_l)i}\,.
\end{equation}
To turn this into an STF identity we write instead
\begin{equation}\label{eq:deltaSTFdecomposition}
    (l+1)\delta^{j\langle i}\hat n^{i_1\cdots i_l\rangle}=\delta^{ji}\hat n^{i_1\cdots i_l}+l\delta^{j\langle i_1}\hat n^{i_2\cdots i_l\rangle i}+c_l\delta^{i\langle i_1}\hat n^{i_2\cdots i_l\rangle j}\,,
\end{equation}
where $c_l$ is yet to be determined. 
The right-hand side is manifestly STF with respect to $i_1,\ldots, i_l$. It can be argued that the first two terms must have the same coefficients as in the symmetrisation identity. The term proportional to $c_l$ has been added to make the right-hand side traceless with respect to $\delta^{ii_1}$. Once this has been achieved it is traceless with respect to all other contractions. We can determine $c_l$ by contracting the equation with $n^in^j$ and using \eqref{eq:STFid1} and \eqref{eq:STFid2} which leads to
\begin{equation}
    c_l=-\frac{2l}{2l+1}\,.
\end{equation}

On $\mathbb{R}^3\backslash\{0\}$ we have the following useful identity
\begin{align}
    \partial_L \left(\frac{1}{r}\right) = (-)^l (2l-1)!! \frac{n^{\langle L \rangle} }{r^{l+1}} \,,\label{eq:d1/r}
\end{align}
where we used the notation $n^{\langle L\rangle} = n^{\langle i_1}\cdots n^{i_l \rangle}$. This can be proven by induction.  The left-hand side is STF because $\partial^2 r^{-1}=0$ on $\mathbb{R}^3\backslash\{0\}$. 
Using this we also find
\begin{align}
    x^i \partial_i \partial_L \left(\frac{I_{L}}{r}\right) = -(l+1) \partial_L \left(\frac{I_{L}}{r}\right)\,.\label{eq:dilatationeigenfunction}
\end{align}

\section{Exterior-zone homogeneous solutions}
This is the accompanying appendix to section \ref{sec:PM} that includes details of certain calculations that were too long to include in the main text. Section \ref{app:instanthomog} includes details for the derivation of \eqref{eq:Miintermed} and \eqref{eq:M0intermed}. Section \ref{App:hom2} gives details for the derivation of \eqref{eq:hijParticular}. Finally, section \ref{sec:Transverse and traceless solution to free wave equation} derives the STF decomposition of a transverse traceless tensor that solves the free wave equation.

\subsection{Poisson equations}\label{app:instanthomog}
Here we give the full derivation of \eqref{eq:Miintermed} and \eqref{eq:M0intermed} starting from \eqref{eq:DecomposeHi,L}.
We start by inserting \eqref{eq:DecomposeHi,L} into \eqref{eq:Ti,L} which leads to
\begin{align}
H_i = \sum_{l=0}^\infty \frac{(-)^l}{l!} \left[ \partial_L \left( \frac{\mathcal{S}_{iL}(t)}{r} \right) -\frac{1}{l+1} \partial_{iL} \left( \frac{\mathcal{T}_{L}(t)}{r} \right)+\frac{1}{l+1}\epsilon_{ikm} \partial_{kL} \left( \frac{\mathcal{A}_{mL}(t)}{r}\right) \right]\,,\label{eq:Hi1} 
\end{align}
where $\partial_{iL}=\partial_i\partial_L$. We can equivalently write
\begin{equation}\label{eq:Hi2}
    H_i=\sum_{l=0}^\infty \frac{(-)^l}{l!} \partial_L \left( \frac{\mathcal{S}_{iL}(t)}{r} \right)+\partial_i T+\varepsilon_{ikm}\partial_k A_m\,,
\end{equation}
where $T$ and $A_k$ are both harmonic functions given by
\begin{eqnarray}
    T & = & \sum_{l=0}^\infty \frac{(-)^{l+1}}{(l+1)!} \partial_{L} \left( \frac{\mathcal{T}_{L}(t)}{r} \right)\,,\\
    A_m & = & -\sum_{l=0}^\infty \frac{(-)^{l+1}}{(l+1)!}  \partial_{L} \left( \frac{\mathcal{A}_{mL}(t)}{r}\right)\,.\label{eq:expAm}
\end{eqnarray}

The harmonic function $A_m$ also obeys the property that
\begin{equation}
    \varepsilon_{ijk}x^i\partial_j A_k=0\,,
\end{equation}
which follows from the fact that
\begin{equation}\label{eq:idencalA_L}
    \epsilon_{ikm}x^i \partial_{kL} \left( \frac{\mathcal{A}_{mL}(t)}{r}\right)=0\,,
\end{equation}
where we used \eqref{eq:d1/r}. Conversely, if we demand that $A_m$ is harmonic and obeys \eqref{eq:idencalA_L} then $\varepsilon_{ikm}\partial_k A_m$ can be expanded as done above in \eqref{eq:Hi1} and \eqref{eq:Hi2}.

Taking the divergence of $H_i$ we find
\begin{align}\label{eq:divHi}
\partial_i H_i = \sum_{l=0}^\infty \frac{(-)^l}{l!}  \partial_{iL} \left( \frac{\mathcal{S}_{iL}(t)}{r} \right)=\sum_{l=1}^\infty \frac{(-)^{l-1}}{(l-1)!}  \partial_{L} \left( \frac{\mathcal{S}_{L}(t)}{r} \right)\,,
\end{align}
which should be equal to the right-hand side of \eqref{eq:condition_H^i}, i.e. $-\partial_0 H-\frac{1}{3}x^i\partial_i\partial_0 H$. In order to compute the multipole expansion of said expression we use \eqref{eq:dilatationeigenfunction} and split the sum into an $l=0$ term and a sum over $l\ge 1$. This leads to
\begin{eqnarray}\label{eq:dot G}
\dot {\mathcal{H}} & = & 0\,,\\
\mathcal{S}_L & = & \frac{1}{c}\frac{2-l}{3l}\dot {\mathcal{H}}_L \quad\text{for $l\ge 1$}  \,.
\end{eqnarray}
Note that $\partial_0=c^{-1}\partial_t$ and the dot denotes a derivative with respect to $t$.
The latter equations implies that we have
\begin{equation}
    \mathcal{S}_{iL} = \frac{1}{c}\frac{1-l}{3(l+1)}\dot {\mathcal{H}}_{iL} \quad\text{for $l\ge 0$} \,.
\end{equation}
Hence, we find that
\begin{align}
    H_i =  -\frac{1}{3c}\sum_{l=0}^\infty \frac{(-)^{l}}{l!} \frac{l-1}{l+1} \partial_L \left( \frac{\dot {\mathcal{H}}_{iL}}{r}\right) +H_i(T)\,,
\end{align}
where $H_i(T)$ is both harmonic and transverse and thus given by \eqref{eq:Hi1} with $S_{iL}=0$, i.e.
\begin{equation}
    H_i(T)=\partial_i T+\varepsilon_{ijk}\partial_j A_k=\sum_{l=0}^\infty\frac{(-1)^{l+1}}{(l+1)!}\left[ \partial_{iL} \left( \frac{\mathcal{T}_{L}(t)}{r} \right)-\epsilon_{ikm} \partial_{kL} \left( \frac{\mathcal{A}_{mL}(t)}{r}\right)\right]\,.
\end{equation}

To expand $M_i(T)=H_i+\frac{1}{3}x^i\partial_0 H$ in STF tensors we rewrite $\frac{1}{3}x^i\partial_0 H$ as follows. First we observe that 
\begin{eqnarray}
    \frac{1}{3}x^i\partial_0 H & = & \frac{1}{3c}\sum_{l=1}^\infty\frac{(2l-1)!!}{l!}r^{-l}\dot {\mathcal{H}}_L n^i n^{\langle L\rangle}\,,
\end{eqnarray}
where we used \eqref{eq:d1/r}. Next we split the sum over $l$ into an $l=1$ term and a sum over $l\ge 2$ and use the identity \eqref{eq:nhatn} to decompose $n^i n^{\langle j_1\cdots j_l\rangle}$ into STF tensors. As explained in appendix \ref{app:propsSTF} we use the notation $n^{L} = n^{ k_1} n^{k_2} \cdots n^{k_l }$ as well as $\hat n^{L} = n^{\langle k_1} n^{k_2} \cdots n^{k_l \rangle}$. The latter is to be able to symmetrise over indices where some of the indices are already part of an STF combination (to avoid double angle brackets).
This leads to 
\begin{align}
    \frac{1}{3}x^i\partial_0 H =  -\frac{r^2}{3c}\sum_{l=1}^\infty \frac{(-1)^{l}}{l!}\frac{1}{2l+1}\partial_{iL}\left(\frac{\dot {\mathcal{H}}_L}{r}\right)+\frac{1}{3c}\sum_{l=0}^\infty\frac{(-1)^{l}}{l!}\frac{2l+1}{2l+3}\partial_L\left(\frac{\dot {\mathcal{H}}_{iL}}{r}\right)\,,
\end{align}
after rearranging the sums. Using \eqref{eq:Mi} it follows that $M_i(T)$ is given by
\begin{eqnarray}
    M_i(T) &=& \frac{1}{c} \sum_{l=0}^\infty \frac{(-)^l}{l!} v_l \partial_L \left( \frac{\dot {\mathcal{H}}_{iL}}{r}\right) - \frac{r^2}{3c} \sum_{l=1}^\infty \frac{(-)^l}{l!} \frac{1}{2l+1} \partial_{iL} \left( \frac{\dot {\mathcal{H}}_{L}(t)}{r} \right)  \nonumber
    \\
   && +\partial_i T+\varepsilon_{ijk}\partial_j A_k\,,
\end{eqnarray}
where
\begin{align}
    v_l = \frac{2}{3} \frac{(l+2)}{(2l+3)(l+1)}\,. \label{eq:vldefinition}
\end{align}

Next we consider $M_0$ in \eqref{eq:M0}. We first compute
\begin{eqnarray}
    -\frac{1}{2}x^i\partial_0 H_i & = & \frac{1}{6c^2}\sum_{l=0}^\infty\frac{(-1)^l}{l!}\frac{l-1}{l+1}x^i\partial_L\left(\frac{\ddot {\mathcal{H}}_{iL}}{r}\right)-\frac{1}{2}x^i\partial_i\partial_0 T\,,
\end{eqnarray}
where we used \eqref{eq:Hi2} and \eqref{eq:idencalA_L}. Using \eqref{eq:d1/r} we can show
\begin{equation}
    \sum_{l=0}^\infty\frac{(-1)^l}{l!}\frac{l-1}{l+1}x^i\partial_L\left(\frac{\ddot {\mathcal{H}}_{iL}}{r}\right)=-n^i\ddot {\mathcal{H}}_i+r^2\sum_{l=3}^\infty\frac{(-1)^l}{l!}\frac{l-2}{2l-1}\partial_L\left(\frac{\ddot {\mathcal{H}}_L}{r}\right)\,.
\end{equation}
It follows that 
\begin{align}
    - \frac{r^2}{12} \partial_0^2 H - \frac{x^i}{2} \partial_0 H_i = & - \frac{r^2}{12c^2} \sum_{l=0}^\infty \frac{(-)^l}{l!} \partial_{L} \left( \frac{\ddot {\mathcal{H}}_L(t) }{r}\right) -\frac{1}{6c^2}n^i\ddot {\mathcal{H}}_i\nonumber\\
    &+\frac{r^2}{6c^2}\sum_{l=3}^\infty\frac{(-1)^l}{l!}\frac{l-2}{2l-1}\partial_L\left(\frac{\ddot {\mathcal{H}}_L}{r}\right)-\frac{1}{2}x^i\partial_i\partial_0 T\nonumber\\
     = & - \frac{r^2}{12c^2} \sum_{l=2}^\infty \frac{(-)^l}{l!} \partial_{L} \left( \frac{\ddot {\mathcal{H}}_L(t) }{r}\right) -\frac{1}{4c^2}n^i\ddot {\mathcal{H}}_i\nonumber\\
    &+\frac{r^2}{6c^2}\sum_{l=2}^\infty\frac{(-1)^l}{l!}\frac{l-2}{2l-1}\partial_L\left(\frac{\ddot {\mathcal{H}}_L}{r}\right)-\frac{1}{2}x^i\partial_i\partial_0 T\,,
\end{align}
where in the second equality we used that $\dot{\mathcal{H}} =0$, split off the $l=0,1$ terms from the first sum and lowered the sum on the second to $l=2$ which can be done trivially because of the $l-2$ factor. In order for this to decay to zero for large $r$ we need that 
\begin{equation}
 \ddot{\mathcal{H}}_i=0\,.   
\end{equation}
\begingroup \allowdisplaybreaks
Continuing like this, we can write 
\begin{eqnarray}
    M_0=\tilde{H}- \frac{r^2}{12} \partial_0^2 H - \frac{x^i}{2} \partial_0 H_i & = & -\frac{r^2}{4c^2}\sum_{l=2}^\infty\frac{(-1)^l}{l!}\frac{1}{2l-1}\partial_L\left(\frac{\ddot {\mathcal{H}}_L}{r}\right)\nonumber\\
    &&+\tilde H-\frac{1}{2}x^i\partial_i\partial_0 T\,.
\end{eqnarray}\label{App:hom1}
To summarise, we have thus found that
\begin{align}
    H =&\sum_{l=0}^\infty \frac{(-)^l}{l!} \partial_{L} \left( \frac{{\mathcal{H}}_L(t) }{r} \right)\,,
    \\
    M_i(T) =& \frac{1}{c} \sum_{l=0}^\infty \frac{(-)^l}{l!} v_l \partial_L \left( \frac{\dot {\mathcal{H}}_{iL}}{r}\right) - \frac{r^2}{3c} \sum_{l=1}^\infty \frac{(-)^l}{l!} \frac{1}{2l+1} \partial_{iL} \left( \frac{\dot {\mathcal{H}}_{L}(t)}{r} \right)  \nonumber
    \\
   &+\partial_i T+\varepsilon_{ijk}\partial_j A_k\, ,
   \\
    M_0 =& - \frac{r^2}{4c^2} \sum_{l=2}^\infty \frac{(-)^l}{l!} \frac{1}{2l-1} \partial_L \left( \frac{\ddot {\mathcal{H}}_L(t)}{r}\right)+\tilde H-\frac{1}{2}x^i\partial_i\partial_0 T\,,
\end{align}
where $T, \tilde H, A_k$ are all harmonic functions with the latter obeying $\varepsilon_{ijk}x^i\partial_j A_k=0$. 
\endgroup

If we use the identities
\begin{eqnarray}
    \mathcal{H}_L r^2\partial_L r^{-1} & = & -(2l-1)\mathcal{H}_L\partial_Lr\,,\label{eq:partialrid1}\\
    x^i\partial_{jL}r^{-1} & = & \partial_{ijL}r-(l+1)\delta_{i(j}\partial_{L)}r^{-1}\label{eq:partialrid2}
\end{eqnarray}
then we can write the solution as
\begin{align}
    H =&\sum_{l=0}^\infty \frac{(-1)^l}{l!} \partial_{L} \left( \frac{{\mathcal{H}}_L(t) }{r} \right)\,,
    \\
    M_i(T) =& -\frac{2}{3c} \sum_{l=0}^\infty \frac{(-1)^{l+1}}{(l+1)!}  \partial_L \left( \frac{\dot {\mathcal{H}}_{iL}}{r}\right)+\frac{1}{3c}\sum_{l=1}^\infty\frac{(-1)^l}{l!}\dot{\mathcal{H}}_L\partial_{iL}r  \nonumber
    \\
   &+\partial_i T+\varepsilon_{ijk}\partial_j A_k\, ,
   \\
    M_0 =&  \frac{1}{4c^2} \sum_{l=2}^\infty \frac{(-1)^l}{l!} \ddot {\mathcal{H}}_L(t) \partial_L r+\tilde H-\frac{1}{2}x^i\partial_i\partial_0 T\,,
\end{align}
This rewriting leads to simpler sum coefficients.

\subsection{The instantaneous part of \texorpdfstring{$h_{ij}(\text{TT})$}{hij(TT)}} \label{App:hom2}
Here we go through the derivation of \eqref{eq:hijParticular} which describes a particular solution to \eqref{eq:propsec}. We do this by rewriting the right-hand side as the $\square$ of some other function. Note that in this subsection we use the rescaled $T$ and $A_k$ as given in \eqref{eq:Hintermed}--\eqref{eq:AT} rather than how they are defined in section \ref{app:instanthomog}.

The right-hand side of \eqref{eq:propsec} can be written as
\begin{align}
    \partial_i \partial_0 M_j(T) + \partial_j \partial_0 M_i(T)  - 2 \partial_i \partial_j M_0 + \frac{1}{3} \delta_{ij} \partial_0^2 H-\frac{1}{3}\partial_{ij}H\,. 
\end{align} 
If we ignore the last term, this consists of terms involving $\ddot{\mathcal{H}}_L$, and terms involving the harmonic functions $T, \tilde H, A_m$. We focus on the former for now and define
\begin{align}
    \partial_0^2 \mathcal{F}_{ij} = \left(\partial_i \partial_0 M_j(T) + \partial_j \partial_0 M_i(T)  - 2 \partial_i \partial_j M_0 + \frac{1}{3} \delta_{ij} \partial_0^2 H\right)_{\text{$\mathcal{H}_L$ terms}}\,, \label{eq:defcalG}
\end{align} 
where on the right-hand side we set $T, \tilde H, A_m$ equal to zero. The goal will be to write the right-hand side in terms of STF tensors. Substituting \eqref{eq:Hintermed}--\eqref{eq:M0intermed} into the right-hand side of \eqref{eq:defcalG} leads to
\begin{eqnarray}
    \partial^2_0\mathcal{F}_{ij} & = & \frac{1}{c^2}\sum_{l=1}^\infty\frac{(-1)^l}{l!}v_l\left[\partial_{iL}\left(\frac{\ddot {\mathcal{H}}_{jL}}{r}\right)+\partial_{jL}\left(\frac{\ddot {\mathcal{H}}_{iL}}{r}\right)\right]\nonumber\\
    &&+\frac{r^2}{c^2}\sum_{l=2}^\infty\frac{(-1)^l}{l!}\left(-\frac{2}{3}\frac{1}{2l+1}+\frac{1}{2}\frac{1}{2l-1}\right)\partial_{ijL}\left(\frac{\ddot {\mathcal{H}}_L}{r}\right)\nonumber\\
    &&+\frac{1}{c^2}\delta_{ij}\sum_{l=2}^\infty\frac{(-1)^l}{l!}\left(\frac{1}{3}+\frac{1}{2l-1}\right)\partial_{L}\left(\frac{\ddot {\mathcal{H}}_L}{r}\right)\\
    &&+\frac{1}{c^2}\sum_{l=2}^\infty\frac{(-1)^l}{l!}\left(\frac{1}{2l-1}-\frac{2}{3}\frac{1}{2l+1}\right)\left[x^i\partial_{jL}\left(\frac{\ddot {\mathcal{H}}_L}{r}\right)+x^j\partial_{iL}\left(\frac{\ddot {\mathcal{H}}_L}{r}\right)\right]\,.\nonumber
\end{eqnarray}
In order to express this in terms of STF tensors we need to rewrite the last line. Using \eqref{eq:d1/r} we can show that 
\begin{eqnarray}
 x^i\partial_{jL}\left(\frac{\ddot {\mathcal{H}}_L}{r}\right) & = & (-1)^{l+1}(2l+1)!!r^{-l-1}\ddot {\mathcal{H}}_L n^L n^i n^j\nonumber\\
    &&+(-1)^l(2l-1)!!lr^{-l-1}\ddot {\mathcal{H}}_{jj_2\cdots j_l}n^i n^{j_2}\cdots n^{j_l}\,,\label{eq:xpartialG}
\end{eqnarray}
where we used that 
\begin{equation}
    \ddot {\mathcal{H}}_L\partial_j n^L=l\ddot {\mathcal{H}}_{j_1\cdots j_l}\left(\partial_j n^{j_1}\right)n^{j_2}\cdots n^{j_l}\,.
\end{equation}
The second line of \eqref{eq:xpartialG} can be expressed in terms of STF tensors using \eqref{eq:vectortimesSTF}. In order to rewrite the first line of \eqref{eq:xpartialG} we repeatedly use \eqref{eq:vectortimesSTF} as well as \eqref{eq:deltaSTFdecomposition}. Explicitly, using \eqref{eq:vectortimesSTF} twice leads to
\begin{align}
    \ddot {\mathcal{H}}_L n^L n^i n^j & = & \ddot {\mathcal{H}}_{j_1\cdots j_l}\left(\hat n^{ijj_1\cdots j_l}+\frac{l+1}{2l+3}\delta^{j\langle i}\hat n^{j_1\cdots j_l\rangle}\right)+\frac{l}{2l+1}\ddot {\mathcal{H}}_{ij_2\cdots j_l}n^j\hat n^{j_2\cdots j_l}\,.
\end{align}
Next we use \eqref{eq:deltaSTFdecomposition} as well as \eqref{eq:vectortimesSTF} to find
\begin{eqnarray}
    \ddot {\mathcal{H}}_L n^L n^i n^j & = & \ddot {\mathcal{H}}_L \hat n^{ijL}+\frac{1}{2l+3}\delta_{ij}\ddot {\mathcal{H}}_L n^L+\frac{l}{2l+3}\left[\ddot {\mathcal{H}}_{jj_2\cdots j_l}\hat n^{ij_2\cdots j_l}+\left(i\leftrightarrow j\right)\right]\nonumber\\
    &&+\frac{(l-1)l}{(2l-1)(2l+1)}\ddot {\mathcal{H}}_{ijj_3\cdots j_l}\hat n^{j_3\cdots j_l}\,.
\end{eqnarray}
Finally, using \eqref{eq:d1/r} again we end up with 
\begin{align}
x^i\partial_{jL}\left(\frac{\ddot {\mathcal{H}}_L}{r}\right)+x^j\partial_{iL}\left(\frac{\ddot {\mathcal{H}}_L}{r}\right)  = & -\frac{2}{2l+3}r^2\partial_{ijL}\left(\frac{\ddot {\mathcal{H}}_L}{r}\right)-2\frac{2l+1}{2l+3}\delta_{ij}\partial_L\left(\frac{\ddot {\mathcal{H}}_L}{r}\right)\nonumber\\
    &-\frac{l(2l-1)}{2l+3}\left(\partial_{jj_2\cdots j_l}\left(\frac{\ddot {\mathcal{H}}_{ij_2\cdots j_l}}{r}\right) +\left(i\leftrightarrow j\right)\right)\,.
\end{align}
This result allows us to write $\partial_0^2 \mathcal{F}_{ij}$ as 
\begin{eqnarray}
    \partial_0^2\mathcal{F}_{ij}
    &=& \sum_{l=1}^\infty \frac{(-)^l}{l!} a_l \partial_0^2 \left[ \partial_{iL}\left( \frac{{\mathcal{H}}_{jL}}{r} \right) + \partial_{jL}\left( \frac{{\mathcal{H}}_{iL}}{r} \right) \right] + \delta_{ij} \partial_0^2\sum_{l=2}^\infty \frac{(-)^l}{l!} b_l \partial_L \left( \frac{{\mathcal{H}}_{L}}{r}\right) \nonumber
    \\
    && +r^2 \partial_0^2\sum_{l=2}^\infty \frac{(-)^l}{l!} c_l \partial_{ijL} \left( \frac{{\mathcal{H}}_{L}}{r}\right)\,, \label{eq:intermed}
\end{eqnarray} 
where 
\begin{align}
    a_l = \frac{l+3}{(2l+5)(l+1)}\,,
    \qquad
    b_l = \frac{2}{3} \frac{l+2}{(2l+3)}\,,
    \qquad
    c_l  = - \frac{1}{6} \frac{1}{2l+3}\,.
\end{align}

Define
\begin{eqnarray}
    \hat{\mathcal{F}}_{ij}
    &=& \sum_{l=1}^\infty \frac{(-)^l}{l!} a_l  \left[ \partial_{iL}\left( \frac{{\mathcal{H}}_{jL}}{r} \right) + \partial_{jL}\left( \frac{{\mathcal{H}}_{iL}}{r} \right) \right] + \delta_{ij} \sum_{l=2}^\infty \frac{(-)^l}{l!} b_l \partial_L \left( \frac{{\mathcal{H}}_{L}}{r}\right) \nonumber
    \\
    && +r^2 \sum_{l=2}^\infty \frac{(-)^l}{l!} c_l \partial_{ijL} \left( \frac{{\mathcal{H}}_{L}}{r}\right)\,.\label{eq:hatcalF}
\end{eqnarray}
This object obeys \eqref{eq:intermed} and has the following properties
\begin{eqnarray}
    \partial^2\hat{\mathcal{F}}_{ij} & = & \frac{1}{3}\partial_{ij}\sum_{l=2}^\infty\frac{(-1)^l}{l!}\partial_L\left(\frac{{\mathcal{H}}_L}{r}\right)\,,\\
    \hat{\mathcal{F}}_{ii} & = & 0\,,\\
    \partial_i\hat{\mathcal{F}}_{ij} & = & 0\,.
\end{eqnarray}
Using $\hat{\mathcal{F}}_{ij}$ we can rewrite \eqref{eq:defcalG} as
\begin{align}
    \square h_{ij}(\text{TT})=&\partial_i \partial_0 M_j(T) + \partial_j \partial_0 M_i(T)  - 2 \partial_i \partial_j M_0 + \frac{1}{3} \delta_{ij} \partial_0^2 H-\frac{1}{3}\partial_{ij}H\nonumber\\
    =&-\square\hat{\mathcal{F}}_{ij}-\frac{1}{3}\partial_{ij}\left(H-\sum_{l=2}^\infty\frac{(-1)^l}{l!}\partial_L\left(\frac{{\mathcal{H}}_L}{r}\right)\right)\nonumber
    \\
    &+\partial_{ij} \left(-2\tilde H+\frac{2}{c}\partial_0 T+\frac{1}{c}x^k \partial_k\partial_0 T\right)+\frac{2}{c}\partial_{(i} \varepsilon_{j)mn}\partial_m\partial_0 A_n\label{eq:rewrittensquarehTT}
\end{align}

Next define
\begin{equation}
    \hat{\hat{\mathcal{F}}}_{ij}=\frac{3}{5}\left(\partial_i\left(\frac{{\mathcal{H}}_j}{r}\right)+\partial_j\left(\frac{{\mathcal{H}}_i}{r}\right)-\frac{2}{3}\delta_{ij}\partial_k\left(\frac{{\mathcal{H}}_k}{r}\right)+\frac{r^2}{18}\partial_{ij}\partial_k\left(\frac{{\mathcal{H}}_k}{r}\right)\right)\,.
\end{equation}
This obeys
\begin{eqnarray}
\partial_0^2\hat{\hat{\mathcal{F}}}_{ij} & = & 0\,,\\
    \partial^2 \hat{\hat{\mathcal{F}}}_{ij} & = & -\frac{1}{3}\partial_{ij}\partial_k\left(\frac{{\mathcal{H}}_k}{r}\right)\,,\\
    \hat{\hat{\mathcal{F}}}_{ii} & = & 0\,,\\
    \partial_i \hat{\hat{\mathcal{F}}}_{ij} & = & 0\,.
\end{eqnarray}
Hence we can rewrite \eqref{eq:rewrittensquarehTT} as 
\begin{eqnarray}
\square \left(h_{ij}(\text{TT})+\hat{\mathcal{F}}_{ij}+\hat{\hat{\mathcal{F}}}_{ij}\right) & = &  \partial_{ij}\left(-2\tilde H+\frac{2}{c}\partial_0 T+\frac{1}{c}x^k\partial_k\partial_0 T-\frac{1}{3}\frac{\mathcal{H}}{r}\right)\nonumber\\
&&+\frac{2}{c}\partial_{(i} \varepsilon_{j)mn}\partial_m\partial_0 A_n\,.\label{eq:propagating}
\end{eqnarray}
We then define
\begin{eqnarray}
    \tilde{\mathcal{F}}_{ij}:= -(\hat{\mathcal{F}}_{ij}+\hat{\hat{\mathcal{F}}}_{ij})
    &=& -\sum_{l=0}^\infty \frac{(-)^l}{l!} a_l  \left[ \partial_{iL}\left( \frac{{\mathcal{H}}_{jL}}{r} \right) + \partial_{jL}\left( \frac{{\mathcal{H}}_{iL}}{r} \right) \right] \nonumber
    \\
    && \hspace{-1cm}- \delta_{ij} \sum_{l=1}^\infty \frac{(-)^l}{l!} b_l \partial_L \left( \frac{{\mathcal{H}}_{L}}{r}\right) -r^2 \sum_{l=1}^\infty \frac{(-)^l}{l!} c_l \partial_{ijL} \left( \frac{{\mathcal{H}}_{L}}{r}\right)\,,\label{eq:calHpartGij}
\end{eqnarray}
where we lowered the starting value of $l$ in each of the sums by one compared to \eqref{eq:hatcalF}.   Using \eqref{eq:partialrid1} and \eqref{eq:partialrid2} we can write
\begin{eqnarray}
    -r^2 \sum_{l=1}^\infty \frac{(-)^l}{l!} c_l \partial_{ijL} \left( \frac{{\mathcal{H}}_{L}}{r}\right) & = & \sum_{l=1}^\infty\frac{(-1)^l}{l!}(2l+3)c_l\mathcal{H}_L\partial_{ijL}r-2\delta_{ij}\sum_{l=1}^\infty\frac{(-1)^l}{l!}c_l\partial_{L} \left( \frac{{\mathcal{H}}_{L}}{r}\right)\nonumber\\
    &&+2\sum_{l=0}^\infty\frac{(-1)^l}{l!} c_{l+1}\left( \partial_{iL}\left(\frac{{\mathcal{H}}_{jL}}{r} \right) + \partial_{jL}\left( \frac{{\mathcal{H}}_{iL}}{r} \right)\right)\,.
\end{eqnarray}
Hence we get
\begin{align}
    \tilde{\mathcal{F}}_{ij}=& \sum_{l=0}^\infty \frac{(-)^l}{l!}\left(2c_{l+1}- a_l\right)  \left[ \partial_{iL}\left( \frac{{\mathcal{H}}_{jL}}{r} \right) + \partial_{jL}\left( \frac{{\mathcal{H}}_{iL}}{r} \right) \right] - \delta_{ij} \sum_{l=1}^\infty \frac{(-)^l}{l!}\left( b_l+2c_l\right) \partial_L \left( \frac{{\mathcal{H}}_{L}}{r}\right) \nonumber
    \\
    & +\sum_{l=1}^\infty\frac{(-1)^l}{l!}(2l+3)c_l\mathcal{H}_L\partial_{ijL}r\nonumber\\
    =&\frac{2}{3} \sum_{l=0}^\infty \frac{(-1)^{l+1}}{(l+1)!}  \left[ \partial_{iL}\left( \frac{{\mathcal{H}}_{jL}}{r} \right) + \partial_{jL}\left( \frac{{\mathcal{H}}_{iL}}{r} \right) \right] - \frac{1}{3}\delta_{ij} \sum_{l=1}^\infty \frac{(-)^l}{l!} \partial_L \left( \frac{{\mathcal{H}}_{L}}{r}\right) \nonumber
    \\
    & -\frac{1}{6}\sum_{l=1}^\infty\frac{(-1)^l}{l!}\mathcal{H}_L\partial_{ijL}r\,.
\end{align}

Finally we define $F$ and $B_m$ such that\footnote{Note that $-2\tilde H+\frac{2}{c}\partial_0 T+\frac{1}{c}x^k\partial_k\partial_0 T-\frac{1}{3}\frac{\mathcal{H}}{r}$ is a harmonic function.}
\begin{equation}\label{eq:defF}
    \partial_0^2 F=-2\tilde H+\frac{2}{c}\partial_0 T+\frac{1}{c}x^k\partial_k\partial_0 T-\frac{1}{3}\frac{\mathcal{H}}{r}\,,\qquad \partial^2F=0\,,
\end{equation}
and 
\begin{equation}\label{eq:defB}
    \partial_0 B_k=\frac{1}{c}A_k\,,\qquad \partial^2B_k=0\,,\qquad\varepsilon_{ijk}x^i\partial_j B_k=0\,.
\end{equation}
This allows us to write \eqref{eq:propagating} as
\begin{eqnarray}
\square \left(h_{ij}(\text{TT})-\tilde{\mathcal{F}}_{ij}+\partial_i\partial_j F+\epsilon_{ikm}\partial_j\partial_kB_m+\epsilon_{jkm}\partial_i\partial_kB_m\right) & = & 0\,.\label{eq:propagating2}
\end{eqnarray}
The term in parenthesis is STF and a solution to the free wave equation. Hence we finally get
\begin{equation}
    h_{ij}(\text{TT})=W_{ij}+\tilde{\mathcal{F}}_{ij}-\partial_i\partial_j F-\epsilon_{ikm}\partial_j\partial_kB_m-\epsilon_{jkm}\partial_i\partial_kB_m\,,
\end{equation}
where $W_{ij}$ is the most general solution to the following set of equations
\begin{equation}
    \square W_{ij}=0\,,\qquad \partial_i W_{ij}=0\,,\qquad W_{ii}=0\,.
\end{equation}

\subsection{Transverse and traceless solution to the free wave equation} \label{sec:Transverse and traceless solution to free wave equation}
In this section we decompose \eqref{eq:SolFreeWave}, a solution to the free wave equation, into STF multipole moments and then solve for the transversality condition. For convenience we restate the solution again here
\begin{align}
    W_{ij} = \sum_{l=0}^\infty \partial_{L} \left( \frac{\mathcal{W}_{ij,L} (u)}{r}\right)\,, \label{eq:AppFreeWaveSol}
\end{align}
where $\mathcal{W}_{ij,L}$ is symmetric traceless in the $ij$ and $L$ indices separately. In addition, the components of the multipole moments $\mathcal{W}_{ij,L}$ are related by the transversality condition
\begin{equation}
    \partial_i W_{ij} = 0\,. \label{eq:transversality_condition}
\end{equation}
This condition is most easily solved for once we have decomposed the multipole moments into STF tensors.

\begingroup \allowdisplaybreaks
Given a tensor $\mathcal{W}_{ij,L}$ that is symmetric and trace-free in $ij$ and $L$ separately but with no symmetry between the two sets of indices we can make the following decomposition
\begin{align}
    \mathcal{W}_{ij,k} =& \mathcal{X}_{ijk} + \delta_{ik} \mathcal{S}_{j} + \delta_{jk} \mathcal{S}_{i} - \frac{2}{3} \delta_{ij} \mathcal{S}_k + \epsilon_{mik} \mathcal{A}_{jm} +  \epsilon_{mjk} \mathcal{A}_{im} 
    \\
    \mathcal{W}_{ij,kl} =& \mathcal{X}_{ijkl} + \delta_{i(k} \mathcal{S}_{l)j} + \delta_{j(k} \mathcal{S}_{l)i} - \frac{2}{3} \delta_{ij} \mathcal{S}_{kl} - \frac{2}{3} \delta_{k l} \mathcal{S}_{ij} + \delta_{i(k} \delta_{|j|l)} \mathcal{N} - \frac{1}{3} \delta_{ij} \delta_{k l} \mathcal{N}  \nonumber
    \\
    &+ \epsilon_{mi(k} \mathcal{A}_{l)jm} +  \epsilon_{mj(k} \mathcal{A}_{l)im} + \epsilon_{mi(k} \delta_{l)j} \mathcal{D}_{m} + \epsilon_{mj(k} \delta_{l)i} \mathcal{D}_{m} 
    \\
    \mathcal{W}_{ij,klm} =& \mathcal{X}_{ijklm} + \delta_{i(k} \mathcal{S}_{lm)j} + \delta_{j(k} \mathcal{S}_{lm)i} - \frac{2}{3} \delta_{ij} \mathcal{S}_{klm} - \frac{4}{5} \delta_{(kl} \mathcal{S}_{m)ij} \nonumber
    \\
    &+ \delta_{i(k} \delta_{|j|l} \mathcal{N}_{m)} - \frac{1}{5} \delta_{ij} \delta_{(kl} \mathcal{N}_{m)} - \frac{1}{5} \left( \delta_{i(k} \delta_{lm)} \mathcal{N}_{j} + \delta_{j(k} \delta_{lm)} \mathcal{N}_{i}\right) \nonumber
    \\
    &+ \epsilon_{ni(k} \mathcal{A}_{lm)jn} +  \epsilon_{nj(k} \mathcal{A}_{lm)in} + \epsilon_{ni(k} \delta_{l|j|} \mathcal{D}_{m)n} + \epsilon_{nj(k} \delta_{l|i|} \mathcal{D}_{m)n} \nonumber
    \\
    &- \frac{1}{5} \left( \epsilon_{ni(k} \delta_{l m)} \mathcal{D}_{jn} + \epsilon_{nj(k} \delta_{lm)} \mathcal{D}_{in} \right),
\\
    \mathcal{W}_{ij,L} =& \mathcal{X}_{ijL} + \delta_{i(k_1} \mathcal{S}_{k_2\cdots k_l)j} + \delta_{j(k_1} \mathcal{S}_{k_2\cdots k_l)i} - \frac{2}{3} \delta_{ij} \mathcal{S}_L - \frac{2l-2}{2l-1} \delta_{(k_1 k_2} \mathcal{S}_{k_3\cdots k_l)ij} \nonumber
    \\
    &+ \delta_{i(k_1} \delta_{|j|k_2} \mathcal{N}_{k_3 \cdots k_l)} - \frac{1}{2l-1} \delta_{ij} \delta_{(k_1 k_2} \mathcal{N}_{k_3 \cdots k_l)} \nonumber
    \\
    &+ \frac{(l-2)(l-3)}{(2l-1)(2l-3)} \delta_{(k_1 k_2} \delta_{k_3 k_4} \mathcal{N}_{k_5 \cdots k_l)ij} \nonumber
    \\
    &  - \frac{l-2}{2l-1} \left( \delta_{i(k_1} \delta_{k_2 k_3} \mathcal{N}_{k_4 \cdots k_l)j} + \delta_{j(k_1} \delta_{k_2 k_3} \mathcal{N}_{k_4 \cdots k_l)i}\right) \nonumber
    \\
    &+ \epsilon_{mi(k_1} \mathcal{A}_{k_2\cdots k_l)jm} +  \epsilon_{mj(k_1} \mathcal{A}_{k_2\cdots k_l)im} \nonumber
    \\
    &+ \epsilon_{mi(k_1} \delta_{k_2|j|} \mathcal{D}_{k_3 \cdots k_l)m} + \epsilon_{mj(k_1} \delta_{k_2|i|} \mathcal{D}_{k_3 \cdots k_l)m} \nonumber
    \\
    &-\frac{l-2}{2l-1} \left( \epsilon_{mi(k_1} \delta_{k_2 k_3} \mathcal{D}_{k_4 \cdots k_l)jm} + \epsilon_{mj(k_1} \delta_{k_2 k_3} \mathcal{D}_{k_4 \cdots k_l)im} \right), \quad \text{for}\ l\geq 4,
\end{align}
where $\mathcal{X}_{L}$, $\mathcal{S}_{L}$, $\mathcal{N}_{L}$, $\mathcal{A}_{L}$ and $\mathcal{D}_L$ are STF tensors and functions of $u$. As a consistency check we see that the degrees of freedom on each side matches. Using that the dof for a STF tensor with $l$ indices is $2l+1$, we see that the dof of the left-hand side is $5(2l+1)$. Meanwhile, the dof on right-hand side is $[2(l+2)+1]+[2l+1]+[2(l-2)+1]+[2(l+1)+1]+[2(l-1)+1] = 5(2l+1)$. Thus, the dof check is passed.

Next, we see that 
\begin{align}
    \partial_{k} \left( \frac{\mathcal{W}_{ij,k}}{r} \right)  =& \partial_{k} \left( \frac{\mathcal{X}_{ijk}}{r} \right) + \partial_{i} \left( \frac{\mathcal{S}_{j}}{r} \right) +  \partial_{j} \left( \frac{\mathcal{S}_{i}}{r} \right) - \frac{2}{3} \delta_{ij} \partial_{k} \left( \frac{\mathcal{S}_k}{r} \right) \nonumber
    \\
    &+ \partial_{k} \left( \frac{\epsilon_{mik} \mathcal{A}_{jm}}{r} \right) +  \partial_{k} \left( \frac{\epsilon_{mjk} \mathcal{A}_{im}}{r} \right) 
    \\
    \partial_{kl} \left( \frac{\mathcal{W}_{ij,kl}}{r} \right) =& \partial_{kl} \left( \frac{\mathcal{X}_{ijkl}}{r} \right) + \partial_{ik} \left( \frac{\mathcal{S}_{kj} }{r} \right) + \partial_{jk} \left( \frac{\mathcal{S}_{ki}}{r} \right) - \frac{2}{3} \delta_{ij} \partial_{kl} \left( \frac{\mathcal{S}_{kl}}{r} \right) - \frac{2}{3} \frac{\ddot{\mathcal{S}}_{ij}}{c^2 r}   \nonumber
    \\
    &+ \partial_{ij} \left( \frac{\mathcal{N}}{r} \right) - \frac{1}{3} \delta_{ij} \frac{\ddot{\mathcal{N}}}{c^2r} + \partial_{kl} \left( \frac{\epsilon_{mik} \mathcal{A}_{ljm}}{r} \right) +  \partial_{kl} \left( \frac{\epsilon_{mjk} \mathcal{A}_{lim}}{r} \right)  \nonumber
    \\
    &+ \partial_{kj} \left( \frac{\epsilon_{mik} \mathcal{D}_{m}}{r} \right) + \partial_{ki} \left( \frac{\epsilon_{mjk}\mathcal{D}_{m} }{r} \right)
    \\
    \partial_{klm} \left( \frac{\mathcal{W}_{ij,klm}}{r} \right) =& \partial_{klm} \left( \frac{\mathcal{X}_{ijklm}}{r} \right) + \partial_{ikl} \left( \frac{\mathcal{S}_{klj}}{r} \right) + \partial_{jkl} \left( \frac{ \mathcal{S}_{kli}}{r} \right) - \frac{2}{3} \delta_{ij} \partial_{klm} \left( \frac{\mathcal{S}_{klm}}{r} \right) \nonumber
    \\
    &- \frac{4}{5} \partial_{k} \left( \frac{ \ddot{\mathcal{S}}_{kij}}{c^2r} \right) +\partial_{ijk} \left( \frac{ \mathcal{N}_{k}}{r} \right)  - \frac{1}{5} \delta_{ij} \partial_{k} \left( \frac{\ddot{\mathcal{N}}_{k} }{c^2 r} \right) \nonumber
    \\
    &- \frac{1}{5} \left(  \partial_{i} \left( \frac{\ddot{\mathcal{N}}_{j}}{c^2 r} \right) + \partial_{j} \left( \frac{\ddot{\mathcal{N}}_{i}}{c^2 r} \right)\right) \nonumber
    \\
    &+ \partial_{klm} \left( \frac{\epsilon_{nik} \mathcal{A}_{lmjn}}{r} \right) + \partial_{klm} \left( \frac{\epsilon_{njk} \mathcal{A}_{lmin}}{r} \right)  + \partial_{jkl} \left( \frac{\epsilon_{nik} \mathcal{D}_{ln}}{r} \right) \nonumber
    \\
    &+  \partial_{ikl} \left( \frac{\epsilon_{njk} \mathcal{D}_{ln}}{r} \right) - \frac{1}{5} \left(\partial_{k} \left( \frac{ \epsilon_{nik}  \ddot{\mathcal{D}}_{jn}}{c^2 r} \right)  + \partial_{k} \left( \frac{\epsilon_{njk} \ddot{\mathcal{D}}_{in}}{c^2 r} \right) \right),
\\
   \partial_{L} \left( \frac{\mathcal{W}_{ij,L}}{r} \right)  =& \partial_{L} \left( \frac{\mathcal{X}_{ijL}}{r} \right)  + \partial_{iL-1} \left( \frac{\mathcal{S}_{jL-1}}{r} \right)  + \partial_{jL-1} \left( \frac{\mathcal{S}_{iL-1}}{r} \right) - \frac{2}{3} \delta_{ij} \partial_{L} \left( \frac{\mathcal{S}_L}{r} \right) \nonumber
   \\
   &- \frac{2l-2}{2l-1} \partial_{L-2} \left( \frac{\ddot{\mathcal{S}}_{ij L-2 }}{c^2 r} \right) + \partial_{ijL-2} \left( \frac{\mathcal{N}_{L-2}}{r} \right) \nonumber
    \\
    &- \frac{1}{2l-1} \delta_{ij} \partial_{L-2} \left( \frac{\ddot{\mathcal{N}}_{L-2}}{c^2r} \right) + \frac{(l-2)(l-3)}{(2l-1)(2l-3)} \partial_{L-4} \left( \frac{\mathcal{N}_{ijL-4}^{(4)}}{c^4r} \right)  \nonumber
    \\
    &- \frac{l-2}{2l-1} \left( \partial_{iL-3} \left( \frac{\ddot{\mathcal{N}}_{jL-3}}{c^2 r} \right) + \partial_{jL-3} \left( \frac{\ddot{\mathcal{N}}_{iL-3}}{c^2 r} \right) \right) \nonumber
    \\
    &+\partial_{kL-1} \left( \frac{ \epsilon_{mik} \mathcal{A}_{jmL-1}}{r} \right) +  \partial_{kL-1} \left( \frac{\epsilon_{mjk} \mathcal{A}_{imL-1}}{r} \right)  \nonumber
    \\
    &+ \partial_{jkL-2} \left( \frac{\epsilon_{mik} \mathcal{D}_{mL-2}}{r} \right)+ \partial_{ikL-2} \left( \frac{\epsilon_{mjk} \mathcal{D}_{mL-2} }{r} \right)\nonumber
    \\
    &- \frac{l-2}{2l-1} \left( \partial_{kL-3} \left( \frac{\epsilon_{mik} \ddot{\mathcal{D}}_{jmL-3}}{c^2 r} \right) + \partial_{kL-3} \left( \frac{\epsilon_{mjk} \ddot{\mathcal{D}}_{imL-3}}{c^2r} \right) \right), \nonumber
    \\
    &\text{for}\ l\geq 4.
\end{align}
At this point we are ready to impose the transversality condition. In order to do this systematically we want to express the condition in a basis of STF unit vectors, $n^{\langle L \rangle}$. We are already halfway there with our decomposition but we need one last rewriting which goes as follows
\begin{align}
    \partial_{jL} \left( \frac{\mathcal{S}_L (u)}{r}\right) = \partial_{\langle jL \rangle} \left( \frac{\mathcal{S}_L(u)}{r}\right) + \frac{l}{2l+1} \partial_{L-1} \left( \frac{\ddot{\mathcal{S}}_{jL-1}(u)}{r} \right), \quad \text{for } l\geq1 
\end{align}
\endgroup

Imposing the transversality condition in \eqref{eq:transversality_condition} we now find that 
\begin{align}
    \mathcal{X}_{ijL} =& \frac{(l+3)(l+4)}{(2l+5)(2l+3)} \partial_u^4 \mathcal{N}_{ijL} \frac{1}{c^4}
    \\
    \mathcal{S}_{iL} =& - \frac{3(l+3)}{2l+5} \frac{1}{c^2} \ddot{\mathcal{N}}_{iL} 
    \\
    \mathcal{A}_{imL} =&- \frac{l+4}{2l+5} \frac{1}{c^2} \ddot{\mathcal{D}}_{imL}
\end{align}
as well as 
\begin{align}
    \ddot{\mathcal{N}} = 0, \qquad \partial_u^4\mathcal{N}_i=0\,, \qquad \ddot{\mathcal{D}}_m = 0\,,
\end{align}
where each dot denotes a derivative with respect to $u$. Putting this back in \eqref{eq:SolFreeWave} we find 
\begin{align}
    W_{ij} =& \sum_{l=0}^\infty \left[ \partial_{ijL} \left( \frac{\mathcal{N}_L}{r}\right) + \delta_{ij} \partial_L \left( \frac{\ddot{\mathcal{N}}_L}{c^2 r}\right) + 2 \partial_L \left( \frac{ \partial_u^4 \mathcal{N}_{ijL}}{c^4 r}\right) - 2 \left( \partial_{iL} \left( \frac{\ddot{\mathcal{N}}_{jL}}{c^2 r}\right) + (i \leftrightarrow j)\right) \right] \nonumber
    \\
    & +\sum_{l=0}^\infty \left[ \partial_{jkL} \left( \frac{\epsilon_{mik} \mathcal{D}_{mL}}{r} \right) - \partial_{kL} \left( \frac{\epsilon_{mik} \ddot{\mathcal{D}}_{mjL}}{c^2 r} \right) + (i \leftrightarrow j) \right]\,.
\end{align}

\section{Exterior-zone particular solutions}\label{app:partsolinstsec}

In this appendix we will construct particular solutions for the equations of section \ref{sec:PartSolExt}. We start with the instantaneous sector given at the start of section \ref{subsec:multipoleexpinstantsec} after which we deal with the propagating sector.

Starting with the Poisson-type equations we consider
\begin{eqnarray}
    \partial^2 P^{[n]}_{ii} & = & -\frac{3}{4}\left(\tau_{00}^{[n]}+\tau_{ii}^{[n]}\right)\,,\label{eq:PoissonPiiv2}\\
    \partial^2\left(P^{[n]}_{0i}+\frac{1}{3}x^i\partial_0P^{[n]}_{jj}\right) & = & -\tau^{[n]}_{0i}-\frac{1}{4}x^i\partial_0\left(\tau_{00}^{[n]}+\tau_{jj}^{[n]}\right)\,,\label{eq:PoissonP0iv2}\\
    \partial^2\left(P^{[n]}_{00}+\frac{1}{6}r^2\partial_0^2P^{[n]}_{ii}+x^i\partial_0P^{[n]}_{0i}\right) & = & -\tau_{00}^{[n]}-\frac{1}{8}r^2\partial_0^2\left(\tau_{00}^{[n]}+\tau_{ii}^{[n]}\right)-x^i\partial_0\tau^{[n]}_{0i}\,.\nonumber\\
    &&\label{eq:PoissonP00v2}
\end{eqnarray}
We will only do this for $n=2$ and we will drop the $[n]$ superscript from now on.

These equations are all of the form $\partial^2 f=S$ for some $f$ and some source $S$ (we suppressed any indices $f$ and $S$ might have). In this section we will construct a lower cutoff independent solution in the exterior that obeys the right boundary conditions to these equations including an expression for $P_{0i}$ that is transverse.

The process will be roughly to first formally solve the above equations using the 4D instantaneous Green's function $-\frac{1}{4\pi}\frac{\delta(t-t')}{\vert x-x'\vert}$. Next, we add a decaying harmonic function to ensure that the particular solution respects the transverse gauge condition. After this we show that there is enough freedom in the class of allowed decaying harmonic functions to make the particular solution independent of the lower cutoff. Finally, we check that the solution thus constructed obeys the boundary conditions. 

Once we have completed the construction of the particular solutions for the instantaneous sector we will construct a cutoff-independent transverse $P_{\langle ij\rangle}$ that obeys \eqref{eq:sourcedwaveeqv2}  which we repeat here for convenience
\begin{equation}\label{eq:sourcedwaveeqv2app}
\square P_{\langle ij\rangle} = -\tau_{\langle ij\rangle}-2\partial_0\partial_{(i}P_{j)0}+\partial_{\langle i}\partial_{j\rangle}\left(P_{00}-\frac{1}{3}P_{kk}\right)\,.   
\end{equation}

\subsection{Constructing \texorpdfstring{$P_{ii}$}{Pii}}

We start with the first of the above three Poisson equations which we will write as $\partial^2 f=S$ where $f=P_{ii}$ and $S=-\frac{3}{4}\left(\tau_{00}+\tau_{ii}\right)$. We need to solve this in the exterior zone $\mathcal{E}$. The formal solution\footnote{At this stage we say formal, because the source is non-compact and we need to check that the integral exists.} is given by
\begin{equation}\label{eq:instantGreen}
    f(t,x)=-\frac{1}{4\pi}\int_{\mathcal{E}}d^3 x'\frac{S(t,x')}{\vert x-x'\vert}-F\,,
\end{equation}
where $x\in\mathcal{E}$. We can think of the exterior zone $\mathcal{E}$ as the  complement of the sphere of radius $\varepsilon$ centred at $r=0$ and in this region we have the vacuum Einstein equations. The function $F$ is a decaying harmonic function used to make $f$ cutoff independent. 

Next define $x^i=rn^i$ and $x'^i=r' n'^i$. Then we have
\begin{eqnarray}
    \frac{1}{\vert x-x'\vert} & = & \frac{1}{r}\frac{1}{\sqrt{1-2\frac{r'}{r}n\cdot n'+\frac{r'^2}{r^2}}}=\frac{1}{r}\sum_{l=0}^\infty P_l(n\cdot n')\left(\frac{r'}{r}\right)^l\qquad\text{for $r>r'$}\,,\\
    \frac{1}{\vert x-x'\vert} & = & \frac{1}{r'}\frac{1}{\sqrt{1-2\frac{r}{r'}n\cdot n'+\frac{r^2}{r'^2}}}=\frac{1}{r'}\sum_{l=0}^\infty P_l(n\cdot n')\left(\frac{r}{r'}\right)^l\qquad\text{for $r<r'$}\,.
\end{eqnarray}
This allows us to write
\begin{eqnarray}
    f & = & -\frac{1}{4\pi}\int_\varepsilon^r dr'\int d\Omega' r'^2 S(t,x')\frac{1}{r}\sum_{l=0}^\infty P_l(n\cdot n')\left(\frac{r'}{r}\right)^l\nonumber\\
    &  & -\frac{1}{4\pi}\int_r^\infty dr'\int d\Omega' r'^2 S(t,x')\frac{1}{r'}\sum_{l=0}^\infty P_l(n\cdot n')\left(\frac{r}{r'}\right)^l-F\nonumber\\
    & = & \sum_{l=0}^\infty\int_\varepsilon^\infty dr' G(r,r')\frac{2l+1}{4\pi}\int d\Omega' S(t,x')P_{l}(n\cdot n')\nonumber\\
    &&-\frac{1}{4\pi}\sum_{l=0}^\infty r^{-l-1}\int_\varepsilon^\infty dr' r'^{l+2}\int d\Omega' S(t,x')P_{l}(n\cdot n')-F\,,
\end{eqnarray}
where in the second equality we used $\int_\varepsilon^r dr'=\int_\varepsilon^\infty dr'-\int_r^\infty dr'$ and where $G(r,r')$ is the following radial Green's function
\begin{equation}
    G(r,r')=-\frac{r'}{2l+1}\left(\left(\frac{r}{r'}\right)^{l}-\left(\frac{r}{r'}\right)^{-l-1}\right)\theta(r'-r)\,,
\end{equation}
where $\theta(x)$ is the Heaviside step function.

Next we use the following identity (see e.g. \cite{Blanchet:1985sp})
\begin{equation}
    \hat n^L\hat n'^L=(2l+1)\frac{l!}{(2l+1)!!}P_l(n\cdot n')\qquad\text{for $l\ge 0$}\,,
\end{equation}
so that we get
\begin{equation}
    \int d\Omega' S(t,x')P_{l}(n\cdot n')=\frac{4\pi}{2l+1}\left(\frac{(2l+1)!!}{4\pi l!}\int d\Omega' S(t,x')\hat n'^L\right)\hat n^L\,.
\end{equation}
We refer to appendix \ref{app:propsSTF} for properties of STF tensors and for notation. For example $\hat n^L$ is defined in equation \eqref{eq:hatn}.
If we expand the source in spherical harmonics 
\begin{equation}\label{eq:sourcexp1}
    S(t,x')=\sum_{l'=0}^\infty S_{L'}(t,r')\hat n'^{L'}\,,
\end{equation}
then the term in parenthesis is simply $S_{L}(t,r')$, i.e.
\begin{equation}\label{eq:sourcexp2}
    \frac{(2l+1)!!}{4\pi l!}\int d\Omega' S(t,x')\hat n'^L=S_L(t,r')\,,
\end{equation}
where we used
\begin{equation}
    \int d\Omega' \hat n'^{L'}\hat n'^L=\frac{4\pi l!}{(2l+1)!!}\delta_{L,L'}\,.
\end{equation}
Hence we conclude that
\begin{equation}\label{eq:LmodesofS}
    \int d\Omega' S(t,x')P_{l}(n\cdot n')=\frac{4\pi}{2l+1}S_L(t,r')\hat n^L\,.
\end{equation}
We thus find for $f$
\begin{eqnarray}
    f & = & \sum_{l=0}^\infty \hat n^L\int_\varepsilon^\infty dr' G(r,r')S_L(t,r')\nonumber\\
    &&-\sum_{l=0}^\infty \frac{1}{2l+1}\frac{\hat n^L}{r^{l+1}}\int_\varepsilon^\infty dr' r'^{l+2}S_L(t,r')-F\,,\label{eq:fin1DGreenold}
\end{eqnarray}
or what is the same 
\begin{eqnarray}
    f & = & -\sum_{l=0}^\infty \frac{1}{2l+1}r^l \hat n^L\int_r^\infty dr' r'^{1-l}S_L(t,r')\nonumber\\
    &&-\sum_{l=0}^\infty \frac{1}{2l+1}\frac{\hat n^L}{r^{l+1}}\int_\varepsilon^r dr' r'^{l+2}S_L(t,r')-F\,.\label{eq:fin1DGreen}
\end{eqnarray}

If we differentiate $f$ with respect to $\varepsilon$ we get
\begin{equation}
    \partial_\varepsilon f=\sum_{l=0}^\infty \frac{1}{2l+1}\frac{\hat n^L}{r^{l+1}} \varepsilon^{l+2}S_L(t,\varepsilon)-\partial_\varepsilon F\,.
\end{equation}
The function $F$ must be a decaying harmonic function and so it is of the form
\begin{equation}\label{eq:expF}
    F=\sum_{l=0}^\infty\frac{(-1)^l}{l!}\partial_L\left(\frac{\mathcal{F}_L(t,\varepsilon)}{r}\right)=\sum_{l=0}^\infty \frac{1}{2l+1}\frac{\hat n^L}{r^{l+1}}\frac{(2l+1)!!}{l!}\mathcal{F}_L(t,\varepsilon)\,.
\end{equation}
We then have that $f$ is $\varepsilon$ independent provided $\mathcal{F}_L(t,\varepsilon)$ obeys
\begin{equation}\label{eq:epsilonderF}
   \frac{(2l+1)!!}{l!} \partial_\varepsilon \mathcal{F}_L(t,\varepsilon)=\varepsilon^{l+2}S_L(t,\varepsilon)\,.
\end{equation}
This can alternatively be formulated as 
\begin{equation}\label{eq:partepsF}
    \partial_\varepsilon F=\frac{1}{4\pi}\int_{r'=\varepsilon}d\Omega' \varepsilon^2\frac{S(t,x')}{\vert x-x'\vert}\,.
\end{equation}

The results \eqref{eq:instantGreen} and \eqref{eq:partepsF} allow us to solve \eqref{eq:PoissonPii} for $x\in\mathcal{E}$ leading to
\begin{equation}\label{eq:Piiv1}
    P_{ii}(t,x)=\frac{3}{16\pi}\int_{\mathcal{E}}d^3 x'\frac{\left(\tau_{00}+\tau_{ii}\right)(t,x')}{\vert x-x'\vert}-F\,,
\end{equation}
where $F$ is a decaying harmonic for which
\begin{equation}\label{eq:partepsF[n]}
    \partial_\varepsilon F=-\frac{3}{16\pi}\int_{r'=\varepsilon}d\Omega' \varepsilon^2\frac{\left(\tau_{00}+\tau_{ii}\right)(t,x')}{\vert x-x'\vert}\,.
\end{equation}
In terms of the radial expansion this leads to 
\begin{equation}\label{eq:condcalF_L}
    \partial_\varepsilon \mathcal{F}_L(t,\varepsilon)=-\frac{3}{16\pi}\int d\Omega'\varepsilon^{2}x'^{\langle L\rangle}\left(\tau_{00}+\tau_{ii}\right)(t,x')\,,
\end{equation}
where we used
\eqref{eq:epsilonderF} and \eqref{eq:sourcexp2} for the appropriate choice of source $S$.

\subsection{Constructing \texorpdfstring{$P_{0i}$}{P0i}}

Let us now consider \eqref{eq:PoissonP0i} which is of the form $\partial^2 f_i=S_i$ with 
\begin{eqnarray}
    f_i & = & P_{0i}+\frac{1}{3}x^i\partial_0P_{jj}\,,\label{eq:fi}\\
    S_i & = & -\tau_{0i}-\frac{1}{4}x^i\partial_0\left(\tau_{00}+\tau_{jj}\right)\,,
\end{eqnarray}
where $P_{0i}$ is transverse and is the object we want to solve for.

Starting with $\partial^2 f_i=S_i$ the solution for $f_i$ is
\begin{equation}
    f_i(t,x)=-\frac{1}{4\pi}\int_{\mathcal{E}}d^3 x'\frac{S_i(t,x')}{\vert x-x'\vert}-F_i\,,
\end{equation}
where $F_i$ is a decaying harmonic function that makes $f_i$ cutoff independent. If we take $f_i$ as in \eqref{eq:fi} where $\partial^2P_{jj}=S=-\frac{3}{4}\left(\tau_{00}+\tau_{ii}\right)$ then we conclude from this that
\begin{eqnarray}
    P_{0i} & = & -\frac{1}{4\pi}\int_{\mathcal{E}} d^3x'\frac{S_i(t,x')-\frac{1}{3}x^i\partial_0S(t,x')}{\vert x-x'\vert}-F_i+\frac{x^i}{3}\partial_0 F\\
    & = & -\frac{1}{4\pi}\int_{\mathcal{E}} d^3x'\frac{S_i(t,x')-\frac{1}{3}x'^i\partial_0S(t,x')}{\vert x-x'\vert}\nonumber\\
    &&+\frac{1}{4\pi}\int_{\mathcal{E}} d^3x'\frac{1}{3}\frac{x^i-x'^i}{\vert x-x'\vert}\partial_0 S(t,x')-F_i+\frac{x^i}{3}\partial_0 F\nonumber\,.
\end{eqnarray}
Note that 
\begin{equation}
    S_i(t,x')-\frac{1}{3}x'^i\partial_0S(t,x')=-\tau_{0i}\,,
\end{equation}
and so
\begin{eqnarray}
    P_{0i} & = & \frac{1}{4\pi}\int_{\mathcal{E}} d^3x'\frac{\left(\tau_{0i}+\frac{x'^i}{4}\partial_0\left(\tau_{00}+\tau_{jj}\right)\right)(t,x')}{\vert x-x'\vert}-F_i\nonumber\\
    &&-\frac{1}{3}x^i\partial_0\left[\frac{3}{16\pi}\int_{\mathcal{E}} d^3x'\frac{\left(\tau_{00}+\tau_{jj}\right)(t,x')}{\vert x-x'\vert}-F\right]\,,\label{eq:solP0i}
\end{eqnarray}
The last line contains $P_{ii}$ and so is $\varepsilon$ independent. This means that $F_i$ has to make the first line after the second equality $\varepsilon$ independent. This leads to 
\begin{eqnarray}
    \partial_{\varepsilon}F_i & = &  -\frac{1}{4\pi}\int_{r'=\varepsilon} d\Omega' \varepsilon^2\frac{\left(\tau_{0i}+\frac{x'^i}{4}\partial_0\left(\tau_{00}+\tau_{jj}\right)\right)(t,x')}{\vert x-x'\vert}\label{eq:partialepsFi}\\
    & = & -\frac{1}{4\pi}\sum_{l=0}^\infty (-1)^l\partial_L r^{-1}\int_{r'=\varepsilon} d\Omega' \varepsilon^2 x'^L\left(\tau_{0i}+\frac{x'^i}{4}\partial_0\left(\tau_{00}+\tau_{jj}\right)\right)(t,x')\,.\nonumber
\end{eqnarray}

We will come back to this later. We first need to ensure that $P_{0i}$ is transverse. If we take the divergence of the first line in \eqref{eq:solP0i} we get
\begin{eqnarray}
    \partial_iP_{0i} & = & -\frac{1}{4\pi}\int_{\mathcal{E}} d^3x'\partial'_i\left(\frac{\tau_{0i}(t,x')}{\vert x-x'\vert}\right)+\frac{x^i}{3}\partial_0\partial_i F+\partial_0 F-\partial_i F_i\,,
\end{eqnarray}
where we used that $\partial_i\vert x-x'\vert^{-1}=-\partial'_i\vert x-x'\vert^{-1}$ and $\partial_i\frac{x^i-x'^i}{\vert x-x'\vert}=\frac{2}{\vert x-x'\vert}$ as well as \eqref{eq:conservationtau1}.  
We thus need to find a decaying harmonic function $F_i$ such that
\begin{equation}\label{eq:partialiFi}
    \partial_i F_i=-\frac{1}{4\pi}\int_{\mathcal{E}} d^3x'\partial'_i\left(\frac{\tau_{0i}(t,x')}{\vert x-x'\vert}\right)+\frac{x^i}{3}\partial_0\partial_i F+\partial_0 F\,,
\end{equation}
which furthermore makes $P_{0i}$ independent of $\varepsilon$.
We can show that
\begin{eqnarray}
    -\frac{1}{4\pi}\int_{\mathcal{E}} d^3x'\partial'_i\left(\frac{\tau_{0i}(t,x')}{\vert x-x'\vert}\right) & = & \frac{1}{4\pi}\int_{r'=\varepsilon}d\Omega' \varepsilon^2 n'^i\frac{\tau_{0i}(t,x')}{\vert x-x'\vert}\\
    & = & \sum_{l=0}^\infty\frac{\varepsilon^{l+2}}{2l+1}\frac{\hat n^L}{r^{l+1}}\frac{(2l+1)!!}{4\pi l!}\int d\Omega'\hat n'^L n'^i\tau_{0i}(t,x')\Big|_{r'=\varepsilon}\,.\nonumber
\end{eqnarray}
Using \eqref{eq:expF} we can also show that
\begin{equation}
    \frac{x^i}{3}\partial_0\partial_i F+\partial_0 F=-\frac{1}{3}\sum_{l=0}^\infty\frac{l-2}{2l+1}\frac{\hat n^L}{r^{l+1}}\frac{(2l+1)!!}{l!}\partial_0\mathcal{F}_L(t,\varepsilon)\,.
\end{equation}
This leads to
\begin{equation}\label{eq:divFi}
    \partial_i F_i=\sum_{l=0}^\infty\frac{(-1)^l}{l!}\partial_L r^{-1}\left[\frac{\varepsilon^{l+2}}{4\pi}\int d\Omega'\hat n'^L n'^i\tau_{0i}(t,x')\Big|_{r'=\varepsilon}-\frac{l-2}{3}\partial_0\mathcal{F}_L(t,\varepsilon)\right]\,.
\end{equation}
Since $F_i$ is a decaying harmonic we can use \eqref{eq:Hi2} and write it as\footnote{A comment on the notation. We use here $\mathcal{S}_L$ which should not be confused with $S_L$ used earlier where $S$ referred to the source.}
\begin{equation}\label{eq:Fi}
    F_i=\sum_{l=0}^\infty \frac{(-)^l}{l!} \partial_L \left( \frac{\mathcal{S}_{iL}(t)}{r} \right)+F_i(T)\,,
\end{equation}
where $F_i(T)$ is transverse. Equation \eqref{eq:divHi} then tells us that
\begin{equation}\label{eq:divFigen}
\partial_i F_i = \sum_{l=1}^\infty \frac{(-)^{l-1}}{(l-1)!}  \partial_{L} \left( \frac{\mathcal{S}_{L}(t)}{r} \right)\,.
\end{equation}
We rewrite \eqref{eq:divFi} as
\begin{eqnarray}
    \partial_i F_i & = & r^{-1}\left[\frac{\varepsilon^{2}}{4\pi}\int d\Omega' n'^i\tau_{0i}(t,x')\Big|_{r'=\varepsilon}+\frac{2}{3}\partial_0\mathcal{F}(t,\varepsilon)\right]\\
    &&+\sum_{l=1}^\infty\frac{(-1)^{l-1}}{(l-1)!}\partial_L r^{-1}\left[-\frac{\varepsilon^{l+2}}{4\pi l}\int d\Omega'\hat n'^L n'^i\tau_{0i}(t,x')\Big|_{r'=\varepsilon}+\frac{l-2}{3l}\partial_0\mathcal{F}_L(t,\varepsilon)\right]\,,\nonumber
\end{eqnarray}
where we split off the $l=0$ term and reordered the $l\ge 1$ terms. Comparing this with \eqref{eq:divFigen} we see that we need the $l=0$ term on the first line to be zero, i.e.
\begin{equation}\label{eq:LcalF}
    \partial_0\mathcal{F}(t,\varepsilon)=-\frac{3\varepsilon^{2}}{8\pi}\int d\Omega' n'^i\tau_{0i}(t,x')\Big|_{r'=\varepsilon}\,,
\end{equation}
and that 
\begin{equation}
    \mathcal{S}_L=-\frac{\varepsilon^{l+2}}{4\pi l}\int d\Omega'\hat n'^L n'^i\tau_{0i}(t,x')\Big|_{r'=\varepsilon}+\frac{l-2}{3l}\partial_0\mathcal{F}_L(t,\varepsilon)\,.
\end{equation}
This means that $F_i$ is given by \eqref{eq:Fi} with $\mathcal{S}_{iL}$ given by
\begin{equation}\label{eq:calSiL}
    \mathcal{S}_{iL}=-\frac{\varepsilon^{l+3}}{4\pi (l+1)}\int d\Omega'\hat n'^{iL} n'^j\tau_{0j}(t,x')\Big|_{r'=\varepsilon}+\frac{l-1}{3(l+1)}\partial_0\mathcal{F}_{iL}(t,\varepsilon)\,.
\end{equation}
We can solve \eqref{eq:LcalF} for $\mathcal{F}(t,\varepsilon)$ as follows
\begin{eqnarray}
    \partial_0\mathcal{F}(t,\varepsilon) & = & -\frac{3\varepsilon^{2}}{8\pi}\int d\Omega' n'^i\tau_{0i}(t,x')\Big|_{r'=\varepsilon}=\frac{3}{8\pi}\int_{\mathcal{E}} d^3 x'\partial'_i\tau_{0i}(t,x')\nonumber\\
    & = & \frac{3}{16\pi}\int_{\mathcal{E}} d^3 x'\partial_0\left(\tau_{00}+\tau_{jj}\right)(t,x')\,,
\end{eqnarray}
where we used \eqref{eq:conservationtau1},
so that we can take 
\begin{equation}\label{eq:calFl=0}
    \mathcal{F}(t,\varepsilon)=\frac{3}{16\pi}\int_{\mathcal{E}} d^3 x'\left(\tau_{00}+\tau_{jj}\right)(t,x')\,.
\end{equation}
This is consistent with \eqref{eq:epsilonderF} for $l=0$. We will show below that this integral converges\footnote{If we integrate \eqref{eq:PoissonPiiv2} over the exterior zone then finiteness of \eqref{eq:calFl=0} is linked to the fall-off condition for $P_{ii}$ as $r\to\infty$ for fixed $t$. In particular we need $P_{ii}=\mathcal{O}(r^{-1})$ near spatial infinity in order that $\int_{\mathcal{E}} d^3 x'\left(\tau_{00}+\tau_{jj}\right)(t,x')$ is finite.} for $n=2$. We will thus write
\begin{equation}\label{eq:F[n]v2}
    F=\frac{3}{16\pi}\frac{1}{r}\int_{\mathcal{E}} d^3 x'\left(\tau_{00}+\tau_{jj}\right)(t,x')+\hat F\,,
\end{equation}
where 
\begin{equation}
    \hat F=\sum_{l=1}^\infty\frac{(-1)^l}{l!}\partial_L\left(\frac{\mathcal{F}_L(t,\varepsilon)}{r}\right)\,.
\end{equation}

\subsection{Constructing \texorpdfstring{$P_{00}$}{P00}}

We have thus constructed the particular solution $P_{0i}$ given in \eqref{eq:solP0i} where $F$ is of the form \eqref{eq:F[n]v2} and where $F_i$ is given by \eqref{eq:Fi} and \eqref{eq:calSiL}. Hence, the only part of $F_i$ that is not yet fixed is the transverse part $F_i(T)$. We will later see that this is enough to make the particular solution cutoff independent.

In a very similar manner we can start with \eqref{eq:PoissonP00} and solve for $P_{00}$. The result is 
\begin{equation}
    P_{00} = \frac{1}{4\pi}\int_{\mathcal{E}}d^3x'\frac{\tau_{00}(t,x')}{\vert x-x'\vert}-\frac{3}{32\pi}\int_{\mathcal{E}}d^3x'\vert x-x'\vert\partial_0^2\left(\tau_{00}+\tau_{ii}\right)(t,x')+F_{00}\,,
\end{equation}
where $F_{00}$ obeys
\begin{equation}\label{eq:F00}
    \partial^2 F_{00}=\partial_0^2 F\,.
\end{equation}
In deriving this we used $\partial^2\vert x-x'\vert=\frac{2}{\vert x-x'\vert}$. In order to solve \eqref{eq:F00} we note that on account of \eqref{eq:partialiFi} we have\footnote{Note that for harmonic $H$ and $H_i$ we have $\partial^2\left(r^2H\right)=4x^i\partial_i H+6H$ and $\partial^2\left(x^iH_i\right)=2\partial_i H_i$.}
\begin{equation}
    \partial^2\left[-\frac{r^2}{6}\partial_0^2 F+x^i\partial_0 F_i+\frac{1}{4\pi}\partial_0\int_{\mathcal{E}}d^3 x'\partial'_i\left(\vert x-x'\vert\tau_{0i}(t,x')\right)\right]=\partial_0^2 F\,.
\end{equation}
Using \eqref{eq:F[n]v2} as well as \eqref{eq:conservationtau1} we can write
\begin{eqnarray}
    P_{00} & = & \frac{1}{4\pi}\int_{\mathcal{E}}d^3x'\frac{\tau_{00}(t,x')}{\vert x-x'\vert}-\frac{3}{32\pi}\int_{\mathcal{E}}d^3x'\left(\vert x-x'\vert-r\right)\partial_0^2\left(\tau_{00}+\tau_{ii}\right)(t,x')\nonumber\\
    &&-\frac{1}{4\pi}\int_{r'=\varepsilon} d\Omega' \varepsilon^2 n'^i\left(\vert x-x'\vert-r\right)\partial_0\tau_{0i}(t,x')\nonumber\\
    &&-\frac{r^2}{6}\partial_0^2 \hat F+x^i\partial_0 F_i-2\tilde F\,,\label{eq:P00v2}
\end{eqnarray}
where $\tilde F$ is a decaying harmonic function.

The expression for $P_{00}$ at the moment does not decay for large $r$. We can work out that
\begin{eqnarray}
    P_{00} & = & \frac{1}{2}n^i\partial_0^2\left[\frac{3}{16\pi}\int_{\mathcal{E}}d^3x' x'^i\left(\tau_{00}+\tau_{ii}\right)(t,x')-\mathcal{F}_i\right]\\
    &&+x^i\partial_0\left(F_i-\frac{1}{4\pi}r^{-1}\int_{\mathcal{E}}d^3 x'\left(\tau_{0i}+\frac{1}{4}x'^i\partial_0\left(\tau_{00}+\tau_{jj}\right)\right)\right)+\mathcal{O}(r^{-1})\,.\nonumber
\end{eqnarray}
If in \eqref{eq:F[n]v2} for $l=1$ we set 
\begin{eqnarray}
    \mathcal{F}_i & = & \frac{3}{16\pi}\int_{\mathcal{E}}d^3x' x'^i\left(\tau_{00}+\tau_{jj}\right)(t,x')\,,\label{eq:calFi}
\end{eqnarray}
which is consistent with \eqref{eq:epsilonderF}
and if we take for $F_i$
\begin{eqnarray}
    F_i & = & \frac{1}{4\pi}r^{-1}\int_{\mathcal{E}}d^3 x'\left(\tau_{0i}+\frac{1}{4}x'^i\partial_0\left(\tau_{00}+\tau_{jj}\right)\right)+\mathcal{O}(r^{-2})\,,\label{eq:LOFi}
\end{eqnarray}
then $P_{00}$ will decay. This together with \eqref{eq:calFl=0} is compatible with equation \eqref{eq:partialiFi} for $\partial_i F_i$ which is now solved at leading order.

We still need to show that the integral in \eqref{eq:calFi} is well-defined which requires $\int d\Omega'n'^i\left(\tau_{00}+\tau_{jj}\right)(t,x')$ to decay strictly faster than $r^{-4}$ for  constant $t$. We will show that this is the case for $n=2$. There are two kinds of terms in $\tau_{00}+\tau_{ii}$. The first kind (type I terms) are terms that decay with $r$ and where the coefficients are functions of $t$. In that case higher multipole moments decay faster and faster. For these types of terms we will see that $\int d\Omega'n'^i\left(\tau_{00}+\tau_{jj}\right)=\mathcal{O}(r^{-5})$. The other types of terms (type II terms) are terms that decay with $r$ where the coefficients depend on $u$ (possibly multiplied by a function of $t$). The integral over $d^3 x'$ is at constant $t$. Here we will use the assumption that the sources  rapidly decay for large negative values of their argument to functions for which the integrals \eqref{eq:calFl=0} and \eqref{eq:calFi} are finite\footnote{We assume that in the distant past the solution settles, up to terms that are exponentially small, to some stationary configuration.}. We will now check that the integral is well-defined for the type I terms. 

\begingroup \allowdisplaybreaks
For $n=2$ we can decompose $\tau_{00}+\tau_{ii}$ into two pieces depending on whether the terms in its multipole expansion are of type I or type II. Using \eqref{eq:sourcetraceP} we define
\begin{equation}
    -\frac{3}{4}\left(\tau_{00}+\tau_{ii}\right)=S^{\text{I}}+S^{\text{II}}\,,
\end{equation}
where $S^{\text{I}}$ is defined as 
\begin{equation}
    S^{\text{I}}=S\Big\vert_{\tilde W_{ij}=0}\,,
\end{equation}
i.e. it is the part of the source term that does not depend on the free wave solutions. We have
\begin{eqnarray}
    S^{\text{I}} & = & \frac{1}{4}\left(\partial_0h^{[1]}_{ii}\right)^2+\frac{1}{4}\left(\partial_i h_{jj}^{[1]}\right)^2\nonumber\\
    &&+\frac{3}{2}\left(G^{[1]}_{ij}+\partial_i\Lambda^{[1]}_j+\partial_j\Lambda^{[1]}_i\right)\partial_{ij}\frac{\mathcal{H}^{[1]}}{3r}\nonumber\\
    &&-\frac{3}{2}\left(G^{[1]}_{ij}+\partial_i\Lambda^{[1]}_j+\partial_j \Lambda^{[1]}_i\right)\partial_{ijk}\left( \frac{\ddot{\mathcal{P}}_{k}}{r}\right)\nonumber\\
    &&-\frac{3}{8}\left(\partial_0 G_{ij}^{[1]}-\partial_i G_{0j}^{[1]}-\partial_j G_{0i}^{[1]}-2\partial_i\partial_j\Lambda^{[1]}_0\right)^2\nonumber\\
    &&+\frac{3}{8}\left(\partial_iG^{[1]}_{kl}+\partial_i\partial_k\Lambda^{[1]}_l+\partial_i\partial_l\Lambda^{[1]}_k\right)^2\nonumber\\
    &&+\frac{3}{8}\left(\partial_k G_{li}^{[1]}-\partial_l G_{ki}^{[1]}+\partial_i\partial_k\Lambda^{[1]}_l-\partial_i\partial_l\Lambda^{[1]}_k\right)^2\,,\\
    S^{\text{II}} & = & \frac{3}{2}\tilde W_{ij}^{[1]}\partial_0^2 \tilde W_{ij}^{[1]}-\frac{3}{8}\left(\partial_0 \tilde W_{ij}^{[1]}\right)^2+\frac{3}{8}\partial_i \tilde W^{[1]}_{kl}\partial_i \tilde W^{[1]}_{kl}\nonumber\\
    &&+\frac{3}{8}\left(\partial_k \tilde W_{li}^{[1]}-\partial_l \tilde W_{ki}^{[1]}\right)\left(\partial_k \tilde W_{li}^{[1]}-\partial_l \tilde W_{ki}^{[1]}\right)\nonumber\\
    &&+\frac{1}{2}\tilde W_{ij}^{[1]}\partial_{ij}\left(\frac{\mathcal{H}^{[1]}}{r}\right)-\frac{3}{2}\tilde W_{ij}^{[1]}\partial_{ijk}\left(\frac{\ddot {\mathcal{P}}_k}{r}\right)\nonumber\\
    &&+ \frac{3}{2}\left(G_{ij}^{[1]}+\partial_i\Lambda^{[1]}_j+\partial_j\Lambda^{[1]}_i\right)\partial_0^2 \tilde W_{ij}^{[1]}\nonumber\\
    &&-\frac{3}{4}\partial_0 \tilde W_{ij}^{[1]}\left(\partial_0 G_{ij}^{[1]}-\partial_i G_{0j}^{[1]}-\partial_j G_{0i}^{[1]}-2\partial_i\partial_j\Lambda^{[1]}_0\right)\nonumber\\
    &&+\frac{3}{4}\partial_i \tilde W^{[1]}_{kl}\left(\partial_iG^{[1]}_{kl}+\partial_i\partial_k\Lambda^{[1]}_l+\partial_i\partial_l\Lambda^{[1]}_k\right)\\
    &&+\frac{3}{4}\left(\partial_k \tilde W_{li}^{[1]}-\partial_l \tilde W_{ki}^{[1]}\right)\left(\partial_k G_{li}^{[1]}-\partial_l G_{ki}^{[1]}+\partial_i\partial_k\Lambda^{[1]}_l-\partial_i\partial_l\Lambda^{[1]}_k\right)\,.\nonumber
\end{eqnarray}
In writing these two types of sources we used the decomposition \eqref{eq:h[1]00}, \eqref{eq:h[1]i0}, \eqref{eq:h[1]ijTT} of the linearised solution. 
\endgroup

It is useful to note that
\begin{eqnarray}
    S^{\text{I}} & = & \frac{1}{4}\left(\partial_0 h^{[1]}_{ii}\right)^2+\frac{1}{4}\left(\partial_i h^{[1]}_{jj}\right)^2+\frac{1}{2}\mathcal{H}^{[1]}G^{[1]}_{ij}\partial_{ij}r^{-1}\nonumber\\
    &&-\frac{3}{8}\left(\partial_0 G_{ij}^{[1]}-\partial_i G_{0j}^{[1]}-\partial_j G_{0i}^{[1]}-2\partial_i\partial_j\Lambda^{[1]}_0\right)^2+\mathcal{O}(r^{-6})\,.
\end{eqnarray}
It follows that 
\begin{equation}\label{eq:partial0SI}
    \partial_0S^{\text{I}} = \mathcal{O}(r^{-5})\,.
\end{equation}

By using the properties of the linearised solution we can show that schematically
\begin{equation}  S^{\text{I}}=r^{-4}\left([l=0]+[l=2]+[l=4]\right)+r^{-5}\left([l=1]+[l=3]+[l=5]+[l=7]\right)+\mathcal{O}(r^{-6})
\end{equation}
where $[l=N]$ denotes a term of form $C_L(t)\hat n^L$ for $l=N$. We conclude from this that 
\begin{eqnarray}
    \int d\Omega S^{\text{I}} & = & \mathcal{O}(r^{-4})\,,\label{eq:falloffSIl=0}\\
    \int d\Omega n^i S^{\text{I}} & = & \mathcal{O}(r^{-5})\,.\label{eq:falloffSIl=1}
\end{eqnarray}
This does not continue as for example $\int d\Omega \hat n^{ij} S^I = \mathcal{O}(r^{-4})$ as opposed to $\mathcal{O}(r^{-6})$. In any case we have shown that \eqref{eq:calFi}, which we can write as
\begin{equation}
    \mathcal{F}_i=-\frac{1}{4\pi}\int_\varepsilon^\infty dr' r'^3\int d\Omega'n'^i\left(S^{\text{I}}+S^{\text{II}}\right)(t,x')\,,
\end{equation}
is finite.

The decaying harmonic functions $F$ and $F_i$ in the solutions for $P_{ii}$ and $P_{0i}$ are now required to be of the following form
\begin{eqnarray}
    F & = & \frac{3}{16\pi}r^{-1}\int_{\mathcal{E}}d^3x' \left(\tau_{00}+\tau_{jj}\right)-\frac{3}{16\pi}\partial_i r^{-1}\int_{\mathcal{E}}d^3x' x'^i\left(\tau_{00}+\tau_{jj}\right)+\check F\,,\nonumber\\
    &&\label{eq:Fnv2}\\
    F_i & = & \frac{1}{4\pi}r^{-1}\int_{\mathcal{E}}d^3 x'\left(\tau_{0i}+\frac{1}{4}x'^i\partial_0\left(\tau_{00}+\tau_{jj}\right)\right)+\hat F_i\,,\label{eq:Fiv2}
\end{eqnarray}
where $\check F$ is order $r^{-3}$ and $\hat F_i$ is order $r^{-2}$. In here we used \eqref{eq:F[n]v2}, \eqref{eq:calFi} and \eqref{eq:LOFi}. The function $\check F$ is given by
\begin{equation}\label{eq:expcheckF}
    \check F=\sum_{l=2}^\infty\frac{(-1)^l}{l!}\partial_L\left(\frac{\mathcal{F}_L(t,\varepsilon)}{r}\right)\,,
\end{equation}
where we used \eqref{eq:expF}.
These expressions for $F$ and $F_i$ solve \eqref{eq:partialiFi} at the leading order, i.e. both sides are now order $r^{-3}$. Furthermore, it can be checked that they remove the $\varepsilon$ dependence at the relevant orders in $1/r$. For $F$ this follows because we can show by differentiating\footnote{Note that $\int_{\mathcal{E}}d^3x'=\int_{\varepsilon}^\infty dr'\int d\Omega' r'^2$ and so we are differentiating with respect to the lower cutoff of the radial integrals.} \eqref{eq:Fnv2} with respect to $\varepsilon$ that
\begin{equation}\label{eq:partepscheckF}
    \partial_{\varepsilon}F=\partial_{\varepsilon}\check F-\frac{3}{16\pi}\int_{r'=\varepsilon}d\Omega'\varepsilon^2\sum_{l=0}^1(-1)^lx'^L\partial_L r^{-1}\left(\tau_{00}+\tau_{jj}\right)\,,
\end{equation}
and this is in agreement with \eqref{eq:partepsF[n]}. In the same manner we can check that the $\varepsilon$ derivative of \eqref{eq:Fiv2} is in agreement with \eqref{eq:partialepsFi}.

These expressions for $F$ and $F_i$ allow us to rewrite $P_{00}$ in
\eqref{eq:P00v2} as 
\begin{eqnarray}
    P_{00} & = & \frac{1}{4\pi}\int_{\mathcal{E}}d^3x'\frac{\tau_{00}(t,x')}{\vert x-x'\vert}-\frac{3}{32\pi}\int_{\mathcal{E}}d^3x'\left(\vert x-x'\vert-r+n^jx'^j\right)\partial_0^2\left(\tau_{00}+\tau_{ii}\right)(t,x')\nonumber\\
    &&-\frac{1}{4\pi}\int_{r'=\varepsilon} d\Omega' \varepsilon^2 n'^i\left(\vert x-x'\vert-r+n^jx'^j\right)\partial_0\tau_{0i}(t,x')\nonumber\\
    &&-\frac{r^2}{6}\partial_0^2 \check F+x^i\partial_0 \hat F_i-2\tilde F\,,
\end{eqnarray}
where we used
\begin{eqnarray}
    -\frac{r^2}{6}\partial_0^2 \hat F+x^i\partial_0 F_i & = & -\frac{r^2}{6}\partial_0^2 \check F+x^i\partial_0 \hat F_i-\frac{3}{32\pi}n_i\int_{\mathcal{E}}d^3x' x'^i\partial_0^2\left(\tau_{00}+\tau_{jj}\right)\nonumber\\
    &&-\frac{1}{4\pi}\int_{r'=\varepsilon}d\Omega' \varepsilon^2 n'^i n^jx'^j\partial_0\tau_{0i}\,,
\end{eqnarray}
which follows in particular from the identity
\begin{equation}
    n^i\int_{\mathcal{E}}d^3x'\partial_0\tau_{0i}=-\frac{1}{2}\int_{\mathcal{E}}d^3x' n^i x'^i\partial_0^2\left(\tau_{00}+\tau_{jj}\right)-\int_{r'=\varepsilon}d\Omega' \varepsilon^2 n'^i n^jx'^j\partial_0\tau_{0i}\,.
\end{equation}
This latter result follows from partial integration and the time derivative of \eqref{eq:conservationtau1}.

Consider equation \eqref{eq:partialiFi}. It is useful to redefine $\hat F_i$ as follows
\begin{equation}\label{eq:redefhatFi}
    \hat F_i=\check F_i+\frac{1}{4\pi}\sum_{l=1}^\infty\frac{(-1)^{l+1}}{(l+1)!}\partial_L r^{-1}\int_{r'=\varepsilon}d\Omega' r'^2 x'^{\langle iL\rangle} n'^j \tau_{0j}\,,
\end{equation}
where $x'^{\langle iL\rangle}=r'^{l+1}\hat n'^{iL}$. 
In here $\check F_i$ is a decaying harmonic that is order $r^{-2}$ and that obeys
\begin{equation}\label{eq:divcheckFi}
    \partial_i\left(\check F_i-\frac{1}{3}x^i\partial_0\check F\right)=0\,,
\end{equation}
which follows from \eqref{eq:partialiFi}.

In terms of the $\check F$ and $\check F_i$ functions we have
\begin{eqnarray}
    P_{ii} & = & \frac{3}{16\pi}\left[\int_{\mathcal{E}}d^3 x'\frac{\tau_{00}+\tau_{ii}}{\vert x-x'\vert}-\sum_{l=0}^1\frac{(-1)^l}{l!}\partial_L r^{-1}\int_{\mathcal{E}} d^3 x' x'^L\left(\tau_{00}+\tau_{jj}\right)\right]\nonumber\\
    &&-\check F\,,\label{eq:Piiv3app}\\
P_{0i} & = & \frac{1}{4\pi}\int_{\mathcal{E}} d^3x'\frac{\tau_{0i}}{\vert x-x'\vert}-\frac{1}{4\pi} r^{-1}\int_{\mathcal{E}}d^3 x' \tau_{0i}\nonumber\\
&&-\frac{1}{16\pi}\partial_i\partial_0\left[\int_{\mathcal{E}} d^3x'\vert x-x'\vert\left(\tau_{00}+\tau_{jj}\right)-\sum_{l=0}^1\frac{(-1)^l}{l!}\partial_L r\int_{\mathcal{E}}d^3 x' x'^L\left(\tau_{00}+\tau_{kk}\right)\right]\nonumber\\
&&-\frac{1}{4\pi}\sum_{l=1}^\infty\frac{(-1)^{l+1}}{(l+1)!}\partial_L r^{-1}\int_{r'=\varepsilon}d\Omega' r'^2 x'^{\langle iL\rangle} n'^j \tau_{0j}\nonumber\\
&&-\check F_i+\frac{1}{3}x^i\partial_0\check F\,,\label{eq:P0iv3app}\\
P_{00} & = & \frac{1}{4\pi}\int_{\mathcal{E}}d^3x'\frac{\tau_{00}}{\vert x-x'\vert}\nonumber\\
    &&-\frac{3}{32\pi}\partial_0^2\left[\int_{\mathcal{E}}d^3x'\vert x-x'\vert\left(\tau_{00}+\tau_{ii}\right)-\sum_{l=0}^1\frac{(-1)^l}{l!}\partial_L r\int_{\mathcal{E}}d^3 x' x'^L\left(\tau_{00}+\tau_{kk}\right)\right]\nonumber\\
    &&-\frac{1}{4\pi}\int_{r'=\varepsilon} d\Omega' \varepsilon^2 n'^j\left(\sum_{l=2}^\infty\frac{(-1)^l}{l!}\partial_L r \left(x'^L-x'^{\langle L\rangle}\right)\partial_0\tau_{0j}\right)\nonumber\\
    &&-\frac{r^2}{6}\partial_0^2 \check F+ x^i\partial_0\check F_i-2\tilde F\,.\label{eq:P00v3app}
\end{eqnarray}
In the derivation of \eqref{eq:P00v3app} we started from \eqref{eq:P00v2} and used
\begin{align}
    & \frac{1}{4\pi}\sum_{l=1}^\infty\frac{(-1)^{l+1}}{(l+1)!}x^i\partial_L r^{-1}\int_{r'=\varepsilon}d\Omega' \varepsilon^2 n'^j x'^{\langle iL\rangle}\partial_0\tau_{0j}\nonumber\\
    =&-\frac{1}{4\pi}\sum_{l=2}^\infty\frac{(-1)^l}{l!}\frac{r^2}{2l-1}\partial_L r^{-1}\int_{r'=\varepsilon}d\Omega' \varepsilon^2 n'^j x'^{L}\partial_0\tau_{0j}\nonumber\\
    =&\frac{1}{4\pi}\sum_{l=2}^\infty\frac{(-1)^l}{l!}\partial_L r\int_{r'=\varepsilon}d\Omega' \varepsilon^2 n'^j x'^{\langle L\rangle}\partial_0\tau_{0j}\nonumber\\
    =&\frac{1}{4\pi}\int_{r'=\varepsilon}d\Omega' \varepsilon^2 n'^j\left(\sum_{l=2}^\infty\frac{(-1)^l}{l!}\partial_L r x'^{\langle L\rangle}\partial_0\tau_{0j}\right)\nonumber\\
    =&-\frac{1}{4\pi}\int_{r'=\varepsilon}d\Omega' \varepsilon^2 n'^j\left(\sum_{l=2}^\infty\frac{(-1)^l}{l!}\partial_L r \left(x'^L-x'^{\langle L\rangle}\right)\partial_0\tau_{0j}\right)\nonumber\\
    &+\frac{1}{4\pi}\int_{r'=\varepsilon}d\Omega' \varepsilon^2 n'^j\left(\vert x-x'\vert-r+n\cdot x'\right)\partial_0\tau_{0j}\,,
\end{align}
where in the second equality we used
\begin{equation}
    \check{\mathcal{F}}_L r^2\partial_L r^{-1}=-(2l-1)\check{\mathcal{F}}_L\partial_Lr\,,
\end{equation}
since $\check{\mathcal{F}}_L$ is any STF tensor.

Note that in \eqref{eq:Piiv3app}--\eqref{eq:P00v3app} for integrals over the entire exterior zone involving $\tau_{00}+\tau_{kk}$ we are always subtracting off the $l=0,1$ terms and that for the integral over the exterior zone involving $\tau_{0i}$ we subtract the $l=0$ term. These subtractions are the result of demanding the particular solutions to obey the boundary conditions and the transverse gauge condition.

The objects $\check F$, $\check F_i$ and $\tilde F$ take the form of a homogeneous solution (similar to $H_i, H, \tilde H$ used in equations \eqref{eq:Mi}--\eqref{eq:condition_H^i}). The dictionary is $H=-\check F$, $H_i=\check F_i$ and $\tilde H=\tilde F$ (and $\check F$ has its $l=0,1$ terms and $\check F_i$ its $l=0$ term removed).

\subsection{cutoff independence}

We still need to show that we have enough freedom in the functions $\check F$, $\check F_i$ and $\tilde F$ to make the particular solutions $\varepsilon$-independent. We already showed this for $P_{ii}$.

To address this for $P_{0i}$ we will first solve \eqref{eq:divcheckFi}. Using a decomposition similar to \eqref{eq:Fi} as well as \eqref{eq:expcheckF} we can solve \eqref{eq:divcheckFi} by writing
\begin{equation}\label{eq:checkFiT}
    \check F_i = \check F_i(T)+\frac{1}{3}x^i\partial_0\check F+\frac{2}{3}\sum_{l=1}^\infty\frac{(-1)^{l+1}}{(l+1)!}\partial_L r^{-1}\partial_0\mathcal{F}_{iL}-\frac{1}{3}\partial_i\partial_0\sum_{l=2}^\infty\frac{(-1)^l}{l!}\partial_L r\mathcal{F}_L\,,
\end{equation}
where $\check F_i(T)$ is harmonic and transverse.
Consider $P_{0i}$ as given in \eqref{eq:P0iv3} and use \eqref{eq:checkFiT} to write it as
\begin{eqnarray}
    P_{0i} & = & \frac{1}{4\pi}\int_{\mathcal{E}} d^3x'\frac{\tau_{0i}}{\vert x-x'\vert}-\frac{1}{4\pi} r^{-1}\int_{\mathcal{E}}d^3 x' \tau_{0i}\nonumber\\
&&-\frac{1}{3}\partial_i\partial_0\left[\frac{3}{16\pi}\int_{\mathcal{E}} d^3x'\vert x-x'\vert\left(\tau_{00}+\tau_{jj}\right)\right.\nonumber\\
&&\left.-\frac{3}{16\pi}\sum_{l=0}^1\frac{(-1)^l}{l!}\partial_L r\int_{\mathcal{E}}d^3 x' x'^L\left(\tau_{00}+\tau_{kk}\right)-\sum_{l=2}^\infty\frac{(-1)^l}{l!}\partial_L r\mathcal{F}_L\right]\\
&&-\frac{1}{4\pi}\sum_{l=1}^\infty\frac{(-1)^{l+1}}{(l+1)!}\partial_L r^{-1}\int_{r'=\varepsilon}d\Omega' \varepsilon^2 n'^j x'^{iL}\tau_{0j}\nonumber\\
&&-\check F_i(T)-\frac{2}{3}\sum_{l=1}^\infty\frac{(-1)^{l+1}}{(l+1)!}\partial_L r^{-1}\partial_0\mathcal{F}_{iL}\,.\nonumber
\end{eqnarray}
Hence we get
\begin{eqnarray}
  \partial_\varepsilon\check F_i(T) & = & -\frac{1}{4\pi}\sum_{l=1}^\infty\frac{(-1)^l}{l!}\varepsilon^{l+2}\partial_L r^{-1}\int_{r'=\varepsilon} d\Omega'\hat n'^L\tau_{0i}-\frac{2}{3}\sum_{l=1}^\infty\frac{(-1)^{l+1}}{(l+1)!}\partial_L r^{-1}\partial_0\partial_\varepsilon\mathcal{F}_{iL}\nonumber\\
  &&+\partial_i\partial_0\left[\frac{1}{16\pi}\sum_{l=2}^\infty\frac{(-1)^l}{l!}\varepsilon^{l+2}\partial_L r\int_{r'=\varepsilon}d\Omega'\left(n'^L-\hat n'^L\right)\left(\tau_{00}+\tau_{jj}\right)\right]\nonumber\\
&&-\frac{1}{4\pi}\sum_{l=1}^\infty\frac{(-1)^{l+1}}{(l+1)!}\partial_L r^{-1}\partial_\varepsilon \int_{r'=\varepsilon}d\Omega' \varepsilon^2 n'^j x'^{iL}\tau_{0j}\,,
\end{eqnarray}
where in the second line we used \eqref{eq:condcalF_L}. If we can show that $\partial_\varepsilon\check F_i(T)$ is harmonic and transverse then there is enough freedom in $\check F_i(T)$ to make $P_{0i}$ independent of $\varepsilon$.
The right-hand side is harmonic\footnote{The middle line is harmonic because $\partial^2 r=2r^{-1}$ and $\partial_L r^{-1}$ is STF so that its contraction with $n'^L-\hat n'^L$ vanishes.}. It can be shown that the right-hand side is also transverse. To show that the right-hand side is transverse we compute
\begin{eqnarray}
\partial_i\partial_{\varepsilon}\check F_i(T) & = & -\frac{2}{3}\sum_{l=2}^\infty\frac{(-1)^l}{l!}\partial_L r^{-1}\partial_0\partial_\varepsilon\mathcal{F}_L\nonumber\\
    &&-\frac{1}{4\pi}\sum_{l=2}^\infty\frac{(-1)^l}{l!}\partial_L r^{-1}\partial_\varepsilon\int_{r'=\varepsilon}d\Omega'\varepsilon^2 n'^i x'^L\tau_{0i}(t,x')\nonumber\\
    &&-\frac{1}{4\pi}\sum_{l=1}^\infty\frac{(-1)^l}{l!}\partial_{iL} r^{-1}\int_{r'=\varepsilon}d\Omega'\varepsilon^2 x'^L\tau_{0i}(t,x')\,.
\end{eqnarray}
Next we rewrite the first line using \eqref{eq:condcalF_L}. Furthermore, we used that\footnote{This follows from the following observation
\begin{eqnarray}
\partial_{\varepsilon}\int_{r'=\varepsilon}d\Omega' \varepsilon^2 n'^iX_i & = & \left(\partial_{r'}\int d\Omega' r'^2 n'^i X_i\right)\Big\vert_{r'=\varepsilon}\nonumber\\
& = & \int_{r'=\varepsilon} d\Omega' r'^2\left[\partial_{r'}\left(n'^i X_i\right)+\frac{2}{r'}n'^i X_i+P'_{jk}\partial'_k\left(P'_{ij}X_i\right)\right]\Big\vert_{r'=\varepsilon}\nonumber\\
& = & \int_{r'=\varepsilon} d\Omega' r'^2\partial'_i X_i\,,
\end{eqnarray}
where the term in square brackets is the divergence in spherical coordinates. We used that 
\begin{equation}
    \int d\Omega' P'_{jk}\partial'_k\left(P'_{ij}X_i\right)=\int_V d^3x'P'_{jk}\partial'_k\left(P'_{ij}X_i\right)\delta(r'-\varepsilon)=0\,,
\end{equation}
 where $V$ is a ball of radius $R>\varepsilon$ with centre at $r=0$. In here $P'_{ij}=\delta_{ij}-n'_i n'_j$ is the projector onto the hypersurface $r'=\text{cst}$.}
\begin{equation}
\partial_\varepsilon\int_{r'=\varepsilon}d\Omega'\varepsilon^2n'^i X_i=\int_{r'=\varepsilon}d\Omega'\varepsilon^2\partial'_i X_i\,,
\end{equation}
for any $X_i$. If we apply this to $X_i=x'^L\tau_{0i}(t,x')$ then we can show that $\partial_i\partial_{\varepsilon}\check F_i(T)=0$ using \eqref{eq:conservationtau1}.
It follows that we can always find an appropriate $\check F_i(T)$ to make $P_{0i}$ $\varepsilon$-independent.

Finally, we need to show that $\tilde F$ can be used to make $P_{00}$ $\varepsilon$-independent. This requires showing that setting $\partial_\varepsilon P_{00}=0$ leads to an equation for $\partial_\varepsilon \tilde F$ that is harmonic. Using \eqref{eq:P00v3} we obtain
\begin{align}
2\partial^2\partial_\varepsilon\tilde F & =  \partial_0^2\left[\partial_\varepsilon \check F-\frac{3}{16\pi}\sum_{l=2}^\infty\frac{(-1)^l}{l!}\partial_L r^{-1}\int_{r'=\varepsilon}d\Omega' \varepsilon^{2}x'^L\left(\tau_{00}+\tau_{ii}\right)\right]=0\,,
\end{align}
where we used \eqref{eq:partepscheckF} and \eqref{eq:condcalF_L}.

Consider the expression for $P_{00}$. The first two terms on the last line can be written as
\begin{equation}
    x^i\left(\check F_i-\frac{1}{3}x^i\partial_0\check F\right)+\frac{r^2}{6}\partial_0^2\check F\,.
\end{equation}
Using \eqref{eq:checkFiT} we have
\begin{eqnarray}
    x^i\left(\check F_i-\frac{1}{3}x^i\partial_0\check F\right) & = & x^i\check F_i(T)+\frac{2}{3}\sum_{l=1}^\infty\frac{(-1)^{l+1}}{(l+1)!}x^i\partial_L r^{-1}\partial_0\mathcal{F}_{iL}\nonumber\\
    &&-\frac{1}{3}x^i\partial_i\partial_0\sum_{l=2}^\infty\frac{(-1)^l}{l!}\partial_L r\mathcal{F}_L\nonumber\\
    & = & x^i\check F_i(T)-\frac{2}{3}\sum_{l=1}^\infty\frac{(-1)^{l+1}}{(l+1)!}\frac{r^2}{2l+1}\partial_{iL} r^{-1}\partial_0\mathcal{F}_{iL}\nonumber\\
    &&+\frac{1}{3}\partial_0\sum_{l=2}^\infty\frac{(-1)^l}{l!}(l-1)\partial_L r\mathcal{F}_L\nonumber\\
    & = & x^i\check F_i(T)-\frac{2}{3}\sum_{l=2}^\infty\frac{(-1)^{l}}{l!}\frac{r^2}{2l-1}\partial_{L} r^{-1}\partial_0\mathcal{F}_{L}\nonumber\\
    &&+\frac{1}{3}\partial_0\sum_{l=2}^\infty\frac{(-1)^l}{l!}(l-1)\partial_L r\mathcal{F}_L\nonumber\\
    & = & x^i\check F_i(T)+\frac{1}{3}\partial_0\sum_{l=2}^\infty\frac{(-1)^l}{l!}(l+1)\partial_L r\mathcal{F}_L\,.
\end{eqnarray}
Now we add $\frac{r^2}{6}\partial_0^2\check F$ to this which upon using that
\begin{equation}
    \mathcal{F}_L r^2\partial_L r^{-1}=-(2l-1)\mathcal{F}_L\partial_Lr\,,
\end{equation}
leads to 
\begin{equation}
    -\frac{r^2}{6}\partial_0^2 \check F+ x^i\partial_0\check F_i=x^i\partial_0 \check F_i(T)+\frac{1}{2}\partial_0^2\sum^\infty_{l=2}\frac{(-1)^l}{l!}\partial_L r\mathcal{F}_L\,.
\end{equation}
This allows us to write
\begin{eqnarray}
P_{00} & = & \frac{1}{4\pi}\int_{\mathcal{E}}d^3x'\frac{\tau_{00}}{\vert x-x'\vert}-\overset{\circ}{F}\\
    &&\hspace{-1cm}-\frac{3}{32\pi}\partial_0^2\left[\int_{\mathcal{E}}d^3x'\vert x-x'\vert\left(\tau_{00}+\tau_{ii}\right)-\sum_{l=0}^1\frac{(-1)^l}{l!}\partial_L r\int_{\mathcal{E}}d^3 x' x'^{L}\left(\tau_{00}+\tau_{kk}\right)\right.\nonumber\\
    &&\left.-\frac{16\pi}{3}\sum^\infty_{l=2}\frac{(-1)^l}{l!}\partial_L r\mathcal{F}_L\right]\,,\nonumber
\end{eqnarray}
where we defined
\begin{equation}
\overset{\circ}{F}=    \frac{1}{4\pi}\int_{r'=\varepsilon}d\Omega'\varepsilon^2 n'^j\left(\sum_{l=2}^\infty\frac{(-1)^l}{l!}\partial_L r \left(x'^L-x'^{\langle L\rangle}\right)\partial_0\tau_{0j}\right)-x^i\partial_0 \check F_i(T)+2\tilde F\,.
\end{equation}
Since all three terms on the right-hand side are decaying harmonic functions we can simply combine them into one object.

The expressions for $P_{0i}$ and $P_{00}$ both contain the following object
\begin{equation}
    \int_{\mathcal{E}}d^3x'\vert x-x'\vert\left(\tau_{00}+\tau_{ii}\right)-\sum_{l=0}^1\frac{(-1)^l}{l!}\partial_L r\int_{\mathcal{E}}d^3 x' x'^{L}\left(\tau_{00}+\tau_{kk}\right)-\frac{16\pi}{3}\sum^\infty_{l=2}\frac{(-1)^l}{l!}\partial_L r\mathcal{F}_L\,.
\end{equation}
The Taylor expansion of $\vert x-x'\vert$ does not contain only STF tensors and for this reason having only STF tensors $\mathcal{F}_L$ is not sufficient to make the expression $\varepsilon$ independent. So we perform one final redefinition
\begin{eqnarray}
    \bar{F}_i(T) & = & \check F_i(T)+\frac{1}{3}\partial_i\partial_0\sum_{l=2}^\infty\frac{(-1)^l}{l!}\partial_L r\left(\mathcal{G}_L-\mathcal{F}_L\right)\,,\\
   \bar{F} & = & \overset{\circ}{F}+\frac{1}{4}\partial_0^2\sum_{l=2}^\infty\frac{(-1)^l}{l!}\partial_L r\left(\mathcal{G}_L-\mathcal{F}_L\right)\,,
\end{eqnarray}
where we introduced $\mathcal{G}_L$ which is totally symmetric but not traceless and whose STF part is equal to $\mathcal{F}_L$, i.e. $\mathcal{G}_{\langle L\rangle}=\mathcal{F}_L$. This latter property can be used to show that $\bar F_i(T)$ is harmonic and transverse and that $\bar F$ is harmonic.

We then find the following expressions
\begin{eqnarray}
    P_{ii} & = & \frac{3}{16\pi}\left[\int_{\mathcal{E}}d^3 x'\frac{\tau_{00}+\tau_{ii}}{\vert x-x'\vert}-r^{-1}\mathcal{M}+\partial_i r^{-1}\mathcal{M}_i\right.\nonumber\\
    &&\left.-\frac{16\pi}{3}\sum^\infty_{l=2}\frac{(-1)^l}{l!}\partial_L r^{-1}\mathcal{F}_L\right]\,,\\
    P_{0i} & = & \mathcal{P}_{0i}-\frac{2}{3}\partial_i\partial_0 Q_{jj}\,,\\
P_{00} & = & {\mathcal{P}}_{00}-\partial_0^2Q_{ii}\,,
\end{eqnarray}
where
\begin{eqnarray}
\mathcal{M}(t) & = & \int_{\mathcal{E}}d^3x' \left(\tau_{00}+\tau_{ii}\right)(t,x')\,,\\
    \mathcal{M}_i(t) & = & \int_{\mathcal{E}}d^3x' x'^i\left(\tau_{00}+\tau_{ii}\right)(t,x')\,.
\end{eqnarray}
In here we defined
\begin{eqnarray}
    Q_{ii} & = & \frac{3}{32\pi}\left[\int_{\mathcal{E}} d^3x'\vert x-x'\vert\left(\tau_{00}+\tau_{ii}\right)-r\mathcal{M}+\partial_i r\mathcal{M}_i\right.\nonumber\\
    &&\left.-\frac{16\pi}{3}\sum^\infty_{l=2}\frac{(-1)^l}{l!}\partial_L r\mathcal{G}_L\right]\,,\\
   \mathcal{P}_{0i} & = &  \frac{1}{4\pi}\int_{\mathcal{E}} d^3x'\frac{\tau_{0i}}{\vert x-x'\vert}-\frac{1}{4\pi} r^{-1}\int_{\mathcal{E}}d^3 x' \tau_{0i}\nonumber\\
   &&-\frac{1}{4\pi}\sum_{l=1}^\infty\frac{(-1)^{l+1}}{(l+1)!}\partial_L r^{-1}\int_{r'=\varepsilon}d\Omega'\varepsilon^2 n'^j x'^{\langle iL\rangle}\tau_{0j}\nonumber\\
&&-\frac{2}{3}\sum_{l=1}^\infty\frac{(-1)^{l+1}}{(l+1)!}\partial_L r^{-1}\partial_0\mathcal{F}_{iL}-\bar F_i(T)\,,\\
    {\mathcal{P}}_{00}& = & \frac{1}{4\pi}\int_{\mathcal{E}}d^3x'\frac{\tau_{00}}{\vert x-x'\vert}-\bar F\,.\label{eq:calP00app}
\end{eqnarray}
Each of these building blocks can be made to be independent of $\varepsilon$ by choosing appropriate $\mathcal{G}_L$, $\bar F_i(T)$ and $\bar F$. They have the properties
\begin{eqnarray}
    \partial^2Q_{ii} & = & P_{ii}\,,\\
    \partial_i{\mathcal{P}}_{0i} & = & \frac{2}{3}\partial_0 P_{ii}\,,\label{eq:divcalP0iapp}\\
    \partial^2 \mathcal{P}_{0i} & = & -\tau_{0i}\,,\\
    \partial^2 \mathcal{P}_{00} & = & -\tau_{00}\,.
\end{eqnarray}

We have shown that the particular solutions obey the gauge condition and that they can be made to be independent of $\varepsilon$. In the next subsection we work out their multipole expansion. This also allows us to fix the remaining freedom residing in $\mathcal{G}_L$, $\bar F_i(T)$ and $\bar F$ by choosing to work with the (Hadamard) finite part of the radial integrals with a lower $\varepsilon$ cutoff.

\subsection{Multipolar expansions in instantaneous sector and finite part}

Using \eqref{eq:fin1DGreen} for $f=P_{ii}$ and $S=-\frac{3}{4}\left(\tau_{00}+\tau_{ii}\right)$ and what we have learnt about the function $F$ we can write
\begin{eqnarray}
    P_{ii} & = & -\sum_{l=0}^1\frac{\hat n^L}{2l+1}r^l\int_r^\infty dr' r'^{1-l}S_L(t,r')+\sum_{l=0}^1\frac{\hat n^L}{2l+1}r^{-l-1}\int_r^\infty dr' r'^{2+l}S_L(t,r')\nonumber\\
    &&-\sum_{l=2}^\infty\frac{\hat n^L}{2l+1}r^l\int_r^\infty dr'  r'^{1-l}S_L(t,r')\\
    &&-\sum_{l=2}^\infty\frac{1}{2l+1}\frac{\hat n^L}{r^{l+1}}\left[\int_\varepsilon^r dr' r'^{l+2}S_L(t,r')+\frac{(2l+1)!!}{l!}\mathcal{F}_L(t,\varepsilon)\right]\nonumber\,.
\end{eqnarray}
We can choose the $\mathcal{F}_L(t,\varepsilon)$ such that the integral in the last line is the finite part of the divergent integral , i.e.
\begin{equation}
    \text{FP}\int_0^r dr' r'^{l+2}S_L(t,r')=\lim_{\varepsilon\to 0^+}\left[\int_\varepsilon^r dr' r'^{l+2}S_L(t,r')+\frac{(2l+1)!!}{l!}\mathcal{F}_L(t,\varepsilon)\right]\,,
\end{equation}
where $\mathcal{F}_L(t,\varepsilon)$ removes the terms that diverge as $\varepsilon\to 0^+$. The final expression for $P_{ii}$ is
\begin{eqnarray}
    P_{ii} & = & -\sum_{l=0}^1\frac{\hat n^L}{2l+1}r^l\int_r^\infty dr' r'^{1-l}S_L(t,r')+\sum_{l=0}^1\frac{\hat n^L}{2l+1}r^{-l-1}\int_r^\infty dr' r'^{2+l}S_L(t,r')\nonumber\\
    &&-\sum_{l=2}^\infty\frac{\hat n^L}{2l+1}r^l\int_r^\infty dr'  r'^{1-l}S_L(t,r')-\sum_{l=2}^\infty\frac{1}{2l+1}\frac{\hat n^L}{r^{l+1}}\text{FP}\int_0^r dr' r'^{l+2}S_L(t,r')\,.\nonumber\\
    &&
\end{eqnarray}
We will write this as
\begin{eqnarray}
    P_{ii} & = & \frac{3}{16\pi}\text{FP}\left[\int_{\mathcal{E}}d^3 x'\frac{\tau_{00}+\tau_{ii}}{\vert x-x'\vert}-r^{-1}\mathcal{M}+\partial_i r^{-1}\mathcal{M}_i\right]\,.\label{eq:FPexpPiiapp}
\end{eqnarray}

We will next work out the STF decomposition of $Q_{ii}$. To this end consider
\begin{equation}
    \int_{\mathcal{E}} d^3x'\vert x-x'\vert S(t,x')=\int_\varepsilon^r dr'\int d\Omega' r'^2\vert x-x'\vert S(t,x')+\int_r^\infty dr'\int d\Omega' r'^2\vert x-x'\vert S(t,x')\,.
\end{equation}
We use that 
\begin{eqnarray}
    \vert x-x'\vert & = & r\sqrt{1-2\frac{r'}{r}n\cdot n'+\frac{r'^2}{r^2}}\nonumber\\
    & = & r\sum_{l=0}^\infty \left[\frac{1}{2l+3}\left(\frac{r'}{r}\right)^{l+2}-\frac{1}{2l-1}\left(\frac{r'}{r}\right)^{l}\right]P_l(n\cdot n')\qquad\text{for $r>r'$}\,,\nonumber\\
    &&\\
    \vert x-x'\vert & = & r'\sqrt{1-2\frac{r}{r'}n\cdot n'+\frac{r^2}{r'^2}}\nonumber\\
    & = & r'\sum_{l=0}^\infty \left[\frac{1}{2l+3}\left(\frac{r}{r'}\right)^{l+2}-\frac{1}{2l-1}\left(\frac{r}{r'}\right)^{l}\right]P_l(n\cdot n')\qquad\text{for $r<r'$}\,.\nonumber\\
    && \label{eq:LmodesofS2}
\end{eqnarray}
Using \eqref{eq:LmodesofS} this allows us to write
\begin{eqnarray}
    \hspace{-.8cm}\frac{1}{4\pi}\int_{\mathcal{E}} d^3x'\vert x-x'\vert S(t,x') & = & \sum_{l=0}^\infty\frac{1}{(2l+1)(2l+3)}\frac{\hat n^L}{r^{l+1}}\int_\varepsilon^r dr' r'^{l+4}S_L(t,r')\nonumber\\
    \hspace{-.8cm}&&-\sum_{l=0}^\infty\frac{1}{(2l-1)(2l+1)}r^{1-l}\hat n^L\int_\varepsilon^r dr' r'^{l+2}S_L(t,r')\nonumber\\
    \hspace{-.8cm}&&+\sum_{l=0}^\infty\frac{1}{(2l+1)(2l+3)}r^{l+2}\hat n^L\int_r^\infty dr' r'^{1-l}S_L(t,r')\nonumber\\
    \hspace{-.8cm}&&-\sum_{l=0}^\infty\frac{1}{(2l-1)(2l+1)}r^{l}\hat n^L\int_r^\infty dr' r'^{3-l}S_L(t,r')\,.
\end{eqnarray}
Furthermore, we have
\begin{eqnarray}
    \hspace{-.6cm}\frac{1}{4\pi}\sum_{l=0}^1\frac{(-1)^l}{l!}\partial_L r\int_{\mathcal{E}}d^3x' x'^L S(t,x')=r\int_\varepsilon^\infty dr' r'^2S(t,r')-\frac{1}{3}n^i\int_\varepsilon^\infty dr' r'^3S_i(t,r').
\end{eqnarray}
Combined we obtain
\begin{align}
    &\frac{1}{4\pi}\int_{\mathcal{E}} d^3x'\vert x-x'\vert S(t,x')-\frac{1}{4\pi}\sum_{l=0}^1\frac{(-1)^l}{l!}\partial_L r\int_{\mathcal{E}}d^3x' x'^L S(t,x')\nonumber\\
    =&\sum_{l=0}^\infty\frac{1}{(2l+1)(2l+3)}\frac{\hat n^L}{r^{l+1}}\int_\varepsilon^r dr' r'^{l+4}S_L(t,r')\nonumber\\
    &-\sum_{l=2}^\infty\frac{1}{(2l-1)(2l+1)}r^{1-l}\hat n^L\int_\varepsilon^r dr' r'^{l+2}S_L(t,r')\nonumber\\
    &+\sum_{l=0}^\infty\frac{1}{(2l+1)(2l+3)}r^{l+2}\hat n^L\int_r^\infty dr' r'^{1-l}S_L(t,r')\nonumber\\
    &-\sum_{l=0}^\infty\frac{1}{(2l-1)(2l+1)}r^{l}\hat n^L\int_r^\infty dr' r'^{3-l}S_L(t,r')\nonumber\\
    &-r\int_r^\infty dr' r'^2S(t,r')+\frac{1}{3}n^i\int_r^\infty dr' r'^3S_i(t,r')\,.
\end{align}
Finally, we have
\begin{eqnarray}
 \sum_{l=2}^\infty\frac{(-1)^l}{l!}\partial_L r\mathcal{G}_L & = & \sum_{l=0}^\infty\frac{(-1)^l}{(l+2)!}\partial_{ijL}r\mathcal{G}_{ijL} \nonumber\\
 &=&\sum_{l=0}^\infty\frac{1}{(2l+1)(2l+3)}\frac{\hat n^L}{r^{l+1}}\frac{(2l+1)!!}{l!}\mathcal{G}_{iiL}\nonumber\\
 &&-\sum_{l=2}^\infty\frac{1}{(2l-1)(2l+1)}r^{1-l}\hat n^L\frac{(2l+1)!!}{l!}\mathcal{G}_{L}\,,
\end{eqnarray}
where we used that
\begin{equation}
    \partial_{ijL}r=\partial_{\langle ijL\rangle}r+\frac{(l+1)(l+2)}{2l+3}\delta_{(ij}\partial_{L)}r^{-1}\,.
\end{equation}
Note that $\mathcal{G}_{iiL}$ and $\mathcal{G}_{L}$ are two independent STF tensors.

If we identity as usual $S=-\frac{3}{4}\left(\tau_{00}+\tau_{ii}\right)$ then we can write
\begin{eqnarray}
    Q_{ii} & = & -\frac{1}{2}\left[\frac{1}{4\pi}\int_{\mathcal{E}} d^3x'\vert x-x'\vert S(t,x')-\frac{1}{4\pi}\sum_{l=0}^1\frac{(-1)^l}{l!}\partial_L r\int_{\mathcal{E}}d^3 x' x'^L S(t,x')\right.\nonumber\\
    &&\left.+\sum^\infty_{l=2}\frac{(-1)^l}{l!}\partial_L r\mathcal{G}_L\right]\,.
\end{eqnarray}
Hence, we finally obtain
\begin{eqnarray}
    -2Q_{ii}&=&\sum_{l=0}^\infty\frac{1}{(2l+1)(2l+3)}\frac{\hat n^L}{r^{l+1}}\left[\int_\varepsilon^r dr' r'^{l+4}S_L(t,r')+\frac{(2l+1)!!}{l!}\mathcal{G}_{iiL}\right]\nonumber\\
    &&-\sum_{l=2}^\infty\frac{1}{(2l-1)(2l+1)}r^{1-l}\hat n^L\left[\int_\varepsilon^r dr' r'^{l+2}S_L(t,r')+\frac{(2l+1)!!}{l!}\mathcal{G}_{L}\right]\nonumber\\
    &&+\sum_{l=0}^\infty\frac{1}{(2l+1)(2l+3)}r^{l+2}\hat n^L\int_r^\infty dr' r'^{1-l}S_L(t,r')\nonumber\\
    &&-\sum_{l=0}^\infty\frac{1}{(2l-1)(2l+1)}r^{l}\hat n^L\int_r^\infty dr' r'^{3-l}S_L(t,r')\nonumber\\
    &&-r\int_r^\infty dr' r'^2S(t,r')+\frac{1}{3}n^i\int_r^\infty dr' r'^3S_i(t,r')\,.
\end{eqnarray}
One might complain that the one before last line contains the integral
\begin{equation}
   \int_r^\infty dr' r'^{3}S(t,r')\,,
\end{equation}
for $l=0$ which for $S=-\frac{3}{4}\left(\tau_{00}+\tau_{ii}\right)$ is divergent because $S^{\text{I}}$ only decays as in \eqref{eq:falloffSIl=0}. This is correct. However $Q_{ii}$ always appears as $\partial_0 Q_{ii}$ and 
\begin{equation}
   \partial_0\int_r^\infty dr' r'^{3}S(t,r')\,,
\end{equation}
is convergent. This follows from \eqref{eq:partial0SI}. 
It can be shown that the time derivative of the last three lines leads to convergent integrals and that all expressions decay to zero as we approach spatial infinity.

We can now fix $\mathcal{G}_{iiL}$ and $\mathcal{G}_{L}$ such that the first two lines are written in terms of the finite parts of the respective integrals. This leaves us with the final expression
\begin{eqnarray}
    -2Q_{ii}&=&\sum_{l=0}^\infty\frac{1}{(2l+1)(2l+3)}\frac{\hat n^L}{r^{l+1}}\text{FP}\int_0^r dr' r'^{l+4}S_L(t,r')\nonumber\\
    &&-\sum_{l=2}^\infty\frac{1}{(2l-1)(2l+1)}r^{1-l}\hat n^L\text{FP}\int_0^r dr' r'^{l+2}S_L(t,r')\nonumber\\
    &&+\sum_{l=0}^\infty\frac{1}{(2l+1)(2l+3)}r^{l+2}\hat n^L\int_r^\infty dr' r'^{1-l}S_L(t,r')\nonumber\\
    &&-\sum_{l=0}^\infty\frac{1}{(2l-1)(2l+1)}r^{l}\hat n^L\int_r^\infty dr' r'^{3-l}S_L(t,r')\nonumber\\
    &&-r\int_r^\infty dr' r'^2S(t,r')+\frac{1}{3}n^i\int_r^\infty dr' r'^3S_i(t,r')\,.
\end{eqnarray}
We will write $Q_{ii}$ as

\begin{equation}
    Q_{ii}=\frac{3}{32\pi}\text{FP}\left[\int_{\mathcal{E}} d^3x'\vert x-x'\vert \left(\tau_{00}+\tau_{ii}\right)-r\mathcal{M}+\partial_i r\mathcal{M}_i\right]\,.
\end{equation}

Using \eqref{eq:fin1DGreen} with $S=-\tau_{00}$ we can write this as
\begin{eqnarray}
    {\mathcal{P}}_{00} & = & \sum_{l=0}^\infty \frac{1}{2l+1}r^l \hat n^L\int_r^\infty dr' r'^{1-l}\tau_{00,L}(t,r')\nonumber\\
    &&+\sum_{l=0}^\infty \frac{1}{2l+1}\frac{\hat n^L}{r^{l+1}}\left[\int_\varepsilon^r dr' r'^{l+2}\tau_{00,L}(t,r')-\frac{(2l+1)!!}{l!}\bar{\mathcal{F}}{}_L\right]\,.
\end{eqnarray}
We will take $\bar{\mathcal{F}}{}_L$ such that we end up with the finite part so the final expression for ${\mathcal{P}}_{00}$ is
\begin{eqnarray}
    {\mathcal{P}}_{00} & = & \sum_{l=0}^\infty \frac{1}{2l+1}r^l \hat n^L\int_r^\infty dr' r'^{1-l}\tau_{00,L}(t,r')\nonumber\\
    &&+\sum_{l=0}^\infty \frac{1}{2l+1}\frac{\hat n^L}{r^{l+1}}\text{FP}\int_0^r dr' r'^{l+2}\tau_{00,L}(t,r')\,.
\end{eqnarray}
We will write this as
\begin{equation}
{\mathcal{P}}_{00} = \frac{1}{4\pi}\text{FP}\int_{\mathcal{E}}d^3x'\frac{\tau_{00}}{\vert x-x'\vert}\,.
\end{equation}

Using standard manipulations we can write
\begin{eqnarray}
    \mathcal{P}_{0i} & = & \sum_{l=0}^\infty\frac{1}{2l+1}r^l\hat n^L\int_r^\infty dr' r'^{1-l}\tau_{0i,L}(t,r')-r^{-1}\int_r^\infty dr' r'^2\tau_{0i}(t,r')\\
    &&+\sum_{l=1}^\infty\frac{1}{2l+1}\frac{\hat n^L}{r^{l+1}}\left[\int_\varepsilon^r dr' r'^{l+2}\tau_{0i,L}(t,r')+\frac{(2l+1)!!}{4\pi(l+1)!}\int_{r'=\varepsilon} d\Omega' r'^2 n'^j\tau_{0j}x'^{\langle iL\rangle}\right]\nonumber\\
    &&+\frac{2}{3}\sum_{l=1}^\infty\frac{1}{2l+1}\frac{\hat n^L}{r^{l+1}}\frac{(2l+1)!!}{(l+1)!}\partial_0\mathcal{F}_{iL}-\bar F_i(T)\,.\nonumber
\end{eqnarray}
The functions $\mathcal{F}_{iL}$ are already constrained by the requirement that $P_{ii}$ can be written by using a finite part expression. This is enough to guarantee that $\partial_i\mathcal{P}_{0i}$ is $\varepsilon$ independent and in fact equal to $\frac{2}{3}\partial_0 P_{ii}$. Hence, the longitudinal part of $\partial_i\mathcal{P}_{0i}$ is $\varepsilon$ independent. The transverse part can be made $\varepsilon$ independent using
$\bar F_i(T)$.
We can choose these functions such that
\begin{eqnarray}
    \mathcal{P}_{0i} & = & \sum_{l=0}^\infty\frac{1}{2l+1}r^l\hat n^L\int_r^\infty dr' r'^{1-l}\tau_{0i,L}(t,r')-r^{-1}\int_r^\infty dr' r'^2\tau_{0i}(t,r')\label{eq:FPexpcalP0i}\\
    &&\hspace{-.7cm}+\sum_{l=1}^\infty\frac{1}{2l+1}\frac{\hat n^L}{r^{l+1}}\text{FP}\left[\int_\varepsilon^r dr' r'^{l+2}\tau_{0i,L}(t,r')+\frac{(2l+1)!!}{4\pi(l+1)!}\int_{r'=\varepsilon} d\Omega' r'^2 n'^j\tau_{0j}x'^{\langle iL\rangle}\right]\,.\nonumber
\end{eqnarray}
We will write this as
\begin{eqnarray}
   \mathcal{P}_{0i} & = &  \text{FP}\left[\frac{1}{4\pi}\int_{\mathcal{E}} d^3x'\left(\frac{1}{\vert x-x'\vert}-\frac{1}{r}\right)\tau_{0i}(t,x')\right.\nonumber\\
   &&\left.-\frac{1}{4\pi}\int_{r'=\varepsilon}d\Omega' r'^2 n'^j\tau_{0j}\sum_{l=1}^\infty\frac{(-1)^{l+1}}{(l+1)!}x'^{\langle iL\rangle}\partial_L r^{-1}\right]\,.
\end{eqnarray}

It will be instructive to rederive this latter result using an approach that we are also going to adopt when dealing with the particular solution in the propagating sector. First of all let us define the instantaneous Green's function
\begin{equation}
    G_{\text{inst}}(T,R)=-\frac{1}{4\pi R}\delta(T)\,,
\end{equation}
where $T=t-t'$ and $R=\vert x-x'\vert$.
We want to construct a $\mathcal{P}_{0i}$ that obeys \eqref{eq:divcalP0i} and we make the following ansatz 
\begin{equation}\label{eq:calP0iapp}
    \mathcal{P}_{0i}=\text{FP}\left[-\int_{\mathbb{R}\times\mathcal{E}}d^4x'\left(G_{\text{inst}}(T,R)-G_{\text{inst}}(T,r)\right)\tau_{0i}(t',x')-C_{0i}\right]\,,
\end{equation}
where $\partial^2 C_{0i}=0$ and which has been added to ensure that taking the divergence leads to \eqref{eq:divcalP0iapp}. Using that the divergence with respect to $x^i$ commutes with taking the finite part (associated with integrating $r'$), and using standard manipulations we can write
\begin{eqnarray}
    \partial_i \mathcal{P}_{0i} & = & \text{FP}\left[\int_{\mathbb{R}\times\mathcal{E}}d^4x'\partial'_i\left[\left(G_{\text{inst}}(T,R)-G_{\text{inst}}(T,r)+x'^j\partial_j G_{\text{inst}}(T,r)\right)\tau_{0i}(t',x')\right]\right.\nonumber\\
    &&\hspace{-.8cm}\left.-\partial_i C_{0i}-\int_{\mathbb{R}\times\mathcal{E}}d^4x'\left[G_{\text{inst}}(T,R)-G_{\text{inst}}(T,r)+x'^j\partial_j G_{\text{inst}}(T,r)\right]\partial'_i\tau_{0i}\right]\,.
\end{eqnarray}
In here we used that $\int_{\mathcal{E}}d^3x'\partial'_j\left(x'^i\tau_{0j}(t,x')\right)$ is convergent. This follows from the following identity
\begin{equation}
    \int_{\mathcal{E}}d^3x'\tau_{0i}(t,x')=\int_{\mathcal{E}}d^3x'\partial'_j\left(x'^i\tau_{0j}(t,x')\right)-\int_{\mathcal{E}}d^3x' x'^i\partial'_j\tau_{0j}(t,x')\,,
\end{equation}
and the fact that $\int_{\mathcal{E}}d^3x'\tau_{0i}(t,x')$ and $\int_{\mathcal{E}}d^3x' x'^i\partial'_j\tau_{0j}(t,x')=\int_{\mathcal{E}}d^3x' x'^i\partial_0(\tau_{00}+\tau_{kk})(t,x')$ are both convergent. We then demand that
\begin{equation}
    \partial_i C_{0i}  =  \int_{\mathbb{R}\times\mathcal{E}}d^4x'\partial'_i\left[\left(G_{\text{inst}}(T,R)-G_{\text{inst}}(T,r)+x'^j\partial_j G_{\text{inst}}(T,r)\right)\tau_{0i}(t',x')\right]\,.
\end{equation}
A harmonic solution to this equation is given by
\begin{equation}
    C_{0i}=\frac{1}{4\pi}\int_{r'=\varepsilon}d\Omega' r'^2 n'^j\tau_{0j}\sum_{l=1}^\infty\frac{(-1)^{l+1}}{(l+1)!}x'^{\langle iL\rangle}\partial_L r^{-1}\,.
\end{equation}
This is the solution used in equation \eqref{eq:redefhatFi}. For reasons that we will become clear further below (around equation \eqref{eq:squareB0i}) it is convenient to instead use the following equally valid solution
\begin{equation}\label{eq:alternatC0i}
    C_{0i}=\frac{1}{4\pi}\int_{r'=\varepsilon}d\Omega' r'^2 n'^j\tau_{0j}\sum_{l=1}^\infty\frac{(-1)^{l+1}}{(l+1)!}x'^{ iL}\partial_L r^{-1}\,,
\end{equation}
where we removed the angle brackets on $x'^{iL}$. In terms of this choice, equation \eqref{eq:calP0iapp} can be written as
\begin{eqnarray}
      \mathcal{P}_{0i} & = &  \frac{1}{4\pi}\int_{\mathcal{E}} d^3x'\frac{\tau_{0i}}{\vert x-x'\vert}-\frac{1}{4\pi} r^{-1}\int_{\mathcal{E}}d^3 x' \tau_{0i}\nonumber\\
   &&-\frac{1}{4\pi}\sum_{l=1}^\infty\frac{(-1)^{l+1}}{(l+1)!}\partial_L r^{-1}\int_{r'=\varepsilon}d\Omega'\varepsilon^2 n'^j x'^{ iL}\tau_{0j}\nonumber\\
&&-\frac{2}{3}\sum_{l=1}^\infty\frac{(-1)^{l+1}}{(l+1)!}\partial_L r^{-1}\partial_0\mathcal{F}_{iL}-\bar F'_i(T)\,,
\end{eqnarray}
where we redefined the last term (from $\bar F_i(T)$ to $\bar F'_i(T)$ which has the same properties). The difference between using $x'^{\langle iL\rangle}$ and $x'^{iL}$ is a term that is harmonic and transverse.
We then obtain
\begin{eqnarray}
    \partial_i \mathcal{P}_{0i} & = & \text{FP}\left[-\frac{1}{2}\int_{\mathbb{R}\times\mathcal{E}}d^4x'\left[G_{\text{inst}}(T,R)-G_{\text{inst}}(T,r)+x'^j\partial_j G_{\text{inst}}(T,r)\right]\partial_0\left(\tau_{00}+\tau_{ii}\right)\right]\nonumber\\
    & = & \frac{2}{3}\partial_0 P_{ii}\,,
\end{eqnarray}
where we used \eqref{eq:conservationtau1} as well as \eqref{eq:FPexpPiiapp}.

\subsection{Constructing \texorpdfstring{$P_{\langle ij\rangle}$}{Pij}}\label{app:partsolpropsec}

It remains to solve \eqref{eq:wavePij} which we repeat here for convenience
\begin{equation}\label{eq:sourcedwaveeqv2}
\square P_{\langle ij\rangle} = -\tau_{\langle ij\rangle}-2\partial_0\partial_{(i}P_{j)0}+\partial_{\langle i}\partial_{j\rangle}\left(P_{00}-\frac{1}{3}P_{kk}\right)\,.   
\end{equation}
Using \eqref{eq:P0iv3} and \eqref{eq:P00v3} we can write this as
\begin{equation}\label{eq:newformsourcedwaveeqapp}
    \square\left(P_{\langle ij\rangle}+\frac{1}{3}\partial_{\langle ij\rangle}Q_{kk}\right)=-\tau_{\langle ij\rangle}+\partial_{\langle ij\rangle}\mathcal{P}_{00}-\partial_0\partial_i\mathcal{P}_{0j}-\partial_0\partial_j\mathcal{P}_{0i}+\frac{2}{3}\delta_{ij}\partial_0\partial_k\mathcal{P}_{0k}\,.
\end{equation}

It will be useful to know the Green's function for an equation of the form 
\begin{equation}
    \partial^2\square f=S\,,
\end{equation}
because if we have this at our disposal we can find a function $f$ that obeys
\begin{equation}
    \square f=-\frac{1}{4\pi}\int_{\mathcal{E}}d^3x'\frac{S(t,x')}{\vert x-x'\vert}\,.
\end{equation}
This will allow us to move terms such as $\mathcal{P}_{00}$ and $\mathcal{P}_{0i}$ over to the left-hand side of \eqref{eq:newformsourcedwaveeqapp} by writing them as the $\square$ of something. In other words we are seeking a Green's function $G(T,R)$ where $T=t-t'$ and $R=\vert x-x'\vert$ such that 
\begin{equation}
    \partial^2\square G(T,R)=\delta(t-t')\delta(x-x')\,,
\end{equation}
and where $G$ vanishes for $t-t'<0$. This Green's function is
\begin{equation}\label{eq:G(T,R)}
    G(T,R)=\frac{c^2}{4\pi R}\left[T\theta(T)-(T-R/c)\theta(T-R/c)\right]\,.
\end{equation}
This has the properties
\begin{eqnarray}
    \partial^2 G(T,R) & = & -\frac{1}{4\pi  R}\delta(T-R/c)=:G_{\text{ret}}(T,R)\,,\\
    \square G(T,R) & = & -\frac{1}{4\pi  R}\delta(T)=:G_{\text{inst}}(T,R)\,,\\
    \partial_0 G(T,R) & = & \frac{c}{4\pi R}\left(\theta(T)-\theta(T-R/c)\right)\,,\\
    \partial^2_0 G(T,R) & = & -G_{\text{inst}}(T,R)+G_{\text{ret}}(T,R)\,,\label{eq:partialt^2G}
\end{eqnarray}
where we defined the retarded and instantaneous Green's functions $G_{\text{ret}}$ and $G_{\text{inst}}$. We also note that $T\theta(T)$ is the Green's function for $\partial_t^2$. 
Finally, we mention that the Green's function \eqref{eq:G(T,R)} is the convolution of a retarded Green's function and an instantaneous one since one can show that
\begin{equation}
    G(T,R)=\frac{1}{16\pi^2}\int_{\mathbb{R}^3}d^3 x''\frac{\delta(t'-t+\vert x-x''\vert/c)}{\vert x-x''\vert \vert x'-x''\vert}\,.
\end{equation}
The function $G(T,R)$ behaves as follows
\begin{equation}\label{eq:GTRstepwise}
    G(T,R)=\frac{c}{4\pi}\left\{\begin{array}{cl}
    0 & T<0\\
    \frac{cT}{R} & 0<T<R/c\\
    1 & T>R/c
        \end{array}\right.\,.
\end{equation}

It will be useful to write
\begin{equation}\label{eq:splitG}
    G(T,R)=G_1(T,R)-G_2(T,R)\,,
\end{equation}
where we defined
\begin{eqnarray}
    G_1(T,R) & = & \frac{c^2}{4\pi R}T\theta(T)\,,\\
    G_2(T,R) & = & \frac{c^2}{4\pi R}(T-R/c)\theta(T-R/c)\,.\label{eq:G2}
\end{eqnarray}
The objects $G_1$ and $G_2$ have the properties
\begin{eqnarray}
    \partial^2 G_1 & = & -c^2T\theta(T)\delta(R)\,,\\
    \square G_1 & = & G_{\text{inst}}(T,R)-c^2T\theta(T)\delta(R)\,,\\
    \partial^2 G_2 & = &-G_{\text{ret}}(T,R)-c^2T\theta(T)\delta(R)\,,\\
    \square G_2 & = & -c^2T\theta(T)\delta(R)\,.
\end{eqnarray}

Consider the equation
\begin{equation}
    \square V_{00}=\mathcal{P}_{00}=\frac{1}{4\pi}\int_{\mathcal{E}}d^3x'\frac{\tau_{00}(t,x')}{\vert x-x'\vert}-\bar F\,,
\end{equation}
where we used \eqref{eq:calP00app}.
This obeys
\begin{equation}\label{eq:diffeqf00}
    \partial^2\square V_{00}=-\tau_{00}\,.
\end{equation}
We can thus write
\begin{equation}
    V_{00}=-\int_{-\infty}^\infty dt'\int_{\mathcal{E}}d^3x' G(T,R)\tau_{00}(t',x')-B_{00}\,,
\end{equation}
where $B_{00}$ is such that $\square B_{00}=\bar F$. This is solved by
\begin{equation}
    B_{00}=\mathcal{W}_{00}-c^2\int_{-\infty}^\infty dt' T\theta(T)\bar F(t',x)\,,
\end{equation}
where $\square \mathcal{W}_{00}=0$.
Using \eqref{eq:splitG} this gives
\begin{eqnarray}
    V_{00} & = & -\int_{-\infty}^\infty dt' c^2 T \theta(T)\left[\frac{1}{4\pi}\int_{\mathcal{E}}d^3x'\frac{\tau_{00}(t',x')}{\vert x-x'\vert}-\bar F(t',x)\right]\nonumber\\
    &&+\int_{-\infty}^\infty dt'\int_{\mathcal{E}}d^3x' G_2(T,R)\tau_{00}(t',x')-\mathcal{W}_{00}\,.
\end{eqnarray}

The first line is manifestly $\varepsilon$ independent. If we differentiate the second line with respect to $\varepsilon$  we get the condition
\begin{equation}\label{eq:epsderW00}
\partial_\varepsilon \mathcal{W}_{00}=-\int_{-\infty}^\infty dt'\int_{r'=\varepsilon}d\Omega'\varepsilon^2 G_2(T,R)\tau_{00}(t',x')\,.
\end{equation}
In the exterior zone $r>\varepsilon$ we can use 
\begin{equation}\label{eq:exptildeG}
    G_2(T,R)=\sum_{l=0}^\infty\frac{(-1)^l}{l!}x'^L\partial_L G_2(T,r)\,.
\end{equation}
Equation \eqref{eq:G2} for $x'=0$ tells us that
\begin{equation}
    G_2(T,r)=\frac{c^2}{4\pi r}\left(T-r/c\right)\theta(T-r/c)\,.
\end{equation}
Since $r>\varepsilon$ in the exterior zone we have $\square G_2(T,r)=0$. We then see that $\square\partial_\varepsilon W_{00}=0$.

For reasons that will become clear later we will take
 \begin{equation}
    \mathcal{W}_{00}=\tilde{\mathcal{W}}_{00}+\frac{1}{4}\int_{\mathbb{R}\times\mathcal{E}} d^4x'\left(G_2(T,r)-x'^i\partial_i  G_2(T,r)\right)\left(\tau_{00}+\tau_{kk}\right)(t',x')\,,
\end{equation}
where $\square\tilde{\mathcal{W}}_{00}=0$ and where $\tilde{\mathcal{W}}_{00}$ is such that we obey \eqref{eq:epsderW00}.
We can choose $\tilde{\mathcal{W}}_{00}$ such that we end up with 
\begin{eqnarray}
    V_{00}& = & \text{FP}\left[-\int_{\mathbb{R}\times\mathcal{E}}d^4x' G(T,R)\tau_{00}(t',x')\right.\nonumber\\
    &&\left.-\frac{1}{4}\int_{\mathbb{R}\times\mathcal{E}} d^4x'\left(G_2(T,r)-x'^i\partial_i G_2(T,r)\right)\left(\tau_{00}+\tau_{kk}\right)(t',x')\right]\,.
\end{eqnarray}

We will construct a $V_{0i}$ such that $\square V_{0i}=\mathcal{P}_{0i}$ so that $\partial^2\square V_{0i}=-\tau_{0i}$. 
In here $\mathcal{P}_{0i}$ is given by 
\eqref{eq:calP0iapp} and \eqref{eq:alternatC0i}.
This is solved by
\begin{equation}\label{eq:defV0i}
    V_{0i}=-\text{FP}\left[\int_{-\infty}^\infty dt'\int_{\mathcal{E}}d^3x' \left[G(T,R)-G(T,r)\right]\tau_{0i}(t',x')+B_{0i}\right]\,,
\end{equation}
where $B_{0i}$ is such that
\begin{equation}\label{eq:squareB0i}
    \square B_{0i}=\frac{1}{4\pi }\int_{r'=\varepsilon}d\Omega' \varepsilon^2 n'^j\tau_{0j}\sum_{l=1}^\infty\frac{(-1)^{l+1}}{(l+1)!}x'^{ iL}\partial_L r^{-1}\,.
\end{equation}
We can solve this by writing
\begin{equation}
    B_{0i}=\mathcal{W}_{0i}-\frac{c^2}{4\pi}\sum_{l=1}^\infty\frac{(-1)^{l+1}}{(l+1)!}\partial_L r^{-1}\int_{-\infty}^\infty dt' T\theta(T)\int_{r'=\varepsilon}d\Omega'\varepsilon^2 n'^j\tau_{0j}(t',x')x'^{ iL}\,,
\end{equation}
where $\mathcal{W}_{0i}$ obeys 
$\square\mathcal{W}_{0i}=0$\,.
This obeys
\begin{equation}
    \partial_i B_{0i}=\partial_i \mathcal{W}_{0i}+\int_{\mathbb{R}\times\mathcal{E}} d^4 x'\partial'_i\left[\frac{c^2}{4\pi}T\theta(T)\left(\frac{1}{R}-r^{-1}+x'^j\partial_j r^{-1}\right)\tau_{0i}(t',x')\right]\,.
\end{equation}

We will also require that
\begin{equation}\label{eq:divB0i}
    \partial_i B_{0i}=\int_{\mathbb{R}\times\mathcal{E}}d^4x'\partial'_i\left[\left(G(T,R)-G(T,r)+x'^j\partial_j G(T,r)\right)\tau_{0i}(t',x')\right]\,,
\end{equation}
in order that the divergence of $V_{0i}$ obeys 
\begin{equation}\label{eq:divV0i}
    \partial_iV_{0i}=-\text{FP}\int_{-\infty}^\infty dt'\int_{\mathcal{E}}d^3x' \left[G(T,R)-G(T,r)+x'^j\partial_j G(T,r)\right]\partial'_i\tau_{0i}(t',x')\,.
\end{equation}
Using \eqref{eq:G(T,R)} we see that we need
\begin{equation}
    \partial_i \mathcal{W}_{0i}=-\int_{\mathbb{R}\times\mathcal{E}} d^4 x'\partial'_i\left[\left( G_2(T,R)-G_2(T,r)+x'^j\partial_j G_2(T,r)\right)\tau_{0i}(t',x')\right]\,,
\end{equation}
where we used \eqref{eq:G2}.
When $r>r'$ this satisfies $\square G_2(T,R)=0$, so that $\square\partial_i \mathcal{W}_{0i}=0$. By using \eqref{eq:exptildeG}
we can write $\mathcal{W}_{0i}$ as 
\begin{equation}\label{eq:W0i}
    \mathcal{W}_{0i}=\sum_{l=1}^\infty\frac{(-1)^{l+1}}{(l+1)!}\int_{-\infty}^\infty dt'\int_{r'=\varepsilon}d\Omega'\varepsilon^2 n'^j\tau_{0j}(t',x')x'^{iL}\partial_L G_2(T,r)\,.
\end{equation}
It is easy to check that this obeys $\square W_{0i}=0$ since $\square G_2(T,r)=0$ in the exterior zone.
We conclude that 
\begin{eqnarray}
    B_{0i} & = & -\frac{c^2}{4\pi}\sum_{l=1}^\infty\frac{(-1)^{l+1}}{(l+1)!}\partial_L r^{-1}\int_{-\infty}^\infty dt' T\theta(T)\int_{r'=\varepsilon}d\Omega'\varepsilon^2 n'^j\tau_{0j}(t',x')x'^{ iL}\nonumber\\
    &&+\sum_{l=1}^\infty\frac{(-1)^{l+1}}{(l+1)!}\int_{-\infty}^\infty dt'\int_{r'=\varepsilon}d\Omega'\varepsilon^2 n'^j\tau_{0j}(t',x')x'^{iL}\partial_L G_2(T,r)\nonumber\\
    & = & -\sum_{l=1}^\infty\frac{(-1)^{l+1}}{(l+1)!}\int_{-\infty}^\infty dt' \int_{r'=\varepsilon}d\Omega'\varepsilon^2 n'^j\tau_{0j}(t',x')x'^{ iL}\partial_L G(T,r)\,.
\end{eqnarray}
If we go back to \eqref{eq:defV0i} we can write this
\begin{eqnarray}
    V_{0i}& = & \text{FP}\left[-\int_{-\infty}^\infty dt'\int_{\mathcal{E}}d^3x' \left[G(T,R)-G(T,r)\right]\tau_{0i}(t',x')\right.\nonumber\\
    &&\left.+\sum_{l=1}^\infty\frac{(-1)^{l+1}}{(l+1)!}\int_{-\infty}^\infty dt' \int_{r'=\varepsilon}d\Omega'\varepsilon^2 n'^j\tau_{0j}(t',x')x'^{ iL}\partial_L G(T,r)\right]\,.
\end{eqnarray}

Consider again equation \eqref{eq:divV0i}. If we use \eqref{eq:conservationtau1} and a partial $t'$ integration we get
\begin{equation}
    \partial_iV_{0i}=-\frac{1}{2}\partial_0\,\text{FP}\int_{-\infty}^\infty dt'\int_{\mathcal{E}}d^3x' \left[G(T,R)-G(T,r)+x'^j\partial_j G(T,r)\right]\left(\tau_{00}+\tau_{kk}\right)(t',x')\,,
\end{equation}
where the boundary terms when doing the partial $t'$ integration vanish. This follows from \eqref{eq:GTRstepwise}. Using \eqref{eq:partialt^2G} we obtain
\begin{eqnarray}
\partial_0\partial_iV_{0i} & = & -\frac{2}{3}P_{ii}\\
&&\hspace{-1.5cm}-\frac{1}{2}\,\text{FP}\int_{-\infty}^\infty dt'\int_{\mathcal{E}}d^3x' \left[G_{\text{ret}}(T,R)-G_{\text{ret}}(T,r)+x'^j\partial_j G_{\text{ret}}(T,r)\right]\left(\tau_{00}+\tau_{kk}\right)(t',x')\,.\nonumber
\end{eqnarray}

We can now write \eqref{eq:newformsourcedwaveeqapp} as
\begin{equation}
    \square\left(P_{\langle ij\rangle}+\frac{1}{3}\partial_{\langle ij\rangle}Q_{kk}-\partial_{\langle ij\rangle}V_{00}+\partial_0\partial_iV_{0j}+\partial_0\partial_jV_{0i}-\frac{2}{3}\delta_{ij} \partial_0\partial_k V_{0k}\right)=-\tau_{\langle ij\rangle}\,.
\end{equation}
This finally can be solved with a retarded Green's function. Hence we obtain
\begin{equation}
    P_{\langle ij\rangle} = -\frac{1}{3}\partial_{\langle ij\rangle}Q_{kk}+\partial_{\langle ij\rangle}V_{00}-\partial_0\partial_iV_{0j}-\partial_0\partial_jV_{0i}+\frac{2}{3}\delta_{ij}\partial_0\partial_kV_{0k}+\mathcal{R}_{ij}\,,
\end{equation}
where we defined
\begin{equation}
    \mathcal{R}_{ij}=-\text{FP}\left[\int_{\mathbb{R}\times\mathcal{E}}d^4x'G_{\text{ret}}(T,R)\tau_{\langle ij\rangle}(t',x')+\mathcal{W}_{ij}\right]\,,
\end{equation}
with $\square \mathcal{W}_{ij}=0$ and $\mathcal{W}_{ij}$ STF.

Demanding that $P_{\langle ij\rangle}$ is transverse we learn that
\begin{equation}\label{eq:transversePij}
    \frac{1}{3}\partial_j\left(\frac{2}{3} P_{kk}+\partial_0\partial_i V_{0i}-2\partial^2 V_{00}\right)+\partial_0\partial^2 V_{0j}-\partial_i\mathcal{R}_{ij}=0\,.
\end{equation}
Using the above results and definitions we have for the various terms in this equation
\begin{eqnarray}
    \partial_j\partial_0\partial_i V_{0i} & = & -\frac{2}{3} \partial_j P_{kk}\\&&\hspace{-3cm}+\text{FP}\left[-\frac{1}{2}\int d^4x'\left(G_{\text{ret}}(T,R)-\sum_{l=0}^2\frac{(-1)^l}{l!}x'^L\partial_LG_{\text{ret}}(T,r)\right)\partial'_j\left(\tau_{00}+\tau_{ii}\right)\right.\nonumber\\
    &&\hspace{-3cm}\left.+\frac{1}{2}\int d^4x'\partial'_j\left[\left(G_{\text{ret}}(T,R)-\sum_{l=0}^2\frac{(-1)^l}{l!}x'^L\partial_LG_{\text{ret}}(T,r)\right)\left(\tau_{00}+\tau_{ii}\right)\right]\right]\,,\nonumber
\end{eqnarray}
\begin{eqnarray}
    \partial_j\partial^2 V_{00} & = & \text{FP}\left[\int d^4x'\partial'_j\left[\left(G_{\text{ret}}(T,R)-G_{\text{ret}}(T,r)\right)\tau_{00}\right]\right.\nonumber\\
    &&\left.-\int d^4x'\left(G_{\text{ret}}(T,R)-G_{\text{ret}}(T,r)\right)\partial'_j\tau_{00}\right.\label{eq:partial^3V00}\\
    &&\left.-\frac{1}{4}\int d^4x'\left(x'^k\partial_k G_{\text{ret}}(T,r)-\frac{1}{2}x'^k x'^l\partial_k\partial_lG_{\text{ret}}(T,r)\right)\partial'_j\left(\tau_{00}+\tau_{ii}\right)\right.\nonumber\\
    &&\left.+\frac{1}{4}\int d^4x'\partial'_j\left[\left(x'^k\partial_k G_{\text{ret}}(T,r)-\frac{1}{2}x'^k x'^l\partial_k\partial_lG_{\text{ret}}(T,r)\right)\left(\tau_{00}+\tau_{ii}\right)\right]\right]\,,\nonumber\\
    \partial_0\partial^2 V_{0j} & = & \text{FP}\left[-\int d^4x'\left(G_{\text{ret}}(T,R)-G_{\text{ret}}(T,r)\right)\partial'_0\tau_{0j}-\partial_0\partial^2 \mathcal{W}_{0j}\right]\,,\\
    \partial_i\mathcal{R}_{ij} & = & \text{FP}\left[\int d^4x'\partial_i'\left[\left(G_{\text{ret}}(T,R)-G_{\text{ret}}(T,r)\right)\tau_{\langle ij\rangle}\right]\right.\nonumber\\
    &&\left.-\int d^4x'\left(G_{\text{ret}}(T,R)-G_{\text{ret}}(T,r)\right)\partial_i'\tau_{\langle ij\rangle}-\partial_i \mathcal{W}_{ij}\right]\,,
\end{eqnarray}
where $\mathcal{W}_{0i}$ is given in \eqref{eq:W0i}. The combination $\partial_j\left(\frac{2}{3} P_{kk}+\partial_0\partial_i V_{0i}-2\partial^2 V_{00}\right)$ only sees the combination $G_{\text{ret}}(T,R)-G_{\text{ret}}(T,r)$. If we add these expressions with the coefficients as in \eqref{eq:transversePij}
and use \eqref{eq:conservationtau2} which can be written as
\begin{equation}
 -\partial_0\tau_{0j}+\frac{2}{3}\partial_j\tau_{00}-\frac{1}{6}\partial_j\left(\tau_{00}+\tau_{kk}\right)+\partial_i\tau_{\langle ij\rangle}=0\,,    
\end{equation}
we find
\begin{eqnarray}
    \partial_i \mathcal{W}_{ij} & = & -\frac{1}{6}\int d^4x'\partial'_j\left[\left(G_{\text{ret}}(T,R)-G_{\text{ret}}(T,r)\right)\left(\tau_{00}+\tau_{ii}\right)\right]\nonumber\\
    &&+\frac{2}{3}\int d^4x'\partial'_j\left[\left(G_{\text{ret}}(T,R)-G_{\text{ret}}(T,r)\right)\tau_{00}\right]\nonumber\\
    &&+\int d^4x'\partial_i'\left[\left(G_{\text{ret}}(T,R)-G_{\text{ret}}(T,r)\right)\tau_{\langle ij\rangle}\right]+\partial_0\partial^2 \mathcal{W}_{0j}\,.
\end{eqnarray}
This can be rewritten as
\begin{eqnarray}
    \partial_i \mathcal{W}_{ij} & = & 
    \partial_0\partial^2 \mathcal{W}_{0j}\\
    &&+\int d^4x'\partial_i'\left[\left(G_{\text{ret}}(T,R)-G_{\text{ret}}(T,r)\right)T_{ij}\right]\,,\nonumber
\end{eqnarray}
where we defined
\begin{equation}
    T_{ij}=\tau_{\langle ij\rangle}+\frac{1}{2}\delta_{ij}\tau_{00}-\frac{1}{6}\delta_{ij}\tau_{kk}\,,
\end{equation}
and where 
\begin{equation}
    \partial_0\partial^2 \mathcal{W}_{0j}=\partial_i\left[-\sum_{l=0}^\infty\frac{(-1)^{l}}{(l+2)!}\int_{-\infty}^\infty dt'\int_{r'=\varepsilon}d\Omega'\varepsilon^2 n'^k\partial'_0\tau_{0k}x'^{ijL}\partial_L G_{\text{ret}}(T,r)\right]\,.
\end{equation}
We thus obtain
\begin{eqnarray}
    \partial_i \mathcal{W}_{ij} & = & 
    \sum_{l=1}^{\infty}\frac{(-1)^{l}}{l!}\times\label{eq:divWijapp}\\&&\times\partial_L\left(r^{-1}\int_{r'=\varepsilon} \frac{d\Omega'}{4\pi}\left[\varepsilon^{l+2}n'^{kL}T_{jk}(u,x')-\frac{1}{l+1}\varepsilon^{l+3} n'^{jkL}\partial'_0\tau_{0k}(u,x')\right]\right)\,.\nonumber
\end{eqnarray}

It can be shown that this can always be solved for $\mathcal{W}_{ij}$. The right-hand side is a vector that solves the free wave equation. Any such object can be written as
\begin{equation}
    \sum_{l=0}^\infty\left[\partial_{jL}\left(\frac{A_L(u)}{r}\right)+\partial_{L}\left(\frac{B_{jL}(u)}{r}\right)+\varepsilon_{jmn}\partial_{mL}\left(\frac{C_{nL}(u)}{r}\right)\right]\,,
\end{equation}
where $A, B, C$ are all STF tensors. An STF $\mathcal{W}_{ij}$ that also obeys the free wave equation and whose divergence gives this vector is given by
\begin{eqnarray}
    \mathcal{W}_{ij} & = & \partial_{\langle ij\rangle}\left(\frac{W(u)}{r}\right)+2\partial_{\langle i}\left(\frac{W_{j\rangle}(u)}{r}\right)+\partial_{\langle ij\rangle}\partial_k\left(\frac{\bar W_k(u)}{r}\right)+2\varepsilon_{mn(i}\partial_{j)m}\left(\frac{\hat W_n(u)}{r}\right)\nonumber\\
    &&+\sum_{l=1}^\infty\partial_{L-1}\left(\frac{B_{ijL-1}(u)}{r}\right)+\sum_{l=1}^\infty\left(\varepsilon_{imn}\partial_{mL-1}\left(\frac{C_{jnL-1}}{r}\right)+\left(i\leftrightarrow j\right)\right)\nonumber\\
    &&+\sum_{l=2}^\infty\left(6\partial_{L-1\langle i}\left(\frac{A_{j\rangle L-1}}{r}\right)-\frac{3}{c^2}\partial_{L-2}\left(\frac{\ddot A_{ijL-2}}{r}\right)\right)\,,
\end{eqnarray}
where 
\begin{eqnarray}
    A & = & \frac{2}{3}\frac{1}{c^2}\ddot W\,,\\
    A_i & = & \frac{1}{3}W_i+\frac{2}{3}\frac{1}{c^2}\ddot{\bar W}_i\,,\\
    B_i & = & \frac{1}{c^2}\ddot{W}_i\,,\\
    C_i & = & \frac{1}{c^2}\ddot{\hat W}_i\,.
\end{eqnarray}

We have thus constructed the following particular solution to the sourced wave equation,
\begin{equation}\label{eq:finalPijapp}
    P_{\langle ij\rangle} = -\frac{1}{3}\partial_{\langle ij\rangle}Q_{kk}+\partial_{\langle ij\rangle}V_{00}-\partial_0\partial_iV_{0j}-\partial_0\partial_jV_{0i}+\frac{2}{3}\delta_{ij}\partial_0\partial_kV_{0k}+\mathcal{R}_{ij}\,,
\end{equation}
where 
\begin{eqnarray}
    V_{00}& = & \text{FP}\left[-\int_{\mathbb{R}\times\mathcal{E}}d^4x' G(T,R)\tau_{00}(t',x')\right.\nonumber\\
    &&\left.-\frac{1}{4}\int_{\mathbb{R}\times\mathcal{E}} d^4x'\left(G_2(T,r)-x'^i\partial_i G_2(T,r)\right)\left(\tau_{00}+\tau_{kk}\right)(t',x')\right]\,,\label{eq:V00finalapp}\\
    V_{0i} & = &  \text{FP}\left[-\int_{-\infty}^\infty dt'\int_{\mathcal{E}}d^3x' \left[G(T,R)-G(T,r)\right]\tau_{0i}(t',x')\right.\nonumber\\
    &&\left.+\sum_{l=1}^\infty\frac{(-1)^{l+1}}{(l+1)!}\int_{-\infty}^\infty dt' \int_{r'=\varepsilon}d\Omega'\varepsilon^2 n'^j\tau_{0j}(t',x')x'^{ iL}\partial_L G(T,r)\right]\,,\\
    \mathcal{R}_{ij} & = & \text{FP}\left[-\int_{\mathbb{R}\times\mathcal{E}}d^4x'G_{\text{ret}}(T,R)\tau_{\langle ij\rangle}(t',x')-W_{ij}\right]\,,
\end{eqnarray}
with $W_{ij}$ STF and obeying \eqref{eq:divWijapp}.

\subsection{Multipolar expansions in propagating sector}\label{app:multipolarexppartsol}

Consider the equation
\begin{equation}
    \square f=S\,.
\end{equation}
We solve this with a retarded Green's function
\begin{equation}\label{eq:partsolsourcedwave}
    f=-\frac{1}{4\pi}\int_{\mathcal{E}}d^3x'\frac{S(t-|x-x'|/c,x')}{|x-x'|}\,.
\end{equation}
We can also write this as 
\begin{eqnarray}
    f & = &  \int_{-\infty}^\infty dt'\int^\infty_\varepsilon dr'\int d\Omega' r'^2S(t',x')G_{\text{ret}}(t'-t,r',r,z)\,,\label{eq:fGret}
\end{eqnarray}
where the retarded Green's function $G_{\text{ret}}$ is
\begin{equation}\label{eq:retGr}
    G_{\text{ret}}(t'-t,r',r,z)=-\frac{1}{4\pi}\frac{\delta(t'-t+|x-x'|/c)}{|x-x'|}\,,
\end{equation}
where we defined $x^i=rn^i$, $x'=r'n'^i$ and $z=n^in'^i$. The retarded Green's function obeys
\begin{equation}
    \square G_{\text{ret}}=\delta(t'-t)\delta(x'-x)\,,
\end{equation}
and it vanishes for $t-t'<0$.

We will now consider the decomposition of $f$ into STF tensors. Since $-1\le z\le 1$ we can perform an expansion of $G_{\text{ret}}(t'-t,r',r,z)$ in terms of Legendre polynomials
\begin{equation}\label{eq:expGret}
    G_{\text{ret}}(t'-t,r',r,z)=\sum_{l=0}^\infty \frac{2l+1}{4\pi rr'}g_{\text{ret},l}(t'-t,r',r)P_l(z)\,,
\end{equation}
where $g_{\text{ret},l}(t'-t,r',r)$ is given by
\begin{equation}\label{eq:2DGreenfun}
    g_{\text{ret},l}(t'-t,r',r)=2\pi rr'\int_{-1}^1dzG_\text{ret}(t'-t,r',r,z)P_l(z)\,.
\end{equation}
Using that in spherical coordinates we have
\begin{eqnarray}
    \square & = & -\frac{1}{c^2}\partial_t^2+\partial_r^2+\frac{2}{r}\partial_r+\frac{1}{r^2}\Delta_{S^2}\,,\\
    \delta(x-x') & = & \frac{1}{rr'}\delta(r-r')\sum_{l=0}^\infty\frac{2l+1}{4\pi}P_l(z)\,,
\end{eqnarray}
we learn that
\begin{equation}\label{eq:2DGreen}
    \left(-\frac{1}{c^2}\partial_t^2+\partial_r^2-\frac{l(l+1)}{r^2}\right)g_{\text{ret},l}(t'-t,r',r)=\delta(t'-t)\delta(r-r')\,.
\end{equation}
We conclude that the functions $g_{\text{ret},l}$ defined in \eqref{eq:2DGreenfun} are 2D Green's functions. Using equation \eqref{eq:retGr} we can write \eqref{eq:2DGreenfun} as
\begin{equation}
    g_{\text{ret},l}(t'-t,r',r)=-\frac{rr'}{2}\int_{-1}^1dz \frac{\delta(t'-t+|x-x'|/c)}{|x-x'|} P_l(z)\,,
\end{equation}
where $\vert x-x'\vert=\left(r^2+r'^2-2rr'z\right)^{1/2}$. We split the $z$ integration range into $[-1,0]$ and $[0,1]$ and replace $z$ by $-z$ in the range $[-1,0]$. This leads to
\begin{eqnarray}
    \hspace{-1cm}g_{\text{ret},l}(t'-t,r',r) & = & -\frac{rr'}{2}\int_{0}^1dz \frac{\delta\left(t'-t+\left(r^2+r'^2-2rr'z\right)^{1/2}/c\right)}{\left(r^2+r'^2-2rr'z\right)^{1/2}} P_l(z)\nonumber\\
    \hspace{-1cm}&&-\frac{rr'}{2}\int_{0}^1dz \frac{\delta\left(t'-t+\left(r^2+r'^2+2rr'z\right)^{1/2}/c\right)}{\left(r^2+r'^2+2rr'z\right)^{1/2}} P_l(-z)\,.
\end{eqnarray}
Considering the argument of the two delta function, let us define $f_\pm(z)$ as
\begin{equation}
    f_\pm(z)=t'-t+\frac{1}{c}\left(r^2+r'^2\pm 2rr'z\right)^{1/2}\,.
\end{equation}
Then we have
\begin{equation}
    f_\pm'(z)=\pm \frac{rr'}{c}\left(r^2+r'^2\pm 2rr'z\right)^{-1/2}\,.
\end{equation}
The function $f_\pm(z)$ has a first order zero at $z=z_0$ was is defined as
\begin{equation}
    c(t-t')=\left(r^2+r'^2\pm 2rr'z_0\right)^{1/2}\,.
\end{equation}
The delta function is zero for $t-t'<0$ so we can assume that $t-t'>0$. Squaring we find
\begin{equation}
    \sigma:=\frac{r^2+r'^2-c^2(t-t')^2}{2rr'}=\mp z_0\,.
\end{equation}
We then have
\begin{equation}
    f_\pm'(z=z_0)=\pm \frac{rr'}{c}\left(r^2+r'^2\pm 2rr'z_0\right)^{-1/2}=\pm \frac{rr'}{c^2(t-t')}\,.
\end{equation}
Next we use
\begin{equation}
    \delta(f_\pm(z))=\frac{\delta(z-z_0)}{\vert f'_\pm(z_0)\vert}=\frac{c^2(t-t')}{rr'}\delta(z\pm\sigma)\,,
\end{equation}
which can be employed to write
\begin{eqnarray}
    g_{\text{ret},l}(t'-t,r',r) & = & -\frac{rr'}{2}\theta(t-t')\int_{0}^1dz \frac{\delta\left(f_-(z)\right)}{\left(r^2+r'^2-2rr'z\right)^{1/2}} P_l(z)\nonumber\\
    &&-\frac{rr'}{2}\theta(t-t')\int_{0}^1dz \frac{\delta\left(f_+(z)\right)}{\left(r^2+r'^2+2rr'z\right)^{1/2}} P_l(-z)\nonumber\\
    & = & -\frac{rr'}{2}\theta(t-t')\int_{0}^1dz \frac{c^2(t-t')}{rr'}\frac{\delta(z-\sigma)}{\left(r^2+r'^2-2rr'\sigma\right)^{1/2}} P_l(\sigma)\nonumber\\
    &&-\frac{rr'}{2}\theta(t-t')\int_{0}^1dz \frac{c^2(t-t')}{rr'}\frac{\delta(z+\sigma)}{\left(r^2+r'^2-2rr'\sigma\right)^{1/2}} P_l(\sigma)\nonumber\\
    & = & -\frac{c}{2}\theta(t-t')P_l(\sigma)\int_{0}^1dz \left(\delta(z-\sigma)+\delta(z+\sigma)\right) \nonumber\\
    & = & -\frac{c}{2}P_l(\sigma)\theta(t-t')\theta(1-\vert\sigma\vert) \,,\label{eq:grettotheta}
\end{eqnarray}
where we used
\begin{equation}
    \int_{0}^1dz \delta(z-\sigma)+\int_{0}^1dz \delta(z+\sigma)=\theta(1-\vert\sigma\vert)\,.
\end{equation}

The Green's function $g_{\text{ret},l}$ is nonzero only when $t-t'>0$ and $\vert\sigma\vert<1$ which is equivalent to 
\begin{equation}
    \vert r-r'\vert< c(t-t')<r+r'\,.
\end{equation}
We can use this to write
\begin{equation}
    \theta(t-t')\theta(1-\vert\sigma\vert)=\theta\left(t-t'-\vert r-r'\vert/c\right)-\theta(t-t'-(r+r')/c)\,.
\end{equation}

By combining \eqref{eq:fGret}, \eqref{eq:expGret} and \eqref{eq:grettotheta} we conclude that the solution $f$ can be decomposed as
\begin{eqnarray}
    f & = & \sum_{l=0}^\infty\frac{2l+1}{4\pi}\int_{-\infty}^\infty dt'\int^\infty_\varepsilon dr' \frac{r'}{r}g_{ret,l}(t'-t,r',r)\int d\Omega' S(t',x') P_l(z)\,.
\end{eqnarray}
Next we expand $S$ as in \eqref{eq:sourcexp1}. Using \eqref{eq:LmodesofS} we finally get
\begin{eqnarray}  \int_{\mathbb{R}\times\mathcal{E}}d^4x'G_{\text{ret}}(T,R)S(t',x') & = & \sum_{l=0}^\infty \hat n^L\int^\infty_\varepsilon dr' \frac{r'}{r}\int_{-\infty}^\infty dt'g_{\text{ret},l}(t'-t,r',r)S_L(t',r')\,.\nonumber\\
    &&
\end{eqnarray}
This is the multipolar expansion of the exterior zone retarded solution.

At the start of this appendix, equation \eqref{eq:fin1DGreen}, we have shown that the multipolar expansion of the instantaneous Green's function is given by
\begin{eqnarray}
\int_{\mathbb{R}\times\mathcal{E}}d^4x'G_{\text{inst}}(T,R)S(t',x') & = & -\sum_{l=0}^\infty \frac{1}{2l+1}r^l \hat n^L\int_r^\infty dr' r'^{1-l}S_L(t,r')\nonumber\\
    &&-\sum_{l=0}^\infty \frac{1}{2l+1}\frac{\hat n^L}{r^{l+1}}\int_\varepsilon^r dr' r'^{l+2}S_L(t,r')\,.
\end{eqnarray}

Using \eqref{eq:partialt^2G} we can use these results to obtain a multipolar expansion of the Green's function $G(T,R)$ that appears in the $V_{00}$ and $V_{0i}$ functions. This leads to 
\begin{eqnarray}
\int_{\mathbb{R}\times\mathcal{E}}d^4x'G(T,R)S(t',x') & = & c^2\int_{\mathbb{R}\times\mathcal{E}}d^4x'G_{\text{ret}}(T,R)S^{(-2)}(t',x')\nonumber\\
&&-c^2\int_{\mathbb{R}\times\mathcal{E}}d^4x'G_{\text{inst}}(T,R)S^{(-2)}(t',x')\,,
\end{eqnarray}
where $S^{(-2)}(t',x')$ is the second anti-derivative of $S$ defined as 
\begin{equation}
    S^{(-2)}(t',x')=\int_{-\infty}^{t'}ds(t'-s)S(s,x')\,,
\end{equation}
where here we assume this integral to be well-defined. If this is not the case we introduce a cutoff and take the finite part. We now have all the tools to perform the multipolar expansion of the particular solution \eqref{eq:finalPijapp} to the propagating sector.

\section{Near-zone expansion of exterior-zone integrals}
This appendix contains the details of the $1/c$--expansion of the exterior-zone integrals that were not included in the main text of section \ref{sec:Ext1/c-exp}.
\subsection{The overlap integral} \label{sec:overlap}
We want to evaluate the following overlap integral
\begin{align}
    I_\text{O}^{\{k\}} = -\frac{1}{4\pi}\int_\epsilon^\Lambda d r' \int d \Omega' \frac{S_L(t) \hat{n}^L(\theta',\phi') }{r'^{n-2}}\vert x-x'\vert^k \,,
\end{align}
for $k=-1,1$.
The first thing we do is to pick coordinates such that $n^i$ aligns with the z-axis. We then have 
\begin{align}
    \vert x-x'\vert = \sqrt{r^2 + r'^2 - 2 r r' \cos\theta' }\,.
\end{align}
Using this we find that 
\begin{align}
    I_\text{O}^{\{k\}} = -\frac{1}{4\pi}\int_\epsilon^\Lambda d r' \int_{-1}^1 d \cos \theta' \frac{S_L(t)  }{r'^{n-2}}\vert x-x'\vert^k \int_0^{2\pi} d\phi'\, \hat{n}^L(\theta',\phi') \,.    
\end{align}
Next, we use that 
\begin{align}
    \int_0^{2\pi} d\phi'\, \hat{n}'^L(\theta',\phi')  = 2\pi e_z^{\langle L\rangle }P_l(\cos\theta')\,,
\end{align}
where $e_z^i$ is the unit vector point along the z-axis. From here it follows that
\begin{align}
    I_\text{O}^{\{k\}} = -\frac{S_L(t) e_z^{\langle L\rangle }}{2}\int_\epsilon^\Lambda d r' \int_{-1}^1 d (\cos \theta') \frac{P_l(\cos\theta')  }{r'^{n-2}}(r^2+r'^2-2r r' \cos\theta')^{k/2} \,.    
\end{align}

At this point we consider each case of $k$ individually.
Starting with $k=-1$, we note that
\begin{align}
    \int_{-1}^1 d (\cos \theta')\frac{P_l(\cos\theta')  }{\sqrt{r^2+r'^2-2r r' \cos\theta'}} = \frac{2}{2l+1} \frac{r_<^l}{r_>^{l+1}}
\end{align}
where $r_< = \min(r,r')$ and $r_> = \max(r,r')$. So we end up with two integrals
\begin{align}
    I_\text{O}^{\{-1\}} = -\frac{S_L(t) e_z^{\langle L\rangle }}{2l+1}\left( \frac{1}{r^{l+1}}\int_\epsilon^r d r' r'^{l+2-n}+r^l\int_r^\Lambda d r'\frac{1}{r'^{n+l-1}}\right)\,.    
\end{align}
At this point we have integrated out the angular dependence and since we chose the z-axis to align with $n^i$, we can replace $e_z^{\langle L\rangle }$ with $\hat n^L$ without loss of generality. 

To evaluate the remaining radial integrals we consider different cases. If $n\neq l+3$ and $n \neq 2-l$ then we find
\begin{align}
    I_\text{O}^{\{-1\}} = - \frac{1}{(3+l-n)(n+l-2)} \frac{\hat{n}^L S_L(t)}{r^{n-2}} + \cdots
\end{align}
Here and below $\cdots$ is used to denote terms that are proportional to a non-zero power of $\epsilon$ or $\Lambda$. Next, we see that for the special case of $n=l+3$ we find
\begin{align}
    I_\text{O}^{\{-1\}} = - \frac{1}{(2l+1)^2} \frac{\hat{n}^L S_L(t)}{r^{l+1}} \left( 1+(2l+1) \log(r/\epsilon)\right) + \cdots
\end{align}
For $n=2-l$ we find
\begin{align}
    I_\text{O}^{\{-1\}} = -\frac{\hat{n}^L S_L(t) r^l}{2 l+1}\left(\log \left(\frac{\Lambda }{r}\right)+\frac{1}{2 l+1} \right) + \cdots
\end{align}

Next, we consider $k=1$. Here we note that 
\begin{align}
    \int_{-1}^1 d (\cos \theta') P_l(\cos\theta')  \sqrt{r^2+r'^2-2r r' \cos\theta'} = \frac{2 r_{<}^{l+2}}{\left(4 l^2+8 l+3\right) r_{>}^{l+1}}-\frac{2 r_{<}^l}{\left(4 l^2-1\right) r_{>}^{l-1}}.
\end{align}
It follows that
\begin{align}
        I_\text{O}^{\{1\}} = \frac{S_L(t) \hat{n}^{\langle L\rangle }}{2l+1}\bigg[& \int_\epsilon^r d r' \left(\frac{1}{2l-1}\frac{r'^{l+2-n}}{r^{l-1}}-\frac{1}{2l+3}\frac{r'^{l+4-n}}{r^{l+1}}\right) \nonumber
        \\
        &+\int_r^\Lambda d r'  \left(\frac{1}{2l-1}\frac{r^{l}}{r'^{n+l-3}}-\frac{1}{2l+3}\frac{r^{l+2}}{r'^{n+l-1}}\right) \bigg]\,. 
\end{align}
If $n\neq l+3$, $n \neq 2-l$, $n \neq l+5$ and $n \neq 4-l$ then we find
\begin{align}
    I_\text{O}^{\{1\}} =\frac{2S_L(t) \hat{n}^{\langle L\rangle }}{(3+l-n)(5+l-n)(l+n-4)(l+n-2)} \frac{1}{r^{n-4}} + \cdots
\end{align}
Meanwhile, for the special case of $n= l+3$
\begin{align}
    I_\text{O}^{\{1\}} = \frac{S_L(t) \hat{n}^{\langle L\rangle }}{4 l^2-1}\left(\log \left(\frac{r}{\epsilon }\right)-\frac{4l^2-8l-1 }{2 \left(4 l^2-1\right)}\right)r^{1-l} + \cdots
\end{align}
For $n = 2-l$ we find
\begin{align}
    I_\text{O}^{\{1\}} = \frac{S_L(t) \hat{n}^{\langle L\rangle } }{4 l (l+2)+3}\left(\log \left(\frac{r}{\Lambda }\right) -\frac{4 l^2+16l+11 }{2 (4 l (l+2)+3)} \right)r^{l+2} + \cdots
\end{align}
For $n = l+5$ we find 
\begin{align}
    I_\text{O}^{\{1\}} =\frac{S_L(t) \hat{n}^{\langle L\rangle }}{4 l (l+2)+3}\left( \log \left(\frac{\epsilon }{r}\right)-\frac{4 l^2 +16l+11 }{2 (4 l (l+2)+3)}\right)r^{-l-1} + \cdots
\end{align}
Finally, for $n = 4-l$ we find
\begin{align}
    I_\text{O}^{\{1\}} = \frac{S_L(t) \hat{n}^{\langle L\rangle }}{4 l^2-1}\left(\log \left(\frac{\Lambda }{r}\right) -\frac{4l^2-8l-1 }{2 \left(4 l^2-1\right)}\right)r^{l} + \cdots
\end{align}

\subsection{Useful integral}
In the $1/c$-expansion of the wave-zone integrals in section \ref{sec:Ext1/c-exp} we will need to evaluate integrals of the form
\begin{align}
\int_\Lambda^\infty dr \frac{S(t-\alpha r/c)}{r^p} \, ,
\end{align}
for $\alpha=1,2$ and with $p\geq1$. For $\alpha=0$ these become completely $\Lambda$ dependent terms. We start by integrating by parts $p$ times. For this we use
\begin{equation}
    \frac{d}{dx}\left[\sum_{m=0}^{k-1}(-1)^{k-1-m}g^{(k-1-m)}f^{(m)}\right]=gf^{(k)}-(-1)^kf g^{(k)}\,,
\end{equation}
with $k=p-1$
\begin{align}
&\int_\Lambda^\infty dr \frac{S(t-\alpha r/c)}{r^p} \nonumber
\\
=& \int_\Lambda^\infty dr S(t-\alpha r/c)\frac{(-)^{p-1}}{(p-1)!} \frac{d^{p-1}r^{-1}}{dr^{p-1}} \nonumber
\\
=&\frac{(-)^{p-1}}{(p-1)!}\int_\Lambda^\infty dr S(t-\alpha r/c) \frac{d^{p-1}r^{-1}}{dr^{p-1}} \nonumber
\\
=&\frac{(-)^{p-1}}{(p-1)!}\bigg(\frac{\alpha^{p-1}}{c^{p-1}} \int_\Lambda^\infty dr S^{(p-1)}(t-\alpha r/c) \frac{1}{r} \nonumber
\\
&\qquad \qquad+ \sum_{m=0}^{p-2} \frac{\alpha^{p-2-m}}{c^{p-2-m}} (-)^m m! \left[  S^{(p-2-m)}(t-\alpha r/c)  \frac{1}{r^{m+1}} \right]_\Lambda^\infty   \bigg)\,.
\end{align}
We integrate the first term by parts and use that the upper boundary in the second term vanishes to obtain
\begin{align}
&\int_\Lambda^\infty dr \frac{S(t-\alpha r/c)}{r^p} \nonumber
\\
=&\frac{(-)^{p-1}}{(p-1)!}\bigg(-\frac{\alpha^{p-1}}{c^{p-1}}  S^{(p-1)}(t-\alpha \Lambda/c) \log (\Lambda) + \frac{\alpha^{p}}{c^{p}} \int_\Lambda^\infty dr S^{(p)}(t-\alpha r/c) \log(r) \nonumber
\\
&\qquad \qquad- \sum_{m=0}^{p-2} \frac{\alpha^{p-2-m}}{c^{p-2-m}} (-)^m m!   S^{(p-2-m)}(t-\alpha \Lambda/c)  \frac{1}{\Lambda^{m+1}}   \bigg)\,.
\end{align}
Finally, we combine the two terms on the first line and perform a change of integration variable from $r$ to $\tau= \alpha r /c$ while also expanding the sum in $\Lambda/c$ (which is allowed since $\Lambda$ is close to the boundary of the near zone). This leads to
\begin{align}
&\int_\Lambda^\infty dr \frac{S(t-\alpha r/c)}{r^p} \nonumber
\\
=&\frac{(-)^{p-1}}{(p-1)!}\bigg( \frac{\alpha^{p}}{c^{p}} \int_{\Lambda}^\infty dr S^{(p)}(t-\alpha r/c) \log(r/\Lambda) +  \frac{\alpha^{p-1}}{c^{p-1}} S^{(p-1)}(t) \sum_{m=0}^{p-2} \frac{1}{m+1}  + \cdots \bigg) \nonumber
\\
=&\frac{(-)^{p-1}}{(p-1)!}\frac{\alpha^{p-1}}{c^{p-1}}\bigg(  \int_0^\infty d\tau S^{(p)}(t-\tau) \log \left(\frac{\tau c}{\alpha \Lambda} \right) +   S^{(p-1)}(t) H_{p-1}+ \cdots \bigg)\,,\label{eq:intbyparts}
\end{align}
where $\cdots$ denote terms that are proportional to a non-zero power of $\Lambda$ and $H_{p}$ is used to denote the $p$'th harmonic number.

\subsection{Leading order \texorpdfstring{$\mathcal{R}_W$}{RW}} \label{sec:LORW}
We wish to determine the order at which $\mathcal{R}_W$, defined in \eqref{eq:calRW}, contributes in the $1/c$-expansion of the near zone. For convenience we repeat \eqref{eq:calRW} here
\begin{align}
    \mathcal{R}_W =& -\frac{1}{4\pi}\int_{\mathcal{E}\backslash\text{O}}d^3 x'\frac{S(t-|x-x'|/c,x')}{\vert x-x'\vert} - G_\Lambda\,,
\end{align}
where for a case III source term we have $S(t,x') = \sum_{l=0}^\infty \hat n^{L} S_L(t,r'/c)$ with $S_L(t,r')=c^{-m}r'^{-n}  C_L^{L',L''}S_{L'}(t-r'/c) \tilde S_{L''}(t)$. Hence, we get
\begin{align}
\mathcal{R}_W =& -\sum_{l=0}^\infty\frac{c^{-m}}{4\pi}\int_{\Lambda}^\infty dr' \int d\Omega' \frac{\psi_L(t-|x-x'|/c,r'/c) \hat n^L(\theta',\phi')}{\vert x-x'\vert}r'^{2-n} - G_\Lambda\,,
\end{align}
where $\psi_L(t,r'/c) = C_L^{L',L''}S_{L'}(t-r'/c) \tilde S_{L''}(t)$. Next we rescale
$x=cy$ and perform a change of variables $x'=cy'$, such that
\begin{align}
\mathcal{R}_W  + G_\Lambda =&\, -\frac{c^{-(m+n-2)}}{4\pi}\int_{|y'|>\Lambda/c}d^3y'\,\frac{\hat n'^L}{|y'|^{n}}\,\frac{\psi_L\big(t-|y-y'|,\,|y'|\big)}{|y-y'|}\nonumber\\
=:&\, c^{-(m+n-2)}\;\Phi\!\left(t,\,y,\,\frac{\Lambda}{c}\right)\,. \label{eq:D26}
\end{align}
At this point, all the $c$-dependence of $\Phi\!\left(t,\,y;\,\frac{\Lambda}{c}\right)$ sits in $y$ and $\Lambda/c$. Since we are considering points in the overlap region, we know that $y<\Lambda/c$. In this region $\Phi\!\left(t,\,y;\,\frac{\Lambda}{c}\right)$ is a solution to the free wave equation. In addition, we know that this is regular at $y=0$ ($r=0$) and so $\Phi\!\left(t,\,y;\,\frac{\Lambda}{c}\right)$ can be expressed as 
\begin{align}
    \Phi\!\left(t,\,r/c;\,\frac{\Lambda}{c}\right) =&\, \partial_L^{(y)} \left( \frac{A_L(t+|y|,\Lambda/c)-A_L(t-|y|,\Lambda/c)}{|y|}\right) \nonumber
    \\
    =&\, c^{l+1}\partial_L \left( \frac{A_L(t+r/c,\Lambda/c)-A_L(t-r/c,\Lambda/c)}{r}\right) \nonumber
    \\
    =&\,\hat n^L\sum_{p\geq0}\frac{2}{(2p)!!\,(2l+2p+1)!!}\, \left(\frac{r}{c} \right)^{\,l+2p}\,\partial_t^{\,2l+2p+1}A_L(t,\Lambda/c)\,.
\end{align}
The last thing left to do is to expand $A_L(t,\Lambda/c)$ in $\Lambda/c$ and take the $\Lambda^0$-coefficient as everything else will get cancelled\footnote{The one exception is $\log(\Lambda/c)$-terms which will combine with terms from the expansion in \eqref{eq:IO}, similar to what was described in and above equation \eqref{eq:hereditary}. This will at most change the counting argument by a factor of $\log c$.} by $G_\Lambda$. Since this coefficient is proportional to $\Lambda^0$, it will also be independent of $c$. Combining this with \eqref{eq:D26} we see that the leading order term in the expansion of $\mathcal{R}_W$ comes in at $N_{\text{PN}}= \frac{1}{2}(m+n+l+2)$ PN order.

\subsection{Counting powers in the source terms} \label{sec:CountingPowers}
\noindent
In section \ref{sec:WavezoneIntegrals} we found the leading PN order at which all the different integrals of the particular solution appears for a certain class of source terms (\eqref{eq:caseI}--\eqref{eq:caseIII}). Here we apply the results to the source terms in transverse gauge. 

\vspace{1mm}
\noindent\textbf{Sources for retarded Green's function and Poisson type integrals}

\noindent We established in section \ref{sec:WavezoneIntegrals} that the wave-zone contribution from the Poisson integral and the retarded Green's function enter at $N_{c} = \left( l + n+m+2\right)$ orders in $1/c$ relative to the $c^0$ part of the metric. However, we are interested in the determining the post-Newtonian order at which these terms appear. For this we remind our selves that PN counter in the metric starts at $g_{ij} \sim \mathcal{O}(c^0)$, $g_{0i} \sim \mathcal{O}(c^{-1})$ and $g_{00} \sim \mathcal{O}(c^{-2})$ (so contributions at this order are 0PN). So, it is useful to treat the different components seperately.

Starting with the spatial components where 0PN corresponds to $c^0$ and thus the wave-zone integrals enter at $N_{\text{PN}} = \frac{1}{2}\left( n+m+l+2\right)$ PN order. Since $l$ is non-negative we have $N_{\text{PN}} \geq \frac{1}{2}\left( n+m+2\right)$, and we will use this in the following argument as a lower bound on the PN order. Consider the sources in \eqref{eq:sourcetraceP}--\eqref{eq:sourcetauij}.
At order $G^2$ these contain three types of source terms, i.e.
\begin{align}
    \partial h^{\text{inst}} \partial h^{\text{inst}}, \qquad \partial h^{\text{inst}} \partial \tilde W, \qquad \partial \tilde W \partial \tilde W\,,\label{eq:relv_wave_source_terms}
\end{align}
where $h^{\text{inst}}$ is a 1PM instantaneous field and $\tilde W$ is given in \eqref{eq:tildeWij}. In the above we have suppressed indices and the exact placement of the derivatives are not important (as we shall see). Furthermore, it is useful to split $h^{\text{inst}}$ up into monopole, dipole or higher multipole parts
\begin{align}
    h^{\text{inst}} = h^{\text{mono}} +  h^{\text{di}} +  h^{\text{multi}}.
\end{align}

We start by noting that for the lowest order terms in the multipole expansion of $\tilde W$ we have\footnote{Higher order terms in the multipole expansion will come with higher orders of $1/c$ or $1/r$.} 
\begin{align}
     \tilde W \sim \frac{c^2}{r^5}f(u) + \frac{c^0}{r^3} \ddot f(u) + \frac{1}{r c^2} \ddddot{f}(u) \,.
\end{align}
Note that all these terms have $n+m = 3$. Similarly, we see that the time-dependent part of $h^{\text{multi}}$ has the structure
\begin{align}
    h^{\text{multi}} = \frac{1}{r^3}f(t) + \frac{1}{r}\frac{1}{c^2} \ddot f(t) + \cdots
\end{align}
where $\cdots$ denote subleading terms. We conclude that the leading order terms in $h^{\text{multi}}$ have $n+m = 3$. We also note that $\partial$ has weight $n+m = 1$. So, we can conclude that any combination of $\tilde W$ and $h^{\text{multi}}$ in \eqref{eq:relv_wave_source_terms} has $n+m +2 \geq 10$ which means that the associated $\mathcal{R}_W$ or $\mathcal{R}_I$ does not contribute until 5PN in the near zone.

Things get a bit more complicated when we include the monopole and dipole terms. Starting with the monopole term for which we know that 
\begin{align}
    h^{\text{mono}} \sim \frac{M}{r} + \frac{1}{c^2} \frac{\mathcal{I}(t)}{r} + \cdots\,,
\end{align}
where the second term has $n+m=3$ like $h^{\text{multi}}$ while the first piece has $n+m=1$ but this is constant. So the leading order $\partial h^{\text{mono}} \partial h^{\text{mono}}$ would have no time dependence and hence does not contribute to $\mathcal{R}_W$ or $\mathcal{R}_I$. On the other hand $\partial h^{\text{mono}} \partial h^{\text{multi}}$ and $\partial h^{\text{mono}} \partial \tilde W$ will contribute to $\mathcal{R}_W$ with $n+m +2 \geq 8$, but that means that it does not contribute until 4PN in the near zone.

Finally, let us consider the dipole term which has 
\begin{align}
    h^{\text{di}} \sim \frac{\mathcal{I}_i(t)}{r^2} + \cdots
\end{align}
where $\ddot{\mathcal{I}}_i(t) =0$. We see that the dipole has $n+m = 2$. So the combination of fields that could possibly produce something that is less than 4PN  would be $\partial h^{\text{di}} \partial h^{\text{mono}}$. However, the only time dependence can come from $\mathcal{I}_i$ which is linear in $t$. This means a case I term, which is entirely $\Lambda$-dependent, in the case of the Poisson integral. Meanwhile for the relativistic Green's function, this means that we get source terms of the form
\begin{equation}
S_{\rm mono \times di}\big(t-|x-x'|/c,\,x'\big) = (A_L + B_L t)\,\hat{n}'^{L} r'^{-n} - \frac{B_L}{c}\,|x-x'|\,\hat{n}'^{L} r'^{-n}\,,
\end{equation}
where $A_L$ and $B_l$ are constants. Inserting this into the retarded integral we get
\begin{equation}
R_W + G_\Lambda = (A_L + B_L t)\Big[-\frac{1}{4\pi}\int_{r'>\Lambda} d^3x'\,\frac{\hat{n}'^{L} r'^{-n}}{|x-x'|}\Big] + \frac{B_L}{4\pi c}\int_{r'>\Lambda} d^3x'\,\hat{n}'^{L} r'^{-n}\,.
\end{equation}
So we see that all the time dependence can be pulled out of the integral and what remain are $\Lambda$-dependent terms that get cancelled against $G_\Lambda$.

Moving on to the $g_{00}$ and $g_{0i}$, here the wave-zone contribution to the retarded Green's function and the Poisson integral comes in at $\frac{1}{2}\left( n+m+l\right)$ and $\frac{1}{2}\left( n+m+l+1\right)$ PN order respectively. The lower bound we used for the spatial components is not good enough here to show that the wave-zone contribution vanishes until 4PN order. We will have to include $l$ in the counting.
First, let us note that no retarded Green's function integrals appear in $P_{00}$ and $P_{0i}$, so any case I terms vanish. Therefore, we need at least one factor of $\tilde W$ to get a non-trivial wave-zone integral. Let us look at a concrete example. The following term appears in $\tau^{[2]}_{00}$
\begingroup \allowdisplaybreaks
\begin{align}
    \tilde W_{ij} \partial_{ij} h_{kk}  =& \Bigg( c^2 \sum_{l=2}^\infty \frac{(-)^l}{l!} \Bigg[ \partial_{ijL} \left( \frac{\mathcal{N}_L}{r}\right) + \delta_{ij} \partial_L \left( \frac{\ddot{\mathcal{N}}_L}{c^2 r}\right)\Bigg] \nonumber\\
    &+\sum_{l=1}^\infty \frac{(-)^l}{l!} \frac{2}{l+1} \left[ \partial_{iL} \left( \frac{\ddot{\mathcal{N}}_{jL}}{r}\right)+\partial_{jL} \left( \frac{\ddot{\mathcal{N}}_{iL}}{r}\right)\right]  \nonumber
    \\
    &+ \frac{1}{c^2} \sum_{l=0}^\infty \frac{(-)^l}{l!} \frac{2}{(l+1)(l+2)}\partial_L \left( \frac{ \partial_u^4\mathcal{N}_{ijL}}{r}\right) \label{eq:examplecaseII}
    \\
    &+\sum_{l=1}^\infty \frac{(-)^l}{l!} \epsilon_{ikm} \partial_{jkL} \left( \frac{{\mathcal{M}}_{mL}}{r} \right)+ (i \leftrightarrow j)\nonumber\\
    &+\frac{1}{c^2}\sum_{l=0}^\infty \frac{(-)^l}{l!}  \frac{1}{l+1} \epsilon_{ikm}\partial_{kL} \left( \frac{\ddot {\mathcal{M}}_{mjL}}{r} \right) + (i \leftrightarrow j) \Bigg) \sum_{k=0}^\infty \frac{(-1)^k}{k!} \partial_{ijK} \left( \frac{\mathcal{H}_{K}(t)}{r}\right)\nonumber.
\end{align}
The first term in this sum is proportional to
\begin{align}
     &c^2\sum_{p=2}^\infty \partial_{ijP} \left(\frac{\mathcal{N}_P(u)}{r} \right) \sum_{k=0}^\infty \partial_{ijK} \left( \frac{\mathcal{H}_{K}(t)}{r}\right)
     \\
     &=c^2\sum_{p=2}^\infty \sum_{k=0}^\infty \partial_{ijP} \left(\frac{\mathcal{N}_P(u)}{r} \right) \partial_{ijK} \left( \frac{\mathcal{H}_{K}(t)}{r}\right)
\end{align}
\endgroup
We now try to find the combination that minimises $N_{\text{PN}}$. We see that every derivative adds $+1$ to either $n$ or $m$ depending on whether it hits the $1/r$ or the $\mathcal{N}_L(u)$. So, taking into account the overall factor of $c^2$ we see that $n+m = 4+k+p$. Meanwhile, since there are no free indices the only thing $\mathcal{N}_{P}$ and $H_K$ can be contracted with $\hat n^{L'}$ or each other. So the minimal $l$ is $l^{\text{min}} = |p-k|$. We now want to minimise $N_{\text{PN}} =\frac{1}{2}( p+k+|p-k|+4)$, given $p\geq2$ and $k\geq0$. This leads to $N_{\text{PN}} = 4$. The same goes for the remaining terms. Extending this analysis to all of \eqref{eq:sourcetraceP}--\eqref{eq:tau0i} we come to the conclusion that the minimal PN order for Poisson integrals in $P_{00}$ and $P_{0i}$ is $N_{\text{PN}} = 4$.

So we have shown that the wave-zone contribution from the Poisson integrals and retarded Green's functions in the transverse gauge particular solution vanish until 4PN. The same goes for wave-zone integrals in \eqref{eq:inst1} and to see this, we recall that the first non-zero contribution comes at $N_{c} = \left( l + n+m\right)$ order in $1/c$ relative to the $c^0$ part of part of the metric. This is 1PN order earlier than the Poisson integral and so one might expect these to come in at 3PN order. However, all of these integrals come with at least two derivatives (either $\partial_0$ or $\partial_i$) in the transverse gauge particular solution (\eqref{eq:Piiv3}--\eqref{eq:P00v3} and \eqref{eq:Pijsol}) which effectively adds 1PN order. To see this, we note that the derivative $\partial_0= \frac{1}{c} \partial_t$ comes with a factor of $1/c$ which pushes the integral up 0.5PN order. Similarly, we note that the spatial derivative hits $R=|x-x'|$ and can then be transferred on to the source terms through integration by parts and using that $\partial_i f(R) = -\partial_i' f(R)$. Again the net in effect is to push the integral up by 0.5PN order.

\vspace{1mm}
\noindent\textbf{Sources for mono/dipole integrals:}

\noindent Lastly, we need to determine the leading PN order in which we get wave-zone contributions from the monopole and dipole integrals (these are integrals of the form \eqref{eq:monopole} with $l=0$ and $l=1$) that appear in the transverse gauge particular solution. We will use the results from here in the analysis of section \ref{sec:EvalWaveZoneInt}. We found that the leading contribution from monopole and dipole integrals over the wave zone enter at $N_{c}=(n+m-l+1)$ order in $1/c$ which for the spatial components is equivalent to $N_{\text{PN}}= \frac{1}{2}(n+m-l+1)$ PN order in the metric. In addition, we see that the monopole and dipole integrals only enter $P_{00}$ and $P_{0i}$ through $Q_{ii}$ which comes with two derivatives on it. These two derivatives compensate for the extra factors of $c$ in the PN counting for $g_{00}$ and $g_{0i}$ and so for all the components of the metric the monopole and dipole integrals enter at $N_{\text{PN}}= \frac{1}{2}(n+m-l+1)$ PN order. In addition, we noted that if $S_{L}(t,r') = S_L(t)/r'^n$ then $\mathcal{R}_M =0$. So, we know that in order to get a non-zero contribution for a given term in the source, it has to contain $u$-dependent multipole moments and therefore at least one factor of $\tilde W_{ij}$. Let us start with the monopole term for the source $\tau_{00}+\tau_{kk}$. We note that since $\tilde W$ only contains quadrupole moments or higher we need to combine it with either $h^{\rm multi}$ or another $\tilde W$ to get a monopole contribution with no free indices. Since $h^{\rm multi}$ and $\tilde W$ both have $n+m=3$ it follows that if we include the two derivatives (either $\partial_0$ or $\partial_i$) in the source ($n+m=1$ each) we find that the minimum order is $N_{\text{PN}}^{\rm min}=4.5$. The other monopole integral that shows up is for the source $\tau_{0i}$, and since there it has one free index, this allows for the combination $\tilde W \times h^{\rm di}$. Given $h^{\rm di}$ has $n+m=2$ this then leads to $N_{\text{PN}}^{\rm min}=4$.

Finally we consider the dipole integral. In this case we have $N_{\text{PN}}=\frac{1}{2}(n+m)$. For $\tau_{00}+\tau_{kk}$ we would expect the first contribution to be 3.5PN since we can have terms of the form $\tilde W \times h^{\rm di}$. However, one can show that this contribution in the source is
\begin{align}
    (\tau_{00}+\tau_{kk})\big|_{\tilde W \times h^{\rm di}}=-60\,\mathcal{I}_k(t)\,\frac{\tilde W_{ij}\,\hat n_{ijk}}{r^4}\,,
\end{align}
where $\ddot{\mathcal{I}}_k(t) = 0$.
Using that $\tilde{W}_{ij}$ is transverse and traceless one can then show that
\begin{align}
    D_i:=\int_{\mathcal{E}\backslash \text{O}} d^3 x'  x'^i (\tau_{00}+\tau_{kk})\big|_{\tilde W \times h^{\rm di}}\,,
\end{align}
reduces to a boundary term. So $D_i(t)$ is just a local-in-time function, not an actual hereditary term. This will show up in $P_{ii}$ and $Q_{ii}$ in the following way:
\begin{align}
    P_{ii} &= \frac{3}{16\pi}\partial_k\left(\frac{D_k(t)}{r}\right) +\cdots\,,
    \\
    Q_{ii} &= \frac{3}{32\pi}\partial_k\left(r D_k(t)\right) +\cdots\,.
\end{align}
None of these can be matched on to a near-zone harmonic function and so a similar local-in-time term must arise from the multipole expansion of the near-zone solution or it would have to be cancelled by a similar term in the exterior-zone homogeneous solution. The only other place it will appear is in $P_{\langle ij \rangle}$ through $\partial_{\langle ij \rangle}V_{00}$ (and $Q_{ii}$) which gives rise to the following term
\begin{align}
    \partial_t^2P_{\langle ij \rangle}& = \frac{c^2}{16\pi}\partial_{\langle ij\rangle k} \left(\frac{D_k(u)}{r}\right) - \frac{1}{32\pi}\partial_{\langle ij \rangle k}\left(r \ddot D_k(t)\right)\cdots\nonumber
    \\
    &= \frac{c^2}{16\pi}\partial_{\langle ij\rangle k} \left(\frac{D_k(t)}{r}\right) +\mathcal{O}\left(\frac{D_k}{c} \right) \cdots\,,
\end{align}
where $D_k(t)$ is order 3.5PN, so the error term above is 4PN. The remaining term cannot be matched onto a near-zone harmonic function and so a similar local-in-time term must arise from the multipole expansion of the near-zone solution or it would have to be cancelled by a similar term in the $1/c$--expansion of exterior-zone homogeneous solution.

The first hereditary terms coming from the dipole integrals (\eqref{eq:monopole} for $l=1$) over $\tau_{00}+\tau_{kk}$ originate from source terms that are of the form $\tilde W \times \tilde W$ or $\tilde W \times \tilde h^{\rm mult}$. Here we use that in order to get a dipole term we need one of the terms to be $l=3$ which comes with an extra derivative and thus raises the $n+m$ by one, so that we obtain $N_{\text{PN}}^{\rm min}=\frac{1}{2}(n+m) = 4.5$.

\section{Details of transverse gauge matching calculation}

In this appendix we provides more details concerning the matching calculations of section \ref{sec:transverse}. The first two subsections provide more details for the full 1.5PN matching discussed in section \ref{sec:matching}. Starting with the multipole expansion of the individual near-zone potentials at 1PN order followed by the matching of the transverse-traceless components of the metric to 1.5PN order. Then, in  section  \ref{sec:fall off} we study the fall-off conditions of the 2PN field $h^{(4)}_{ij}(\text{TT})$ and show that it goes like $1/r$ for $r \rightarrow \infty$ as is needed to argue that the near-zone harmonic function vanishes in \eqref{eq:h4ijSol}.

\subsection{Multipole expansion of near-zone potentials} \label{App:1.5PNMatch}
We find the following multipole expansion of the 1PN near-zone potentials
\begin{subequations} \label{eq:NearZonePotMul}
\begin{align}
    U(x,t) =& G\sum_{l=0}^\infty \frac{(-)^l}{l!} \partial_L \left( \frac{\mathcal{I}_L^{(0)}}{r}\right)\,, \label{eq:Upot}
    \\
    U^i(x,t) =& G\sum_{l=0}^\infty \frac{(-)^l}{(l+1)!} \partial_L \left( \frac{\dot{\mathcal{I}}_{\langle iL \rangle}^{(0)}}{r}\right) + G\sum_{l=1}^\infty \frac{(-)^l}{(l+1)!}l \partial_{kL-1} \left(\frac{\epsilon_{imk} \mathcal{J}_{mL-1}^{(0)}}{r} \right) \nonumber
    \\
    &- G\sum_{l=0}^\infty \frac{(-)^l}{l!} \frac{1}{(2l+3)(l+2)} \partial_{iL} \left( \frac{\dot{\mathcal{I}}_{kkL}^{(0)}}{r}\right) \,, \label{eq:Uipotential}
    \\
    2 \partial_i \dot X=&\,2G\sum_{l=1}^\infty \frac{(-)^l}{l!} \dot{\mathcal{I}}_{\langle L \rangle} \partial_{iL} r+2G\sum_{l=0}^\infty \frac{(-)^l}{l!} \frac{1}{2l+3} \partial_{iL} \left( \frac{\dot{\mathcal{I}}_{kkL}^{(0)}}{r} \right) \,, \label{eq:PdtdiU}
    \\
    \ddot X(t) =& -G r^2 \sum_{l=2}^\infty \frac{1}{2l-1} \frac{(-)^l}{l!} \partial_L \left( \frac{\ddot{\mathcal{I}}_{L}^{(0)}}{r}\right) + G\sum_{l=0}^\infty \frac{1}{2l+3} \frac{(-)^l}{l!} \partial_L \left( \frac{\ddot{\mathcal{I}}_{kkL}^{(0)}}{r}\right) \,, \label{eq:Xpot}
    \\
    \psi(x,t) =& G\sum_{l=0}^\infty \frac{(-)^l}{l!} \partial_L \left( \frac{\mathcal{I}_L^{(2)}}{r}\right)+ G\sum_{l=0}^\infty \frac{(-)^l}{l!} \frac{1}{(l+1)(l+2)} \partial_{L} \left( \frac{\ddot{\mathcal{I}}_{kkL}^{(0)}}{r} \right) \nonumber
    \\
    &+ G\sum_{l=0}^\infty \frac{(-)^l}{l!} \frac{2}{(l+1)(l+3)} \partial_{kL} \left( \frac{\epsilon_{mnk} \dot{\mathcal{J}}_{mnL}^{(0)}}{r} \right) + G\sum_{l=2}^\infty \frac{(-)^l}{l!} \frac{8(l-1)}{(l+1)} \partial_{L} \left( \frac{\mathcal{P
    }_{kkL}^{(0)}}{r} \right) , \label{eq:psipot}
\end{align}
\end{subequations}
where we used $\dot{\mathcal{I}}=0$, $\ddot{\mathcal{I}_i}=0$ and $\dot{\mathcal{J}_i}=0$ as well as 
\begin{align}
    \ddot{\mathcal{I}}_{L} &= \ddot{\mathcal{I}}_{\langle L \rangle} + \frac{l(l-1)}{2(2l-1)} \delta_{(i_1 i_2} \ddot{\mathcal{I}}_{i_3\cdots i_l)kk} + \cdots
\end{align}
where the $\cdots$ denote terms with two or more Kronecker deltas. 

This leads to the following 1PN near-zone metric
\begin{align}
    \mathcal{M}\left( g_{tt}^{0PN} \right) =&2 G\sum_{l=0}^\infty \frac{(-)^l}{l!} \partial_L \left( \frac{\mathcal{I}_L^{(0)}}{r}\right), \label{eq:0PNgtt}
     \\
    \mathcal{M}\left( g_{tt}^{1\text{PN}} \right) =& - 2U^2 +G\sum_{l=0}^\infty \frac{(-)^l}{l!} \partial_L \left( \frac{2\mathcal{I}_L^{(2)}}{r}\right)+3 Gr^2 \sum_{l=2}^\infty \frac{1}{2l-1} \frac{(-)^l}{l!} \partial_L \left( \frac{\ddot{\mathcal{I}}_{L}^{(0)}}{r}\right) \nonumber
    \\
    &-G \sum_{l=0}^\infty \frac{l(3l+5)}{(2l+3)} \frac{(-)^l}{(l+2)!} \partial_L \left( \frac{\ddot{\mathcal{I}}_{kkL}^{(0)}}{r}\right) + 16G\sum_{l=2}^\infty \frac{(-)^l}{l!} \frac{(l-1)}{(l+1)} \partial_{L} \left( \frac{\mathcal{P
    }_{kkL}^{(0)}}{r} \right)  \nonumber
    \\
    &+ G\sum_{l=0}^\infty \frac{(-)^l}{l!} \frac{4}{(l+1)(l+3)} \partial_{kL} \left( \frac{\epsilon_{mnk} \dot{\mathcal{J}}_{mnL}^{(0)}}{r} \right)\,, \label{eq:1PNgtt}
    \\
    \mathcal{M}\left( -g_{it}^{1\text{PN}} \right)=&  4G\sum_{l=0}^\infty \frac{(-)^l}{(l+1)!} \partial_L \left( \frac{\dot{\mathcal{I}}_{\langle iL \rangle}^{(0)}}{r}\right) - 4G\sum_{l=0}^\infty \frac{(-)^l}{l!} \frac{1}{l+2} \partial_{kL} \left(\frac{\epsilon_{imk} \mathcal{J}_{\langle mL \rangle}^{(0)}}{r} \right) \nonumber
    \\
    &+G \sum_{l=1}^\infty \frac{(-)^l}{l!} \frac{4l}{(l+2)(l+1)} \partial_{iL} \left(\frac{\epsilon_{\langle i_1|mk} \mathcal{J}_{ mk| i_2 \cdots i_l\rangle}^{(0)}}{r} \right) \nonumber
    \\
    &+2G\sum_{l=0}^\infty \frac{(-)^l}{l!} \frac{l}{(2l+3)(l+2)} \partial_{iL} \left( \frac{\dot{\mathcal{I}}_{kkL}^{(0)}}{r}\right) + 2 G\sum_{l =1}^\infty \frac{(-)^l}{l!} \dot{\mathcal{I}}_{\langle L \rangle}^{(0)} \partial_{iL} r \,, \label{eq:1PNgit}
    \\
    \mathcal{M}\left( g_{ll}^{1PN} \right) =& 6 G\sum_{l=0}^\infty \frac{(-)^l}{l!} \partial_L \left( \frac{\mathcal{I}_L^{(0)}}{r}\right)\,. \label{eq:1PNgll}
\end{align}

\subsection{Matching of transverse traceless components} \label{sec:matchingTT}

The matching condition for the transverse traceless components of the metric to 1.5PN order is given by
\begin{align}
    \mathcal{C} (h_{ij}(\text{TT}) )= \mathcal{C} \left(   \tilde{W}_{ij}+G_{ij} + 2\partial_{(i} \Lambda_{j)}\right) = \mathcal{O}(1/c^2)\,. \label{eq:matchingijTT}
\end{align}
This is actually several conditions since $\Lambda_{i}$ and $G_{ij}$ has terms that go like $c^2$. More specifically, we get 
\begin{align}
    \mathcal{C}\left(G_{ij}+ 2\partial_{(i} \Lambda_{j)}\right) = -c^2\partial_{ijk} \left( \frac{\mathcal{P}_k^{(0)}}{r}\right)-c^2  \sum_{l=0}^\infty \frac{(-)^l}{l!} \partial_{ijL} \left( \frac{ \mathcal{F}_L^{(0)}}{r}\right)  + \mathcal{O}(c^0)\,.
\end{align}
Meanwhile, we know that 
\begin{align}
    \tilde W_{ij} =& c^2 \sum_{l=2}^\infty \frac{(-)^l}{l!} \Bigg[ \partial_{ijL} \left( \frac{\mathcal{N}_L(u)}{r}\right) + \delta_{ij} \partial_L \left( \frac{\ddot{\mathcal{N}}_L(u)}{c^2 r}\right)\Bigg] \nonumber\\
    &+\sum_{l=1}^\infty \frac{(-)^l}{l!} \frac{2}{l+1} \left[ \partial_{iL} \left( \frac{\ddot{\mathcal{N}}_{jL}(u)}{r}\right)+\partial_{jL} \left( \frac{\ddot{\mathcal{N}}_{iL}(u)}{r}\right)\right]  \nonumber
    \\
    &+ \frac{1}{c^2} \sum_{l=0}^\infty \frac{(-)^l}{l!} \frac{2}{(l+1)(l+2)}\partial_L \left( \frac{ \partial_u^4\mathcal{N}_{ijL}(u)}{r}\right) 
    \\
    &+\sum_{l=1}^\infty \frac{(-)^l}{l!} \epsilon_{ikm} \partial_{jkL} \left( \frac{{\mathcal{D}}_{mL}(u)}{r} \right)+ (i \leftrightarrow j)\nonumber\\
    &+\frac{1}{c^2}\sum_{l=0}^\infty \frac{(-)^l}{l!}  \frac{1}{l+1} \epsilon_{ikm}\partial_{kL} \left( \frac{\ddot {\mathcal{D}}_{mjL}(u)}{r} \right) + (i \leftrightarrow j)\nonumber\,.
\end{align}
So the first condition is given by
\begin{align}
    c^2  \sum_{l=2}^\infty \frac{(-)^l}{l!}   \partial_{ijL} \left( \frac{\mathcal{N}_L^{(0)}(t)}{r}\right) =-c^2\partial_{ijk} \left( \frac{\mathcal{P}_k^{(0)}}{r}\right)+c^2  \sum_{l=0}^\infty \frac{(-)^l}{l!} \partial_{ijL} \left( \frac{ \mathcal{F}_L^{(0)}}{r}\right) \,,
\end{align}
from which it follows that 
\begin{align}
    &\mathcal{N}_L^{(0)} = \mathcal{F}_L^{(0)} \quad \text{for}\quad  l\geq 2\,,\\
    &\mathcal{P}_k^{(0)}= \mathcal{F}_k^{(0)}\, \qquad \mathcal{F}^{(0)}=0\,, \label{eq:P_k}
\end{align}
where we know from matching of the $tt$ components that $\ddot{\mathcal{F}_L}^{(0)} =2 \mathcal{I}_L^{(0)}-\frac{1}{3} \delta_{l,0}\mathcal{H}^{(0)}$. We notice that the last condition is consistent with $\mathcal{H}^{(0)}= 6 \mathcal{I}^{(0)}$.

Next, we match at order $c^0$. For this let us introduce the following notation
\begin{align}
    \mathcal{C} \left(   \tilde W_{ij} \right) =& c^2 \tilde{W}_{ij}^{(\sm 2)} + c^0 \tilde{W}_{ij}^{(0)} + \mathcal{O}(1/c)\,,
    \\
     \mathcal{C} \left( G_{ij} \right) =& c^2 G_{ij}^{(\sm 2)} + c^0 G_{ij}^{(0)} + \mathcal{O}(1/c)\,, 
     \\
     \mathcal{C} \left( \Lambda_{i} \right) =& c^2 \Lambda_{i}^{(\sm 2)} + c^0 \Lambda_{i}^{(0)} + \mathcal{O}(1/c)\,.
\end{align}
We see that 
\begin{align}
    \tilde{W}_{ij}^{(0)} =&  \sum_{l=2}^\infty \frac{(-)^l}{l!} \Bigg[ \partial_{ijL} \left( \frac{\mathcal{N}_L^{(2)}(t)}{r}\right) + \frac{1}{2} \partial_{ijL} \left( r \ddot{\mathcal{N}}_L^{(0)}\right)+ \delta_{ij} \partial_L \left( \frac{\ddot{\mathcal{N}}_L^{(0)}(t)}{ r}\right) \Bigg]\nonumber
    \\
    &+ \sum_{l=1}^\infty \frac{(-)^l}{l!} \frac{2}{l+1} \left( \partial_{iL} \left( \frac{\ddot{\mathcal{N}}_{jL}^{(0)}(t)}{ r}\right) + (i \leftrightarrow j)\right) \nonumber
    \\
    &+ \sum_{l=1}^\infty \frac{(-)^l}{l!} \left( \partial_{jkL} \left( \frac{\epsilon_{mik} \mathcal{D}_{mL}^{(0)}(t)}{r} \right) +(i \leftrightarrow j)\right)\,.
\end{align}
Here we used that 
\begin{align}
    \partial_{ijL} = \partial_{\langle ijL \rangle} 
    + \frac{1}{3+2l} \binom{l+2}{2} \delta_{(ij}\partial_{L)} \partial^2+ \cdots\,,
\end{align}
where $\cdots$ denotes terms that contain at least two Laplace operators. Using this we see that
\begin{align}
     \frac{1}{2} \partial_{ijL} \left( r \ddot{\mathcal{N}}_L^{(0)}\right) =&- \frac{r^2}{2l+3}\partial_{ijL} \left( \frac{{\mathcal{I}}_L^{(0)}}{r} \right) + \frac{2}{2l+3}  \delta_{ij} \partial_L \left( \frac{{\mathcal{I}}_L^{(0)}}{r}\right) \nonumber
     \\
     &+ \frac{2}{2l+3} \left[  l  \partial_{iL-1} \left( \frac{{\mathcal{I}}_{jL-1}^{(0)}}{r} \right)+ l  \partial_{jL-1} \left( \frac{{\mathcal{I}}_{iL-1}^{(0)}}{r}\right) \right]\,.
\end{align}
It then follows that 
\begin{align}
    \sum_{l=0}^\infty \frac{(-)^l}{l!} \frac{1}{2} \partial_{ijL} \left( r \ddot{\mathcal{N}}_L^{(0)}\right) =&  \sum_{l=2}^\infty \frac{(-)^l}{l!} \Bigg[ - \frac{r^2}{2l+3}\partial_{ijL} \left( \frac{{\mathcal{I}}_L^{(0)}}{r} \right) + \frac{2}{2l+3}  \delta_{ij} \partial_L \left( \frac{{\mathcal{I}}_L^{(0)}}{r}\right) \Bigg]\nonumber
    \\
    &-  \sum_{l=1}^\infty \frac{(-)^l}{l!}  \frac{2}{2l+5}\left[  \partial_{iL} \left( \frac{{\mathcal{I}}_{jL}^{(0)}}{r} \right)+   \partial_{jL} \left( \frac{{\mathcal{I}}_{iL}^{(0)}}{r}\right) \right]\,, 
\end{align}
and thus 
\begin{align}
    \tilde{W}_{ij}^{(0)} =&  \sum_{l=2}^\infty \frac{(-)^l}{l!}  \partial_{ijL} \left( \frac{\mathcal{N}_L^{(2)}}{r}\right) +\sum_{l=1}^\infty \frac{(-)^l}{l!} \Bigg[\partial_{jkL} \left( \frac{\epsilon_{mik} \mathcal{D}_{mL}^{(0)}}{r} \right) +\partial_{ikL} \left( \frac{\epsilon_{mjk} \mathcal{D}_{mL}^{(0)}}{r} \right) \Bigg] \nonumber
    \\
    &+ \sum_{l=2}^\infty \frac{(-)^l}{l!} \Bigg[ - \frac{r^2}{2l+3}\partial_{ijL} \left( \frac{{\mathcal{I}}_L^{(0)}}{r} \right) + \frac{4(l+2)}{2l+3}  \delta_{ij} \partial_L \left( \frac{{\mathcal{I}}_L^{(0)}}{r}\right) \Bigg]\nonumber
    \\
    &+\sum_{l=1}^\infty \frac{(-)^l}{l!} \frac{6(l+3)}{(2l+5)(l+1)}\left[  \partial_{iL} \left( \frac{{\mathcal{I}}_{jL}^{(0)}}{r} \right)+   \partial_{jL} \left( \frac{{\mathcal{I}}_{iL}^{(0)}}{r}\right) \right]\,. \label{eq:W0ij}
\end{align}

\begingroup \allowdisplaybreaks
Meanwhile, for the other part we find 
\begin{align}
    G_{ij}^{(0)}& +2 \partial_{(i} \Lambda_{j)}^{(0)} \nonumber
    \\
    =& - \sum_{l=0}^\infty \frac{(-)^l}{l!} \partial_{ijL} \left( \frac{\mathcal{F}_L^{(2)}}{r}\right) -\partial_{ijk} \left( \frac{\mathcal{P}_k^{(2)}}{r}\right)  + 2\epsilon_{km(i} \partial_{j)k} \left( \frac{\mathcal{Q}_m^{(0)}}{r}\right)\nonumber
    \\
    &\ - \sum_{l=0}^\infty \frac{(-)^l}{l!} \left(  \partial_{ikL} \left( \frac{\epsilon_{jkm} \mathcal{B}^{{(0)}}_{mL}}{r}\right) +  \partial_{jkL} \left( \frac{\epsilon_{ikm}  \mathcal{B}^{(0)}_{mL}}{r}\right) \right) \nonumber
    \\
    &+\frac{9}{5}\left[ \partial_i\left(\frac{\ddot{\mathcal{P}}^{(0)}_j}{r}\right) + \partial_j\left(\frac{\ddot{\mathcal{P}}^{(0)}_i}{r}\right) - \frac{2}{3}\delta_{ij}\,\partial_k\left(\frac{\ddot{\mathcal{P}}^{(0)}_k}{r}\right) + \frac{r^2}{18}\,\partial_{ijk}\left(\frac{\ddot{\mathcal{P}}^{(0)}_k}{r}\right) \right] \nonumber
    \\
    &\ - \sum_{l=0}^\infty \frac{(-)^l}{l!} 6a_l \left[ \partial_{iL}\left( \frac{\mathcal{I}^{(0)}_{jL}}{r} \right) + \partial_{jL}\left( \frac{\mathcal{I}^{(0)}_{iL}}{r} \right) \right] - \delta_{ij} \sum_{l=1}^\infty \frac{(-)^l}{l!} 6b_l \partial_L \left( \frac{\mathcal{I}^{(0)}_{L}}{r}\right) \nonumber
    \\
    &\ -r^2 \sum_{l=1}^\infty \frac{(-)^l}{l!} 6c_l \partial_{ijL} \left( \frac{\mathcal{I}^{(0)}_{L}}{r}\right)\,,  \label{eq:G0ij}
\end{align}
\endgroup
where
\begin{align}
    6c_l = - \frac{1}{2l+3}\,,
    \qquad
    6b_l = \frac{4(l+2)}{2l+3}\,,
    \qquad
    6a_l = \frac{6(l+3)}{(2l+5)(l+1)}\,. 
\end{align}
and where from section \ref{sec:matching} we know that 
\begin{align}
    \dot{\mathcal{B}}_{mL}^{(0)} =&\, \frac{4}{l+2} J_{\langle mL \rangle}\,,
    \\
    \ddot{\mathcal{F}}_L^{(2)} =&\,2 \mathcal{I}_{\langle L\rangle}^{(2)} - \frac{1}{3}\mathcal{H}^{(2)} \delta_{l,0} +  \frac{l(l-1)}{(2l+3)(l+2)(l+1)} \ddot{\mathcal{I}}_{kk \langle L \rangle}^{(0)} +16\frac{l-1}{l+1} \mathcal{P}_{kkL}^{(0)} \nonumber
    \\
    &+ \frac{4(l-1)}{(l+2)(l+1)} \epsilon_{mn\langle i_1} \dot{\mathcal{J}}^{(0)}_{|mn|i_2 \cdots i_l \rangle}\,.
\end{align}
We see that the last two lines of \eqref{eq:G0ij} cancel the last three lines of \eqref{eq:W0ij} when we use $\ddot{\mathcal{P}}_k^{(0)} =2\mathcal{I}_k^{(0)}$ which follows from \eqref{eq:P_k}. The matching condition thus becomes
\begin{align}
    &\sum_{l=2}^\infty \frac{(-)^l}{l!}  \partial_{ijL} \left( \frac{\mathcal{N}_L^{(2)}}{r}\right) +\sum_{l=1}^\infty \frac{(-)^l}{l!} \Bigg[\partial_{jkL} \left( \frac{\epsilon_{mik} \mathcal{D}_{mL}^{(0)}}{r} \right) +\partial_{ikL} \left( \frac{\epsilon_{mjk} \mathcal{D}_{mL}^{(0)}}{r} \right) \Bigg]= \nonumber
    \\
    & \sum_{l=1}^\infty \frac{(-)^l}{l!} \partial_{ijL} \left( \frac{\mathcal{F}_L^{(2)}}{r}\right) +\partial_{ijk} \left( \frac{\mathcal{P}_k^{(2)}}{r}\right)  - 2\epsilon_{km(i} \partial_{j)k} \left( \frac{\mathcal{Q}_m^{(0)}}{r}\right)\nonumber
    \\
    &\ + \sum_{l=0}^\infty \frac{(-)^l}{l!} \left(  \partial_{ikL} \left( \frac{\epsilon_{jkm} \mathcal{B}^{{(0)}}_{mL}}{r}\right) +  \partial_{jkL} \left( \frac{\epsilon_{ikm}  \mathcal{B}^{(0)}_{mL}}{r}\right) \right)\,. \nonumber
\end{align}
It follows from here that 
\begin{align}
    \mathcal{D}_{mL}^{(0)} &=\mathcal{B}_{mL}^{(0)} \quad \text{for} \quad l\geq 1\,,
    \\
    \mathcal{N}^{(2)}_L &=\mathcal{F}_L^{(2)}  \quad \text{for} \quad l\geq 2\,,
\end{align}
as well as
\begin{align}
    \mathcal{P}_k^{(2)}=  \mathcal{F}_k^{(2)}\, \qquad Q_m^{(0)} = \mathcal{B}_m^{(0)}\, \qquad \mathcal{F}^{(2)}=0\,.
\end{align}
From the last condition it follows that $\mathcal{H}^{(2)} = 6 \mathcal{I}^{(2)}$. One can confirm that this is indeed in agreement with the multipole expansion of \eqref{eq:EoMij2PN}.

Finally, the matching condition \eqref{eq:matchingijTT} at order $1/c$ (1.5PN order in the metric) is trivial and when we include the matching with the 1.5PN near-zone metric for the other components (which all vanish at this order) we find 
\begin{align}
   \ddot N^{(3)}_L = \ddot{\mathcal F}^{(3)}_L =0\,, \qquad
    \dot{\mathcal B}^{(1)}_{mL} = \dot D^{(1)}_{mL}=0\,,
    \qquad \mathcal P^{(3)}_k =\mathcal Q^{(1)}_k=0\,.
\end{align}

\subsection{Fall-off of near-zone potential} \label{sec:fall off}
To argue that the near-zone harmonic functions vanish in \eqref{eq:h4ijSol} we want to show that (the transverse traceless part of) the particular solution vanishes as $r \rightarrow \infty$. We note that the transverse traceless part of the particular solution in \eqref{eq:h4ijSol} is given by 
\begin{align}
    h_{\langle ij \rangle}^{(4)} =& 4P[4\pi G E_{(\sm 2)}v^{\langle i} v^{j \rangle}] + 4 \partial_{\langle i} \dot X_{j \rangle} +\frac{1}{12}  \partial_{\langle ij \rangle}  Y^{\{ 1\}}[4\pi G \ddot{E}_{(\sm 2)}] - P[U \partial_{\langle ij \rangle} U]
    \nonumber
     \\
    & + 3 P[\partial_{\langle i} U \partial_{j \rangle} U]+ \frac{1}{2}\partial_{\langle ij \rangle} Y^{\{ 0\}} [4 \pi G (E_{(\sm 2)} (2v^2-U) + 6P_{(0)})]\,.
\end{align}
We know that the Poisson integrals above all go like $r^{-1}$ as $r \rightarrow \infty$. Next, since ${Y^{\{0\}} = \mathcal{O}(r)}$ when $r \rightarrow \infty$, we see that the $\partial_{\langle ij \rangle} Y^{\{ 0\}}$--term is $\mathcal{O}(r^{-1})$. Using the same argument we naively get that $\partial_{\langle i} \dot X_{j \rangle}= \mathcal{O}(r^0)$. However, due to the time derivative on $X_i$, the leading order term in the multipole expansion vanishes\footnote{This follows from the current conservation equation.} and so in fact  $\partial_{\langle i} \dot X_{j \rangle} = \mathcal{O}(r^{-1})$. 

Finally, since $Y^{\{ 1\}}$ goes like $r^3$ for large $r$, one might naively think that the $\partial_{\langle ij \rangle}  Y^{\{ 1\}}$--term goes like $r$ as $r\rightarrow \infty$. However, this is proven wrong by a more careful analysis. If we use \eqref{eq:mult} and the leading order conservation equation ($\dot{\mathcal{I}}^{(0)} =0$) we get
\begin{align}
    \partial_{\langle ij \rangle}  Y^{\{ 1\}}[4\pi G \ddot{E}_{(\sm 2)}] = \frac{1}{2} G\partial_{\langle ij \rangle} \partial_{k l} \left( r^3 \ddot{\mathcal{I}}_{kl}\right) +\mathcal{O}(r^{-2})= \mathcal{O}(r^{-1})\,.
\end{align}
So, in the end we find that $h^{(4)}_{\langle ij \rangle}= \mathcal{O}(r^{-1})$ as $r\rightarrow \infty$.

Additionally, using $\partial_{ij} U = \mathcal{O}(r^{-3})$ as $r \rightarrow \infty$, it follows that $h^{(4)}_{\langle ij \rangle}\partial_{ij} U = \mathcal{O}(r^{-4})$ as $r \rightarrow \infty$. Therefore the Poisson integral over $h^{(4)}_{\langle ij \rangle}\partial_{ij} U$ is convergent.

\addcontentsline{toc}{section}{References}
\bibliographystyle{JHEP}
\bibliography{Biblio.bib}

\end{document}